\documentclass[12pt]{article}
\usepackage{latexsym}
\usepackage{amsmath}
\usepackage{amssymb}
\usepackage{epsfig,graphics}
\usepackage{graphicx}
\usepackage{booktabs}
\usepackage{multirow}
\usepackage{caption}
\usepackage{subcaption}
\usepackage{tikz}
\usepackage{soul}
\usepackage[
      colorlinks=true,
      linkcolor=blue,
      urlcolor=blue,
      filecolor=black,
      citecolor=red,
      ]{hyperref}

\newcommand{\be}{\begin{equation}}
\newcommand{\ee}{\end{equation}}

\numberwithin{equation}{section}

\begin{document}

\begin{titlepage}

%\vspace*{0.6in}

\begin{center}
  {\large\bf Phases of $Z(N)$ and $U(1)$ lattice gauge theories in 2+1 dimensions: \\
    spectra, string tensions, monopoles, vortices and confinement}\\
  \vspace*{0.45in}
{Andreas Athenodorou$^{a}$, Sergei Dubovsky$^{b}$, Conghuan Luo$^{c}$ and Michael Teper$^{d,e}$\\
  \vspace*{.25in}
$^{a}$ Computation-based Science and Technology Research Center, The Cyprus Institute, 20 Kavafi Str., Nicosia 2121, Cyprus\\
%\vspace*{.1in}
$^{b}$ Center for Cosmology and Particle Physics, Department of Physics, New York University New York, NY, 10003, USA\\
%\vspace*{.1in}
$^{c}$ {Department of Physics and Astronomy, University of Southern California, Los Angeles, CA 90089, USA}\\
%\vspace*{.1in}
$^{d}$ Rudolf Peierls Centre for Theoretical Physics,  Clarendon Laboratory, University of Oxford, Parks Road, Oxford OX1 3PU, UK\\
$^{e}$  All Souls College, University of Oxford, High Street, Oxford OX1 4AL, UK
}
\end{center}

\vspace*{0.4in}

\begin{center}
{\bf Abstract}
\end{center}

We determine various physical properties of $Z(N > 4)$ lattice gauge theories in 3 dimensions,
working directly in the lattice gauge theory rather than in the dual spin model. We calculate
the mass spectrum and the confining string tension in the confining phase and show that the
approach to the $U(1)$ theory is very rapid. For the lowest values of $N$ we fit the
critical exponents that govern the mass gap and string tension as we approach the deconfining
phase transition. Working mainly but not solely in $Z(6)$ we identify a number of phases and
determine which are confining. In particular, we find a center symmetric small volume regime
in which the neutral spectrum displays conformal finite size scaling. We describe the phase
structure in an effective field theory approach and compare its predictions against our numerical
results. One  major focus is to understand the mechanism driving linear confinement. For this purpose
we identify the monopole-instantons in each lattice field and the $Z(N)$ flux between them, as well
as the remaining $Z(N)$ flux that is encoded in closed centre vortex loops containing no monopoles.
Contrasting the fields that belong to the confining and non-confining phases we conclude 
that linear confinement arises from the flux associated with monopoles and not from the
closed vortex loops.

\vspace*{0.45in}

{\it E-mail:} {a.athenodorou@cyi.ac.cy, sergeidubovsky@gmail.com, \\
  luocongh@usc.edu, mike.teper@physics.ox.ac.uk}

\end{titlepage}

\setcounter{page}{1}
\newpage
\pagestyle{plain}

{\small{
\tableofcontents}}

\section{Introduction}
\label{section_intro}

As is well known, in the  $D=2+1$ $U(1)$ lattice gauge theory the interesting dynamics
is entirely driven by monopole-instantons
at weak bare coupling (neglecting lattice corrections that will become significant at small $\beta$).
For example, both the mass gap $aM_{0^{--}} \propto \beta^{1/2}\exp\{-c\beta\}$ and the confining string
tension  $a^2\sigma \propto \beta^{-1/2}\exp\{-c\beta\}$
\cite{A0a}-\cite{A1d} take a characteristic semiclassical form. 
For $Z(N)$ we have a zero temperature deconfining phase
transition at a finite value of $\beta=\beta_c(N)\stackrel{N\to\infty}{\longrightarrow}\infty$, which 
appears to be second order except for $N=3$
\cite{A2}.
As $\beta$ approaches this phase transition any
earlier $U(1)$-style exponential behaviour changes to a power law governed by the appropriate
critical exponents. For us the case of $Z(6)$ is a particularly interesting example because the
phase transition is at sufficiently weak coupling $\beta_c(N=6)\sim 3.0$, so that we can expect a range of
$\beta < \beta_c$ where dynamics approximately tracks the exponential $U(1)$ behaviour before being
captured by the power law behaviour. At the same time, this value of $\beta_c$ is not too weak 
 to be accessed
numerically. Many of our calculations in this paper will therefore focus on the case of $Z(6)$,
although we also examine other values of $N>4$, as well as $U(1)$ for comparison. 

A particular interest in $Z(N)$ theories in this paper arises from the fact
that while these theories have  monopole-instantons, just like $U(1)$, they also have closed
loops of discrete flux (`centre vortex loops'), unlike $U(1)$. They also possess various phases,
some linearly confining and some not, and so we can attempt to learn about the relative
importance of monopoles and closed vortex loops in driving linear confinement.
We recall that both monopoles and $Z(N)$ vortices have been suggested as a possible
dynamics for linear confinement in $SU(N)$ gauge theories
\cite{A3a}-\cite{A3e}.
While the $Z(N)$ lattice gauge theory is a different theory, it provides us with a laboratory in
which we can identify both types of excitations in any given lattice field configuration and so
can in principle determine their role, if any, in driving linear confinement.

To complement our initial numerical exploration of the phases of the theory we also
perform a detailed effective field theory analysis. Having specific predictions against
which to compare our calculations motivated a number of more precise numerical calculations,
and also motivated the numerical confirmation of further phases on very small volumes
and very high temperatures.

Most of the past calculations in $Z(N)$ lattice gauge theories have taken advantage
of the duality with generalised $Z(N)$ spin models
\cite{A5}
as have many $U(1)$ calculations. (See for example
\cite{A6,A7}.)
Calculations of $\beta_c(N)$ or of the confining potential can be carried out very
accurately by mapping to the dual theory. By contrast,
in this paper we shall work directly with the gauge theory, using the same techniques
that have been used in studying the physics of $SU(N)$ gauge theories
\cite{A8a}-\cite{A8d}.
In doing so we are not aiming to compete in precision for those quantities that can
be precisely calculated in the dual theories. Instead we are aiming to calculate
the broad range of physical properties of the $Z(N)$ theory that one typically
calculates in non-Abelian gauge theories.

In Section~\ref{section_prelim} we provide a brief description of the lattice theory, how we
calculate the particle (`glueball') masses and the confining string tension, and we compare
the $Z(N)$ and $U(1)$ lattice fields.
To prepare the ground for our analysis of the $Z(N)$ dynamics we describe in detail,
in Section~\ref{section_mono_vor}, the definition and construction of monopole-instanton
and vortex fields.
In Section~\ref{section_ZNtoU1} we calculate some basic physical
quantities in various $Z(N)$ gauge theories at two typical values of $\beta$ and show
that the approach to the corresponding physics of the $U(1)$ theories as $N$ increases
is remarkably precocious.
In Section~\ref{sec:EFT} we recall the large volume effective field theory description
of the dual spin model, whose renormalisation group flow provides an expectation
for how the physics of the gauge theory changes as one varies the lattice coupling.
It also provides predictions for the nature of the phase transition and for the
associated critical exponents which we calculate in Section~\ref{section_MKfits}.
In addition to this analysis of the large volume, $V\sim \infty$, and zero temperature,
$T\sim 0$, system, we also determine the predictions as one torus becomes small, i.e.
high $T$, and when two tori become small, i.e. small spatial volumes. This points to
extra phases at very small volumes and at very high temperatures which our numerical
calculations verify in  Section~\ref{section_phases}. In Section~\ref{section_MKfits} we present
some of our results for the  masses of the lightest `glueball' states and the string tension
for a range of values of $\beta$ and for various $Z(N)$ gauge theories. In the case of
$Z(5)$ and $Z(6)$ we provide some estimates of the relevant critical exponents from the way
these quantities vary as we approach the second order phase transition. And we
compare $Z(6)$ to $U(1)$, particularly as the mass gap decreases below unity in units
of the string tension. In Section~\ref{section_phases} we identify numerically various
`phases' of the $Z(N)$ theories both at low and high temperature, $T$, using $Z(6)$
as our main example. We determine which phases are linearly confining and which are not.
The ratio of the $J^{PC}=0^{--}$ and $0^{++}$ masses is found to provide a useful
order parameter for the confining phases, as does the monopole density. Of
particular interest are the small volume regime, where the neutral spectrum exhibits conformal finite size scaling,
and the deconfined high $T$ phase, that exhibits spatial confinement, which one
encounters as one shrinks the volume or the temporal torus respectively. Equally
interesting are additional small volume and high $T$ phases that one encounters as we
make $V$ much smaller or $T$ much higher and which are predicted within the effective
field theory with appropriately small tori. Recalling that in
non-Abelian gauge theories the spontaneous breaking of the (one-form) center symmetry
provides a simple and easily calculable order parameter that signals high $T$
deconfinement, we examine in Section~\ref{subsection_symbreak} the behaviour of the global
center symmetry in the various $Z(N)$ phases. In the $Z(N)$ theory the flux is necessarily
carried by vortices which we separate into two types: open vortices that begin and end on
(anti)monopoles and closed vortices that form closed loops that do not pass through monopoles.
In Section~\ref{section_vortices} we calculate the length and number distributions of both
kinds of vortices in the various phases of the theory, in order to see if one or the other
is associated with linear confinement. In Section~\ref{appendix_D} we discuss the possible roles
of monopoles and vortices in producing a confining string tension and we argue that at low
temperatures a necessary condition for closed vortex loops to do so is that there must be a
percolating closed vortex loop in almost every lattice field, a possibility that we investigate
numerically in Section~\ref{section_vortices}. Finally, Section~\ref{section_discuss} summarises the
various calculations in this paper and draws some conclusions. In addition there are several
appendices containing more technical details.

A number of the numerical calculations in this paper were previously presented and discussed
in~\cite{A8e}.

During the course of this work a paper appeared
\cite{A9}
addressing similar questions about the role of monopoles and/or center vortices 
in generating linear confinement in various theories including the $Z(N)$ gauge
theories we consider here. The methods are very different to ours but the
conclusions, where we overlap, are broadly similar, providing a very useful
complementary perspective on the physics of these theories.

\section{Preliminaries}
\label{section_prelim}

\subsection{Lattice setup}
\label{section_lattice}

We work with the $D=3$ Euclidean field theory on a periodic $L_1\times L_2\times L_3$ lattice
with the lattice spacing labelled by $a$ and with the coordinates of the sites
by $(x_1,x_2,x_3)$ in lattice units. We also use the labels
$(x_1,x_2,x_3) \leftrightarrow (x,y,t)$ and $L_1,L_2,L_3 \leftrightarrow L_x,L_y,L_t$
with sometimes $t$ replaced by $z$ and $L$ replaced by other labels.
The fields $U_l$ live on the links $l$ of the cubic lattice, where $l$ is a shorthand for
$(\mu,x_1,x_2,x_3)$, with
$\mu\in [1,3]$ being the direction of the link and $(x_1,x_2,x_3)$ being the site from
which the link emanates in the positive direction. We use the labels $U_l$ and
$U_{\mu}(x_1,x_2,x_3)$ or $U_\mu(x)$ interchangeably.
The $Z(N)$ fields are phases that take values in $Z(N)$,
i.e. $U_l = \exp\{i\theta_l\} = \exp\{i2\pi n/N\}$ with $n \in [0,N-1]$.
The $U(1)$ fields are phases that take values in $U(1)$,
i.e. $U_l=\exp\{i\theta_l\}$ with $\theta_l \in (-\pi,\pi]$.
For links that are traversed backwards the field is conjugated, $U_l\to U_l^\star$.
Our lattice action involves the phase $U_p$ associated with the plaquette (elementary square)
labelled by $p \leftrightarrow (\mu,\nu;x,y,t)$ where $\mu<\nu$ defines the plane of the plaquette
and $(x,y,t)$ the site from which the plaquette emanates in the positive $\mu,\nu$ directions.
If the perimeter of the plaquette $p$ consists of the links $l_1,l_2,l_3,l_4$ in order, with
{\bf $l_1,l_2$} in the positive $\mu,\nu$ directions, then we define the plaquette
phase $U_p$ by $U_p = U_{l_1}U_{l_2}U_{l_3}^\star U_{l_4}^\star = \exp\{i\theta_p\}$ with
$\theta_p = \theta_{l_1}+\theta_{l_2}-\theta_{l_3}-\theta_{l_4}$.
We shift $\theta_p$ by a multiple of $2\pi$ to obtain its principal value
$\bar{\theta}_p\in(-\pi,\pi]$. This is the magnetic flux through the plaquette $p$.

The partition function we use is
%{\bf eqn changed}
%
\be
Z = \int \prod_l d\theta_l \exp\{-\beta \sum_p (1-\mathrm{Re} Up)\}
= \int \prod_l d\theta_l \exp\{-\beta \sum_p (1 - \cos\theta_p)\}
\label{eqn_Z}
\ee
which is just the standard Wilson plaquette action with $\beta$ the inverse coupling. With
this action the theory has a local gauge invariance. The $Z(N)$ gauge theory has a well-known
strong/weak coupling duality with $Z(N)$ spin models where $\beta$ becomes the coupling
\cite{A5}.
In this paper we work entirely with the local gauge theories rather than with the dual
spin models.

The above choice of assigning the group elements as the degrees of freedom rather than
the non-compact Lie algebra elements is not anodyne. It leads to the fact that a flux
of $2\pi$ is invisible and hence we can have Dirac strings, monopole-instantons and
linear confinement. Non-compact lattice $U(1)$ theories are very different theories
with none of these interesting physical properties.

Our computations employ a standard Metropolis algorithm for the $Z(N)$ theories. Since we
focus here on small $N$, e.g. $N=6$, we simply update a link field by offering one of the
$N$ fields to the Metropolis algorithm as an update. In $U(1)$ we have sometimes used a
tuned Metropolis and sometimes a heatbath. In $U(1)$ we have tested including the obvious  
over-relaxation step and find that it increases the efficiency significantly, just as in
non-Abelian gauge theories. However we have not incorporated this in most of the calculations in
this paper. When we have updated all the links of the lattice we say that we have performed
a single sweep. Our calculations typically involve $O(10^5)$ sweeps to `thermalise' the
field starting from some simple field, e.g. $U_l=1\, \forall l$, followed by $O(10^6)$ or
$O(10^7)$ sweeps from which we extract our measurements, typically taken every 20 sweeps.

%{NEW}
Since most of our calculations are in the $Z(6)$ theory it is worth seeing how efficient
our Metropolis algorithm is for $Z(6)$. We recall that we use any of the $Z(6)$ phases,
chosen at random, when offering a change of phase on a link. We then repeat the attempt to
change the link phase 5 times before moving on to the next link. Since the minimum change
is fixed at $2\pi/6$ the probability of accepting the change will decrease with increasing
$\beta$. In Table~\ref{table_Nhits_beta_Z6} we show what is the probability that a change
of the link phase is accepted after the 5 tries, i.e. after one sweep. This also equals the
average number of link phases that are changed in one sweep. Since we typically perform
measurements every 20 sweeps we see that typically almost all link phases will have been
changed between neighbouring measurements for $\beta\leq 2.90$. However for $\beta>3.20$
the number of sweeps needed to change the field becomes rapidly much larger. Indeed
for $\beta=4.50$ we need about 1000 sweeps. This is an aspect of critical slowing down 
(and indeed only one amongst others). At large $\beta$ only the smallest phase changes
occur and so we can limit the choice of trial phases to $\pm 2\pi/6$ thus gaining a factor
of $\sim 2.5$ in the probabilities listed in the Table. In addition in $U(1)$ one finds
that including overrelaxation steps is very worthwhile. Although this does not work in
$Z(N)$ because it leads to a phase that is not in $Z(N)$, this phase will lie between
two $Z(N)$ phases and one can try choosing one of those with a Metropolis step. However in this
paper we do not attempt to incorporate either of these `speed-up' tactics.

\begin{table}[htb]
\centering
\begin{tabular}{|c|c|c|c|} \hline
\multicolumn{4}{|c|}{probability link change per sweep in $Z(6)$}   \\ \hline
$\beta$  & change prob  & $\beta$  & change prob  \\ \hline
1.60  & 0.53  & 3.20 & 0.021   \\
1.90  & 0.36  & 3.60 & 0.0064  \\
2.20  & 0.26  & 4.00 & 0.0023  \\
2.60  & 0.15  & 4.50 & 0.0007  \\
2.90  & 0.07  &  &   \\ \hline
\end{tabular}
\caption{The probability of changing the phase on a given link
after 5 Metropolis attempts at various values of $\beta$ in $Z(6)$.}
\label{table_Nhits_beta_Z6}
\end{table}
%{ENDNEW}

%
%
\subsection{Calculating the glueball spectrum}
\label{subsection_G}

We shall give a brief summary here. For more details, and caveats,
see for example the discussion of the very similar $SU(N)$ calculations in
\cite{A8a}.

Let ${\cal{C}}(x)$ be a closed and contractible space-like path on the lattice that
begins and ends at the site $x$. Let $\Phi_{\cal{C}}(x)$ be the operator obtained
by taking the product of the phases on the links that form  $\cal{C}$.
Since these phases commute $\Phi_{\cal{C}}(x)$ is gauge invariant. From now on we
will usually sum our operators over all the spatial sites, so that we have
$p=0$ operators at time $t$, which we label $\Phi_{\cal{C}}(t)$. We can decompose
the correlator of this operator in terms of the energy eigenstates
$|n\rangle$ and the eigenvalues $E_n$ in the standard way
\begin{equation}
  C(t)
  =
  \langle \Phi^\dagger(t)\Phi(0)\rangle
  =
  \sum_n |\langle n|\Phi|vac \rangle|^2 \exp\{-E_nt\}
  \stackrel{t\to\infty}{=}
  |\langle 0|\Phi|vac \rangle|^2 \exp\{-aE_0n_t\}.
\label{eqn_Mcor}
\end{equation}
where  $t=an_t$, $|n=0\rangle$ denotes the lightest state such that
$\langle 0|\Phi|vac \rangle \neq 0$, i.e. which has the same quantum numbers as $\Phi$, 
and $aE_0$ is the energy of that lightest state. We will refer to it as a glueball
although for some quantum numbers it may be a multiparticle state and in some phases
may be an extended rather than particle-like state. Since $n_t$ is
our lattice variable we obtain the energy in lattice units as $aE_0$. By taking linear
combinations of rotated operators and adding/subtracting reflections we can form
operators that belong to the irreducible representations of the lattice rotation group.
The theories we consider here have a continuum limit in the sense that $am_G\to 0$
as $\beta$ is suitably varied and in that limit we recover the full rotation group.
Ideally we should label the states we calculate by the specific spin $J$ and parity
$P$ that the state extrapolates to in that limit. In practice we only do so for the
important states and the others we label by the lowest value of $J$ that
contributes to that lattice representation. In addition the real part is $C=+$
and the imaginary part is $C=-$.
So to obtain the lightest mass with specific $J^{PC}$ quantum numbers
we simply take correlators of operators with those quantum numbers. Excited
states will be obtained through the standard variational extension of
eqn(\ref{eqn_Mcor}), as in
\cite{A8a}.

Our Monte Carlo calculation of the correlator in eqn(\ref{eqn_Mcor}) has
statistical errors that are roughly independent of $t$, while the exact correlator
decreases exponentially in $t$, so if the asymptotic exponential
is to be visible we need an operator with a large enough overlap onto the ground
state that this asymptotic exponential already  dominates the correlator at small $t$.
This can usually be achieved by using operators that are iteratively `blocked'
\cite{A8a,A8d,A10a,A10b}.
(A useful improvement in the blocking of $Z(N)$ fields is outlined
in Appendix~\ref{appendix_A}.)
To check the credibility of the identification of an asymptotic exponential
it is useful to define an effective energy
\begin{equation}
  \frac{C(n_t)}{C(n_t-1)}
  =
  \frac{\langle \Phi^\dagger(n_t)\Phi(0)\rangle}{\langle \Phi^\dagger(n_t-1)\Phi(0)\rangle}
  =
  \exp\{-aE_{eff}(n_t)\}
  \stackrel{n_t\to\infty}{\to}
  \exp\{-aE_{0}\}
\label{eqn_Eeff}
\end{equation}
which approaches the ground state energy $aE_{0}$ with the quantum numbers of
the operator $\Phi$ at large enough $n_t$.
If we observe  a plateau in the values of $aE_{eff}(n_t)$ for $n_t \geq n_0$ then
we obtain an estimate of the energy $aE_{0}$ from a single exponential fit
for  $n_t \geq n_0$ . On a periodic finite lattice we replace the exponential
in the above by an appropriate cosh function.
Since the statistical error on  $aE_{eff}(n_t)$
grows exponentially in $n_t$ it is clear that our calculations of masses
and energies will be most reliable for the states that are simultaneously
quite light and have a large overlap onto our basis of operators.

%{NEW}
A caveat is appropriate when  the mass is extremely light in lattice units.
To avoid finite volume and finite temperature corrections, the lattice
spatial volume and temporal extent should
be correspondingly large, ideally several Compton wavelengths. This can
be computationally challenging because of the large lattice size but more
importantly because the long range correlations may undermine the effective  
ergodicity of the numerical calculation (critical slowing down). This can
affect the reliability of our mass calculation, particularly if the overlap
onto the best operator is not large, so that we can only extract the mass
at large $n_t$. In the cases where we believe this may be an issue in our
calculations, we will alert the reader.
%{ENDNEW}

We recall that in the $U(1)$ theory at $T=0$ and in a large enough volume
the mass gap has quantum numbers $0^{--}$ and other states are 
multiparticle states of this one (up to lattice spacing corrections).
To see whether this is also the case in $Z(N)$ theories we have 
calculated the low-lying spectrum in all irreducible representations
in a number of cases. Where the state is a single particle we expect
to have a sizable overlap onto our variational basis of operators with an
effective energy  $aE_{eff}(n_t)$ that exhibits a plateau starting at small
values of time separation $n_t$. Where the lightest state is a multiparticle 
state there will be nearby states with differing relative momenta which form a
continuum spectrum in the infinite volume limit. In such a situation one must go
to large $n_t$ in order to filter out these nearby states and determine the
lightest energy {\bf $aE_{0}$}. In this case the normalised overlap,
$|\langle 0|\Phi|vac \rangle|^2/\sum_n|\langle n|\Phi|vac \rangle|^2$
will inevitably be quite small, and because the error-to-signal ratio
grows exponentially with $n_t$ the mass determination becomes less reliable.
One can imagine a dedicated calculation where one includes operators
that are designed to include multiparticle states with various relative
momenta but we do not pursue that here. 

In Table~\ref{table_Z6_glueballs} we show  the masses of the lightest states
in each irreducible representation, as well as the first excited $0^{--}$,
for the case of $Z(6)$ on a $48^3$ lattice at $\beta=2.20$,
which is roughly in the middle of the range of $\beta$ of interest in this
paper. We also give the normalised overlap for each state.
The spatial lattice size is large in units of the mass gap and the
temperature, $aT/aM_{0^{--}} \simeq 0.1$, is close to zero.
We see that the only state with a large overlap is the lightest
$0^{--}$ state. The lightest $0^{++}$ energy is consistent with
being that of two $0^{--}$ particles with zero momenta.
The first excited  $0^{--}$ energy is consistent with
being that of three $0^{--}$ particles with zero momenta.
The other states have small overlaps and larger energies indicating that they
are scattering states and also that the systematic error associated
with identifying the effective mass plateau is no doubt much larger than
the stated errors. (The $J=1$ states have such small
overlaps that the listed energies for those states are not meaningful.)
We conclude that the spectrum of $Z(6)$ is similar to that of $U(1)$:
there is the $J^{PC}=0^{--}$ mass gap and all other states are
multiparticle states composed of this particle (up to small lattice
spacing corrections).

As an aside we note that the spectrum in Table~\ref{table_Z6_glueballs}
shows that the mass gap is indeed $J=0$ in the continuum limit. The reason
we can claim this is
that in $D=2+1$ we have parity doubling for $J\neq 0$ in the continuum limit,
so if the mass gap were, say, $4^{--}$ rather than $0^{--}$ then
we would expect a state corresponding to the $4^{+-}$ of  nearly
the same mass (up to small lattice spacing corrections) in the irreducible
representation that we label by $0^{+-}$. This is very clearly not the case.
A similar argument applies to the $0^{++}$ state: we see no state
in the $0^{-+}$ representation with a similar mass.

Because the only glueball particle in $Z(N)$ gauge theories is the
$0^{--}$ ground state, we shall only present results for that particle
and for the $0^{++}$ ground state. Whether the ratio of the $0^{++}$ and $0^{--}$
masses is $\sim 2$ will turn out to be useful in indicating whether we are in the
normal $T\sim 0, V\sim \infty$ phase or not. (Note that we shall often use the
label `masses' for the energies of what are, for example, multiparticle states.)

\begin{table}[htb]
\centering
\begin{tabular}{|ccc|ccc|} \hline
\multicolumn{6}{|c|}{ $Z(6)$ : `glueball' masses at $\beta=2.20$} \\ \hline
$J^{PC}$  & $aM$ & overlap & $J^{PC}$ & $aM$ & overlap \\ \hline 
$0^{--}$  & 0.217(2)  & 0.95  & $2^{--}$    & 0.786(13) & 0.38   \\
$0^{--\star}$ & 0.65(2)  & 0.50  & $2^{+-}$  & 0.83(4)  & 0.37   \\
$0^{++}$  & 0.447(14) & 0.66  & $1^{\pm +}$  & 1.24(9)  & 0.06   \\
$0^{-+}$  & 0.73(7)   & 0.23  & $1^{\mp +}$  & 1.49(9)  & 0.14   \\
$0^{+-}$  & 0.98(3)   & 0.28  & $1^{\pm -}$  & 1.34(6)  & 0.14   \\
$2^{++}$  & 0.54(3)   & 0.34  & $1^{\mp -}$  & 1.48(7)  & 0.20   \\
$2^{-+}$  & 0.641(10) & 0.46  &   &   &    \\ \hline
\end{tabular}
\caption{Masses of lightest states in the various irreducible representations
  for $Z(6)$ at $\beta=2.20$ on $48^3$ lattices. A `$\star$' denotes the first
  excited state. The $J^{PC}$ label corresponds to the smallest $J$
  in that irreducible representation considered as a subgroup of the
  continuum rotation group.} 
\label{table_Z6_glueballs}
\end{table}

In calculating glueball masses it is important that the volume should be large
enough that the associated systematic error is not larger than the quoted
statistical error. In Appendix~\ref{appendix_B} we perform a set of calculations
that address this issue. We also address there the similar errors that arise in the
calculation of the confining string tension, to which we now turn.

\subsection{Calculating the string tension}
\label{subsection_K}

To calculate the confining string tension we calculate the energy 
of a confining flux tube that winds around, say, the $x$ direction
of our finite periodic lattice. If this length is $l$ we denote this
energy by $E_f(l)$. The calculation is the same as described above for
the glueballs except that the operators are built on curves $\cal{C}$
that are closed but non-contractible: they wind once around a spatial torus.
For large $l$ we can obtain the string tension  $\sigma$ from the fact that
$E_f(l)\to \sigma l$ as $l\to\infty$. However since  $E_f(l)$ becomes large
at large $l$, and so difficult to calculate reliably, we will in practice
calculate  $\sigma$ from intermediate values of $l$ where higher order
corrections to the linear behaviour may be significant. These higher
order corrections are accurately given by the formula
\begin{equation}
  E_f(l)
  =
  \sigma l \left(1-\frac{\pi}{3\sigma l^2}\right)^{\frac{1}{2}}
\label{eqn_NG}
\end{equation}
which encodes all the known universal corrections
\cite{A11aa,A11a,A11b,A11c}
and which is known to work well in $SU(N)$
\cite{A12a,A12b,A12c,A12d}
and $SO(N)$ gauge theories
\cite{A13a,A13b}
down to small values of {\bf $l\surd\sigma$}. However this formula assumes
that the lattice length transverse to the string, $l_\perp$, is large enough,
and for small $l$ this typically means $l_\perp \gg l$. 
In Appendix~\ref{appendix_B} we perform calculations at a representative
value of $\beta$ to determine how large $l_\perp/l$ needs to be, as a function
of $l$, for both $U(1)$ and $Z(6)$. And we then determine the smallest value
of $l\surd\sigma$ at which eqn(\ref{eqn_NG}) holds accurately enough for the
purposes of our calculations in this paper. At the same time this will allow
us to validate the presence of at least the lowest order universal correction
in eqn(\ref{eqn_NG}).

Since the calculation of the flux tube energy is the same as that for glueballs,
except for the type of operator used, the same caveat applies: when the energy
is very small in lattice units and the overlap is not good, the calculation
becomes challenging and less reliable. We shall alert the reader whenever this
caveat becomes relevant.

Note also that for eqn(\ref{eqn_NG}) to be valid, one needs to be in the regime of validity of the effective string theory, which in particular implies that $ml\gg1$, where $m$ is the mass of the lightest glueball. Given that, unlike in non-Abelian gluodynamics,  the mass gap in the Polyakov $U(1)$ model  is parametrically small compared to the string tension $m/\sqrt{\sigma}\ll 1$, one may expect to observe significant deviations from eqn(\ref{eqn_NG}) both in $U(1)$ and $Z(N)$ models. The corresponding modification of eqn(\ref{eqn_NG}) has recently been discussed in \cite{A24}. However, as we will discuss in detail later, in our simulations we achieve only moderately small values of $m/\sqrt{\sigma}\sim 1/2$, so that eqn(\ref{eqn_NG}) is adequate for our purposes.

\subsection{Z(N) and U(1) lattice fields}
\label{section_fields}

The physics of $U(1)$ fields in $D=2+1$ is largely understood; much of it can be
calculated analytically
\cite{A0a}-\cite{A0g}
and this has been complemented by extensive numerical work, e.g.
\cite{A1a}-\cite{A1d}.
The fields on the links are continuous and can be thought of as (exponentials of)
gauge potentials. The plaquette angle, $\theta_p$, is then the integral of the
gauge potential around the perimeter of the plaquette, i.e. the magnetic flux
through the plaquette $p$ if we think of the $D=2+1$ $U(1)$ fields as being
static 3 dimensional magnetic fields (as we shall do in this paper).
%The fact that the gauge potentials are
%only defined on the lattice links allows us to have Dirac strings without
%singular potentials, and hence allows magnetic monopoles to be present in these
%gauge fields. 
Writing the plaquette angle as a principal value plus an integer multiple of
$2\pi$, compactness of the $U(1)$ link variables makes the integer part
invisible to the Wilson action. This integer part is the lattice Dirac string,
whose endpoints are magnetic monopoles.
In $D=2+1$ a symmetric monopole  field is  a minimum of
the action, i.e. an instanton. For brevity we shall usually refer to a
monopole-instanton as a monopole.

The $Z(N)$ fields should approach the $U(1)$ fields as $N\to\infty$, albeit not
uniformly. At smaller $N$ there must be some differences. Unlike $U(1)$ there
is a smallest non-zero plaquette angle, $2\pi/N$, and a corresponding smallest
non-zero value for the plaquette action. As $\beta$ increases the fields will
consist of loops of plaquettes that mostly carry the minimal flux. One
readily sees that the flux is conserved.
% up to multiples of $2\pi$ (which can be considered to be Dirac strings that are invisible to the action). 
The
action of such a loop of flux is
$\beta(1-\cos\{2\pi/N\})\stackrel{N\to\infty}{\simeq} 2\beta(\pi/N)^2$
per plaquette, and so this acts to suppress the probability of a loop of length $l$
as $\propto \exp\{-\beta l (1-\cos\{2\pi/N\}) \}$. In compensation the number of
loops of length $l$ (starting from a given site) is roughly
$\propto \exp\{+c^\prime l\}$ with $c^\prime > 0$. So there is a phase transition
at $\beta=\beta_c = c^\prime /(1-\cos\{2\pi/N\})$. For $\beta<\beta_c$
the vacuum contains arbitrarily long loops of flux, which can drive physics
on long distance scales, while for $\beta>\beta_c$ the vacuum contains only
small loops of flux and hence any `physics' is on the scale of the lattice cutoff.
This is essentially a `freeze out' transition. It is seen in Monte Carlo
calculations of the dual spin theory as a second order transition. As predicted
above, one finds $\beta_c \propto 1/(1-\cos\{2\pi/N\})$ to a very good approximation
even at small values of $N$. For example the observed values of $\beta_c$
for $Z(6)$ and $Z(5)$ are in the ratio
$\beta_c(N=6)/\beta_c(N=5) \simeq 3.00683/2.1796 \simeq 1.3795$ versus
$(1-\cos\{2\pi/5\})/(1-\cos\{2\pi/6\}) \simeq 1.3820$. We note, by way of
comparison, that the asymptotic $\propto N^2$ dependence would have predicted
a ratio of $1.44$.

\section{Vortices and monopoles on the lattice}
\label{section_mono_vor}

We are in $D=3$ Euclidean dimensions on a cubic lattice with spacing $a$. The
fields are phases $U_l=\exp\{i\theta_l\}$ on the links $l$ of the lattice
with $U_l\in U(1)$ or $U_l\in Z(N)$. In the path integral we sum (or integrate)
over the fields $U_l$ or equivalently over $\theta_l\in[0,2\pi)$ for $U(1)$ 
and $\theta_l = 2\pi n/N,\, n\in[0,N-1]$ for $Z(N)$. For $U(1)$ the angle
$\theta_l$ becomes the gauge potential $A_\mu(x)$ in the naive $\beta\to\infty$
continuum limit so a natural definition of the  flux out of the plaquette
is the path ordered sum of the angles around the plaquette. We adopt this as
the definition of `magnetic' flux for $Z(N)$ theories as well. One can readily see
that with this definition the total outward magnetic flux from a lattice cube is
zero: magnetic flux is conserved.  \\

\subsection{Vortices}
\label{subsection_vor}

For $Z(N)$ the absolute value of the flux through a plaquette has a minimum non-zero value $2\pi/N$. 
We call this our unit vortex flux piercing the plaquette. If a plaquette has $2\pi n/N$
units of flux we consider that to be $n$ unit vortex fluxes. From now on when we refer to
a vortex it is to be understood to be a unit flux vortex unless explicitly stated otherwise.
We can assign all the fluxes into closed loops of unit flux. (They must close by flux
conservation.) That is to say, a $Z(N)$ lattice field consists of some collection of
closed loops of unit flux.

%NEW
The definition of the vortex loops becomes more elegant and transparent if we map
the vortices onto the dual lattice whose sites are at the centers of the cubes of
our lattice. A link on the dual lattice passes through the center of a plaquette
on the original lattice and we assign the magnetic flux through the plaquette to
this dual link. If we change the phase on a link of the original lattice by $2\pi n/N$
this creates a flux of $2\pi n/N$ through the four plaquettes containing that link
and hence a corresponding flux around the plaquette on the dual lattice that is
pierced by the changed link on the original lattice. This is a closed loop and as the
elementary update step is iterated throughout the lattice the resulting elementary
closed loops of flux can overlap leading to larger closed loops on the dual lattice.
There is clearly a random element in this process and in our discussions below we shall
sometimes talk of the closed loops of flux in terms of a random walk. While this simple
description can provide a heuristic understanding and may be a good approximation
in many contexts, it is important to keep in mind that it is not a precise
description and may be occasionally misleading.  

We shall henceforth represent vortex loops as closed paths on the dual lattice.
Several unit vortices may share a dual link.
%\ENDNEW
The decomposition into closed loops is not unique. For example, if two separated vortices
merge into the same plaquette and subsequently separate out again, there is an ambiguity
in choosing which closed loops to assign them to. We make a choice that is essentially
random. This is in fact a minor ambiguity: multiple fluxes through a plaquette are
rare. We see this in Table~\ref{table_Z6plaqhist} where we show the fraction of plaquettes
carrying various units of flux on lattices at various values of $\beta$ in $Z(6)$.
(The flux is modulo $2\pi$: a $2\pi$ flux is invisible to the action and, as we shall
shortly see, can be thought of as an invisible Dirac string which we choose to ignore.)
More generally the ambiguity arises when we have more than 2 occupied dual links
attached to a dual site, e.g. when two vortices cross at right angles. We show in
Table~\ref{table_Z6dualsites} how the fraction of dual sites varies according to the
number of vortices ending or beginning at that site for a number of values of $\beta$.
We see that the fraction for which this number is $\geq 4$ is usually significant.
The physical significance of the values of $\beta$ in Table~\ref{table_Z6plaqhist} is as
follows. At $\beta=1.80,1.90$ the $Z(6)$ theory is in the phase where it is very similar to the
$U(1)$ theory with the mass gap and string tension decreasing exponentially with $\beta$.
At $\beta=2.15,2.20$ we are in a region where the mass gap is transitioning from the
$U(1)$-style exponential behaviour to being captured by the second order phase transition
at $\beta=\beta_c\simeq 3.0$. At $\beta=2.60$ we are well in the region where the mass gap
and string tensions decrease as powers of $(\beta_c-\beta)$ with the powers determined
by the critical exponents of the 2nd order phase transition. At $\beta=2.95$ the $80^2100$
lattice we are using has entered a conformal-like small volume phase. At $\beta=3.05$
we are in the center-symmetry broken phase just beyond the phase transition at $\beta_c$.
This covers the main region of $\beta$ of interest in this paper, and as we see the fluxes
through the plaquettes are almost entirely single vortices, so that the dual links
nearly always carry single vortices, but the number of crossing vortices, where there
is necessarily an ambiguity, is usually significant. This creates an additional
uncertainty when analysing the distribution of vortices on a single lattice field,
and is best dealt with by averaging over an ensemble of fields which may
average out this ambiguity for most purposes.

\begin{table}[htb]
\centering
\begin{tabular}{|c|cccc|} \hline
  \multicolumn{5}{|c|}{$Z(6)$: fraction of plaquettes with flux $2n\pi/6$} \\ \hline
$\beta$ & $0$  &  $2\pi/6$ &   $4\pi/6$  &   $6\pi/6$  \\ \hline
 1.80    &  0.621  & 0.353   & 0.0236    & 0.0025  \\
 2.20    &  0.723  & 0.270   & 0.0066    & 0.00026  \\
 2.60    &  0.819  & 0.179   & 0.0015    & 0.00002  \\
 2.95    &  0.923  & 0.076   & 0.0002    & $<10^{-6}$  \\
 3.05    &  0.959  & 0.041   & 0.00006   & $<10^{-6}$  \\    \hline
\end{tabular}
\caption{Fraction of plaquettes in $Z(6)$ with flux $2n\pi/6$ (modulo $2\pi$)
  on fields with no cooling.  }
 \label{table_Z6plaqhist}
\end{table}

\begin{table}[htb]
\centering
\begin{tabular}{|c|cccc|} \hline
  \multicolumn{5}{|c|}{$Z(6)$: fraction of dual sites with $n$ vortices} \\ \hline
$\beta$ & $n=0$  &  $n=2$ &   $n=4$  &   $n=6$  \\ \hline
 2.15    &  0.278  & 0.562   & 0.149     & 0.0105  \\
 2.60    &  0.504  & 0.446   & 0.049     & 0.0010  \\
 2.95    &  0.778  & 0.213   & 0.009     & 0.00006  \\
 3.05    &  0.879  & 0.118   & 0.003     & 0.000014  \\    \hline
\end{tabular}
\caption{Fraction of dual sites in $Z(6)$ with $n$ vortices entering or leaving
  the site. On fields with no cooling.  }
 \label{table_Z6dualsites}
\end{table}

\begin{figure}[h]
\centering
\setlength{\unitlength}{0.35cm}
\begin{picture}(27,20)(0,-12)

\put(1.0,1.0){\line(1,0){5.0}}
\put(1.0,1.0){\line(1,1){2.0}}
\put(3.0,3.0){\line(1,0){5.0}}
\put(6.0,1.0){\vector(1,1){2.0}}

\put(1.0,6.0){\line(1,0){5.0}}
\put(1.0,6.0){\line(1,1){2.0}}
\put(3.0,8.0){\line(1,0){5.0}}
\put(6.0,6.0){\line(1,1){2.0}}

\put(1.0,1.0){\line(0,1){5.0}}
\put(3.0,3.0){\line(0,1){5.0}}
\put(6.0,1.0){\line(0,1){5.0}}
\put(8.0,3.0){\line(0,1){5.0}}

\put(7.7,2.0){$\frac{\pi}{3}$}

\put(7.0,4.5){\line(1,0){2.0}}
\put(9.5,4.5){\line(1,0){2.0}}
\put(11.6,5.0){$B=\frac{\pi}{3}$}
\put(12.0,4.5){\vector(1,0){1.0}}
\put(13.0,4.5){\line(1,0){1.0}}
\put(14.5,4.5){\line(1,0){2.0}}
\put(17.0,4.5){\line(1,0){2.0}}
\put(19.5,4.5){\line(1,0){2.0}}
\put(22.0,4.5){\line(1,0){2.0}}
\put(24.5,2.0){\line(0,1){2.0}}
\put(24.5,-0.5){\line(0,1){2.0}}
\put(24.5,-3.0){\line(0,1){2.0}}
\put(24.5,-3.5){\vector(0,-1){1.0}}
\put(25.0,-5.5){$B=\frac{\pi}{3}$}
\put(24.5,-4.5){\line(0,-1){1.0}}
\put(24.5,-8.0){\line(0,1){2.0}}
\put(24.5,-10.5){\line(0,1){2.0}}
\put(4.5,-10.5){\line(1,0){2.0}}
\put(7.0,-10.5){\line(1,0){2.0}}
\put(9.5,-10.5){\line(1,0){2.0}}
\put(12.0,-10.5){\line(1,0){1.0}}
\put(14.0,-10.5){\vector(-1,0){1.0}}
\put(12.0,-11.5){$B=\frac{\pi}{3}$}
\put(14.5,-10.5){\line(1,0){2.0}}
\put(17.0,-10.5){\line(1,0){2.0}}
\put(19.5,-10.5){\line(1,0){2.0}}
\put(22.0,-10.5){\line(1,0){2.0}}
\put(4.5,-10.0){\line(0,1){2.0}}
\put(4.5,-7.5){\line(0,1){2.0}}
\put(4.5,-5.0){\vector(0,1){1.0}}
\put(1.5,-4.5){$B=\frac{\pi}{3}$}
\put(4.5,-4.0){\line(0,1){1.0}}
\put(4.5,-2.5){\line(0,1){2.0}}
\put(4.5,-0.0){\line(0,1){2.0}}

\put(11.6,5.0){$B=\frac{\pi}{3}$}

\put(11.0,1.0){\vector(1,1){2.0}}
\put(16.0,1.0){\vector(1,1){2.0}}
\put(21.0,1.0){\vector(1,1){2.0}}
\put(6.0,-4.0){\vector(1,1){2.0}}
\put(11.0,-4.0){\vector(1,1){2.0}}
\put(16.0,-4.0){\vector(1,1){2.0}}
\put(21.0,-4.0){\vector(1,1){2.0}}
\put(6.0,-9.0){\vector(1,1){2.0}}
\put(11.0,-9.0){\vector(1,1){2.0}}
\put(16.0,-9.0){\vector(1,1){2.0}}
\put(21.0,-9.0){\vector(1,1){2.0}}

\end{picture}
\caption{A simple example of a vortex line in $Z(6)$ theory.}
\label{fig:vortex}
\end{figure}
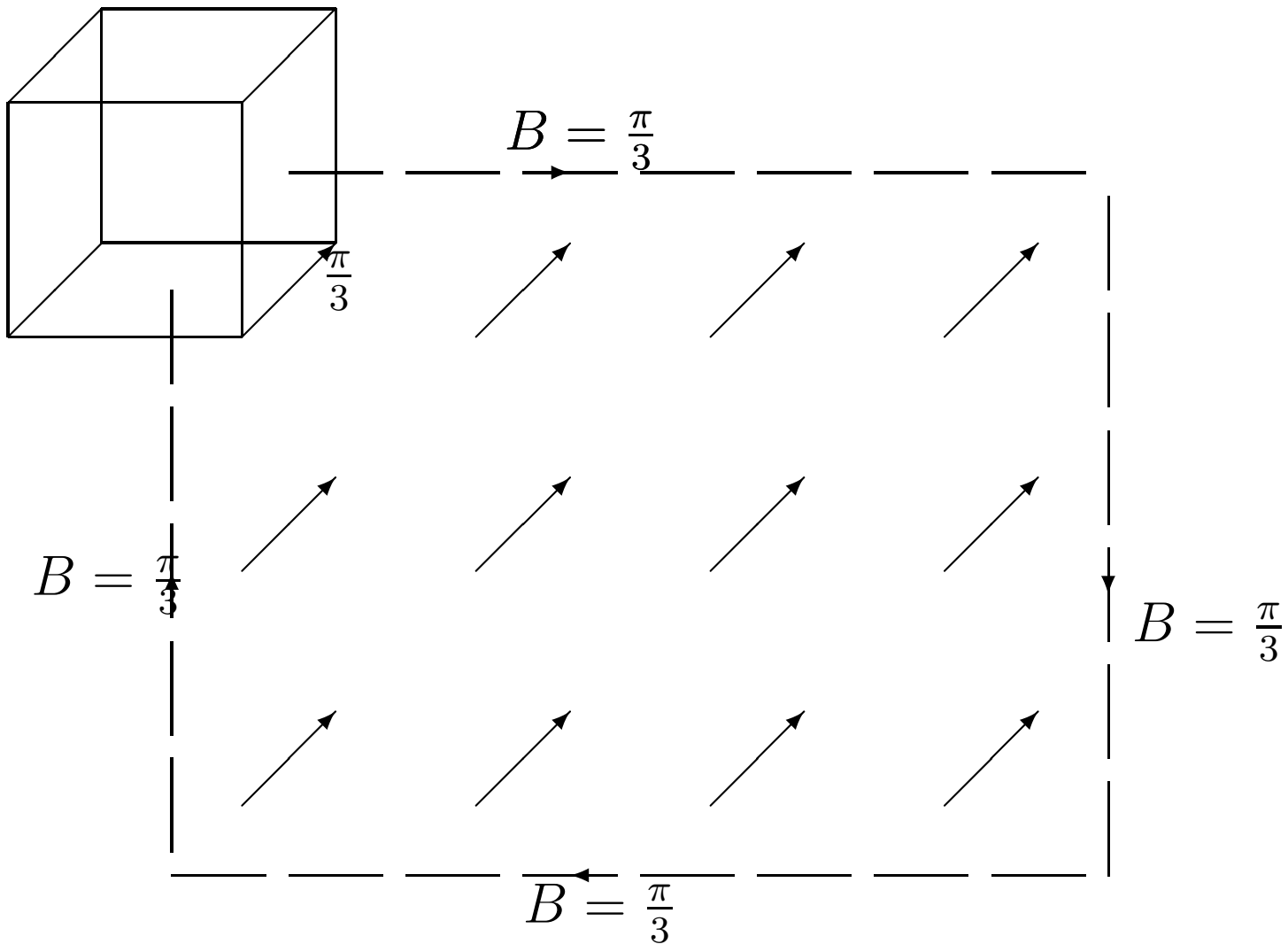

We provide an illustration of  a closed vortex on our cubic lattice in Fig.~\ref{fig:vortex}.
We have $Z(6)$ in mind although generalisations to $Z(N)$ or $U(1)$ should be obvious.
For simplicity we consider a lattice where initially all $U_l=1$ i.e. a flat field.
Then we multiply by $\exp\{i\pi/3\}$ all the links shown with an arrow at their head.
(We only show one cube of the lattice so as to avoid cluttering the figure.)

To be specific, in this diagram the links with $\theta_l=\pi/3$ point in the
$y$-direction, and the flux moves around the large $x\times z$ perimeter of this
connected cluster of arrow-headed links. We could construct a connected cluster of
arrow-headed links of any size and shape. By attaching links in the $z$-direction
with $\theta_l=\pi/3$ we could construct a closed loop of magnetic flux in any shape
in our 3 dimensions. It is clear that the only non-zero plaquettes are on the perimeter
of the cluster and it is this perimeter that defines the closed loop of magnetic flux.
Note that in the path integral multiplying a link field by a group element does not
change the measure. And since the group element is an element of the center, all the
plaquettes {\it within} the cluster are unchanged, with the change confined to the
perimeter of the cluster. So this construction can be used for realistic fluctuating
quantum fields: it adds a closed loop of magnetic flux to the existing quantum vacuum. 

While the gauge invariant local physics is unchanged except along the perimeter by
the construction in Fig.~\ref{fig:vortex}, the Wilson/Polyakov lines that wind around the
$y$-torus acquire an extra phase factor of $\exp\{i2\pi/6\}$ if they intersect
the surface bounded by the closed vortex loop. If we are in a centre symmetry broken
phase with the field originally having Polyakov loops $\propto 1$ then the vortex loop
creates a `bubble' of Polyakov loops in the $y$ direction that are in a different $Z_6$
vacuum. Remaining in this symmetry broken phase, suppose we extend the perimeter so
that its sides along the $x$ direction wind around the $x$-torus, so that the sides in
the $z$ direction mutually annihilate at the $x$ boundary. Now all the Polyakov loops
around the $y$-torus fall into two regions of $z$; one where they have value $\propto 1$
and one where they have value $\propto \exp\{i2\pi/6\}$. The two boundaries between
these two $Z_6$ vacua are the two vortex lines that wind around the $x$ torus. That is
to say the vortex line is the `domain wall' between the two $Z_6$ vacua. This
one dimensional `wall' obviously differs  from the corresponding domain walls in $SU(N)$
gauge theories which constitute genuine walls of finite thickness even on individual
lattice gauge fields. So in $Z(6)$ when we are in a centre symmetry broken phase,
it is pairs of winding vortices that drive the tunnelling between different vacua.

\subsection{Monopoles}
\label{subsection_mono}

How do monopole(-instantons) fit into this picture of a vacuum composed of closed
vortex loops? As a simple example consider 6 vortex loops on a $Z(6)$ lattice. Each
carries a flux of $\pi/3$. Now suppose that they all pass through (dual) sites $n_1$ and
$n_2$. At each of these two sites there must be 6 ingoing and 6 outgoing vortices.
Suppose that the 6 vortices ingoing to $n_1$ from $n_2$ reside on the same line of dual
links all the way between $n_1$ and $n_2$ i.e. they pass through the same line
of plaquettes. Since the total flux carried by such a dual link is $6\times\pi/3 = 2\pi$
they are invisible in the action: they form a Dirac string. So we have a monopole
at the lattice cube centered on $n_1$ and an antimonopole on $n_2$. That is to say
a monopole can be thought of as corresponding to a particular set of vortex loops where
some parts of these loops form an invisible Dirac string. This can be generalised to a gas of
monopole-antimonopole pairs.

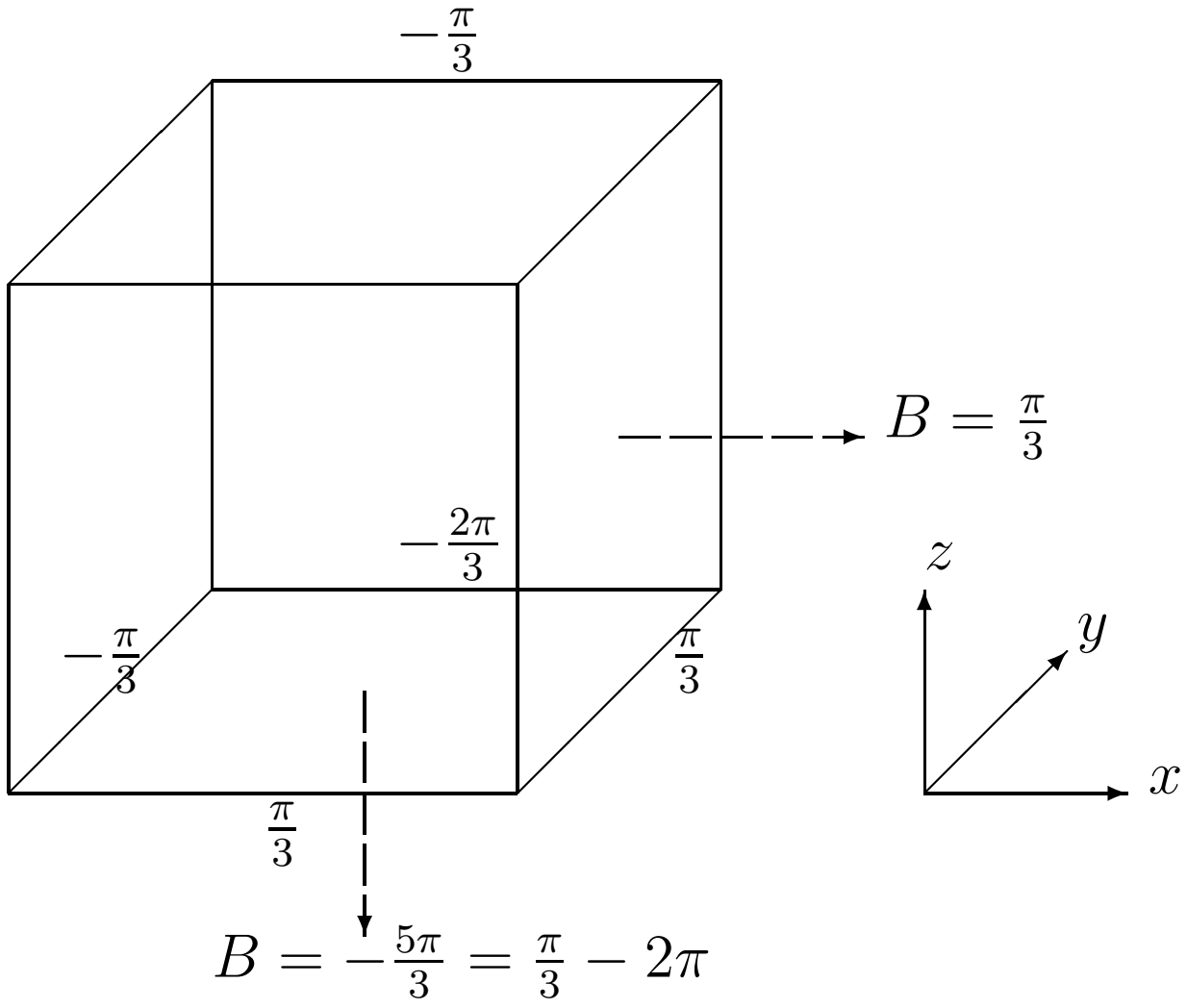
\begin{figure}[h]
\centering
\setlength{\unitlength}{0.7cm}
\begin{picture}(13.5,10)(0,-1)

\put(1.0,1.0){\line(1,0){5.0}}
\put(1.0,1.0){\line(1,1){2.0}}
\put(3.0,3.0){\line(1,0){5.0}}
\put(6.0,1.0){\line(1,1){2.0}}

\put(1.0,6.0){\line(1,0){5.0}}
\put(1.0,6.0){\line(1,1){2.0}}
\put(3.0,8.0){\line(1,0){5.0}}
\put(6.0,6.0){\line(1,1){2.0}}

\put(1.0,1.0){\line(0,1){5.0}}
\put(3.0,3.0){\line(0,1){5.0}}
\put(6.0,1.0){\line(0,1){5.0}}
\put(8.0,3.0){\line(0,1){5.0}}

\put(1.5,2.2){$-\frac{\pi}{3}$}
\put(7.5,2.2){$\frac{\pi}{3}$}
\put(3.5,0.5){$\frac{\pi}{3}$}
\put(4.8,3.3){$-\frac{2\pi}{3}$}
\put(4.8,8.3){$-\frac{\pi}{3}$}
%\put(3.5,6.2){$0$}
%\put(1.7,7.2){$0$}
%\put(7.5,7.1){$0$}

\put(4.5,2.0){\line(0,-1){0.4}}
\put(4.5,1.5){\line(0,-1){0.4}}
\put(4.5,1.0){\line(0,-1){0.4}}
\put(4.5,0.5){\line(0,-1){0.4}}
\put(4.5,0.0){\vector(0,-1){0.4}}
\put(3.0,-0.8){$B=-\frac{5\pi}{3}=\frac{\pi}{3}-2\pi$}

\put(7.0,4.5){\line(1,0){0.4}}
\put(7.5,4.5){\line(1,0){0.4}}
\put(8.0,4.5){\line(1,0){0.4}}
\put(8.5,4.5){\line(1,0){0.4}}
\put(9.0,4.5){\vector(1,0){0.4}}
\put(9.6,4.5){$B=\frac{\pi}{3}$}

\put(10.0,1.0){\vector(1,0){2.0}}
\put(10.0,1.0){\vector(1,1){1.4}}
\put(10.0,1.0){\vector(0,1){2.0}}
\put(12.2,1.0){$x$}
\put(11.5,2.5){$y$}
\put(10.0,3.2){$z$}

%\put(4.5,2.5){\circle*{0.2}}
%\put(4.7,2.15){$h$}
%\put(4.7,2.5){$M$}

\end{picture}
\caption{A simple example of a monopole in $Z(6)$ theory.}
\label{fig:monopole}
\end{figure}

Let us now inspect in more detail a simple example of a monopole field in $Z(6)$,
as presented in Fig.~\ref{fig:monopole}.
We show only the cube that contains the monopole; the rest of the lattice is to be understood.
The angle on a link $l$ of this cube is $\theta_l=0$ except where we indicate a non-zero value.
Summing the angles around each of the 6 plaquettes we see that the outgoing flux is $\pi/3$
out of the 5 'upper' plaquettes and $-5\pi/3$ out of the lower $(x,y)$ plaquette, so that the
net flux out of the cube is zero as it must be. (In the figure we show the outgoing flux $B$
from only two of the six faces so as to avoid clutter.) 

The useful intuition is that the
exceptional value $-5\pi/3$ should not be viewed as a large physical magnetic field through
that plaquette. In a compact theory the plaquette action distinguishes fluxes only modulo $2\pi$.
Thus the apparently large value $-5\pi/3$ is naturally read as a small flux $+\pi/3$,
together with an invisible Dirac string carrying $-2\pi$ through the plaquette. We carry over this
interpretation to $Z(N)$ and, here, to $Z(6)$. With this interpretation we have, in $Z(6)$,
a vortex outgoing from each of the 6 plaquettes
matching the 6 vortices that enter the cube as a composite Dirac string. This is just
the construction of a monopole from 6 particular closed vortex loops that we
described above.
%
% Previous version of the intuitive explanation:
% If we were in $U(1)$ and if we thought of the lattice field as embedded in a smooth continuum
% field, then it would be reasonable to assume that we should infer a singularity piercing the
% lowest plaquette, effectively carrying a flux $-2\pi$, so that the physical flux out of that
% plaquette is $\pi/3$ -- since otherwise the energy density through that lowest plaquette,
% $\propto (5\pi/3)^2$, is much larger than the value $\propto (\pi/3)^2$ that we obtain if we
% assume the presence of a Dirac string. (When the lattice spacing is small, there is a very
% large factor of $1/a^2$ in these energy densities.)

The above is a particular example of what is the standard algorithm
%\cite{DG-T80}
\cite{A14a}
for determining whether a cube on a lattice in the $U(1)$ gauge theory contains a
monopole and which proceeds as follows. 
For each plaquette $p$ on the cube we calculate the product of links around the
plaquette  $U_p=\exp\{i\theta_p\}$, where $\theta_p = \sum_{l\in\partial{p}}s_l\theta_l$
with $s_l=+1$ or $s_l=-1$ for links traversed in the positive or negative directions
respectively and $\theta_l \in (-\pi,\pi]$ is the phase on the link $l$.
We now decompose the plaquette phase $\theta_p$ into two parts:
$\theta_p= \bar{\theta}_p + 2\pi n_p$ where $\bar{\theta}_p \in (-\pi,\pi]$
is interpreted as giving the physical flux through the plaquette $p$ and $n_p$
is the net number of Dirac strings through the plaquette. So the monopole
charge in the cube $c$ is
\be
m = \sum_{p\in\partial{c}}s_pn_p = -\frac{1}{2\pi}\sum_{p\in\partial{c}}s_p\bar{\theta}_p
\label{eqn_mon}
\ee
where $s_p=\pm 1$ depending on whether the flux outgoing from the cube $c$ is forward
or backward going and we use the fact that $\sum_{p\in\partial{c}}s_p{\theta}_p=0$.
With this definition of physical flux, what we have is the conservation
of flux modulo $2\pi$ thus allowing the existence of sources of flux that are multiples
of $2\pi$. Since an isolated monopole is a minimum of the action it is in fact
an instanton in Euclidean $D=3$ theory but since the fields are just like those of monopoles
in $D=3+1$ they are referred to as monopoles or monopole-instantons. One can show
%\cite{ZS-MT93}
\cite{A14b}
that the $U(1)$  monopoles identified by this prescription have the same long distance physics
as the `real' monopoles in the $U(1)$ Villain model, thus confirming the algorithm's reliability. 

In the present work we use the same algorithm in $Z(N)$ for identifying the cubes containing
monopoles. The explicit example given above works equally well for the $Z(6)$ theory. 
One can ask to what extent monopoles identified in $Z(N)$ possess the properties that make
them useful degrees of freedom just as in $U(1)$. We address some aspects of this question 
in Appendix~\ref{appendix_C}.

The symmetric $U(1)$ monopole is an instanton as its field is a minimum of the action.
This makes it useful: an instanton provides a basis for controlled analytic
calculations, at least in the semiclassical limit. In $Z(N)$ things appear to be
different. In our $Z(6)$ example the $2\pi/6$ units of flux emitted from each face
of an isolated monopole continue as vortices to infinity with a finite action per
unit length: so an isolated $Z(6)$ monopole field has infinite action. This
is the case for any $Z(N)$. For very large $N$ the fields near the monopole
will have flux per plaquette $\gg 2\pi/N$ and will, there, resemble those of a $U(1)$
monopole. However since these fields decrease $\propto 1/r^2$  with distance $r$
from the monopole, eventually they will decrease to $2\pi/N$ and will thereafter
exist as $N$ vortices just as in the $Z(6)$ monopole. (This will occur at roughly
$r^2 \sim N/4\pi$ in lattice units.) This infinite action is, however, deceptive:
it can disappear in the sum over fields. In particular the number of vortices
of length $l$ emanating from a given site is roughly $\propto \exp\{+cl\}$ with
$c>0$. The action cost is $\exp\{-\beta c^\prime l\}$ with $c^\prime =  (1-\cos{2\pi/N})$.
So there is a critical $\beta_c$,
\be
\beta_c = \frac{c}{(1-\cos{2\pi/N})} \stackrel{N\to\infty}{=} \frac{c}{2\pi^2}N^2.
\label{eqn_betac}
\ee
For $\beta < \beta_c$ the vortex `entropy' overwhelms the action and the probability
of vortices of arbitrary length is not suppressed. Effectively the monopole in
$Z(N)$ has finite action. Note that the same argument applies to closed vortex loops
as discussed earlier:
for $\beta < \beta_c$ they can be arbitrarily long while for $\beta > \beta_c$ their
length will be close to minimal. That is to say, at $\beta=\beta_c$ we have the
freeze out transition. So this simple argument suggests that the presence in
the vacuum of mutually distant monopoles goes along with that of long closed vortex
loops for $\beta < \beta_c$. The argument is however very approximate: we neglect
the effect of crossing vortices, which will not be infrequent for $\beta < \beta_c$,
and the difference between the entropy of a loop of length $l$ and one that extends
out to a distance $l$. In addition the actual mechanism by which a flux loop increases
its size, i.e. by the accretion of elementary square loops of flux, is more complex
than a simple random walk. All this might potentially separate the values of $\beta$ up to
which the monopole has effectively finite action and that up to which very long closed
vortex loops are present. However the above argument does serve to make plausible that
a range of $\beta$ where the monopoles have a finite effective action does exist even
if the values of $c$ in eqn(\ref{eqn_betac}) differ for closed vortex loops and for
monopole-instantons.

Once we have identified all the monopoles in a given lattice field we can divide the
vortices in that field into two classes. The first class consists of vortices
that begin and end on (anti)monopoles. We call these `open vortices'.
By flux conservation any vortex beginning on an (anti)monopole must end on a
(anti)monopole. So the remaining vortices will form closed loops that have no
monopoles along them, and we label these as `closed vortices'. The open
vortices carry the flux of the monopole plasma and if we find that they
produce the observed area decay of large Wilson loops in a particular phase, then
that means that the linear confinement observed in that phase is produced
by the monopole plasma.

As remarked in the Introduction, one can produce simple arguments to show how either a plasma
of monopoles or a suitable gas of `percolating' vortices can produce an area decay behaviour
in large Wilson loops and hence linear confinement. Examples of such arguments are given
in Section~\ref{appendix_D}. 

In this paper the most relevant property of the monopoles is the density of those
monopoles that are well separated from each other, i.e. the monopole plasma, since
it is these monopoles that produce the area law for Wilson loops in $U(1)$. In
practice our algorithm for identifying monopoles will also introduce monopoles and
antimonopoles in neighbouring cubes. These can be more numerous than those
composing the physically interesting plasma because their action is reduced
by the fact that they share a plaquette. These small dipoles are lattice artifacts
and should only contribute to the uninteresting perimeter piece of a Wilson loop expectation
value. However because they are numerous they can make it difficult to identify
changes in the monopole plasma density as we cross phases. To eliminate
(most of) these ultraviolet dipoles we perform a very limited smoothening
of the Monte Carlo generated fields. To be specific we pass through the
lattice field updating each link phase so as to minimise the action, which only
involves the 4 plaquettes attached to that link. We call this a `cooling' sweep.
This is just like a single Monte Carlo sweep through the lattice
except that the link phase is chosen to minimise the local action rather than
using the heat bath or Metropolis algorithms to update the link phase. In practice
we typically choose to make 5 such cooling sweeps and we identify the monopoles
on these cooled lattices. In the calculations of this paper we typically cool
and measure monopoles every 20'th Monte Carlo generated field and there are
typically 50000 such measurements for a given lattice at a given $\beta$,
the actual number varying between 10000 and 250000. (This `cooling' technique
has long been used to calculate the topological charge of $SU(N)$ gauge fields
in $D=3+1$
\cite{A15a,A15b,A15c}.)
While a few cooling sweeps will not affect the long distance physics, they have
a drastic effect on the ultraviolet physics, and in particular on the values
of the plaquettes. As an example we show in Table~\ref{table_Z6plaqhist_cl5}
the distribution of plaquette values on the same fields as in
Table~\ref{table_Z6plaqhist} but after 5 cooling sweeps. We see from
the comparison that the number of dual links occupied by 2 or more vortices
becomes completely negligible on the cooled lattices.

Since we are mainly interested in the possible role of monopoles in driving
confinement in the various phases of the $Z(N)$ gauge theories, it is of course
important that the ensemble of cooled fields should have the same confining
properties as the ensemble of Monte Carlo generated fields from which the
cooled fields originate. One would expect that just as 5 Monte Carlo sweeps
will not change the long distance physics of a lattice field, neither will
5 cooling sweeps -- both involve local changes
\cite{A16}.
We confirm this expectation in Appendix~\ref{appendix_E} by explicit calculations
of the energy of winding flux loops on cooled fields. We also provide
calculations illustrating the stability of those monopoles that survive
5 cooling sweeps, and the rapid instability of those that do not. (See also
Appendix~\ref{appendix_C}.)

In addition to the monopoles we also identify, in a number of cases, all
the open and closed vortices on the cooled ensembles in each phase of the theory.
We begin by locating all the (dual) sites of all the monopoles and hence
all the open vortices by the fact that they begin and end on the sites
of (anti)monopoles. We then decompose the remaining vortices into a
collection of closed vortices. This decomposition is clearly ambiguous whenever
a dual site contains more than one vortex passing through it, but as we see from  
Table~\ref{table_Z6dualsites_cl5} this is infrequent on the cooled lattice fields
and becomes very rare with increasing $\beta$.
We also see by comparing Tables~\ref{table_Z6plaqhist} and \ref{table_Z6plaqhist_cl5},
that the total length of the vortices, which is essentially the total number
of non-trivial plaquettes, is much larger in the original fields than in
the cooled fields. So the calculations in the former are expensive and most
of our calculations of vortices will be made on the cooled fields.
We typically do so only every 200'th sweep for any given ensemble of fields,
corresponding to a total of 500 measurements, and so sacrifice some statistical
accuracy. On a number of individual fields we perform more detailed calculations.

\begin{table}[htb]
\centering
\begin{tabular}{|c|cccc|} \hline
  \multicolumn{5}{|c|}{$Z(N=6)$: fraction of plaquettes with flux $2n\pi/N$ after 5 cools} \\ \hline
$\beta$ & $0$  &  $2\pi/N$ &   $4\pi/N$  &   $6\pi/N$  \\ \hline
 1.80    &  0.8869  & 0.1119  & 0.00102     & 0.00019  \\
 2.20    &  0.9186  & 0.0813  & 0.000093    & 0.000018  \\
 2.60    &  0.9408  & 0.0592  & 0.0000025   & 0.0000005  \\
 2.95    &  0.9798  & 0.0202  &  $<10^{-7}$  & $<10^{-8}$  \\
 3.05    &  0.9969  & 0.0031  & $<10^{-8}$   & $<10^{-8}$  \\    \hline
\end{tabular}
\caption{Fraction of plaquettes in $Z(6)$ with flux $2n\pi/6$ (modulo $2\pi$) after
  5 cooling sweeps.  }
\label{table_Z6plaqhist_cl5}
\end{table}

\begin{table}[htb]
\centering
\begin{tabular}{|c|cccc|} \hline
  \multicolumn{5}{|c|}{$Z(6)$: fraction of dual sites with $n$ vortices after 5 cools} \\ \hline
$\beta$ & $n=0$  &  $n=2$ &   $n=4$  &   $n=6$  \\ \hline
 1.90    &  0.682  & 0.307   & 0.0070    & 0.0038  \\
 2.15    &  0.729  & 0.267   & 0.0036    & 0.0009  \\
 2.60    &  0.808  & 0.191   & 0.0012    & 0.00002  \\
 2.95    &  0.934  & 0.066   & 0.000095  & $<10^{-8}$  \\
 3.05    &  0.989  & 0.011   & 0.000004  & $<10^{-8}$  \\    \hline
\end{tabular}
\caption{Fraction of dual sites in $Z(6)$ with $n$ vortices entering or leaving
  the site. On fields after 5 cooling sweeps.  }
 \label{table_Z6dualsites_cl5}
\end{table}

The ambiguity discussed above obviously affects the decomposition into
open and closed vortices. Imagine a closed vortex loop and an open
vortex that intersects it at one site. This can be categorised
as a single open vortex or as an open vortex and a separate closed
vortex depending on which of the 2 directions at the intersection one takes in
following the open vortex. Since the number of open loops is fixed to be
6 times the number of (anti)monopole pairs, we see that this ambiguity
will affect the number of closed vortices but not the number of open
vortices. However it does affect the length of both kind of vortex.
As we see from Table~\ref{table_Z6dualsites_cl5} such ambiguities are
rare on the cooled fields, which is where we usually make our monopole and vortex
calculations. Moreover we
note that in taking averages over fields we are in effect largely finessing
the ambiguity in the sense of summing over all possibilities.

Nonetheless  we note that this is clearly an intrinsic ambiguity that cannot
be completely avoided and perhaps suggests that a focus on vortex loops is not the
optimal choice of `degrees of freedom' when analysing individual fields.

\section{Approach of $Z(N)$ to $U(1)$}
\label{section_ZNtoU1}

Our expectations about the physics of $Z(N)$ lattice gauge theories  are guided by
our knowledge of the physics of $U(1)$ lattice gauge theories where one has
analytic control as $\beta\to\infty$, and detailed lattice results at finite $\beta$.
This is clearly plausible at very large values of $N$. To see how plausible it is to
use this intuition in the range of $\beta$ in which we perform most of our detailed
calculations, i.e. between $\beta\sim  1.6$ and $\beta\sim 3.0$, we perform
calculations for the basic physical quantities for various $N$ at two typical
values of $\beta$, i.e. $\beta=2.20$ and $\beta=2.50$.

In Table~\ref{table_ZNU1_b2.20} we show our calculated values at $\beta=2.20$
of the mass of the  lightest $J^{PC}=0^{--}$ state (the mass gap), the mass of the
lightest $J^{PC}=0^{++}$ state, and the string tension $\sigma$, all in lattice units
and on similarly sized lattices for $Z(N>5)$. For  $Z(N\leq 5)$ the freeze out transition
occurs for $\beta=\beta_c(N)<2.20$ so we simply choose values of $\beta$ where the value
of the mass gap is similar to that of the higher $N$ theories at $\beta=2.2$.
We see that even $Z(6)$ is quite close to $U(1)$ while $Z(7)$ is very close.
The masses in units of the string tension are very close to the $U(1)$ masses,
even for $Z(5)$. By contrast $Z(2), Z(3)$ and $Z(4)$ (which is essentially
$Z(2)\times Z(2)$) are very different and we have chosen not to investigate
these theories in this paper.

\begin{table}[htb]
\centering
\begin{tabular}{|c|cc|ccc|} \hline
\multicolumn{6}{|c|}{$Z(N)$ and $U(1)$ lightest masses and string tension} \\ \hline
group & $\beta$ & $L_s^2L_t$ & $aM_{0^{++}}$ &  $aM_{0^{--}}$ & $a\surd\sigma$ \\ \hline
$U(1)$   & 2.20  & $48^3$  & 0.5386(23) & 0.2691(14) & 0.16646(62) \\
$Z(100)$ & 2.20  & $48^3$  & 0.5320(23) & 0.2648(12) & 0.16683(50) \\
$Z(10)$  & 2.20  & $48^3$  & 0.5367(23) & 0.2673(17) & 0.16488(39) \\
$Z(8)$   & 2.20  & $48^3$  & 0.5267(92) & 0.2644(17) & 0.16469(76) \\
$Z(7)$   & 2.20  & $40^260$ & 0.521(18) & 0.2530(50) & 0.16125(77) \\
$Z(6)$   & 2.20  & $48^3$  & 0.451(9)   & 0.2167(18) & 0.13920(31) \\  \hline
$Z(5)$   & 1.95 & $36^248$ & 0.478(10)  & 0.2390(28) & 0.12734(70) \\
$Z(4)$   & 1.512642 & $40^270$ & 0.2078(28) & 0.2162(27) & 0.06892(32) \\
$Z(3)$   & 1.0825   & $40^270$ & 0.2243(32) & 0.697(8)   & 0.1099(12) \\
$Z(2)$   & 0.756321 & $40^270$ & 0.2118(19) & --         & 0.06881(33) \\  \hline
\end{tabular}
\caption{Quick overview of some calculations demonstrating the rapid approach
  of $Z(N\ge 6)$ to $U(1)$. For $Z(N\le 5)$ the coupling
  $\beta=2.20$ is above the phase transition, so we use lower values of
  $\beta$.}
\label{table_ZNU1_b2.20}
\end{table}

In Table~\ref{table_ZNU1_b2.50} we repeat the exercise at $\beta=2.5$,
albeit with lower precision and restricting ourselves to $N\geq 6$.
Here we also calculate the average number of monopoles, $\bar{n}_M$
after 5 cooling sweeps.
The calculations are all on the same  $48^260$ lattice size, so the energy
at different $N$ of the winding flux tube, $aE(l=48)$, from which we extract
the string tension, can be  directly compared.
We see that there is very little change in the energies of the states
even including $Z(7)$. There is a large difference for $Z(6)$ but that
is because in that theory $\beta=2.50$ is well within the range captured
by the nearby 2nd order phase transition, in contrast to $\beta=2.20$,
and in fact the ratios $M/\surd\sigma$ is very close to that of $U(1)$

\begin{table}[htb]
\centering
\begin{tabular}{|c|ccc|cc|} \hline
\multicolumn{6}{|c|}{$Z(N)$ vs $U(1)$ at $\beta=2.50$} \\ \hline
 $group$  & $aM_{0^{--}}$ &  $aM_{0^{++}}$ & $aE(l=48)$ & $\bar{n}_M$  & $\langle u_p \rangle$ \\ \hline
 $Z(6)$   & 0.071(10)   & 0.263(21)   & 0.278(20)   &   3.60(12)  &  0.894690(6) \\ 
 $Z(7)$   & 0.122(14)   & 0.311(33)   & 0.575(17)   &  12.02(25)  &  0.862928(6) \\ 
 $Z(8)$   & 0.123(10)   & 0.290(32)   & 0.579(15)   &  14.47(29)  &  0.855883(7) \\ 
 $Z(9)$   & 0.139(19)   & 0.276(20)   & 0.545(12)   &  14.79(28)  &  0.854327(6) \\ 
 $Z(10)$  & 0.134(15)   & 0.335(14)   & 0.577(18)   &  14.80(19)  &  0.854010(5) \\ 
 $Z(20)$  & 0.139(9)    & 0.295(26)   & 0.568(23)   &  15.20(23)  &  0.853934(5) \\ 
 $Z(100)$ & 0.137(15)   & 0.308(30)   & 0.575(21)   &  15.10(24)  &  0.853940(6) \\ 
 $Z(500)$ & 0.131(19)   & 0.309(22)   & 0.581(19)   &  15.00(31)  &  0.853945(6) \\ \hline 
 $U(1)$   & 0.147(19)   & 0.325(22)   & 0.573(23)   &  15.35(26)  &  0.853935(6) \\ \hline
\end{tabular}
\caption{Approach of $Z(N)$ to $U(1)$ as $N\uparrow$. On $48^260$ lattices
  at $\beta=2.5$ with $10^5$ thermalisation sweeps followed by $2\times 10^5$
  sweeps with measurements every 20 sweeps.} 
  \label{table_ZNU1_b2.50}
\end{table}

We conclude that there is a very rapid approach of the physics of $Z(N)$ lattice
gauge theories to that of the $U(1)$ lattice gauge theory. This motivates using
the dynamics of the $U(1)$ theory as a starting point for analysing the dynamics
of $Z(N)$ gauge theories even at small $N$, despite the naive differences between
the field theories.

\section{Effective Field Theory Description of the Critical Behavior}
\label{sec:EFT}
\subsection{Infinite Volume RG Flow}
\label{subsec:RG}
3d $Z(N)$ lattice gauge theories are dual to 3d $Z(N)$ clock spin models \cite{A5} and are known to possess a second order phase transition at a finite coupling, which is pushed to infinity when $N \to \infty$, consistent with the fact that $U(1)$ gauge theory only has one confining phase
%\cite{bhanot1980phase,Borisenko:2012nf}.
\cite{A17a,A17b}.
  Moreover, the measurement of critical exponents indicates that the corresponding phase transition is described by the 3d XY universality class
%\cite{Borisenko:2013xna, scholten1993critical, miyashita1997nature}. 
\cite{A2,A18a,A18b}.

Measurements in the spin models involve standard thermodynamic observables like susceptibility and Binder cumulants, which are straightforwardly related to critical exponents.  The XY clock spin models with $Z(N)$ anisotropic terms have also been studied \cite{LouSandvikBalents,A22a}. 
However, simulations are rarely performed directly in the $Z(N)$ lattice gauge theory, not to mention the interpretations of the mass spectrum on this side, as done in the present paper. 
As a guidance for interpreting our results, it is instructive to describe an effective field theory description of the spin models dual to the  lattice gauge theory around the fixed point, which is largely based on the ideas presented in 
%\cite{oshikawa2000ordered},
\cite{A21}.

The effective Landau-Ginzburg model that describes the universal behavior of $Z(N)$ clock spin model is based on a single complex scalar field $\Phi$,
\begin{equation}
    S = \int d^3 x \left( |\partial_{\mu} \Phi|^2 + u a^{-2} |\Phi|^2 + a^{-1} |\Phi|^4 + \lambda_N a^{N/2-3}(\Phi^N + \bar{\Phi}^N) \right) \,,
    \label{o2action}
\end{equation}
where $u$ and $\lambda_N$ are dimensionless couplings, and we denoted the dimensionful $|\Phi|^4$ coupling as $a^{-1}$ to emphasize that this Landau--Ginzburg Lagrangian should be thought of as a UV completion of the model replacing the (dual) lattice spin model description. In the $O(2)$ symmetric limit $\lambda_N=0$,  this theory describes the 3d XY critical behavior with $u\sim \beta-\beta_c$  being the tuning parameter. Namely, by tuning to the critical temperature $\beta=\beta_c$ one obtains an RG flow originating at the free complex Gaussian fixed point in the UV and interpolating into an $O(2)$ symmetric XY CFT. In the vicinity of the critical temperature the XY CFT is perturbed by its leading relevant (``thermal'') operator. Depending on the sign of $u$ it flows either into a gapped $O(2)$ symmetric phase with the mass gap 
\be
K\sim |\beta - \beta_c|^{\nu}/a \,,
\ee
 or describes a massless $O(2)$ Nambu--Goldstone (NG) boson $\theta$, whose decay constant is also set by the same scale $K$,
\begin{equation}
\label{SNG}
    S_{NG} = \int d^3 x {K\over 2} (\partial_{\mu} \theta)^2 +\dots\,,
\end{equation}
where $\theta $ is a $2\pi$ periodic field. Here dots stand for higher derivative shift invariant self-interactions of $\theta$, which are all suppressed by appropriate powers of $K$, indicating that $K$ sets the scale where the XY behavior is replaced by the NG dynamics.

The critical exponent $\nu$ is related to the scaling dimension $\Delta_\epsilon$ of the thermal operator in the XY model,
\[
\nu={1\over 3-\Delta_\epsilon}\;.
\]
Its most precise determination is currently achieved by the numerical conformal bootstrap
%\cite{Chester:2019ifh}
\cite{A19}
yielding $\nu^{CB} = 0.6718(1)$, and by the high precision measurement from Monte Carlo simulations yielding $\nu^{MC} = 0.6717(1)$, while the revised data analysis of the $\lambda$-point experiment conducted in space results in $\nu^{EXP} = 0.6709(1)$\footnote{It has long been a puzzle why the experimental value disagrees with the Monte Carlo simulations and the conformal bootstrap. }. We also note that the critical exponents $\nu$ for $Z(N)$ clock spin models for different values of $N$ are measured in
%\cite{Borisenko:2013xna},
\cite{A2}
and are found to be in general agreement  with these results at $N \geq 5$, within a few standard deviations. 

In the dual $Z(N)$ gauge theory description the confining phase corresponds to the sign of $u$ leading to the spontaneous breaking of the $O(2)$ (and $Z(N)$) symmetry of the clock model. The mass gap arises as a result of  an explicit $O(2)$ symmetry breaking down to $Z(N)$
by the $\lambda_N$ term in (\ref{o2action}). The RG flow in the presence of the  $\lambda_N$ term is somewhat peculiar, because the leading $O(2)$ breaking and $Z(N)$ preserving operator is 
irrelevant at the XY fixed point for $N\geq 4$,  \cite{A22a,A19,A22b}.
On the other hand in the IR NG phase the corresponding operator $\cos N\theta$ is relevant for all $N$, providing an example of a ``dangerously irrelevant" behavior \cite{A23}.

As an aside remark note that in the UV Landau--Ginzburg Lagrangian (\ref{o2action}) the $\lambda_N$ term is less relevant than the $|\Phi^4|$ coupling at $N>4$ (and is truly irrelevant at $N>6$). At $N=4$ it competes with the leading $|\Phi^4|$ interaction, which explains why $Z(4)$ gauge theory with the minimal Wilson action exhibits Ising$^2$ critical behavior, rather than the RG trajectory of the type described here. This may change for non-minimal choices of the $Z(4)$ lattice gauge theory action, which would introduce additional $O(2)$ symmetric interactions between nearest-neighbor spins in the clock spin model, which is known to lead to the XY universality class 
\cite{A22a}.

\begin{figure}
    \centering
    \includegraphics[width=0.75\linewidth]{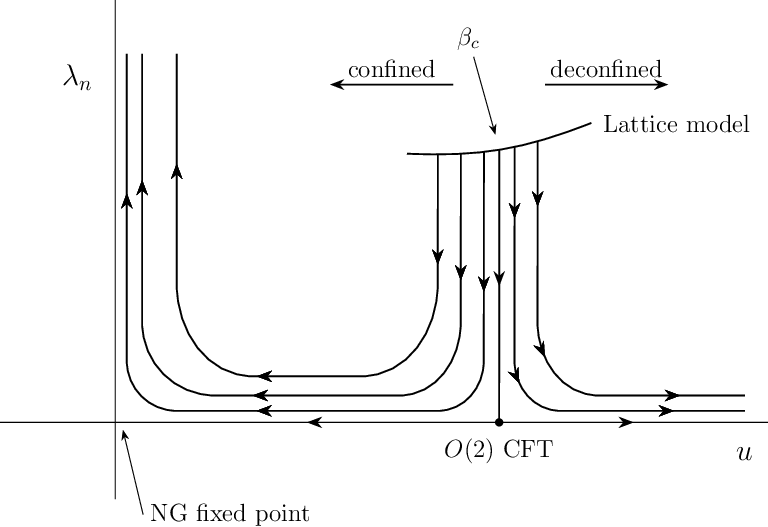}
    \caption{The phase diagram of the lattice $Z(N)$ gauge theory. }
    \label{fig:ZN_phase_diagram}
\end{figure}

For $N\geq 5$ the effect of the $\lambda_N$ term in the NG phase is to turn $\theta$ into a pseudo-NG mode, whose $U(1)$ shift symmetry is broken down to $Z(N)$,
\be
\label{SN}
\Delta S_N=-\int d^3 x\mu^3\cos N \theta\;.
\ee
The height $\mu^3$ of this potential is suppressed compared to the $K^3$ scale due to the fact that the running of the $\lambda_N$ term between the IR scale $K$ and the deep UV scale  $a^{-1}$ is governed by the XY scaling, and the corresponding operator is irrelevant in the XY CFT. As a result, the scaling of $\mu$ takes the following form,
\be
\label{muscaling}
\mu^3\sim \lambda_N K^3(Ka)^{-y_N}\sim \lambda_N|\beta-\beta_c|^{\nu(3-y_N)}/a^3\;,
\ee
where the dimension of the $\lambda_N$ operator in the XY model is given by
\[
\Delta_N=3-y_N\;,
\]
and $y_N<0$ in our case.
We illustrated this RG behavior for the model in the phase diagram presented in Fig~\ref{fig:ZN_phase_diagram}.

To translate these results in terms of the gauge theory observables measured in our paper, note that the lightest $0^{--}$ glueball corresponds to the massive perturbative $\theta$ excitation. On the other hand, the confining string corresponds to a domain wall connecting two adjacent vacua in the $Z(N)$ invariant potential (\ref{SN}). This results in the following scaling for the glueball mass $m^2$ and the string tension $\sigma$,
\begin{gather}
m^2\sim N^2\mu^3/K\sim N^2|\beta-\beta_c|^{\nu(2-y_N)}/ a^2\\
\sigma\sim \mu^3/m\sim N^{-1}|\beta-\beta_c|^{\nu(2-{y_N\over 2})}/a^2
\end{gather}
As an interesting consequence of the dangerously relevant behavior the glueball mass is parametrically light in string units in the scaling regime,
\be
\label{mtos}
{m^2\over \sigma}\sim N^3|\beta-\beta_c|^{-{\nu y_N\over 2}}\sim N^3(K a)^{-{ y_N\over 2}}\;.
\ee
Plugging in the known numerical values for the RG exponents \cite{A22a,A22b,A22c},
\begin{equation}
    y_5 = -1.250(6), \quad y_6 = -2.484(9) \,,
\end{equation}
we expect the following scaling for  $N=5$ 
\begin{equation}
    m \sim |\beta-\beta_c|^{1.092(2)}, \quad  \sigma \sim  |\beta-\beta_c|^{1.763(2)} \,,
    \label{Z5_theory}
\end{equation}
and  $N=6$ 
\begin{equation}
    m \sim  |\beta-\beta_c|^{1.506(3)}, \quad  \sigma \sim  |\beta-\beta_c|^{2.178(3)} \,.
    \label{Z6_theory}
\end{equation}

It is instructive to compare this description with the Polyakov solution for the $U(1)$ gauge theory, 
\be
S_P=\int d^3x\left( {g^2\over 2}(\partial_\mu \sigma)^2-\zeta \cos\sigma \right)\;,
\ee
where $\sigma$ is the $2\pi$-periodic dual photon, 
\[
g^2\sim {1\over a\beta}
\]
is the gauge coupling constant, and the monopole fugacity $\zeta$ takes the semiclassical form
\be
\label{fugacity}
\zeta\sim a^{-3} e^{-{c_M\over ag^2}}\;.
\ee
By introducing the rescaled field $\sigma_N=N\theta$, the local infrared
Lagrangian in $Z(N)$ gauge theory  takes the same form as Polyakov's dual-photon action, with the
identification
\[
 g^2\leftrightarrow {K\over N^2},\qquad \zeta\leftrightarrow \mu^3\;.
\]
Consequently, observables that depend only on this local dynamics, such as
local glueball correlators and fixed-charge string tensions, are matched after
this identification. 

This equivalence only applies to the local infrared dynamics and to observables
whose definition is kept fixed as $N$ is varied.
 In the $Z(N)$ theory the field
$\sigma_N=N\theta$ has period $2\pi N$, while in the compact $U(1)$ theory
$\sigma$ has period $2\pi$. Consequently the $Z(N)$ theory admits vertex
operators such as $e^{i\sigma_N/N}=e^{i\theta}$, which are not local operators
in the $U(1)$ theory. However, we will see in the next subsection that this discrepancy can (and must) be fixed.

The electric flux sectors are also different and this is the real major physical difference. 
The
one-form symmetry is $Z(N)$ in the $Z(N)$ gauge theory, so $N$ fundamental strings
are trivial. On the other hand, the electric one-form symmetry  of the  Polyakov $U(1)$ theory is $U(1)$ and  the electric flux is integer valued.

Also, as we already saw, these theories have different  scaling properties.
In particular, as follows from (\ref{mtos}), the mass-to-tension ratio in the $Z(N)$ theory  is power law suppressed as $Ka\to 0$, while in the Polyakov 
model it becomes exponentially small,
\be
{m^2\over\sigma}\sim \left({\zeta \over g^6}\right)^{1/2}\sim (a g^2)^{-3/2}e^{-{C_M\over 2 ag^2}}\;, 
\ee
which can be intuitively explained from the $Z(N)$ theory perspective by noting that $-y_N\to \infty$ at large $N$.

\subsection{Finite Temperature }
\label{subsec:finiteT}
This effective description also gives a simple way to understand  small size regimes discussed later in the paper. In the following discussion we denote physical lengths by calligraphic letters, reserving $L$, $L_t$, etc., for lattice sizes in lattice units as in the rest of the paper. If one spatial circle has physical size $\mathcal L$, then at energies below $1/\mathcal L$ the zero mode of $\theta$ is described by the dimensionally reduced action
\be
\label{eqn_small_circle_theta}
S_{\mathcal L}=\int dtdx\left({K \mathcal L\over 2}(\partial_\mu\theta)^2-\mu^3 \mathcal L\cos N\theta\right)
%=\int dtdx\left({K \mathcal L\over 2N^2}(\partial_\mu\sigma_N)^2+\mu^3 \mathcal L\cos\sigma_N\right)
\;.
\ee
Thus  $\mathcal L$ controls the stiffness of the two dimensional compact boson.

The two dimensional scaling dimension of the cosine potential in (\ref{eqn_small_circle_theta}) is 
\be
\label{eqn_small_circle_dimension}
\Delta_{N}^{(2d)}={N^2\over 4\pi K \mathcal L}\;.
\ee
Consequently the cosine potential becomes irrelevant for $\Delta_N^{(2d)}>2$, i.e. below the Berezinski--Kosterlitz--Thouless  (BKT) scale \cite{BerezinskiiBKT,KosterlitzThouless}
\be
\label{eqn_small_circle_BKT}
\mathcal L_{\rm mBKT}= {N^2\over 8\pi K}\;.
\ee
We call this the magnetic BKT transition because $e^{iN\theta}$ and $e^{-iN\theta}$ insert a monopole and an antimonopole, respectively, and their scaling dimension determines when $\cos N\theta$ becomes irrelevant.
For $\mathcal L<\mathcal L_{\rm mBKT}$ the infrared theory is therefore a free compact scalar. Note that this free scalar regime is only guaranteed to exist at large enough $N$, because at $\mathcal L<K^{-1}$ the finite size spectrum is controlled instead by the $XY$ fixed point. The parametric separation between these two compactification scales is only possible at large $N$ thanks to the factor of $N^2$ in the numerator of (\ref{eqn_small_circle_BKT}).

If the remaining spatial direction is also put on a circle of physical size $\mathcal R$, the oscillator part of the free boson spectrum is
\be
\label{eqn_small_circle_oscillators}
E_{\rm osc}={2\pi\over \mathcal R}\sum_{n=1}^{\infty}n\left(N_n^++N_n^-\right)\;,
\ee
where the total momentum is given by
\be
p={2\pi\over \mathcal R}\sum_{n=1}^{\infty}n\left(N_n^+-N_n^-\right)\;
\ee
and $N_n^\pm$ indicate the number of quanta carrying $\pm n$ units of the Kaluza--Klein (KK) momentum.
Since the field $\theta$ has $0^{--}$ quantum numbers, the lightest zero-momentum oscillator states are 
\begin{gather}
\label{eqn_small_circle_local_levels}
N_1^+=N_1^-=1\; \mbox{\rm with }\; E_{0^{++}}= {4\pi\over \mathcal R}\;, \\
N_1^\pm=2\,,\;N_2^\mp=1\; \mbox{\rm with }\; E_{0^{--}}= {8\pi\over \mathcal R}\;,
\end{gather}
where, in the small circle geometry, the  $J^{PC}$ labels should be understood only as indicating the local lattice channels to which the corresponding operators have overlap. The lightest oscillator states carry non-zero momentum and are $C$-odd, 
\be
N_1^\pm=1\; \mbox{\rm with }\; E= {2\pi\over \mathcal R}\;.
\ee

The free scalar regime is somewhat reminiscent of the deconfined phase, given that it describes a free massless photon.\footnote{Here $\theta$ corresponds to a magnetic photon, but it may also be dualized into a $T$-dual scalar, which would correspond to an electric photon.}  
However, this analogy is not fully accurate. The mBKT phase transition does not lead to a spontaneous breaking of the electric center symmetry, and the Polyakov loop wrapped around $\mathcal L$ direction does not develop a vev at $\mathcal L<\mathcal L_{\rm mBKT}$.
As a result
electric flux tubes 
 wrapping the small circle are also present in this phase.  In the free regime these are described by twist sectors along the $\mathcal R$-direction. A flux tube carrying $0<q<N$ units of electric flux and wound along the $\mathcal L$ circle corresponds to 
 \be
 \theta={2\pi q x\over \mathcal R N}\;,
 \ee
 where $x$ is the coordinate along the $\mathcal R$ direction,
and hence  its finite-$\mathcal R$ energy is
\be
\label{eqn_small_circle_flux_energy}
E_q(\mathcal L,\mathcal R)= {K \mathcal L\over 2\mathcal R}\left({2\pi q\over N}\right)^2
%={2\pi^2 K \mathcal L\over N^2\mathcal R}q^2
\ee
in the regime where the cosine potential can be neglected. This is the small circle continuation of the winding flux tube state; for $\mathcal L>\mathcal L_{\rm mBKT}$ the same state is instead described semiclassically as a kink of (\ref{eqn_small_circle_theta}), with energy of order $\sigma_q \mathcal L$. Note that the flux tube states are not merely winding states of $\theta$, given that $\theta$ has $2\pi$ periodicity but its change over the $\mathcal R$-circle in the presence of a charge $q$ flux tube is equal to $\Delta\theta=2\pi q/N$. This indicates that, in order for the Landau--Ginzburg description to reproduce the full $Z(N)$ gauge theory rather than only its local neutral sector, the $Z(N)$ symmetry $\theta\to\theta+2\pi/N$ has to be gauged. The winding electric flux tubes then appear as twisted sectors, which allows $\theta$ to change by $2\pi q/N$ around the transverse circle \cite{A5,FradkinDisorder}.

Note that this gauging also eliminates magnetically charged vertex operator $e^{iq\theta}$ with $q\neq 0\;\mbox{\rm mod}\; N$ from the physical spectrum.
This fixes one of the global differences between the $U(1)$ and $Z(N)$ effective theories. Equivalently, one may say that the $\sigma_N$ field which naturally corresponds to the
 $U(1)$ dual photon $\sigma$ also has periodicity $2\pi$ rather than $2\pi N$.

Note that, as always, one may interpret the $\mathcal L$ circle as a thermal one, and the mBKT transition corresponds then to the thermal deconfinement transition at $T_m=1/\mathcal L_{\rm mBKT}$, modulo the caveat which we just discussed.   It is interesting to note that the deconfinement temperature $T_m$ is set by the leading XY scaling, so it is of order $K$ up to a power law
 $1/N^2$ prefactor without additional exponential suppression present for $m$ and $\sigma$.  This is completely analogous to the $U(1)$ case, as discussed  for example, in Section 3.3 of
\cite{A1d}.

This is the only thermal phase transition in the $U(1)$ case. Indeed, its electric 1-form $U(1)$ symmetry reduces to 0-form $U(1)$ symmetry at high temperature with Polyakov loop being the corresponding order parameter. Given the spontaneous breaking of a continuous symmetry is impossible in two dimensions, the Polyakov loop never develops a vev  in the Polyakov $U(1)$ model.

However, for $Z(N)$ gauge theory the center symmetry is a finite $Z(N)$ group, which can be spontaneously broken in two dimensions. Hence, it is natural to expect for the Polyakov loop
to acquire a vev at a high enough temperature. Indeed, the free compact boson $\sigma_N$ can be dualized to an electric  $2\pi$-periodic  ``photon" $a_N$, with the action
\be
\label{eqn_electric_photon_action}
S_{\mathcal L}^{\rm el}=\int dtdx\,{N^2\over 8\pi^2 K\mathcal L}(\partial_\mu a_N)^2\;.
\ee
The photon $a_N$ shifts as
\[
a_N\to a_N+{2\pi\over N}\]
under the electric $Z(N)$ center symmetry. As a result the electric BKT transition happens when the operator $\cos Na_N$ invariant under the center symmetry and breaking the shift symmetry of $a_N$
becomes relevant.
This happens at 
\be
\label{eqn_electric_BKT_scale}
T_{e}={1\over \mathcal L_{\rm eBKT}}={ \pi K\over 2}\;.
\ee
However, unlike for the magnetic BKT transition, this argument is not fully robust, given that the resulting transition temperature $T_e$ is not parametrically separated from the scale $K$ where the free boson description should be replaced by the XY regime. Nevertheless, MC simulations of finite-temperature $Z(N)$ gauge theories indeed confirmed the existence of the two BKT transitions \cite{A17c}. The resulting finite temperature phase diagram is sketched in Fig.~\ref{fig:Tphases}. Here the solid curves indicate the magnetic and electric BKT transitions. The electric one (red) actually plays a double role---above this curve the Polyakov loop develops a vev and also XY description becomes more appropriate than a compact boson. We also used a dashed line to separate schematically the regions where the physics is expected to be well approximated by the $U(1)$ gauge theory, from the genuine $Z(N)$ regime. Unlike the solid curves, it is not associated with a sharp transition. Note also that this diagram is meant as a schematic continuum description at sufficiently large $\beta$, where the relevant transition temperatures are well below the lattice cutoff. If one extrapolates the BKT estimates to smaller $\beta$, the corresponding temperatures eventually become of order $a^{-1}$ ($N_t\sim 1$ in lattice language), and their continuation becomes non-universal cutoff physics.

\begin{center}
\begin{minipage}{0.86\linewidth}
\centering
\includegraphics[width=0.95\linewidth]{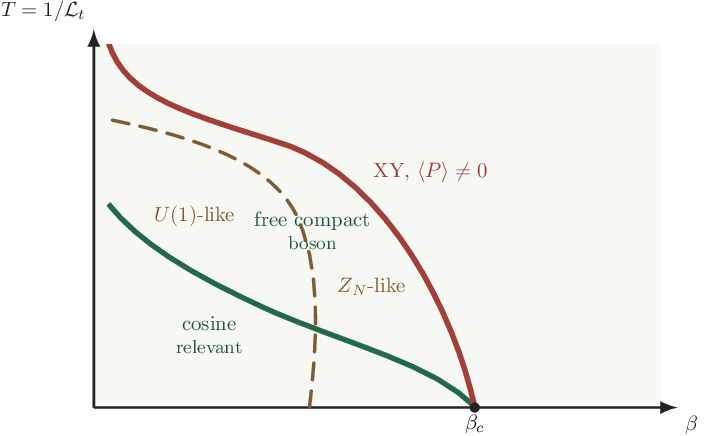}
\captionof{figure}{A schematic finite temperature phase diagram. The solid curves indicate the magnetic (green) and electric (red) BKT transitions, while the dashed curve indicates the approximate crossover between the $U(1)$-like and $Z(N)$-like regimes.}
\label{fig:Tphases}
\end{minipage}
\end{center}

\subsection{Finite Volume }
\label{subsec:finiteV}
Another small  size regime explored in our simulations is the small area region, where both spatial circles are taken equal, 
\[
\mathcal L_x=\mathcal L_y=\mathcal L\;,
\]
Of course, no sharp phase transition is possible in finite volume, however, some qualitative features of this regime are still expected to be similar to the finite temperature regime.
Namely,  for $\mathcal L\ll K^{-1}$ the small area spectrum can be approximated by the XY spectrum, and for $\mathcal L\gg K^{-1}$ it is governed by compactification of the dual photon theory. Similarly to a single small circle case, at large $N$ one may then expect to find an intermediate range of scales $\mathcal L\gtrsim K^{-1}$, where the cosine potential (\ref{SN}) can be neglected and the spectrum is well described by a free compact boson.
To estimate the corresponding range of scales let us concentrate on the dynamics of zero KK modes, because this is the sector where the difference between a (light) massive field of mass $m$, and a massless compact boson is most pronounced. The corresponding dimensionally reduced action is 
\be
\label{eqn_small_area_theta}
S_{\mathcal L\mathcal L}=\int dt\left({K \mathcal L^2\over 2}\dot\theta^2-\mu^3 \mathcal L^2\cos N\theta\right)\;.
%=\int dt\left({K A\over 2N^2}\dot\sigma_N^2+\mu^3 A\cos\sigma_N\right)\;.
\ee
Neglecting the cosine potential one obtains a free rotor spectrum,
\be
\label{eqn_small_area_rotor}
E_n={n^2\over 2K \mathcal L^2}\;,\qquad n\in{\mathbb Z}\;,
\ee
where the $n=0$ state corresponds to the vacuum. The low lying rotor states with $n\neq 0\; \mbox{\rm mod } N$ carry a non-vanishing magnetic $Z(N)$ charge. They are therefore projected out by the gauging of the Landau--Ginzburg $Z(N)$ symmetry and are not part of the spectrum of the $Z(N)$  gauge theory. In addition to the remaining rotor excitations with $n=k N$, in this regime one also finds excited KK states, which at $p=0$ start at $E=4\pi/\mathcal L$ (the lightest two particle state).

This spectrum should be contrasted to the situation when the gap is dominated by the potential rather than by the field periodicity. In this case the first magnetically neutral $p=0$ excited states
have a  gap which is  set by the mass and does not depend on $\mathcal L$. To estimate when the crossover between the two regimes happens, note the leading order effect of
the potential in (\ref{eqn_small_area_theta}) on the low lying rotor spectrum is to introduce a mixing between the vacuum  $n=0$ and first excited $n=\pm N$ states, which is of order $\mu^3\mathcal L^2$. Hence, one expects to find a rotor-like regime when this mixing is small compared to the energy difference between these states, which translates into
\be
\label{freeKK}
\mathcal L\ll \mathcal L_r=\left({N^2\over K\mu^3}\right)^{1/4}\;.  
\ee
Note that as a consequence of (\ref{muscaling})  the crossover scale $\mathcal L_r$ is exponentially longer than $K^{-1}$ at large $N$. Also this crossover happens in the regime when the mass is small compared to the KK scale,
\[
m\mathcal L_r\sim \left({N^2 \mu\over K}\right)^{3/4}\;,
\]
which may be considered as a self-consistency check for this estimate.  As a result in the window
\[
K^{-1}\ll \mathcal L \ll \mathcal L_r\;
\]
we expect to observe a KK spectrum of the free massless field, analogously to a single small circle case.
Let us describe now the low lying spectrum in this window. First, the $\mathcal L_x=\mathcal L_y=\mathcal L$ spatial torus preserves exact $Z(4)$ rotation symmetry for any $\mathcal L$, so that $J^{PC}$ labels here correspond to the actual symmetry properties of the corresponding states\footnote{With the conventional caveat, that states are labeled by $Z(4)$ rather than $U(1)$ representations.}. Single particle excitations are labeled by their KK momentum, which is now a vector,
\begin{equation}
\label{eq:two-circle-momentum}
\vec p=\frac{2\pi}{\mathcal L}(n_x,n_y)\;.
\end{equation}
As before the lowest lying KK excitations correspond to four single particle states with the lowest KK momentum with 
\begin{equation}
\label{eq:one-photon-shell}
(n_x,n_y)=(\pm1,0),\qquad (0,\pm1),
\end{equation}
and the corresponding energy is 
\begin{equation}
\label{eq:one-photon-energy}
E_{1}=\frac{2\pi}{\mathcal L}.
\end{equation}

The lightest $p=0$ KK states are linear combinations of two-particle KK states of the form 
\begin{equation}
\label{eq:axial-states}
|x\rangle\sim |(1,0),(-1,0)\rangle,\qquad
|y\rangle\sim |(0,1),(0,-1)\rangle,
\end{equation}
which are exchanged by a $\pi/2$ rotation and invariant under $P$ and $C$. The combinations
\begin{equation}
\label{eq:axial-combinations}
|0^{++}\rangle\sim |x\rangle+|y\rangle,\qquad
|2^{++}\rangle\sim |x\rangle-|y\rangle
\end{equation}
therefore give a  \(0^{++}\) and a \(2^{++}\) state, which are degenerate in the free boson limit,
\begin{equation}
\label{eq:0pp-2pp-degeneracy}
E_{0^{++}}=E_{2^{++}}=\frac{4\pi}{\mathcal L}.
\end{equation}

The next pair of $p=0$ states are linear combinations of two KK quanta with opposite diagonal momenta
\begin{equation}
\label{eq:diagonal-states}
|d_+\rangle\sim |(1,1),(-1,-1)\rangle,\qquad
|d_-\rangle\sim |(1,-1),(-1,1)\rangle,
\end{equation}
which are $C$-even and interchanged by the $P$-parity. As a result
one obtains a $0^{++}$ state and a $2^{-+}$ state,
\begin{equation}
\label{eq:diagonal-combinations}
|0^{++}_1\rangle\sim |d_+\rangle+|d_-\rangle,\qquad
|2^{-+}\rangle\sim |d_+\rangle-|d_-\rangle
\end{equation}
which are again degenerate in the free theory limit with 
\begin{equation}
\label{eq:2mp-energy}
E_{0_1^{++}}=E_{2^{-+}}=\frac{4\pi\sqrt{2}}{\mathcal L}\;.
\end{equation}
Going higher in energy one finds $p=0$ 3-particle states which are linear combinations of 
\begin{equation}
\label{eq:triangle-triples}
\begin{aligned}
|A\rangle&=|(1,0),(0,1),(-1,-1)\rangle\;,\\
|B\rangle&=|(0,1),(-1,0),(1,-1)\rangle\;,\\
|C\rangle&=|(-1,0),(0,-1),(1,1)\rangle\;,\\
|D\rangle&=|(0,-1),(1,0),(-1,1)\rangle\;,
\end{aligned}
\end{equation}
They form $0^{--}$, $2^{+-}$ and a two-dimensional $1^-$ representation of $Z(4)$, and the corresponding energy is 
\begin{equation}
\label{eq:triangle-0mm}
E_{0^{--}}=E_{2^{+-}}=E_{1^{-}}=\frac{2\pi}{\mathcal L}(2+\sqrt{2}).
\end{equation}
Finally, the lightest $2^{--}$ state appears as a linear combination of collinear three-particle KK excitations, such as
\begin{equation}
\label{eq:collinear-triple}
|(1,0),(1,0),(-2,0)\rangle\;.
\end{equation}
The corresponding energy is 
\begin{equation}
\label{eq:2mm-energy}
E_{2^{--}}=\frac{8\pi}{\mathcal L}\;.
\end{equation}

Finally, similarly to the small circle case, one can also construct twisted states corresponding to electric flux tubes. The main difference is that their energies are constant in this window. Namely, for electric fluxes $q_x,q_y$ winding around the two spatial cycles one obtains
\be
\label{eqn_small_area_flux_energy}
E_{q_x,q_y}={2\pi^2 K\over N^2}\left(q_x^2+q_y^2\right)\;,
\ee
where $q_x,q_y$ are defined modulo $N$.

\section{Exponential and Power Law Fits}
\label{section_MKfits}

A screened monopole-instanton plasma, as in $U(1)$, has a screening
mass $M_{0^{--}}$ that behaves as an exponential,
\be
aM_{0^{--}} \propto \beta^{1/2}\exp\{-\gamma \beta\}
\label{eqn_Mexp}
\ee
while as we approach close to the $Z(N)$ critical point, $\beta_c$,
we expect a power law behaviour to set in,
\be
aM_{0^{--}} \propto (\beta_c-\beta)^{\nu}
\label{eqn_Mpower}
\ee
with $\nu$ a critical exponent, for which there are theoretical
expectations as discussed in Section~\ref{sec:EFT}. Similar comments apply to the string tension $a^2\sigma$
except that the exponential behaviour is modified by a different power of $\beta$,
\be
a^2\sigma \propto \frac{1}{\beta}aM_{0^{--}} \propto \beta^{-1/2}\exp\{-\gamma \beta\}.
\label{eqn_Kexp}
\ee
We note the prediction that the exponent $\gamma$ should be the same
for $a^2\sigma$ and $aM_{0^{--}}$ and numerical calculations, e.g. in
\cite{A1d},
support this expectation.

Here we attempt exponential and power fits to some of our 
data for $Z(5)$, $Z(6)${\bf , $Z(7)$}, and $Z(8)$. We are looking for a range
of $\beta$ where the exponential fit is good, followed by a range
of $\beta$ closer to $\beta_c$ where the power fit is good.
 (Although for $Z(7)$ and $Z(8)$ the latter range of $\beta$ is not accessible numerically.)
For comparison we include an  analysis of $U(1)$ masses 
for a comparable range of $\beta$.

Note a caveat: our fits only include the above leading terms. So we can
expect that the more our data becomes precise the worse will our fits become
unless we include subleading terms as well, which we shall not attempt
to do in this paper.
%At present this does not seem to be necessary.

%As far as Conghuan's masses are concerned I extracted them from
%the corresponding correlators using the same criteria as for my
%masses (so as to have at worst a uniform systematic bias).
%So they may differ very slightly from Conghuan's mass
%estimates. 

The $Z(5)$ and $Z(6)$ masses are listed in Tables~\ref{table_Z5_M0--} and
\ref{table_Z6_M0--}. The $Z(7)$ and $Z(8)$ masses are listed in
Table~\ref{table_Z7Z8_M0--}. The $U(1)$ masses are listed in
Table~\ref{table_U1_M0--}.
The  $Z(5)$ and $Z(6)$ string tensions are listed in
Tables~\ref{table_Z5_K},~\ref{table_Z6_K}. The string tensions have
been calculated from the measured winding flux tube energies using
the Nambu-Goto formula in eqn(\ref{eqn_NG}). Our various finite volume
calculations indicate that it is sufficiently accurate for the lattice
sizes used here.

\subsection{$Z(5)$}
\label{subsection_MKfitsZ5}

In  Table~\ref{table_Z5_M0--} we list the mass of the lightest $J^{PC}=0^{--}$
as a function of $\beta$. In  Appendix~\ref{appendix_B} we concluded that
finite volume corrections to the mass gap are $<1\%$ if the lattice size $l$
satisfies $laM_{0^{--}}>4$. Accordingly we exclude from our fits the starred
values in the Table. The masses at the largest three values of $\beta$
are slightly below this limit but since their errors are $\gg 1\%$ it seems
safe to include them in the fits (although doing so makes no significant
difference to the actual fits precisely because of their large errors). We plot
the masses against $\beta$ in Fig.~\ref{fig_M0mm_Z5fits} together
with an exponential fit as in eqn(\ref{eqn_Mexp}) at smaller $\beta$, and
a power fit as in eqn(\ref{eqn_Mpower}) as one approaches the phase transition
at $\beta_c\simeq 2.1796$
\cite{A2}.
%(from arXiv:1310.5997 - may be same as A3 ?)

To be specific the exponential dependence provides a fit over
the limited range $\beta\in[1.65,1.85]$ with
\be
aM_{0^{--}}=e^{5.92(10)} \beta^{1/2}\exp\{-3.84(6) \beta\}  \quad ; \quad Z(5)
\label{eqn_Mexp_Z5}
\ee
with a chi-squared per degree of freedom of
$\chi^2/n_{df} = 4.7/3 \sim 1.6$,
which is marginally acceptable.

A power law fit begins to be marginally acceptable in the range
$\beta\in [\beta_{min},2.13]=[2.029,2.13]$ and as we increase $\beta_{min}$
the effective power $\nu$ decreases as shown in Fig.~\ref{fig_nu0mm_Z5fits}.
This behaviour is presumably due to the presence of terms that are higher order
in powers of $(\beta_c-\beta)$ and which
disappear as $\beta \to \beta_c$. To minimise this source of
systematic error while maintaining a usefully modest statistical error,
we choose to fit over the range  $\beta\in[2.067,2.13]$ giving
\be
aM_{0^{--}}=1.037 (\beta_c-\beta)^{1.121(54)}  \quad ; \quad Z(5)
\label{eqn_Mpow_Z5}
\ee
with $\beta_c=2.1796$ 
and with a good chi-squared per degree of freedom of
$\chi^2/n_{df} = 9.69/9 \sim 1.1$. In Fig.~\ref{fig_nu0mm_Z5fits} we
indicate the theoretically expected value $\nu_{theory}\simeq 1.098$
\cite{A22a}
and we see from the plot that our calculated values are close to that value
and are quite consistent with approaching it as $\beta_{min}$ increases.

We now turn to the dependence on $\beta$ of the confining string tension $a^2\sigma$.
%\fixme{Should we provide a plot for this or not?}
Our $Z(5)$ values are listed in Tables~\ref{table_Z5_K}. Fitting these values with a
power law, $a^2\sigma \propto (\beta_c-\beta)^\nu$ over the range
$\beta\in[\beta_{min},2.13]$ we extract the values for $\nu$ shown in 
Fig.~\ref{fig_nuK_Z5fits}. The open circles indicate unacceptable values of $\chi^2$
while for the solid points the $\chi^2$ values are acceptable. Choosing the fitting
range $\beta\in[2.067,2.13]$ we obtain 
\be
a^2\sigma = 0.1667 (\beta_c-\beta)^{1.683(45)}  \quad ; \quad Z(5)
\label{eqn_Kpow_Z5}
\ee
with $\beta_c=2.1796$ and with a good chi-squared per degree of freedom of
$\chi^2/n_{df} = 9.57/9 \sim 1.1$. We note that this is close to the
theoretically expected value $\nu = 1.77$.

Fits at smaller $\beta$ with an exponential are ambiguous. The `acceptable' fits
are only over very small ranges of $\beta$ and they produce very different results.
For example we obtain an acceptable fit in the range $\beta\in[1.975,2.033]$
\be
a^2\sigma=e^{17.70(31)} \beta^{-1/2}\exp\{-10.98(16) \beta\}  \quad ; \quad Z(5)
\label{eqn_Kexp_Z5}
\ee
while over the range $\beta\in[1.80,1.933]$ we obtain
\be
a^2\sigma=e^{9.79(22)} \beta^{-1/2}\exp\{-6.94(7) \beta\}  \quad ; \quad Z(5)
\label{eqn_Kexp_Z5b}
\ee
In both cases the exponent is very different from the one for $aM_{0^{--}}$
in eqn(\ref{eqn_Mexp_Z5}) but given the ambiguities and the fact that the ranges
of $\beta$ are very different, and the fact that the fitted ranges for $a^2\sigma$
are so narrow suggests that these fits are accidental and not to be
taken seriously. Reinforcing this view is the fact that, as we shall see below,
  in the case of $U(1)$ an exponential fit to $a^2\sigma$ is only acceptable for
  $\beta\geq 2.1$.

%With Conghuan's data I averaged values where there were
%more than one at the same $\beta$, sometimes excluding
%the smallest volumes. I used my date up to $\beta=1.85$,
%and also the $36^2$ and $60^3$ values at $\beta=1.95$, that I averaged
%with Conghuan's $60^2$ data.

%
%
\subsection{$Z(6)$}
\label{subsection_MKfitsZ6}

In  Table~\ref{table_Z6_M0--} we list the masses of the lightest $J^{PC}=0^{--}$
states as a function of $\beta$. We again recall that in  Appendix~\ref{appendix_B} we
concluded that finite volume corrections to the mass gap
 appear to be $<1\%$ if the spatial lattice size $l$
satisfies $laM_{0^{--}}>4$. All the masses in  Table~\ref{table_Z6_M0--} satisfy
this condition except for those starred and also all those for $\beta > 2.625$.
(We include the $\beta=2.625$ value since it is only a little less than our
cut-off and its statistical error is $\gg 1\%$.) 
In Fig.~\ref{fig_M0mm_Z6fits} we plot a selection of the relevant masses together
with an exponential fit at smaller $\beta$, as in eqn(\ref{eqn_Mexp}), and
a power fit, as in eqn(\ref{eqn_Mpower}), as one approaches the phase transition
at $\beta_c\simeq 3.00683$. (Where we have more than one calculation at the same
value of $\beta$ we show only the one with the smallest error so as not to clutter
the plot.)

To be specific the exponential dependence provides a fit to the relevant values
listed in  Table~\ref{table_Z6_M0--} over the range $\beta\in[1.65,2.05]$ with
\be
aM_{0^{--}}=e^{4.455(33)} \beta^{1/2}\exp\{-2.868(19) \beta\}  \quad ; \quad Z(6)
\label{eqn_Mexp_Z6}
\ee
with  a good chi-squared per degree of freedom of
$\chi^2/n_{df} = 15.67/16 \sim 0.98$.

A power law fit begins to be roughly acceptable in the range
$\beta\in [\beta_{min},2.625]=[2.30,2.625]$ and as we increase $\beta_{min}$
the effective power $\nu$ decreases as shown in Fig.~\ref{fig_nu0mm_Z6fits}.
If, just as for $Z(5)$, we choose a $\beta_{min}$ close to $\beta_c$
while maintaining a usefully modest statistical error, we find, fitting
the range  $\beta\in[2.425,2.625]$,
\be
aM_{0^{--}}= e^{-1.221(51)} (\beta_c-\beta)^{2.007(74)} \quad ; \quad Z(6)
\label{eqn_Mpow_Z6}
\ee
with $\beta_c=3.00683$ and with a good chi-squared per degree of freedom of
$\chi^2/n_{df} = 9.46/10 \sim 0.95$. In Fig.~\ref{fig_nu0mm_Z6fits} we
indicate the theoretically expected value $\nu_{theory}\simeq 1.53$.
We see from the plot that our calculated values are quite far from that
value in contrast to our $Z(5)$ analysis. A plausible reason for this is that
while in the case of $Z(5)$ our fitted range extended to
$\beta = 2.13 = 0.977\beta_c$ for $Z(6)$  our range only extends to
$\beta = 2.625 = 0.873\beta_c$. That is to say, in $Z(6)$ our fits are much
further away from the phase transition. If we wished to approach the
transition just as closely as in $Z(5)$, while maintaining a volume
$laM_{0^{--}}>4$, we would need to be on lattices with a size $l\sim 1000$,
which would require a dedicated calculation that is beyond the scope of
the present paper.

We now turn to the dependence on $\beta$ of the confining string tension $a^2\sigma$.
Our $Z(6)$ values are listed in Tables~\ref{table_Z6_K}. Fitting these values with a
power law, $a^2\sigma \propto (\beta_c-\beta)^\nu$ over the range
$\beta\in[\beta_{min},2.70]$ we extract a value for $\nu$. 
Choosing the fitting range $\beta\in[2.50,2.70]$ we obtain 
\be
a^2\sigma = 0.01995(\beta_c-\beta)^{1.95(14)} \quad ; \quad Z(6)
\label{eqn_Mpow_Z6b}
\ee
with $\beta_c=3.00683$ and with a good chi-squared per degree of freedom of
$\chi^2/n_{df} = 5.77/7 \sim 0.82$. We note that this is quite close to the
theoretically expected value $\nu = 2.20$, although our fitting range is not
very close to the phase transition.

We can fit $a^2\sigma$ with an exponential at lower $\beta$, albeit only over a
small range. We can obtain an acceptable fit over $\beta\in[1.75,2.05]$:
\be
a^2\sigma=e^{3.572(22)} \beta^{-1/2} \exp\{-3.202(13) \beta\} \quad ; \quad Z(6)
\label{eqn_Kexp_Z6}
\ee
with a chi-squared per degree of freedom of
$\chi^2/n_{df} = 5.5/5 \sim 1.1$.
We note that this exponent is $\sim 12\%$ larger than the one for the
mass gap, rather than being equal to it as one has in $U(1)$ at large $\beta$. This
small difference may well be due to the fact that the fitting range  here is
at much lower $\beta$ than in our corresponding fits for $U(1)$ and $Z(N>6)$ (see below).

\subsection{$Z(7)$}
\label{subsection_MKfitsZ7}

Our calculations of the $Z(7)$ mass gap are listed in Table~\ref{table_Z7Z8_M0--}.
They cover the range  $\beta\in[1.70,2.80]$ which is well below the expected
phase transition at $\beta_c \sim 4$ and so we do not expect to see any
sign of the power law behaviour that sets in as we approach the phase transition.
And indeed we can fit the whole range $\beta\in[1.70,2.80]$,
with a simple exponential
\be
aM_{0^{--}} = e^{4.226(46)} \beta^{1/2}\exp\{-2.715(25) \beta\} \quad ; \quad Z(7)
\label{eqn_Mexp_Z7}
\ee
with an acceptable chi-squared per degree of freedom of
$\chi^2/n_{df} = 13.6/10 \sim 1.36$. (Dropping the $\beta=1.70$ value
reduces the $\chi^2/n_{df}$ to $\sim 1.1$ while leaving the
fit the same within the statistical errors.)

We now turn to the dependence on $\beta$ of the confining string tension $a^2\sigma$.
We can fit with an exponential in the range $\beta\in[2.20,2.80]$ as follows:
\be
a^2\sigma=e^{2.68(7)} \beta^{-1/2} \exp\{-2.699(30) \beta\} \quad ; \quad Z(7)
\label{eqn_Kexp_Z6b}
\ee
with a chi-squared per degree of freedom of
$\chi^2/n_{df} = 5.50/5 \sim 1.1$.
We note that this exponent is indeed identical within errors
to the one for the mass gap above.

\subsection{$Z(8)$}
\label{subsection_MKfitsZ8}

Our calculations of the $Z(8)$ mass gap are listed in Table~\ref{table_Z7Z8_M0--}.
They cover the range  $\beta\in[1.60,2.80]$ which is far below the expected
phase transition at $\beta_c \sim 5.3$ and so we do not expect to see any
sign of the power law behaviour that sets in as we approach the phase transition.
And indeed, just as for $Z(7)$, we can fit the whole range $\beta\in[1.60,2.80]$,
with a simple exponential
\be
aM_{0^{--}} = e^{4.118(12)} \beta^{1/2}\exp\{-2.653(6) \beta\} \quad ; \quad Z(8)
\label{eqn_Mexp_Z8}
\ee
with a good chi-squared per degree of freedom of
$\chi^2/n_{df} = 17.95/20 \sim 0.90$. The exponent is very close to that of the
$U(1)$ theory fitted over the same range of $\beta$ -- see below.

For the string tension we obtain a good exponential fit in the range
$\beta\in [2.10,2.70]$:
\be
a^2\sigma=e^{2.52(4)} \beta^{-1/2} \exp\{-2.604(18) \beta\} \quad ; \quad Z(8)
\label{eqn_Kexp_Z8}
\ee
with a chi-squared per degree of freedom of $\chi^2/n_{df} = 6.53/9 \simeq 0.73$.
We note that the exponent is very close to that of the mass gap in
eqn(\ref{eqn_Mexp_Z8}) as predicted in eqn(\ref{eqn_Kexp}) for $U(1)$ at
large $\beta$.

\subsection{$U(1)$}
\label{subsection_MKfitsU1}

In
\cite{A1d}
%\cite{AA-MT18}
%
the calculated mass gap was fitted in the range $\beta\in[1.70,2.80]$ with an exponential
\be
aM_{0^{--}} = e^{4.085(20)} \beta^{1/2}\exp\{-2.633(10) \beta\} \quad ; \quad U(1)
\label{eqn_Mexp_U1old}
\ee
with a (marginally) acceptable chi-squared per degree of freedom of
$\chi^2/n_{df} = 13.39/10 \sim 1.34$. This data satisfies our `large' volume criterion,
except at $\beta=2.80$ where $laM_{0^{++}} \simeq 3.71(25) < 4$. (But here the statistical
error is large enough to dominate any small systematic error.)

We have complemented this calculation with the newly calculated values listed in
Table~\ref{table_U1_M0--} all of which satisfy our `large' volume criterion.
We obtain a fit with an exponential in the whole range $\beta\in[1.70,2.80]$
\be
aM_{0^{--}} = e^{4.072(21)} \beta^{1/2}\exp\{-2.620(11) \beta\} \quad ; \quad U(1)
\label{eqn_Mexp_ZU1}
\ee
with a good chi-squared per degree of freedom of $\chi^2/n_{df} = 20.80/23 \sim 0.90$. 
We note that this is entirely compatible with the earlier fit quoted
in eqn(\ref{eqn_Mexp_U1old}). As pointed out in
\cite{A1d}
the exponent is remarkably close to the semi-classical value
$0.2527\pi^2\beta\simeq 2.494\beta$.

Our above calculations of the mass gap were performed on large lattices which
makes our calculations of the string tension unreliable: the energies of the
winding flux loops are large so that the identification of an effective energy
plateau is often ambiguous. More useful lattice sizes were used in
\cite{A1d}
and there the calculated string tension was fitted in the range $\beta\in[2.1,2.7]$
with an exponential
\be
a^2\sigma=11.56(6) \beta^{-1/2} \exp\{-2.561(22) \beta\} \quad ; \quad U(1)
\label{eqn_Kexp_ZU1}
\ee
with a chi-squared per degree of freedom of $\chi^2/n_{df} \sim 1.9$.

\subsection{Mass gap in units of string tension}
\label{subsection_MKU1Z6}

In most gauge theories the mass gap is significantly larger than the string tension
and any effects of the bulk fields on the spectrum of the confining string are, in
practice, invisible with the universal terms, as encoded for the ground state in
eqn(\ref{eqn_NG}), providing an excellent approximation to the energy and
other properties of the ground state. By contrast in the $D=2+1$ $U(1)$ theory
the mass gap, $aM_{0^{--}}$, decreases faster with increasing $\beta$ than the
string tension, $a\surd\sigma$, so that $aM_{0^{--}}/a\surd\sigma \to 0$ as
$\beta\to \infty$. As recently pointed out in
\cite{A24}
when  $aM_{0^{--}} \ll a\surd\sigma$ then at energies of $O(aM_{0^{--}})$ one has
interesting physical effects on the confining string that are not predicted
by the universal terms. Some of these effects have been seen in a very recent
lattice calculation
\cite{A25}.
It has recently been shown in \cite{ABC26} that, by introducing an additional coupling to the monopole density in the lattice action, one can approach an alternative continuum limit of the (U(1)) theory in which the ratio $(M_{0^{--}}/\sqrt{\sigma})$ remains finite and non-zero.

An interesting question is how accessible is this limit in the $Z(N)$
gauge theories that we study in this paper. These theories differ from the
$U(1)$ theory in that the mass gap and string tension vanish as a power
as one approaches the second order phase transition at $\beta_c$. Does the
mass gap to string tension ratio decrease below unity in this region? Since as
$N\to\infty$ we have $\beta_c\to\infty$, while to pose this question numerically
we need to work at a modest value of $\beta$, we focus on $Z(6)$.
At the same time it is interesting to see how small $aM_{0^{--}}/a\surd\sigma$
becomes in the range of $\beta$ where we also calculate the $U(1)$ theory.

We therefore plot in Fig.~\ref{fig_MKratio_Z6U1} the ratio
$aM_{0^{--}}/a\surd\sigma$ obtained from our $U(1)$ and $Z(6)$ calculations,
over the range of $\beta$ where we believe finite volume effects to be small.
We see that our current calculations allow us to reach a value
$aM_{0^{--}}/a\surd\sigma \sim 0.6$ but not smaller than that.
If we perform power law fits separately to $aM_{0^{--}}$ and to $a\surd\sigma$
at larger $\beta$ in $Z(6)$ we obtain the curve shown,
\be
\frac{aM_{0^{--}}}{a\surd\sigma} = 2.088 (\beta_c-\beta)^{1.032}
\label{eqn_MKratio_Z6}
\ee
where $\beta_c\simeq 3.00683$.
A similar exercise in $U(1)$, but using exponential fits, gives the other
curve in the plot,
\be
\frac{aM_{0^{--}}}{a\surd\sigma} = 17.257 \beta^{3/4} \exp\{-1.3395\beta\}
\label{eqn_MKratioM_Z6}
\ee
Both these fits have substantial statistical and systematic errors so that
when we use them to extrapolate to higher $\beta$ we should only rely on the
qualitative features of our results. Nonetheless we can use these extrapolations
to estimate the value of the ratio $aM_{0^{--}}/a\surd\sigma$ as a function
of $\beta$ and then to calculate the corresponding values of the mass gap.
As an example we plot in Table~\ref{table_MgK_U1Z6} three such values
showing the corresponding values of $\beta$ and $aM_{0^{--}}$ for both
$Z(6)$ and $U(1)$. We see that a ratio $aM_{0^{--}}/a\surd\sigma \sim 0.40$
corresponds to a mass gap of $\sim 0.01$ in both $Z(6)$ and $U(1)$.
Since an $L^3$ lattice enters a very different small volume phase
when $L$ decreases below the inverse mass gap, as discussed below in
Section~\ref{section_phases}, we clearly need to work on lattices
$L\sim \mathrm{few} \times 100$ to access even this not so small
mass ratio. To access a ratio $\sim 0.23$ we see from Table~\ref{table_MgK_U1Z6}
that we need to work on lattices $L\sim \mathrm{few} \times 300$.
This is possible but requires a large scale dedicated calculation that
is beyond the scope of the present paper.

An interesting feature of the examples listed in Table~\ref{table_MgK_U1Z6}
is that for a given value of  $aM_{0^{--}}/a\surd\sigma$ the corresponding
values of the mass gap $aM_{0^{--}}$ for $Z(6)$ and $U(1)$ are very
similar, despite the values of $\beta$ being very different.
Of course in the Table the three values listed are obtained by extrapolations
that are not very reliable. So it is interesting to perform a comparison
between $Z(6)$ and $U(1)$ in the range of masses and ratios where we actually
take our data. Such a comparison is provided in Fig.~\ref{fig_MKratioM_Z6U1}.
Here we simply plot the value of  $aM_{0^{--}}/a\surd\sigma$ against the
value of the mass gap for individual calculations in $Z(6)$ and $U(1)$.
We see that the $Z(6)$ and $U(1)$ calculations are nearly degenerate within quite
small errors across the whole range of mass gaps, in sharp contrast to their
relative values when plotted against $\beta$ as in Fig.~\ref{fig_MKratio_Z6U1}.
(The $Z(6)$ calculations had much higher statistics then in the case of $U(1)$
and hence have smaller errors.)

Since we know that the $Z(2)$ theory, the $Z(3)$ theory (where the phase
transition is first not second order) and the $Z(4)$ theory (which is a product
of two $Z(2)$ theories) have quite different physics from $U(1)$ it is instructive
to contrast the near agreement between $Z(6)$ and $U(1)$ with lower $N$ theories.
This we do in Fig.~\ref{fig_MKratioM_Z6U1} where we have added the results
of our calculations in $Z(5)$ as well as two values in $Z(2)$ which are
the same as the values for $Z(4)$. One of the values for $Z(2)$ is obtained in 
\cite{A26}
by extrapolating from calculations  at several values of $\beta$ to the continuum limit
provided by the 2nd order phase transition which is at $\beta_c\simeq 0.7614133(22)$
\cite{A27}.
The second is at $\beta=0.756321$ and is taken from
\cite{A28}.
We have checked that calculating the spectrum in $Z(4)$ at twice this value of
$\beta$ does indeed give precisely the same masses, as one expects. (The doubly
degenerate spectra in $Z(4)$ are between the positive and negative charge conjugation
sectors.) It is clear that the physics of $Z(2)$ and $Z(4)$ gauge theories
differs qualitatively from $U(1)$, although the theories are still linearly confining.
The next theory after $Z(4)$ is $Z(5)$ and we see that although this is substantially 
different to $Z(6)$ and $U(1)$ this difference is quantitative and no longer qualitative.
One reason that we focussed our calculations on $Z(6)$ rather than $Z(5)$ is that
the latter is localised at stronger coupling and this may be playing a role here.
In summary this comparison emphasises how rapidly the physics of $Z(N)$ gauge
theories becomes essentially identical to that of $U(1)$ as we increase $N$ above $N=4$.

We conclude that one can access small values of  $aM_{0^{--}}/a\surd\sigma$ in $Z(6)$ just
as in $U(1)$ but one would need essentially the same very large lattice sizes in
both cases. More interestingly the results shown in Fig.~\ref{fig_MKratioM_Z6U1}
indicate that, at zero temperature and in infinite volume, the string tensions in
$Z(N\geq 6)$ and $U(1)$ agree to a very good approximation when we
match the theories at equal values of the mass gap. And this is the
case even as we approach $\beta=\beta_c$ in $Z(6)$ where the physical
quantities have a power like dependence determined by the critical exponents,
while the $U(1)$ quantities exhibit an exponential dependence.
Moreover the same is true of the density of monopoles, which drive most of the
physics in these theories, as shown in Fig.~\ref{fig_MonMg_Z6U1}.
Thus the approach to compact $U(1)$ in the confining phase is remarkably rapid with $N$:
once the couplings are matched through the mass gap, the correspondence is already apparent
at $N=6$ and persists up to the closest approach to $\beta_c$ reached in our calculations.

\section{Phases of $Z(N)$ and $U(1)$ gauge theories}
\label{section_phases}

Here we examine various `phases' of $Z(N)$ lattice gauge theories.
These `phases' are not necessarily separated by sharp phase
transitions but have sufficiently different properties that we have chosen
 to call them phases in this paper. Our main aim here is to identify useful order parameters and
 to determine which phases are confining and which are not. We will also analyse these phases
 within the context of the effective field theory. In a later section we will analyse
in some detail the monopole and closed vortex loop content of the corresponding vacua,
which may be confining or not, so as to infer something about what is driving confinement
in these theories. Nearly all our calculations are in the $Z(6)$ gauge theory.

The phases of $Z(6)$ that we consider here are as follows.\\
$\bullet$ At low $\beta$, on large volumes, physical quantities such as the mass gap,
the string tension, and the density of monopoles have a behaviour that is roughly exponential
in $\beta$, very similar to that of the $U(1)$ theory. In our calculations this is roughly
in the range $\beta\in [1.60,1.95]$.\\
$\bullet$ This is followed by a broad cross-over to a later region, roughly $\beta\in [2.35,3.00]$,
where the variation becomes a power $\propto (\beta_c-\beta)^\gamma$ with the
exponent $\gamma$ related to the critical
exponents of the second order `freeze-out' transition at $\beta=\beta_c\simeq 3.00683$.\\
$\bullet$ Beyond $\beta_c$ the global $Z(6)$ center symmetry is broken spontaneously so that
we are in a vacuum where Wilson loops exhibit the perimeter law, and Polyakov loops are locked into a
corresponding $Z(6)$  phase for an arbitrarily large compact circle.
On a finite lattice volume one can have tunnelling between these $Z(6)$ phases, although in practice
this is only visible very close to the phase transition.\\
$\bullet$ As $\beta \to \beta_c$ the  mass gap
{\bf $aM_{0^{--}}\propto |\beta_c-\beta|^{\gamma}$} vanishes
so we need the lattice size $L$ to diverge, $L \propto 1/aM_{0^{--}}$, in order to
remain in a large physical volume. This becomes impractical very close to $\beta_c$ and if
instead we maintain the volume fixed in lattice units once  $\beta$ is sufficiently close
to $\beta_c$ then we enter the small volume compact boson regime discussed in Section~\ref{subsec:finiteV}.
There is also a further transition at much smaller volumes.
%This conformal regime ends at the same  transition at $\beta_c$.
\\
$\bullet$ All the above are zero temperature phases, $T=0$.  Finite temperature corresponds to considering a 
$L^2L_t$ lattice with $L\gg L_t$. As discussed in Section~\ref{subsec:finiteT}, one expects then to observe two 
 BKT phase transitions at  temperatures  $T_m$ and $T_e$, such that $T_e\sim K\gg T_m$.
 Both temperatures are high in the sense that ratios such as  $T_{e,m}/M_{0^{--}}$, $T_c/\sigma^{1/2}$ diverge as $\beta\to\beta_c$. 

%Note that within both small volume and large temperature conformal phases one expects to see a transition between the free compact boson regime (at larger volumes/smaller temperatures) and the  XY scaling.

%
%
%For $\beta<\beta_c$ 
%we expect that any confining phase will experience a deconfining phase transition at
%some finite temperature $T=T_c$. Here this should occur on a $L^2L_t$ lattice
%when we choose a value of $\beta$ such that $L_t=1/a(\beta)T_c$ and $L\gg L_t$.
%Unlike most other physical quantities $aT_c\propto 1/\beta\propto ag^2$.
%(See for example Section 3.3 of
%\cite{A1d}.)
%So ratios such as $T_c/M_{0^{--}}$ diverge as $\beta\to\beta_c$, i.e. the theory confines at
%all values of $T$ in that limit if we choose the mass gap or string tension
%as our physical length scale.\\

These phases are characteristic of all the $Z(N>4)$ and $U(1)$ gauge theories
except that the value of $\beta_c$ grows with increasing $N$.
As an illustration of the various $T\simeq 0$ phases we show in
Fig.~\ref{fig_M0mm0pplog_Z6b}
our calculation of the lightest $J^{PC}=0^{--}$ and $0^{++}$ masses in $Z(6)$.
Here we initially increase the lattice size with increasing $\beta$ 
so as to remain in the {\bf $V\simeq \infty$} phase, but for $\beta\ge 2.60$ we keep
the lattice fixed to $80^2100$. We recall that
the spectrum of the $U(1)$ gauge theory contains only the lightest $0^{--}$
particle with all other states being composed of multiples of these.
Thus the energy of the lightest $0^{++}$ should be twice that of the $0^{--}$.
In a numerical calculation there will be finite lattice spacing and
finite volume corrections, but within these ambiguities earlier work, e.g.
\cite{A1d},
has confirmed these expectations. In Fig.~\ref{fig_M0mm0pplog_Z6b} we show
our results for the  $0^{--}$ and $0^{++}$ ground states in the $Z(6)$
gauge theory. We see that {\bf $aM_{0^{++}}\sim 2aM_{0^{--}}$} just as in $U(1)$,
as long as we increase the lattice volume with $\beta$, and that this is the
case not only in the range of $\beta$ where the masses decrease exponentially
with $\beta$, just as in $U(1)$, but it also continues to be the case
in the phase where the masses have a power dependence on $\beta$ as they
begin to approach the 2nd order phase transition. However once we cease
increasing the lattice volume we soon cross over into a quite different
phase, which occurs roughly around $\beta \simeq 2.75$ where the extrapolated
screening length is $1/M_{0^{--}} \sim 100$ and our $80^2100$ lattice
therefore enters a small volume phase. This phase is most starkly
characterised by a reversal of the ordering of the $0^{--}$ and $0^{++}$
masses and the fact that their values are orders of magnitude greater
than the values of those masses in the large volume phase
(as obtained by a power-law extrapolation from smaller $\beta$).
This is in accord with the discussion in Section~\ref{sec:EFT}, where these states were identified with three and two particle KK excitations in the small volume phase.
As a result, as we see now,  the ordering of the $0^{--}$ and $0^{++}$ ground
states provides a very effective order parameter to distinguish
between the large volume and small volume phases.
Finally, we observe the location of the `freeze-out' transition 
at $\beta_c \simeq 3.00683$ where the theory deconfines and enters into a gapped phase, which is in fact a non-trivial 
 topological field theory due to the presence of a spontaneously broken 1-form electric $Z(N)$ symmetry.
We now look at these phases in more detail.

\subsection{Low $T$ and large $V$ phases}
\label{subsection_lowTlargeV}

In Fig.~\ref{fig_M0mm_Z5Z6fits} we display our calculations of the mass of the lightest
$0^{--}$ state (the mass gap), for both $Z(5)$ and $Z(6)$ gauge theories. We observe
a $U(1)$-like exponential behaviour at smaller $\beta$ that transitions to a powerlike
behaviour as $\beta\to\beta_c(N)$ with exponents governed by the critical exponents
of the second order phase transition at $\beta=\beta_c(N)$. The exponential fits are
\be
 aM_{0^{--}} \propto \beta^{1/2}\exp\{-3.84\beta\} \qquad \qquad :\, Z(5)
\ee
 and 
\be
 aM_{0^{--}} \propto \beta^{1/2}\exp\{-2.87\beta\} \qquad \qquad :\, Z(6)
\ee
 while the power-like fits are
\be
 aM_{0^{--}} \propto (2.1796 - \beta)^{1.12} \qquad \qquad :\, Z(5)
\ee
 and 
\be
 aM_{0^{--}} \propto (3.00683-\beta)^{2.01} \qquad \qquad :\, Z(6)
\ee
as discussed in Section~\ref{section_MKfits}.
The exponent in the exponential is related to the action of a monopole-instanton   
and that will clearly vary with the discreteness of the plaquette value in the theory.

We expect the $Z(N)$ lattice gauge theories to be linearly confining
just like the $U(1)$ theory. To confirm this numerically we show in
Fig.~\ref{fig_k1NG_Z5b2.00b1.85} the energy $E(l)$ of a winding flux tube
versus its length $l$ for $Z(5)$ at $\beta=1.85$ and at $\beta=2.00$.
We also show the Nambu-Goto best fit. We use this fit to extract the
string tension $a^2\sigma$ from the calculations at larger $l$ where
it is a good fit, and we then use this $\sigma$ as the scale in which to
express both $l$ and $aE(l)$. This is the natural way to make the plot since
if we have linear confinement we expect that the relevant string scale in
the effective string action should be the string tension. We observe
unambiguous evidence for linear confinement, i.e. $E(l)\simeq \sigma l$
once $l\surd\sigma \gg 1$, at both values of $\beta$.

We have chosen $\beta=1.85$ because, as we see from Fig.~\ref{fig_M0mm_Z5Z6fits},
this lies in the phase where we have a $U(1)$-like exponential behaviour.
We choose $\beta=2.0$ because it lies well within the power-law phase
closer to the 2nd order transition. So we see that we do indeed have clear evidence
for linear confinement in both phases.

For larger $N$ we expect the physics of $Z(N)$ to approach that of $U(1)$.
The comparison in Section~\ref{section_ZNtoU1} indicates that this approach is
rapid. In Fig.~\ref{fig_k1NG_Z5U1} we show how $aE(l)$ varies with $l$
in $U(1)$ at $\beta=2.2$ and compare to the $Z(5)$ values in
Fig.~\ref{fig_k1NG_Z5b2.00b1.85}. (At $\beta=2.2$ the $U(1)$ value of $a\surd\sigma$
lies roughly midway between the $Z(5)$ values at $\beta=1.85$ and $\beta=2.0$.)
The $l$ dependence is nearly identical between $U(1)$ and $Z(5)$, significantly
at the small values of $l$ where the variation of the energy
$aE(l)$ with $l$  deviates strongly from Nambu-Goto. The latter typically occurs,
as for $SU(2)$ in $D=2+1$
\cite{A12b},
%\cite{AAMTD3-16},
%
when there is a higher order phase transition at a nearby smaller value
of $l$. Here, as in $SU(2)$, one expects that to be the finite temperature
phase transition (after a relabelling of the Euclidean time and space axes).

As far as the mass spectrum of $Z(6)$ is concerned, we recall
our discussion above of Fig.~\ref{fig_M0mm0pplog_Z6b}. The large
volume spectrum is like that of $U(1)$ with the lightest $0^{++}$
mass being about twice that of the $0^{--}$. This is the case not
only where the dependence of the masses is exponential in $\beta$ but
also as we approach the phase transition with a power law behaviour.
Our mass calculations in $Z(7)$ and $Z(8)$ show the same behaviour
although there we are limited to a $\beta$ range where masses
vary exponentially.

It is interesting to note that in these theories the mass gap $M_G$ decreases in
units of the string tension $M_G/\surd\sigma \stackrel{\beta\to\beta_c}{\to} 0$,
as is evident from the various fits above. For example
in $Z(6)$ at $\beta=2.70$ we already have $M_{0^{--}}/\surd\sigma \sim 0.5$,
which is in stark contrast to $SU(N)$ non-Abelian gauge theories where
$M_{0^{--}}/\surd\sigma \sim 6.0 \gg 1.0$
\cite{A8c}.
Theories derived using holographic duality typically require such a separation
of scales,  $m_G \ll \surd\sigma$, for supergravity to be calculable.
%\fixme{ref? ask Sergei}

The above discussion depends on the reliability of our calculations of the ground state
energies of the $0^{--}$ glueball and of the winding flux loop. This effectively involves
identifying an effective energy plateau in the correlator $C(n_t)$ and how significant
the evidence for such an identification is will introduces a systematic error which is difficult
to estimate. One can obtain an idea of whether this error is small or, potentially, large
by plotting the effective energies obtained using eqn(\ref{eqn_Eeff}). To do so we
consider the $Z(6)$ gauge theory which is our major focus in this paper. We begin, in
Fig.~\ref{fig_Eeff_l0--0++Z6b1.90}, with the $Z(6)$ theory at $\beta=1.90$ which lies
within the region where the behaviour is exponential. We have chosen the lattices which are
used to obtain the $0^{--}$ mass listed in Table~\ref{table_Z6_M0--} and the winding flux
loop energy used to obtain the string tension listed in Table~\ref{table_Z6_K}.
We see that both quantities possess easily identifiable effective energy plateaux.
We also show the $0^{++}$ where, as one would expect for a multiparticle state, a plateau
is less well defined but the statistical errors are large as well. We also show, in
Fig.~\ref{fig_Eeff_l0--0++Z6l14b1.90}, similar plots on a smaller $14^236$ lattice
 at $\beta=1.90$, where the flux loop energy is smaller and thus can be calculated more
accurately, which confirms our ability to identify the mass gap and winding flux loop  
energy with sufficient accuracy for our purposes. We turn now to a value of coupling,
$\beta=2.50$, which is well with the range where the mass gap and string tension
vary as powers of $\beta_c-\beta$ rather than as exponential in $\beta$. We show
in Fig.~\ref{fig_Eeff_l0--0++Z6l60b2.50} the effective mass plots obtained on
a $60^280$ lattice at $\beta=2.50$. The $0^{--}$ effective mass plateau is unambiguous
and leads to a very precise mass. That of the winding flux loop is convincing but
the resulting energy is clearly much less precise. The $0^{++}$ plateau is very
plausible but the mass estimate will have large statistical errors. These various plots
are typical of our calculations in the large volume, low temperature confining phases.

\subsection{Small $V$ phases}
\label{subsection_smallV}

To be in the large {\bf $V=L^2L_t$} confining phase of the $U(1)$ theory we clearly need
the lattice size to be larger than the monopole screening length, ideally
$L \gg 1/aM_{0^{--}}$. As we shall see below, in the $Z(6)$ theory linear
confinement is driven by a gas of monopole-instantons so we expect this
$U(1)$ criterion to continue to be appropriate. This creates a computational
challenge for numerical calculations as we approach close to the phase transition at
e.g. $\beta_c\simeq 3.00683$ in $Z(6)$. For example, at $\beta=2.95$ in $Z(6)$
we expect $1/aM_{0^{--}} \sim 1450$ using the power law fit obtained from
smaller values of $\beta$. However this does provide an opportunity to study
the small volume physics on lattices that are very large in lattice units. 

To study the small $V$ phase we begin by performing calculations on
a fixed $80^2100$ lattices for $\beta\ge 2.60$. As we saw in
Fig.~\ref{fig_M0mm0pplog_Z6b} the $Z(6)$ theory enters the small volume phase
at $\beta\sim 2.75$, where the lattice size shrinks below $\sim 1/M_{0^{--}}$.
To show that this is not a peculiarity of $Z(6)$ we show in 
Fig.~\ref{fig_M0mmlog_ZNU1} the behaviour of the lightest $0^{--}$
mass in $Z(7)$ and $U(1)$ on lattices fixed to  $80^2100$ for $\beta\ge 2.60$.
%check this!
We also show $Z(5)$ although here the lattice size at larger $\beta$ is
fixed to a slightly smaller $60^280$. We do not show the lightest $0^{++}$
mass to avoid cluttering the plot, but the behaviour is the same as we saw
in $Z(6)$ with a reversal of the masses in the small $V$ phase.

In the above the mass $aM_{0^{--}}$ refers to the large volume mass gap
in lattice units. It is this mass, when expressed in units of the spatial lattice
size, that determines the onset of the small volume phase where the mass gap
switches to the $0^{++}$ ground state\footnote{Here and below, when discussing the small volume phases, by the mass gap
we somewhat loosely mean the energy of the  lightest local zero momentum state and sometimes refer to its value as a mass.
It is important to keep in mind though that  the lowest energy local excitation in this phase carries one unit of KK momentum (and the absolute lowest energy excitation is a non-local flux tube state).
 }. In the small volume phase the measured $0^{++}$
and $0^{--}$ ground state masses are very much larger than the corresponding masses
in the large volume limit at the same $\beta$, but the $0^{--}$ will have lost
its interpretation as an inverse screening length. In this small volume phase the $L=80$
spatial size, in lattice units, is much larger than the inverse mass gap in that volume,
with $L\times aM_{0^{++}} \sim 80\times 0.1 \sim 8$, which, without our additional
calculations, could easily obscure the fact that this is a small volume phase.

There are several striking features in Fig.~\ref{fig_M0mmlog_ZNU1}. The
first is that the $Z(N)$ mass gap, even at the small value $N=7$, is already 
nearly identical to the exponentially decreasing $U(1)$ mass gap in the region
$\beta\le 3.1$, beyond which {\bf $Z(7)$}  enters the small $V$ phase. For $Z(7)$ the
second order freeze-out transition is at $\beta\sim 4$ and so it is not
surprising that we do not access here the $\beta$ range in which a
power law takes over from the exponential.

The second striking feature is that $aM_{0^{--}}$ does not change significantly
with $\beta$ in the small $V$ phase. Moreover it is the same on the $80^2100$
lattices in $Z(6),\,Z(7)$ and $U(1)$. The fact that it is a little higher on the
smaller $60^280$ $Z(5)$ lattices is a hint that the mass depends on the lattice
volume, something that we shall confirm below.

%As the lattice size decreases below $\sim 1/aM_{0^{--}}$ (where $aM_{0^{--}}$ is the
%large volume mass) the $0^{--}$ loses its function as a screening mass,
%and we saw in Fig.~\ref{fig_M0mm0pplog_Z6b} that
%we return to the conventional situation where the most symmetric state, the $0^{++}$,
%becomes the mass gap. This is equally the case for $Z(7)$ and $U(1)$.%We remark that in the large volume phase near but below the crossover to the
%small volume phase, the first excited $0^{--}$ has a mass similar to that
%of the ground state in the small $V$ phase, but this may be coincidental.

Since monopole-instantons drive linear confinement in the $U(1)$ theory
and since we have seen that the $Z(N)$ theories are very close to $U(1)$
even for quite small $N$, it is relevant to calculate what happens to
the density of monopoles as we vary $\beta$ and $N$. As explained in
Section~\ref{section_mono_vor} we choose to employ the density of the monopoles
not in the original fields but after smoothening these fields with 5 `cooling'
sweeps. This procedure largely rids the fields of the numerous physically
irrelevant dipoles allowing us to focus upon the plasma of monopoles. Since the
fields after cooling remain linearly confining with the same string tension, as
shown in Appendix~\ref{appendix_E}, we can investigate the dynamics of confinement
with calculations on the cooled fields.
We display in Fig.~\ref{fig_Mon_Z6Z7U1} the number of
monopoles per $10^4$ lattice cubes, as obtained on the same lattices as we used
for the mass gap in Fig.~\ref{fig_M0mmlog_ZNU1} but after smoothening those
fields with 5 cooling sweeps. (There is an equal number of antimonopoles.)
We observe that the onset of the finite volume phase coincides with a very sharp
decrease in the monopole density. For example in the case of $Z(6)$ 
at $\beta=2.80$ about $95\%$ of the $80^2100$ lattice fields have no monopoles
at all and by $\beta=2.95$ this has increased to $\sim 99.9\%$. That is to say,
if the small $V$ phase were to be linearly confining then this could not be due to
a gas of monopoles since these are simply not present in almost all the fields.

We turn now to the quantitative analysis of the excitation spectrum of this small $V$ phase. As we shall see our main conclusion
is that dynamics of  this finite volume phase qualitatively and quantitatively agrees with the effective field theory results summarized in 
section~\ref{subsec:finiteV}.

Let us start with presenting the lightest $0^{++}$ and $0^{--}$  energies, see Fig.~\ref{fig_m0mm0pp_ll_Z6b2.90}, which shows how these energies vary with the spatial volume $l^2$
as $l$ increases from $l=10$ to $l=120$ at $\beta=2.90$ in the $Z(6)$ gauge
theory.  Solid lines here show free theory predictions, eqns(\ref{eq:0pp-2pp-degeneracy}) and (\ref{eq:triangle-0mm}).
We observe that the measured energies agree with these predictions very well apart from the smallest values of $l$, where they are well below the free boson values. One may wonder whether 
this discrepancy is due to discretization effects at the corresponding (very small) lattices, or due to an expected transition to the XY regime at the smallest volume.
To answer this  in Fig.~\ref{fig_m0mm0pp_ll_Z6b2.90log}  we added more data points at the smallest lattice sizes, and plotted the energies using the log scale on the $l$ axis.
We also presented a theoretical expectation for the energy of the lightest $0^{++}$ state in the XY theory on a torus, which was obtained by \cite{A27a} using the $\epsilon$-expansion (and supported by an exact diagonalization of  lattice spin models). Quite remarkably, we observe a plateau which agrees with the XY prediction starting at $l=8$ and all the way down to $l=3$.

%{NEW}

In Table~\ref{table_Z6_mGvsl_b2.90} we list not only the lightest $0^{++}$ and $0^{--}$ glueball masses
appearing in Fig.~\ref{fig_m0mm0pp_ll_Z6b2.90log} but also the lightest $2^{++}$ and $2^{--}$ masses
and their variation with $l$ on $l^2l_t$ lattices at $\beta=2.90$, with $l_t\in [100,200]$.
(That is to say the energies of states that couple to contractible non-winding operators.)
The larger $l$ are in the small volume state that one enters from the familiar linearly confining
large volume phase as one reduces $l$ at fixed $\beta$. Here the lightest $0^{++}$ and $2^{++}$
states are degenerate with $aM_{0^{++}} \simeq aM_{2^{++}} \simeq 4\pi/l$ and with
$aM_{0^{--}} \simeq (4+2\sqrt 2)\pi/l$ and $aM_{2^{--}} \simeq 8\pi/l$, all as expected theoretically. 
As we reduce $l$ much further we are essentially running backwards along the renormalisation group
trajectory to where we pass close to the XY fixed point so we are in a regime governed by that fixed point.
Here the $0^{++}$ energy decreases by a factor close to 2 as we see in  Fig.~\ref{fig_m0mm0pp_ll_Z6b2.90log},
very close to the value expected as one approaches the XY fixed point. The transition region is broad in $l$
and during the transition the $2^{++}$ mass remains at $\simeq 4\pi/l$ as we see in
Table~\ref{table_Z6_mGvsl_b2.90}, and so breaks away from the
$0^{++}$ mass. There is some evidence that once we are in the XY regime the  $2^{++}$ mass decreases
a little to twice the $0^{++}$ mass, but since the masses are becoming large in lattice units the
errors are becoming less reliable. It is worth recalling that since in the large volume confining phase the
$0^{++}$ and $2^{++}$ energies are also degenerate, the large breaking of this degeneracy provides
a useful order parameter for the XY regime.

\begin{table}[th]
\centering
\begin{tabular}{|c|cccc|} \hline
  \multicolumn{5}{|c|}{$aM_G$ on $l^2l_t$ at $\beta=2.90$ in $Z(6)$} \\ \hline
  $l$ & $aM_{0^{++}}$ &  $aM_{2^{++}}$ &  $aM_{0^{--}}$ &  $aM_{2^{--}}$  \\ \hline
 120 & 0.108(3)  & 0.110(4)  & 0.193(7)  &  0.220(6)  \\
 100 & 0.126(4)  & 0.130(4)  & 0.220(6)  &  0.269(5)  \\
  80 & 0.154(4)  & 0.162(4)  & 0.275(7)  &  0.361(7)  \\
  60 & 0.209(5)  & 0.213(5)  & 0.359(6)  &  0.442(5)  \\
  40 & 0.311(2)  & 0.315(2)  & 0.524(6)  &  0.669(7)  \\
  30 & 0.399(3)  & 0.418(3)  & 0.675(10) &  0.824(6)  \\
  20 & 0.532(5)  & 0.617(6)  & 0.920(25) &  1.167(26)  \\
  14 & 0.616(3)  & 0.896(3)  & 1.340(12) &  1.538(26)  \\
  10 & 0.663(6)  & 1.19(3)   & 1.71(6)   &  1.85(18)  \\
   8 & 0.747(7)  & 1.516(11) & 2.14(11)  &    \\
   6 & 0.933(7)  & 1.976(7)  &   &    \\
   5 & 1.110(5)  & 2.254(10) &   &    \\
   4 & 1.369(8)  & 2.647(25) &   &    \\
   3 & 1.78(4)   &   &   &    \\
   2 & 2.61(11)  &   &   &    \\ \hline
\end{tabular}
\caption{Energies of the lightest ${0^{--}}$, ${2^{++}}$, ${0^{--}}$
  and ${2^{--}}$ states on $l^2l_t$ lattices in $Z(6)$ at $\beta=2.90$,
  in the small volume phases.}
\label{table_Z6_mGvsl_b2.90}
\end{table}

%\{ENDNEW]

In Fig.~\ref{fig_m02mm02pp_ll_Z6b2.95n} we presented energies for a larger set of states calculated 
on $l^2$ spatial lattices at $\beta=2.95$ and over the range $l\in[30,120]$. We again see a reasonably
good agreement with the free KK mode
predictions apart  from the odd $2^{--}$ outlier at $l=80$. As a check that this is not peculiar to $Z(6)$
we show in Fig.~\ref{fig_m0mm0pp_ll80_AllCFTn}
some results for $Z(7)$ and $U(1)$ obtained in their respective small volume phases.
The latter calculations are less precise though and hence show greater fluctuations, and would not
be too conclusive on their own.

%The qualitative features of this small volume phase motivate a quantitative comparison
%with the expectations of the small volume predictions of the effective field theory
%analysis in Section~\ref{sec:EFT}. Here the excitations are massless Kaluza-Klein (KK)
%modes where the lightest modes have unit momentum, $2\pi/L$, around one of the two
%circles around our $L^2$ spatial torus. The lightest $p=0$ excitations will have two such
%basic modes with opposite momenta and hence a mass (energy) of $4\pi/L$. These are
%the $0^{++}$ and $2^{++}$ ground states, as in eqn(\ref{eq:0pp-2pp-degeneracy}).
%The $0^{--}$ ground state involves three KK modes: two with unit momentum but around
%different tori and one with unit momenta around both tori. This gives an energy
%of $2\pi (2 + \surd 2)/L$, as in eqn(\ref{eq:triangle-triples}), and the $2^{--}$
%an energy $8\pi/L$ as in  eqn(\ref{eq:2mm-energy}). We show in
%Fig.~\ref{fig_m02mm02pp_ll_Z6b2.95n} our values for these masses as calculated
%on $l^2$ spatial lattices at $\beta=2.95$, well within the small volume phase of $Z(6)$,
%and over the range $l\in[30,120]$. We see very good agreement with the KK mode
%predictions apart  from the odd $2^{--}$ outlier at $l=80$. It is only at the smallest
%values of $l$ that one begins to see deviations and it would be interesting to go to
%smaller $l$ to see if this is the onset of a move to the XY fixed point as discussed
%in Section~\ref{sec:EFT}. As a check that all this is not an artifact of our particular
%choice of $\beta$ we show the lightest $0^{++}$ and $0^{--}$ energies at $\beta =2.90$.

All the states in the previous paragraph are composites of two or more KK modes. To see
a single KK mode we need to calculate states with non-zero momenta. Some results
for the lightest $0^{--}$ and $2^{--}$ are shown in Fig.~\ref{fig_m0mm2mm_p_ll80_CFT}.
(An important caveat:for $p\neq 0$ our naive $J=2$ operators will mix with $J=0$. This
mixing should vanish as $p\to 0$ but with increasing $p$ some of what we observe may
be due to such mixing.) We observe that the two states are degenerate for $p\neq 0$
and that their energies fall very accurately on the massless dispersion relation $E^2=p^2$,
as one would expect for the KK modes. For contrast we show in Fig.~\ref{fig_m0pp2pp_p_ll80_CFT}
the $0^{++}$ and $2^{++}$ dispersion relations. At first
the plot looks very odd, but it makes sense when we consider the individual states as
composites of more than one KK mode. For example it is easy to see why the $q^2=0,2,4$
energies of the $0^{++}$ and $2^{++}$ ground states are equal: they are all composed of
pairs of unit momentum KK modes with momenta equal or opposite and along the same torus
or along different tori. 

We finish our summary of local small volume excitations by listing in
Table~\ref{table_Z6_p_b2.95} the ground state energies at different
momenta shown in the above figures.
We also show in Table~\ref{table_Z6_M_b2.95} the lightest two $p=0$ energies in
each irreducible representation of the lattice rotation-parity group as
obtained on an $80^2100$ $Z(6)$ lattice at $\beta=2.95$. Just as for $p\neq 0$
 these values can be understood within the effective field theory framework.
For example the prediction in eqn(\ref{eq:2mp-energy}) that the $2^{-+}$ ground state
energy should equal that of the first excited $0^{++}$ state, with both energies
$\simeq 0.222$ is well verified in Table~\ref{table_Z6_M_b2.95}.

\begin{table}[th]
\centering
\begin{tabular}{|c|cccc|} \hline
  \multicolumn{5}{|c|}{$Z(6)$ at $\beta=2.95$ on $80^2100$ lattices} \\ \hline
  $q^2$ & $aE_{0^{--}}$ &  $aE_{2^{--}}$ &  $aE_{0^{++}}$ &  $aE_{2^{++}}$  \\ \hline
 0  & 0.273(11)  & 0.338(12)  & 0.169(6)  & 0.165(7)   \\
 1  & 0.0822(23) & 0.0835(29) & 0.191(6)  & 0.191(6)   \\
 2  & 0.109(4)   & 0.108(3)   & 0.169(4)  & 0.171(4)   \\
 4  & 0.155(3)   & 0.155(3)   & 0.163(5)  & 0.162(6)   \\
 5  & 0.177(2)   & 0.176(3)   & 0.193(5)  & 0.209(4)   \\
 8  & 0.221(3)   & 0.218(5)   & 0.251(5)  & 0.238(6)   \\ \hline
\end{tabular}
\caption{Energies of the lightest ${0^{--}}$, ${2^{--}}$, ${0^{++}}$
  and ${2^{++}}$ states at given values of the momentum squared, $p^2=p^2_x+p^2_y$,
  with $p=2q\pi/80$, on $80^2100$ lattices in $Z(6)$ at $\beta=2.95$,
  well within the small volume compact boson regime.}
\label{table_Z6_p_b2.95}
\end{table}

\begin{table}[th]
\centering
\begin{tabular}{|cc|cc|} \hline
  \multicolumn{4}{|c|}{Masses in $Z(6)$ at $\beta=2.95$} \\ \hline
  irrep & $J^{PC}$... & ground state &  1st ex \\ \hline
  A1+  & $0^{++}$   &  0.162(5)   &  0.221(6)    \\
  A2+  & $2^{++}$   &  0.157(5)   &  0.316(5)    \\
  A3+  & $0^{-+}$   &  0.355(5)   &  0.397(9)    \\
  A4+  & $2^{-+}$   &  0.224(5)   &  0.357(4)    \\
  A5+  & $1^{\pm +}$ & 0.372(12)  &  0.427(7)   \\ \hline
  A1-  & $0^{+-}$   &    0.369(8) &  0.447(15)        \\
  A2-  & $2^{+-}$   &    0.272(8) &  0.374(7)       \\
  A3-  & $0^{--}$   &    0.282(9) &  0.330(9)        \\
  A4-  & $2^{--}$   &    0.332(6) &  0.362(9)        \\
  A5-  & $1^{\pm -}$ &   0.278(8) &  0.324(6)      \\ \hline
\end{tabular}
\caption{Masses of the lightest two states in the irreps listed,
  on $80^2100$ lattices in $Z(6)$ at $\beta=2.95$,
  well within the small volume compact boson regime.}
\label{table_Z6_M_b2.95}
\end{table}

Before presenting the results for flux tube states let us discuss 
 an important question---how reliable are our mass and energy calculations?
In Fig.~\ref{fig_Eeff_l0--0++Z6l80b2.90} we show the relevant
effective energy plots on $80^2100$ lattices at $\beta=2.90$, i.e. well within
the small volume phase. The effective energy plots for the $0^{++}$ and $0^{--}$
ground states are quite typical---after a rapid initial fall-off caused by overlaps with higher excited
states they rapidly reach well defined plateaux, which become noisy at late times.
The winding flux tube effective energy looks quite different. Its initial rapid fall is
followed by a smooth decrease over a remarkably long time interval.

A natural explanation would be an admixture of excited states. Indeed, fitting the
correlator on $l^2\times 200$ lattices with two coshs works reasonably well and yields an excited state energy about three times
the ground state energy. What could this state be? At first sight this pattern corresponds to a state with two additional flux tubes of opposite orientation.
However, in the free compact boson regime
the flux spreads over the whole transverse circle. There is just one uniform
gradient for each net twist, so two flux tubes and an oppositely oriented one
give the same ground state as a single tube. Then the remaining  candidate excitation is obtained by adding  a pair of KK modes with zero total momentum.
However, the energy cost of this is at least 
 $4\pi/l$ in lattice units, which is well above the fitted splitting.

These considerations lead us to a simple alternative explanation. To see how it
works, let us first look more closely at what we measure in the simulation.
Consider a flux loop winding around the $x$ direction. At large time separations, where we
can neglect the KK excitations, we are dealing with a single free compact boson
in $0+1$ dimensions. Indeed, the phase of the loop is the electric photon $a_N$
of Eq.~(\ref{eqn_electric_photon_action}). Keeping only its zero mode in the
transverse direction $y$ and using that the two spatial circles have the same
length, we obtain
\be
\label{eqn_flux_rotor_action}
S=\frac{1}{4E_1}\int_0^{a l_t}dt\,\dot a_N^2\;,
\ee
where $E_1=E_{1,0}=2\pi^2K/N^2$ is the energy of a single flux tube,
see Eq.~(\ref{eqn_small_area_flux_energy}).

This is just the quantum mechanics of a free particle on a circle. Its integer
angular momentum $q$ is the electric flux, with $q$ modulo $N$ giving the
center charge. A state of flux $q$ has energy $q^2E_1$, and the loop operator
$e^{ia_N}$ raises $q$ by one. Hence, between the two loop insertions we propagate a state of
flux $q+1$ and for the remainder of the time circle a state of flux $q$. Thus
\be
\label{eqn_flux_rotor_trace}
\frac{C(n_t)}{C(0)}
=\frac{\sum_{q\in{\mathbb Z}}\exp\left\{-aE_1\left(q^2(l_t-n_t)+(q+1)^2n_t\right)\right\}}
{\sum_{q\in{\mathbb Z}}\exp\left\{-aE_1 q^2l_t\right\}}\;.
\ee
For $aE_1l_t\gg 1$ the two terms $q=0,-1$ dominate the numerator and we
recover the usual single cosh. So where could the observed time dependence
come from?

In the path integral the particle can go around the circle an arbitrary number
of times, $a_N(a l_t)-a_N(0)=2\pi n$. To see the contribution of each winding
$n$, we complete the square in $q$ in Eq.~(\ref{eqn_flux_rotor_trace}) and
perform a Poisson resummation,
\be
\label{eqn_flux_rotor_windings}
\frac{C(n_t)}{C(0)}
=e^{-aE_1 n_t(1-n_t/l_t)}
\frac{\sum_{n\in{\mathbb Z}}e^{-\pi^2 n^2/(aE_1l_t)}\,e^{-2\pi i n n_t/l_t}}
{\sum_{n\in{\mathbb Z}}e^{-\pi^2 n^2/(aE_1l_t)}}\;.
\ee
Both factors in the sum over windings have a simple physical interpretation.
At fixed $n$, the trajectory of least action winds uniformly, so its action is
$\pi^2n^2/(aE_1l_t)$. Along this trajectory the phase of the loop advances by
$2\pi n n_t/l_t$ between the insertions, giving the factor $e^{-2\pi i n n_t/l_t}$
in the product $P^\dagger(n_t)P(0)$. Notice that as we increase $l_t$ the single cosh
approximation improves, but more and more windings contribute to the path
integral. For instance, for $l_t=200$ and $aE_1=0.0629$ as determined below,
only half of the paths in equilibrium have $n=0$.

How easy is it to sample these windings in a Monte Carlo calculation?
Since $a_N$ is the phase of the loop around $x$, its change over the whole
time circle is the total flux through the $(x,t)$ torus. To change $n$ by one
with local updates a monopole has to travel around the $y$ circle. Given how
rare monopoles are in this regime, it is quite plausible that a simulation
started with all links equal to unity stays in the $n=0$ sector. This is
analogous to the freezing of the topological charge in lattice QCD
\cite{Brower:2003yx,Aoki:2007ka}.

Keeping just $n=0$ in Eq.~(\ref{eqn_flux_rotor_windings}) gives
\be
\label{eqn_zero_winding_correlator}
\frac{C(n_t)}{C(0)}=\exp\left\{-aE_1 n_t\left(1-\frac{n_t}{l_t}\right)\right\}\;.
\ee
The logarithmic slope $-d\log C/dn_t=aE_1(1-2n_t/l_t)$ now decreases linearly
with the separation. Interestingly, Eq.~(\ref{eqn_zero_winding_correlator})
also explains why fitting the correlator with two coshs gave an apparent
excited state with about three times the fitted ground state energy.
Indeed, fitting Eq.~(\ref{eqn_zero_winding_correlator}) with a sum of two coshes
over the same time interval $30\leq n_t\leq 98$ as for the $40^2\times 200$
data gives an energy ratio of approximately $3.1$.

On the $40^2\times 200$ lattice we fit the logarithm of the normalised correlator
to $-aE_1 n_t(1-n_t/l_t)$, as given by Eq.~(\ref{eqn_zero_winding_correlator}),
with $aE_1$ as the only free parameter. Using diagonal weights over
$10\leq n_t\leq 99$ we obtain $aE_1=0.0629(5)$, with the statistical error
estimated by jackknife. With this value fixed, Eq.~(\ref{eqn_zero_winding_correlator}) reproduces
the peculiar dependence of the effective energy on $l_t$ in
Fig.~\ref{fig_Eeff_l_Z6b2.90} without any additional parameters.
Separate fits at $l=20$ give $aE_1\simeq 0.0616$, $0.0629$ and $0.0615$ for
$l_t=100$, $200$ and $300$, respectively. As shown in Fig.~\ref{fig_El_Z6b2.90n},
the extracted energy is approximately independent of $l$ for $10\leq l\leq 80$,
as expected for a free compact boson on a square torus.

\subsection{High $T$ phases}
\label{subsection_highT}

Consider a lattice $l\times L \times L$ with $L\gg l$. This can be regarded
as a $L^2$ spatial volume at temperature $aT=1/l$ if we choose to view the
$l$-torus as being the Euclidean `time' torus.
We recall that as discussed  in section~\ref{subsec:finiteT}, $Z(N)$ gauge theory is expected to exhibit two BKT thermal phase transitions, see Fig.\ref{fig:Tphases}. The magnetic BKT transition 
is similar to the one present in the $U(1)$ theory and is associated with the monopole condensation at temperatures below $T_m$, leading to the large volume confining phase.
The electric BKT transition is associated with the Polyakov loop developing a vev at $T_e>T_m$. As we will see, the magnetic transition is easier to observe and our discussion here will be mostly focussed on this transition. We will comment on the center symmetry breaking electric BKT transition in section~\ref{subsection_symbreak}.

Note that we may equally choose to regard
the `spatial' volume to be $l\times L$ in which case we have a  highly asymmetric
finite volume system at near-zero temperature, $aT=1/L$.  Within this description
 finite temperature phase transitions discussed above will
become   finite volume phase transition at $l=l_{m,e}=1/a(\beta)T_{m,e}$.
 We will calculate
the glueball and winding flux tube energies of the transfer matrix 
defined on the $l\times L$ `spatial' volume. If we revert to thinking of
the $l$ torus as being timelike then calculations of flux tubes winding around
the $l$-torus will tell us whether the theory at $aT=1/l$ is confining or
not, while calculating those winding around the longer $L$ direction will provide
an estimate of the so-called spatial string tension at $aT=1/l$. With
the $l$ torus being timelike, the glueball masses we calculate on the $l\times L$
volume are related to inverse
%{NEW}
spatial screening lengths at $aT=1/l$ at $l<l_m$~\footnote{ Recall that the theory enters into a conformal free boson phase at $l<l_m$,so that these screening lengths are set by the spatial size $L$ in this
regime.}.
%{ENDNEW}
%screening lengths at $aT=1/l$ at $l>l_m$~\footnote{ Recall that the theory enters into a conformal free boson phase at $%l<l_m$,so that these screening lengths are set by the spatial size $L$ in this
%regime.}
Note also that a $l\times L$ spatial volume breaks
the $\pi/2$ rotation symmetry down to $\pi$ rotations only, leaving us only with separate representations for even
and odd ``spins".
 (And as usual we label the lightest even spin state as $J=0$.)
With this dictionary understood, we will refer to our calculations as being
at temperature $aT=1/l$.

%We recall that the $D=2+1$ $U(1)$ gauge theory has a finite temperature phase
%transition. In the Euclidean space-time setting a $l^2l_t$ lattice with
%$l\to\infty$ and $l_t$ fixed corresponds to the theory at a temperature
%$a(\beta)T=1/l_t$. At small $l_t$ the monopole fields become just like the
%vortices of the $D=2$ XY-model and as we vary $\beta$ there will be the usual
%infinite order phase transition between a phase where the monopole-vortices
%are condensed and a phase where they form small dipoles with no impact on the
%long distance physics. A simple calculation implies that on a lattice the phase
%transition occurs at $aT_c\propto 1/\beta$. (See
%\cite{A1d}
%%\cite{AA_MT18}
%for a brief review.)
%Since the mass gap and string tension decrease exponentially
%with $\beta$ this implies that $T_c/\mu\to\infty$ as $\beta\to\infty$
%for $\mu=M_{0{--}}$ or $\mu=\surd\sigma$. However in the region $\beta\in [1.6,3.0]$
%of most interest in this paper the ratio is not very large. We would expect
%that $Z(N)$ theories might well have a similar finite $T$ phase transition
%given that the $T\sim 0$ vacuum contains a plasma of $Z(N)$ monopole-instantons.
%Whether this picture is alterred by the presence in $Z(N)$ of closed vortex
%loops that are not associated with monopoles but which also disorder Wilson loops
%is a relevant issue but one which we do not investigate in this paper.

As an example we focus here on $Z(6)$ at $\beta=2.60$ which is well within the region
of $\beta$ where the mass gap and string tension are varying with $\beta$ in line
with the critical exponents of the second order phase transition at $\beta\simeq 3.0$. It is instructive to estimate the value of $l_m$ for this theory by using eqn.(\ref{eqn_small_circle_BKT}).
 Extracting $K$ from the measured values of $M_{0^{--}}$ and $\sigma$ at $\beta=2.60$ listed in Tables~\ref{table_Z6_M0--},~\ref{table_Z6_K} we find
\be
\label{lmnum}
l_m={N^2\over 8\pi aK}={aM_{0^{--}}\over \pi a^2\sigma}=4.6(5)\;.
\ee

We begin with calculations on $l\times L \times L$ lattices choosing $l\times L$
as our `space' and the remaining $L$ as time, and with $l\in[4,80]$ and $L$ `large'.
In Fig.~\ref{fig_m0mm0pp_l_yz120b2.60} we show how the lightest $0^{--}$ and $0^{++}$
glueball masses vary with $l\in [4,60]$ on $l\times 120\times 120$ lattices.
As we discussed before (and also observed in the finite volume case in section~\ref{subsection_smallV}) the ratio of these masses provides a useful diagnostic of whether we are in a conventional
confining large circle (low temperature) phase or in the conformal free boson phase.
Also here  we observe that
the large $l$ relation $M_{0^{++}}\simeq2M_{0^{--}}$ is gradually reversed in a cross-over
range $l\in [10,20]$ where the $0^{--}$ mass rapidly increases, 
so that at small $l$ we have roughly $M_{0^{--}}\simeq 2M_{0^{++}}$, as expected in the small circle free boson phase at $l<l_m$.
Relabelling $l$ as timelike, this system is at a temperature $aT=1/l$
and what we are seeing is a finite temperature phase transition. The increase in
the $0^{++}$ and $0^{--}$ masses (now playing the role of inverse screening lengths)
mirrors the behaviour we have observed previously on symmetric lattices
as we transition into the small volume phase at $aT\sim 0$, as shown
in Fig.~\ref{fig_M0mm0pplog_Z6b}.

%We note that at $\beta=2.60$ the large $V$ and small $T$
%mass gap is $aM_{0^{--}}\simeq 0.045$ so that $laM_{0^{--}}\simeq 1$ at $l\sim 20$,
%which characterises the start of the cross-over to the high $T$ phase.
%However since we expect that in $U(1)$ we will have $aT_c\propto 1/\beta$ while
%$aM_{0^{--}}\propto \exp\{-c\beta\}$ we cannot expect this relation between $aT_c$
%and $aM_{0^{--}}$ to persist at other values of $\beta$.

Nevertheless, the energies presented in  Fig.~\ref{fig_m0mm0pp_l_yz120b2.60} have significant uncertainties, and deducing the precise location of the transition temperature $T_m$ from this
plot appears problematic. Given that the magnetic BKT transition is associated with monopole condensation, it is natural to inspect  the behavior of the monopole density in the same range of $l$.
In Fig.~\ref{fig_monc5_l_yz120b2.60} we show the average number of monopoles
(per $120^2$ cubes) on $l\times 120^2$ lattices at $\beta=2.60$ after 5 cooling sweeps.
We clearly see the onset of a rapid suppression as $T$ enters the crossover into
the high $T$ phase. 
This looks very much like the suppression
in the symmetric small volume case for $\beta\geq 2.75$, as shown in
Fig.~\ref{fig_Mon_Z6Z7U1}. 

Fig.~\ref{fig_monc5_l_yz120b2.60} appears consistent with the monopole density vanishing at around (\ref{lmnum}). Nevertheless, 
one may be puzzled by Figs.~\ref{fig_m0mm0pp_l_yz120b2.60} and \ref{fig_monc5_l_yz120b2.60}  given that the energy spectrum and, even in a more pronounced way, the monopole density exhibit very strong deviations from the infinite volume regime starting at around $l\sim 20$, which correspond to a much larger circle size (lower temperature) than the expected location of the BKT transition. However, there is a natural explanation to this after one notices that the infinite volume mass for $Z(6)$  at $\beta=2.6$ is also equal to $M_{0^{--}}\approx(19.7a)^{-1}$. Hence, this initial rearrangement of the energy spectrum and the sharp drop in the monopole density is associated with the transition to the high temperature regime where dynamics can be described by a dimensionally reduce two-dimensional sin-Gordon action (\ref{eqn_small_circle_theta}). This transition happens at the temperatures parametrically lower than the BKT transition.

Hence, in the range $l_m<l<(aM_{0^{--}})^{-1}$ the theory is expected to be well approximated by a solvable (integrable)
two dimensional sine-Gordon model with a dimensionally reduced action (\ref{eqn_small_circle_theta}).
 In principle this opens a possibility to predict  analytically the spectrum also in this regime and even accounting for finite volume effects. We will not attempt to do it in the present paper, but will use some 
of the exact infinite volume sine-Gordon results.

We now focus on $l\times L^2$ lattices at $\beta=2.60$ with $l=6$ and $L\in [40,240]$.
This corresponds to a temperature somewhat below the BKT transition. However,
using the sine-Gordon spectrum and mass-coupling relation \cite{ZZFactorizedSMatrix,ZamMassScaleSG},
one finds that for $l_m$ as given  in eqn.(\ref{lmnum}) and $M_{0^{--}}\approx(19.7a)^{-1}$ the
neutral mass gap of the reduced two dimensional theory (\ref{eqn_small_circle_theta}) is 
$aM_{\rm gap}(\ell=6) \simeq 1.1\times 10^{-4}$. Hence $M_{\rm gap}L<0.03$ over the whole
range $L\in[40,240]$.  As a result, for all practical purposes one expects to observe
conformal free boson behavior on these lattices.

We calculate the energy of the flux loop winding around the short circle
using our usual basis of winding loop operators. As we see in the upper panel
of Fig.~\ref{fig__El6_lperpb2.60}, the energy extracted from the correlator
is well described by $aE=c_{\rm fit}/L$, with $c_{\rm fit}=1.345(12)$.
The $1/L$ dependence is just what we expect for flux spread over the whole
transverse circle. However, the coefficient is appreciably larger than one
would infer from the infinite volume spectrum. Indeed, for $l=N=6$,
Eq.~(\ref{eqn_small_circle_flux_energy}) gives
\be
\label{eqn_short_flux_coefficient}
aE_1 L=c\equiv\frac{\pi^2 aK}{3}=\frac{3\pi}{2l_m}\;,
\ee
so that Eq.~(\ref{lmnum}) gives $c=1.02(11)$.

We encountered a similar puzzle in section~\ref{subsection_smallV}, where
the finite extent of the time direction affected the extraction of the
energy of a very light flux loop. Could the same effect be important here?

There is a slight difference between the two cases. Upon dimensional
reduction we are now left with a free compact boson in $1+1$ dimensions
on a square torus of side $aL$. However, the lightest nonzero KK mode
has energy $2\pi/(aL)$, so its Boltzmann weight in the thermal trace is
$e^{-2\pi}$. Furthermore, since we project onto zero transverse momentum,
the lightest oscillator excitation that the loop can create from the vacuum
is a pair of KK modes with opposite momenta, with an additional energy
$4\pi/(aL)$. Hence at sufficiently large time separations we can again
restrict ourselves to the quantum mechanics of the zero mode.

Notice that as we increase $L$ the time extent $l_t=L$ grows at precisely
the same rate as the inverse flux energy. Hence $aE_1l_t=c$ stays of order
one and the states with $q=\pm1$ enter the thermal trace
(\ref{eqn_flux_rotor_trace}) with an appreciable relative weight $e^{-c}$.
On the other hand, in the sum over windings
(\ref{eqn_flux_rotor_windings}) even the $n=\pm1$ terms are suppressed by
$e^{-\pi^2/c}$. Thus we arrive at precisely the same expression
(\ref{eqn_zero_winding_correlator}) as in section~\ref{subsection_smallV},
this time in thermal equilibrium, independently of whether the winding
freezes in the simulation.

What happens if we now apply our usual procedure for extracting energies
to this correlator? Recall that we obtained the conventional single cosh
behaviour by keeping only the transitions between the vacuum and the states
carrying one unit of flux in Eq.~(\ref{eqn_flux_rotor_trace}).
Here we also have an appreciable contribution from transitions between
states carrying one and two units of flux. Since the energy of a state
of flux $q$ is $q^2E_1$, these transitions give rise to a second cosh
with energy difference $4E_1-E_1=3E_1$.

Interestingly, a single cosh still describes the correlator extremely
well. For $c=0.877$ as determined below, a single cosh fits
Eq.~(\ref{eqn_zero_winding_correlator}) to within $0.05\%$ over
$0.2\leq n_t/L\leq0.5$. Why then does the apparent plateau give an
energy appreciably larger than $E_1$? At the midpoint the second cosh
contributes only $e^{-2c}\simeq17\%$ as much as the first, but differentiating
twice enhances this ratio by a factor of nine, to $9e^{-2c}\simeq1.56$. It is precisely
the curvature that determines the effective energy near the midpoint,
\be
\label{eqn_short_flux_curvature}
(aE_{\rm eff})^2\simeq
\left.\frac{1}{C(n_t)}\frac{d^2 C(n_t)}{dn_t^2}\right|_{n_t=L/2}
=\frac{2c}{L^2}\;.
\ee
Thus the apparent energy still exhibits the expected $1/L$ dependence,
but with a coefficient $\sqrt{2c}$ in place of $c$. This provides a natural
explanation for the discrepancy in Fig.~\ref{fig__El6_lperpb2.60}.

We can test this explanation using the loops winding around the long circle
on the very same lattices, shown in Fig.~\ref{fig__Ely_x6yt40-240b2.60}.
Interchanging the two spatial directions in Eq.~(\ref{eqn_small_circle_flux_energy})
gives $aE_{\rm long}=cL/36$. A fit to these energies gives $c=0.877(7)$,
consistent with the less precise estimate from the infinite volume spectrum.
For the long loop even at $L=40$ we have $aE_{\rm long}L\simeq39$, so the
thermal corrections are negligible. For the short loop the midpoint estimate
is then $\sqrt{2c}=1.324(5)$. The single cosh fit to
Eq.~(\ref{eqn_zero_winding_correlator}) over $0.2\leq n_t/L\leq0.5$
gives $aE_{\rm eff}L=1.339$, in good agreement
with $c_{\rm fit}=1.345(12)$. The lower panels of
Fig.~\ref{fig__El6_lperpb2.60} illustrate this comparison.

In this regime the winding flux fills the transverse volume and there is
no associated string world sheet. In the nearby BKT phase the string tension
vanishes in the thermodynamic limit $L\to\infty$.

In considering the above physics of the high $T$ phase, we can ask 
if the winding state satisfies bulk Lorentz invariance up to at most
small lattice corrections, as it should
unless we are on the strong coupling side of a roughening transition.
As one test of this we calculate the energy of this winding state for the
lightest two non-zero transverse momenta, i.e. $p_\perp=2\pi/L$ and  $p_\perp=4\pi/L$,
in addition to the  $p_\perp=0$ values shown in Fig.~\ref{fig__El6_lperpb2.60}.
We show in Fig.~\ref{fig__El6p_lperpb2.60} that the energies do indeed follow
the relativistic dispersion relation, $E^2(p)=E^2(0)+p^2$, to a very good approximation.
However we note that since $E^2(0) \sim E^2(p)/100$ at these momenta, its value is
not usefully constrained by the dispersion relation even though the errors on $E^2(p)$
are small. 

In Fig.~\ref{fig__El4-80_yt80-120_b2.60} we plot the energies of these flux loops
for the transverse sizes $L=80$ and $L=120$ as the length $l$ is varied over a wide range.
(The $l=100$ value has been obtained on a $100^2140$ lattice.) We see three distinct regimes
in this plot. At large  $l$ the tension is consistent with being independent of the
transverse size, and is well reproduced by the Nambu--Goto result indicated by the dashed line
and displays linear confinement. At $l\lesssim  (aM_{0^{--}})^{-1}$ one may approximate the
flux tube energy by using the exact result for the soliton mass in the dimensionally reduced
sine-Gordon theory (shown by the orange line). Finally at small $l$ we enter
the free boson regime just discussed at $l=6$. Here Eq.~(\ref{eqn_small_circle_flux_energy})
gives $aE_1 L=\pi^2 aK l/18$, so the apparent energy extracted near the
midpoint grows as $\sqrt{l}$ while the flux energy grows linearly with $l$.

To estimate this effect we fit a single cosh to the full sum in
Eq.~(\ref{eqn_flux_rotor_trace}) with $l_t=L$ and $aK=0.2665$ from
Fig.~\ref{fig__Ely_x6yt40-240b2.60}. We divide the measured energies by the
ratio of the fitted energy to $E_1$. For both transverse sizes this ratio
is $1.53$ at $l=6$ and approaches unity as the $q=0,-1$ terms come to
dominate the sum. Extrapolating this prescription through the crossover
gives $1.08$ at $l=14$ and $1.02$ at $l=20$. The corrected energies follow
the expected straight lines at small $l$ quite well.

We turn now to the flux loop that winds around the long $L$ torus of the $6\times L$
spatial volume on our $6\times L\times L$ lattice. Typically, the tension of such a
flux tube is not affected by a high temperature (small $l$) phase  transition and is
determined by a confining dynamics of a dimensionally reduced theory. In particular,
starting with a $2+1$ dimensional theory with a gauge coupling $g$, at high temperatures
one arrives at a dimensionally reduced two-dimensional gauge theory, which confines
already at the classical level, and the corresponding string tension is given by the
reduce gauge coupling $\sigma=g^2T$. $Z(6)$ lattice gauge theory exhibits a similar behavior.
We calculate at $\beta=2.60$  the energy of the flux loop of length $L$
%\fixme{The notation about the system size seems to change in these two paragraphs. Check and clarify}
with a fixed transverse spatial extent of $l=6$
and plot the resulting energies in Fig.~\ref{fig__Ely_x6yt40-240b2.60}.
We clearly see evidence for linear confinement. (Despite the caption only the
linear piece of Nambu-Goto is really tested here. Also the largest energies have
uncertain errors because of their very large effective energies.)  

Continuing with the winding flux loops around the large $L$ torus of our $l\times L$
spatial volume we now consider keeping $L$ fixed while varying the size $l$ that is
transverse to the flux loop over the range $l\in[4,80]$, and we do so separately for
the three values $L=60$, $L=80$  and $L=120$. The corresponding energies of the flux loops of
lengths $60a$, $80a$ and $120a$ respectively are plotted in Fig.~\ref{fig__El60-80-120_lperpb2.60}.
(In the plot $l$ is labelled $l_\perp$.)  
We see that at large transverse sizes the energy (and hence string tension) is 
independent of the transverse size. 
However as the transverse size $l$ decreases and the system enters the crossover
region to the high $T$ phase, the energy begins to increase as $\propto 1/l = aT$, just as
in the high $T$ phase of non-Abelian theories.

In fact, this behavior follows directly from the three dimensional sine-Gordon action
defined by Eqs.~\eqref{SNG} and \eqref{SN}. A flux tube wrapped around the long $L$
circle is described by a static domain wall of $\theta$ across the transverse circle of
physical size $al$, interpolating between two neighboring vacua, $\theta=0$ and
$\theta=2\pi/N$. We denote by $x$ the physical coordinate along this circle. The first integral of the static
equations is
\begin{equation}
\label{eqn_finite_l_wall_first_integral}
{K\over 2}\left({d\theta\over dx}\right)^2+\mu^3\cos N\theta=c .
\end{equation}
The integration constant $c$ is fixed by the transverse size,
\begin{equation}
\label{eqn_finite_l_wall_size}
al=
\int_0^{2\pi/N}
{d\theta\over
\sqrt{{2\over K}\left(c-\mu^3\cos N\theta\right)}} .
\end{equation}
The corresponding classical energy results in the flux tube tension of the form
\begin{equation}
\label{eqn_finite_l_wall_energy}
\sigma(l)=
\int_0^{2\pi/N} d\theta\,
{c+\mu^3-2\mu^3\cos N\theta\over
\sqrt{{2\over K}\left(c-\mu^3\cos N\theta\right)}} .
\end{equation}
For the comparison with the lattice flux tube energies we use this finite circle
tension together with the same GGRT correction in the long direction as
in Eq.~\eqref{eqn_NG}. A simultaneous fit to all the data in
Fig.~\ref{fig__El60-80-120_lperpb2.60}, using $K$ and $\mu$ or equivalently
$\sigma$ and $M_{0^{--}}$ as two common parameters, gives
\begin{equation}
\label{eqn_finite_l_wall_fit_values}
aM_{0^{--}}=0.0534(20),
\qquad
a^2\sigma=0.00316(11).
\end{equation}
The resulting
curves are shown in Fig.~\ref{fig__El60-80-120_lperpb2.60} and reproduce the data quite well. The fitted values are
compatible with the corresponding direct large volume estimates listed in
Tables~\ref{table_Z6_M0--} and \ref{table_Z6_K}.
%
%Moreover comparing the $L=60$, $L=80$
%and $L=120$ energies we see that they are close to the ratio $3:4:6$ that one would
%expect from linear confinement. This is clear in the high $T$ region
%of $l$, as we have shown systematically in Fig.~\ref{fig__Ely_x6yt40-240b2.60}
%for the case $l=6$. Of course the fact that in $U(1)$ and $SU(N)$ spatial Wilson loops
%at high $T$  show an area law with a string tension $\sigma \propto g^2T$ can be seen 
%in perturbation theory using the fact that the dimensionless couplng $g^2/T\to 0$
%as $T\to\infty$. Even in the free theory this follows simply from the periodicity in the
%direction transverse to the Wilson loop.
%
%
%

In addition to the flux tubes, we also calculate the lightest $0^{++}$ and $0^{--}$ masses
on the $6\times L$ spatial volumes of our $6\times L^2$ lattices. These are displayed in
Fig.~\ref{fig_m0mm0pp_l6_lperp_b2.60nn}. In this high $T$ phase, there is a clear and
quite rapid decrease of the masses as we increase $L$. However the errors are much larger
than for the flux loop mass and it is not clear whether these masses plateau at
non-zero values for $L\geq 180$ or if they continue to fall as $L$ increases. This
depends on how seriously one takes the values and their errors on the extreme $L=240$
lattice where the effects of critical slowing down are likely to be largest.
In any case one observes a rough agreement with the values of $4\pi/L$ and $8\pi/L$
predicted in the effective field theory result in eqn(\ref{eqn_small_circle_local_levels}).

Masses decreasing with increasing spatial volume is also what happens in
the small-volume phase. In Fig.~\ref{fig_m0mm0pp_ll_Z6b2.90}  we showed how, on $l^2l_t$ 
lattices, the lightest $0^{++}$ and $0^{--}$ masses vary with the spatial volume $l^2$
as $l$ increases from $l=10$ to $l=120$. We see a behaviour strongly reminiscent
of the high $T$ variation in Fig.~\ref{fig_m0mm0pp_l6_lperp_b2.60nn}.

%NEW
Our above study of the high temperature phases has largely been carried out at a fixed $\beta$
by varying at fixed $a$ the length $l_x$ of the temporal circle and hence of $aT=1/l_x$
on a $l_x\times l_y\times l_z$ lattice with $l_y,l_z\gg l_x$. In these
calculations at $\beta = 2.60$ the deconfining high $T$ phase sets in below $l_x=1/aT \sim 10$
so that one only has available a few integer values of $1/aT$ in the high $T$ phase.
In particular this makes it difficult to study any new phase at even higher $T$. So we now
turn to a complementary strategy in which we keep the length of the temporal torus fixed
but vary $\beta$. In this way we can study the system at a temperature $T=1/a(\beta)l$
that can be continuously varied. We choose to perform a scan across a wide range of $\beta$ on
$4\times 80^2$ lattices in $Z(6)$. As we saw above on this lattice we are well within
the usual high $T$ deconfined phase at $\beta=2.60$. If we decrease $\beta$ the
temperature decreases and we should eventually enter the standard large volume confined
phase of the theory. While if we increase $\beta$ we initially remain in the standard deconfined
phase, but at larger $\beta$ we may enter other high $T$ and small volume phases.

Some of the results of these calculations are listed in Table~\ref{table_Z6_highT_beta}. In this Table we
list the values of the lightest $0^{++}$ and $0^{--}$ `glueballs', the ground state energy, $aE(l=80)$,
of the flux tube that winds around the long $l_y=80$ spatial circle (from which we extract the
spatial string tension), the average number of monopoles per lattice field after 5 cooling sweeps,
and the average values of the Polyakov loops around the short $l_x=4$ and long $l_y=80$ spatial circles.
(By $\bar{l}_\mu$ we mean the average of ${l}_\mu$ for a single lattice field and clearly
$\langle \bar{l}_\mu \rangle$ = $\langle {l}_\mu \rangle$.)
Before examining these results in detail, first some caveats
and explanations. Typically at each $\beta$ we generate a sequence of $2\times 10^6$ lattice
fields and make measurements every 20 fields, with our Metropolis update making 5 attempted changes
on each link. Because of the fixed discreteness of the $Z(6)$ field, the acceptance rate
decreases rapidly with increasing $\beta$. For example at $\beta=2.90$ a given link is
changed on the average every 6 fields while at $\beta=4.50$ it will be changed on the average
after about 1000 fields. In the latter case a sequence of  $2\times 10^6$ lattice fields
is very little -- one aspect of critical slowing down. In addition the masses or energies are
in some cases too large to be estimated usefully, and in those cases we make no entry
in the Table. We omit the real or imaginary part of $\langle \bar{l}_{x,y}\rangle$
if its absolute value is below $0.001$. If both parts meet this condition,
we enter $0.0$. For the monopoles we write $0.0$ where
$N_M(5) < 0.0001$ corresponding to less than one field in $10^4$ fields containing any monopoles
at all. We now turn to detailed comments on some of these results.

Consider first the lightest $0^{++}$ and $0^{--}$ masses on the $4\times 80$ slice of the
$4\times 80^2$ lattice, with correlators taken in the remaining $l=80$ direction.
(We only have rotations by $\pi$ so we can only separate even from odd spins. We label the
lightest even spin by $J=0$.) For all $\beta > 1.80$ we see that the $0^{++}$ is lighter
than the $0^{--}$ showing that we are not in the standard confining large volume phase. For
$\beta\leq 1.80$ we are consistent with being not entirely in either the high or the
low $T$ phases, but presumably in the transition between the two. For $\beta \in [2.20,2.70]$
the $0^{++}$ and $0^{--}$ masses are roughly independent of $\beta$ with values of $\sim 4\pi/80$
and $\sim 8\pi/80$ respectively, as we have seen is both expected and observed in the high $T$ phase. 
There is then a marked change of behaviour around $\beta\sim 2.75, 2.80$ with both the masses
increasing strongly with $\beta$ indicating a new higher $T$ phase there. (By contrast as the
system passes through $\beta=\beta_c \simeq 3.00683$ it exhibits no change of behaviour.)

Consider  now $\bar{l}_x$, the Polyakov loop winding around the $l=4$ torus averaged over
a single lattice field. This is close to zero for $\beta<2.0$, consistent with being in a
confining phase, then shows large fluctuations for $\beta \in [2.00,2.75]$, just as we
observe in the high $T$ phase (see Section~\ref{subsection_symbreak} below), and then
exhibits strong symmetry breaking for $\beta > 2.80$, implying the spontaneous breaking of the
associated global centre symmetry (and, necessarily, deconfinement which already occurs
in the earlier high $T$ phase). That is to say we are seeing two high $T$ deconfined phases
with very different spectra, with the one at lower $T$ not breaking the centre symmetry
associated with the short $l_x=4$ temporal circle while the one at higher $T$ does break
the symmetry spontaneously.

Consider finally the density of monopoles. This is strongly suppressed except at the very smallest
values of $\beta$ where we expect that we are leaving the high $T$ deconfining phase.
Indeed the monopole density at $\beta=1.60$ is $\sim 93\%$ of the density on our large
volume $T\sim 0$ lattices at that $\beta$. This is supported by our calculations of
the ground state energy from Polyakov loops that wind around the short $l=4$ torus.
At $\beta=1.60$ this energy, $aE(l=4) \simeq 0.486(2)$, produces an effective string tension
that is $\sim ~80\%$ of our calculated large volume string tension, and becomes consistent with the
latter if we include the Luscher string correction.

We conclude that in terms of the schematic phase diagram in Fig.~\ref{fig:Tphases}
our system is crossing the phases not parallel to either axis, but rather along a curve
that begins on the confining side of the transition to the first deconfining phase and then
proceeds at an angle that varies with $\beta$ to cross the further phase transition to
the second high $T$ phase where the centre symmetry is broken.

\begin{table}[htb]
\centering
\begin{tabular}{|c|cccccc|} \hline
\multicolumn{7}{|c|}{$4\times 80^2$ lattices in $Z(6)$}   \\ \hline
$\beta$  & $aM(0^{++})$  & $aM(0^{--})$ & $aE(l=80)$  & $\langle \bar{l}_x \rangle$
&  $\langle \bar{l}_y \rangle$   & $N_M(5)$ \\ \hline
1.60  & 1.037(28)  & 0.921(20)  & -        &  0.0               & 0.0   & 159.7(3) \\
1.80  & 0.444(14)  & 0.368(19)  & -        &  0.0               & 0.0   & 62.23(3) \\
2.00  & 0.086(8)   & 0.134(31)  & -        &  0.01(2)+i0.01(2)  & 0.0   & 13.28(7) \\
2.20  & 0.169(11)  & 0.248(16)  & -        & -0.04(3)+i0.06(4)  & 0.0   & 1.493(11) \\
2.30  & 0.139(27)  & 0.19(18)   & -        & -0.03(4)+i0.00(4)  & 0.0   & 0.505(7) \\
2.40  & 0.144(18)  & 0.352(13) & 4.0(9)    &  0.05(4)+i0.00(5)  & 0.0   & 0.168(3) \\ 
2.50  & 0.163(19)  & 0.372(8)  & 3.34(23)  &  0.03(5)-i0.08(5)   & 0.0   & 0.052(2) \\
2.60  & 0.122(22)  & 0.351(9)  & 3.04(14)  & -0.17(5)-i0.02(5)  & 0.0   & 0.0162(5) \\
2.65  & 0.148(14)  & 0.343(8)  & 2.79(8)   &  0.06(6)-i0.01(6)  & 0.0   & 0.0088(3) \\ 
2.70  & 0.153(24)  & 0.341(9)  & 2.56(5)   &  0.03(6)+i0.03(7)  & 0.0   & 0.0041(2) \\ 
2.75  & 0.096(13)  & 0.309(21)  & 2.00(15)  & -0.16(7)-i0.06(7) & 0.0   & 0.0023(2) \\ 
2.80  & 0.094(10)  & 0.367(11)  & 1.85(10)  &  0.33(6)+i0.25(8) & 0.0   & 0.0010(1) \\ 
2.85  & 0.153(24)  & 0.504(13)  & 1.604(41) &  0.8699(3)  &  0.0     & 0.0005(1) \\ 
2.90  & 0.286(12)  & 0.646(28)  & 1.317(21) &  0.9101(1)  &  0.0     & 0.0002(1) \\ 
2.95  & 0.408(23)  & 0.966(33)  & 1.140(5)  &  0.9345(1)  &  0.0     & 0.0  \\ 
3.00  & 0.561(19)  & 1.28(6)    & 0.860(18) &  0.9506(1)  &  0.0     & 0.0  \\ 
3.00683 & 0.567(25)  & 1.07(16) & 0.803(28) &  0.9524(1)  &  0.0     & 0.0  \\ 
3.01  & 0.566(23)  & 1.26(10)   & 0.813(3)   & 0.9532(1)  &  0.0     & 0.0  \\ 
3.05  & 0.738(10)  & 1.35(15)   & 0.763(8)   & 0.9618(1)  &  0.0     & 0.0   \\ 
3.10  & 0.868(24)  & 1.86(23)   & 0.611(10)  & 0.9697(1)  & -0.002(1)       & 0.0  \\ 
3.20  & 1.01(21)   & 2.41(26)   & 0.328(30)  & 0.9801(1)  &  i0.002(3)      & 0.0  \\ 
3.30  & 1.385(28)  &  -         & 0.267(15)  & 0.9862(1)  & -0.009(5)       & 0.0  \\ 
3.60  & 2.07(8)    &  -         & 0.062(8)   & 0.9946(1)  &  0.04(2)+i0.3(2)  & 0.0  \\ 
4.00  & 2.87(25)   &  -         &   -        & 0.9981(1)  &  i0.22(6)         & 0.0  \\  
4.50  &  -         &  -         &   -        & 0.9994(1)  & -0.75(3)+i0.35(6) & 0.0   \\ \hline 
\end{tabular}
\caption{$Z(6)$ fields at high $T$ on $4\times 80^2$ lattices at various $\beta$.
  The lightest $0^{++}$ and $0^{--}$ masses, $aM(0^{++})$ and $aM(0^{--})$ respectively,
  on the $4\times 80$ time-slice, as well as the energy, $aE(l=80)$, of the lightest
  flux loop winding around the long $l=80$ torus. Also the Polyakov loops around the
  short x-torus and the long y-torus averaged over each lattice field. And the average
  number of monopoles, $N_M(5)$, after 5 cooling sweeps.}
\label{table_Z6_highT_beta}
\end{table}
 
%ENDNEW

%
%
\subsection{Monopole density}
\label{subsection_mon_density}

Since monopole-instantons drive the physics of the $U(1)$ lattice gauge theory, it is
relevant to ask how the density of monopoles varies as we pass between the different
phases of the $Z(N)$ gauge theory. For the reasons explained earlier we shall use monopole
densities calculated on fields that have been subjected to 5 cooling sweeps.

We recall that in the $U(1)$ theory the relation between the monopole density and the string
tension can be calculated in a semiclassical approximation using the Villain form of
the $U(1)$ action
\cite{A33}
%\cite{Villain}:
%
\be
\bar{n}_M \propto \beta_V (a^2\sigma)^2
\label{eqn_nmon_villain}
\ee
where $\beta_V$ is the $\beta$ in the Villain action. The plaquette and Villain
actions fall into the same universality class and one can derive
\cite{A33}
%\cite{Villain}
%
an approximate relation between the plaquette $\beta$ and the Villain $\beta_V$
\be
\beta_V(\beta) = \left( 2 \ln \left( \frac{I_0(\beta)}{I_1(\beta)}\right)\right)^{-1}
\label{eqn_b_bv}
\ee
which has been found 
\cite{A1b}
%\cite{Wensley_Thesis}
%
to be already quite accurate in our range of $\beta$. (Here $I_n(z)$ is the usual modified
Bessel function.) We note that $\beta_V\to \beta$ as $\beta\to\infty$ and since the
semi-classical formulae are in any case approximate, we simply replace $\beta_v$ by
$\beta$ in the approximate dependence on $\beta$ with which we fit our data.
(As we have already done for the mass gap and the string tension in
eqns(\ref{eqn_Mexp}), (\ref{eqn_Kexp}).)

In Fig.~\ref{fig_Mon_Z5Z6U1} we plot the average number of monopoles per $10^4$ lattice
cubes for $Z(5)$, $Z(6)$ and $U(1)$. We obtain a good exponential fit to the $U(1)$ data
\be
\bar{n}_M \propto \exp\{-5.253(7)\beta\} \quad ; \quad U(1)
\label{eqn_nmon_U1}
\ee
over the range $\beta\in[2.20,3.00]$ with $\chi^2/n_{df} \simeq 1.1$. This is shown
as the straight line in Fig.~\ref{fig_Mon_Z5Z6U1}. Of course our algorithm for identifying
the relevant monopoles, i.e. those that survive 5 cooling sweeps, must lead to some systematic
errors. As a first guess we take the difference between the value of $\bar{n}_M$ after 5
and 20 cooling sweeps as a systematic error. While this is always small compared to  $\bar{n}_M$,
it is very much larger than the statistical error at small $\beta$ and it is only around
$\beta\sim 2.5$ that it rapidly begins to be smaller than the statistical error. If, then, we
perform a fit on the values after 20 cooling sweeps we obtain a good fit
$\bar{n}_M \propto \exp\{-5.235(7)\beta\}$ over the range $\beta\in[2.20,3.00]$. This is very
close to the fit to the data after 5 cools which is reassuring. If instead we take the
difference between 5 and 20 cools as just a measure of the magnitude of typical systematic errors
that may be randomly distributed at different $\beta$ values, then we can simply add it to
the statistical error on our values after 5 cools and we then find that  we obtain a good fit
$\bar{n}_M \propto \exp\{-5.215(12)\beta\}$ over the much larger range $\beta\in[1.90,3.00]$.
Again the exponent has not changed very much. So taking these results for the monopole density
seriously we can compare to the semi-classical prediction in eqn(\ref{eqn_nmon_villain}).
From our earlier fit in eqn(\ref{eqn_Kexp_ZU1}) we see that
\be
\beta (a^2\sigma)^2 \propto \beta \left(\beta^{-1/2} \exp\{-2.561(22) \beta\}\right)^2
\propto  \exp\{-5.122(44) \beta\}
\label{eqn_KKexp_U1}
\ee
and that this exponent is indeed remarkably close to that in eqn(\ref{eqn_nmon_U1}).

We see in Fig.~\ref{fig_Mon_Z5Z6U1} that the $Z(6)$ monopole density closely tracks
that of $U(1)$ up to $\beta\sim 1.9$. It then gradually departs from the $U(1)$ values and
falls more steeply in $\beta$ with a dependence that can eventually be fitted with a power law
\be
\bar{n}_M \propto (\beta_c-\beta)^{4.83(4)}  \quad ; \quad Z(6)
\label{eqn_nmon_Z6}
\ee
in the range $\beta\in[2.40,2.70]$ with $\beta_c=3.00683$.
This is roughly the range of $\beta$ in which we can
fit both the mass gap and string tension with a power law. Beyond $\beta=2.70$ the monopole
density decreases precipitously as it crosses over into the small volume phase.
It is clear that the monopole density (after several cooling sweeps) accurately reveals
the presence of the changes of phase as $\beta$ increases: it provides an effective
order parameter.

An analysis of the $Z(5)$ calculations of the monopole density shows very similar features
to $Z(6)$, and we obtain an acceptable power law fit
\be
\bar{n}_M \propto (\beta_c-\beta)^{2.91(3)}  \quad ; \quad Z(5)
\label{eqn_nmon_Z5}
\ee
in the range $\beta\in[2.025,2.125]$ with $\beta_c=2.1796$. This is roughly the range of
$\beta$ in which we can fit both the mass gap and string tension with a power law.
%\fixme{Would it make a difference if we fit with $\beta (\beta_c - \beta)^\nu$}

As an aside we remark that we do not attempt fits of the form
$\propto \beta^\alpha (\beta_c-\beta)^\gamma$ since if we write
$\beta^\alpha = (\beta_c-(\beta_c-\beta))^\alpha$ we see that such a factor
would corresponds to a series of powers of $(\beta_c-\beta)$ in our fits,
which would be part of the higher order correction terms that we have chosen
not to include, because of our limited statistical accuracy.

It is instructive to compare power laws (\ref{eqn_nmon_Z6}), (\ref{eqn_nmon_Z5}) with the expectations based on the effective field theory in the scaling regime. Let us first recall how the monopole density is related to the effective field theory parameters.
Starting with the sine-Gordon path integral 
\begin{equation}
\label{eqn_nmon_sg_partition}
Z=\int D\theta\,
\exp\left\{
-\int d^3x\left({K\over 2}(\partial_\mu\theta)^2-\mu^3\cos N\theta(x)\right)
\right\}
\end{equation}
and expanding the cosine,
\begin{equation}
\label{eqn_nmon_vertex_expansion}
\mu^3\cos N\theta
=
{\mu^3\over 2}e^{iN\theta}
+
{\mu^3\over 2}e^{-iN\theta},
\end{equation}
one observes that $\mu^3/2$ is the fugacity for inserting a monopole or an antimonopole in
the Coulomb gas representation. More explicitly, the interaction term generates
the expansion
\begin{equation}
\label{eqn_nmon_coulomb_gas_expansion}
Z=
\sum_{N_+,N_-}
{(\mu^3/2)^{N_++N_-}\over N_+!N_-!}
\prod_{i=1}^{N_+}\int d^3x_i
\prod_{j=1}^{N_-}\int d^3y_j\,
\left\langle
\prod_{i=1}^{N_+}e^{iN\theta(x_i)}
\prod_{j=1}^{N_-}e^{-iN\theta(y_j)}
\right\rangle\;.
\end{equation}
Differentiating with respect to the fugacity counts the total number of monopole
and antimonopole insertions. Since their average densities are equal, the
monopole density is half of this total,
\begin{equation}
\label{eqn_nmon_density_derivative}
n_M=
{1\over 2V_3}{\partial\log Z\over\partial\log\mu^3}
=
{\mu^3\over2}\langle \cos N\theta\rangle .
\end{equation}
In the
three dimensional massive phase $\langle\cos N\theta\rangle\approx 1$. Consequently,
for scaling purposes one expects
\begin{equation}
\label{eqn_nmon_mu3_scaling}
n_M\approx {\mu^3\over2}\propto (\beta_c-\beta)^{\nu(3-y_N)}.
\end{equation}
For $Z(5)$ this gives the power $\nu(3-y_5)\simeq 2.86$, in a good agreement
with the fitted value $2.91(3)$ in eqn(\ref{eqn_nmon_Z5}). For $Z(6)$ the same
estimate gives $\nu(3-y_6)\simeq 3.68$, while the fit in
eqn(\ref{eqn_nmon_Z6}) gives $4.83(4)$. This is similar to what we already observed  for the mass and string tension
fits, and  indicates that the present $Z(6)$ range is still rather far from the true scaling regime.

For now, our discussion has been focussed on the monopole density in the large $V$ and low $T$ regimes. However, as we saw, it serves as a sensitive diagnostic of entry into the small volume and high temperature regimes. So it is  natural to see whether effective field theory can be used to reproduce this behavior. Let us focus on the high $T$ phase and provide an effective field theory explanation of the monopole density as a function of $T$ as presented in Fig.~\ref{fig_monc5_l_yz120b2.60}.  The asymptotic value of the monopole density at large $l$ (low $T$) should agree with eqn.(\ref{eqn_nmon_mu3_scaling}). Indeed, by plugging the corresponding values for $\sigma$ and $M_{0^{--}}$ from Tables~\ref{table_Z6_M0--},~\ref{table_Z6_K}, one finds, in the normalization of Fig.~\ref{fig_monc5_l_yz120b2.60},
\begin{equation}
\label{eqn_nmon_large_l_estimate}
n_M(l\to\infty)
=
{R^2\over 2}(a\mu)^3
=
{R^2\over 16}(a^2\sigma)(aM_{0^{--}})
\simeq 0.16
\qquad (R=120).
\end{equation}
Comparing this to the asymptotic low $T$ density of the cooled monopoles in Fig.~\ref{fig_monc5_l_yz120b2.60}, we conclude that cooled monopoles account for around
\be
\label{Acool}
A_{cool}\approx 0.86
\ee
of expected monopoles, which we consider to be a quite good agreement.

To reproduce the monopole density drop at high temperatures let us calculate the monopole density (\ref{eqn_nmon_density_derivative}) by evaluating $\langle \cos N\theta\rangle$ in the dimensionally reduced two dimensional sine-Gordon model (\ref{eqn_small_circle_theta}). The corresponding exact result was obtained in \cite{LukyanovZamolodchikovVEV} and, in the normalization inherited from (\ref{eqn_small_circle_theta}), reads
\begin{equation}
\label{eqn_sg_cos_vev}
\left\langle \cos N\theta\right\rangle_{\rm SG}
=
{\cal C}_{\rm LZ}(\Delta)
\left(\mathcal L M_{B_1}(\mathcal L)\right)^{\Delta},
%\qquad
%\Delta\equiv\Delta_N^{(2d)}={N^2\over4\pi K\mathcal L},
\end{equation}
where $\Delta $ is the dimension of the monopole operator after dimensional reduction as given by (\ref{eqn_small_circle_dimension}), and
$M_{B_1}(\mathcal L)$ is the mass of the first sine-Gordon breather (which at weak coupling corresponds simply to a perturbative $\theta$ excitation). Finally, 
\begin{equation}
\label{eqn_sg_cos_vev_coefficient}
{\cal C}_{\rm LZ}(\Delta)
=
{(1+\xi)\pi\,\Gamma(1-\Delta/2)
\over16\sin(\pi\xi)\,\Gamma(\Delta/2)}
\left(
{\Gamma\!\left(\frac12+\frac{\xi}{2}\right)
 \Gamma\!\left(1-\frac{\xi}{2}\right)
\over4\sqrt{\pi}}
\right)^{\Delta-2},
\qquad
\xi={\Delta\over2-\Delta}.
\end{equation}

A peculiar feature of this exact answer is that the prefactor ${\cal C}_{\rm LZ}(\Delta)$ takes order one values for a generic $\Delta $, but develops a pole at $\Delta=1$. At this point the breather reaches the kink--antikink threshold and becomes unstable for $\Delta>1$.  This pole indicates that $\langle \cos N\theta\rangle$ develops a UV singularity at $\Delta=1$. Physically this singularity is related to an ambiguity in defining the monopole density due  to a possibility to add short scale monopole-antimonopole pairs. This is exactly the issue which motivates the cooling procedure in the first place.
To get around this problem and to develop an analytic benchmark for the cooled monopole density, we chose to replace the exact (but singular) expression (\ref{eqn_sg_cos_vev}) with the heuristic smooth one, by setting $ {\cal C}_{\rm LZ}(\Delta)=1$ and by replacing $M_{B_1}(\mathcal L)$ with the mass gap $M_{\rm gap}(\mathcal L)$ in the neutral sector.

An alternative way to interpret the resulting formula is to note that a relevant monopole operator in the dimensionally reduced action  (\ref{eqn_small_circle_theta}), gives rise to a dynamical IR scale $\Lambda_{2d}$  where it gets strong,
\be
\label{L2d}
\Lambda_{2d}\simeq\left(\mu^3{\mathcal L}^{1+\Delta}\right)^{1\over 2-\Delta}.
\ee
Then on dimensional grounds it is natural to estimate the three dimensional
monopole density as
\be
\label{eqn_monopole_density_dimensional}
n_M\sim {\Lambda_{2d}^2\over \mathcal L}
=\mu^3\left(\mathcal L\Lambda_{2d}\right)^\Delta .
\ee
Our estimate, guided by the exact sine-Gordon result,  amounts to replacing $\Lambda_{2d}$ with the mass gap, which is of the same order of magnitude at a generic $\Delta$.

The final step is to match the three dimensional monopole vertex onto the
dimensionally reduced theory.  The derivation is presented in
Appendix~\ref{appendix_sg_matching}.  Neglecting interactions between monopoles in the non-compact 3d theory the same
matching coefficient 
\be
\label{ZKK}
Z_{\rm KK}(\mathcal L)
=\left(
{1-e^{-m\mathcal L}\over m\mathcal L}
\right)^\Delta 
\ee
multiplies the cosine in the reduced action and an
external monopole insertion,
\be
\label{eqn_small_circle_matched}
\begin{split}
S_{\mathcal L}^{\rm matched}
&=\int dtdx\left(
{K\mathcal L\over2}(\partial_\mu\theta)^2
-\mu^3\mathcal L Z_{\rm KK}(\mathcal L)\cos N\theta
\right),\\
\left(\cos N\theta\right)_{3d}
&=Z_{\rm KK}(\mathcal L)\left(\cos N\theta\right)_{2d}.
\end{split}
\ee
  In particular, the neutral mass gap
$M_{\rm gap}(\mathcal L)$ entering the smooth version of
(\ref{eqn_sg_cos_vev}) is calculated using the matched reduced action in
(\ref{eqn_small_circle_matched}).  Combining the matched operator with this
mass gap gives the following estimate for the cooled monopole pair density in
physical units,
\be
\label{eqn_cooled_monopole_density}
n_M^{\rm cool}(\mathcal L)
=A_{\rm cool}{\mu^3\over2}
Z_{\rm KK}(\mathcal L)
\left(\mathcal L M_{\rm gap}(\mathcal L)\right)^\Delta .
\ee
The corresponding monopole pair count is obtained by multiplying
(\ref{eqn_cooled_monopole_density}) by the transverse area.
This estimate is heuristic because the cooled monopole density depends on the
subtraction prescription for short monopole--antimonopole dipoles. On the other hand it is essentially parameter free---the only adjustable parameter which we introduced is the overall normalization factor
$A_{\rm cool}$ which is fixed in (\ref{Acool}) by the cooled monopole density for a large circle size.

Fig.~\ref{fig_monc5_l_yz120b2.60_sg} compares this heuristic monopole
density with the data and with the exact sine-Gordon result
(\ref{eqn_sg_cos_vev}) in its domain of validity, $\Delta<1$. The exact result is implemented using the same 3d tot 2d matching as for the heuristic curve. We see that the heuristic density (\ref{eqn_cooled_monopole_density}) tracks the behavior of cooled monopoles quite well apart from the smallest range of $l$'s (the yellow shaded region in  Fig.~\ref{fig_monc5_l_yz120b2.60_sg}) where the mass gap becomes so small that the finite size effects become important.

\subsection{Center symmetry breaking}
\label{subsection_symbreak}

In $SU(N)$ gauge theories both in 3d and 4d, confinement is associated with a global $Z_N$ center
symmetry under which the winding Polyakov loops $l_p$ which project onto winding flux tubes
transform by factors of $z\in Z_N$ as  $l_p \to z l_p$, while contractible closed loops
$l_g$ which project onto glueballs are invariant. In a confining phase
$\langle l_p \rangle = 0$ and the vacuum is invariant under this symmetry.
Deconfinement on the other hand is associated with the spontaneous breaking of that
symmetry so that $\langle l_p \rangle \propto z \neq 0$ for some  $z\in Z_N$ . This implies
that any flux tube operator has a finite projection onto the vacuum and so can break 
and we do not have confinement. That is to say the center symmetry provides a
useful order parameter for confinement. 

The situation in the compact 3d $U(1)$ theory is different, because the center symmetry here
is continuous $U(1)$ rather than discrete.
Then the Coleman--Mermin--Wagner theorem in the dimensionally reduced high temperature theory
prevents this symmetry from being spontaneously broken and the Polyakov loop does not develop a vev.
As we discussed, the only finite temperature transition in this case is the magnetic BKT transition, where the theory exhibits a transition into a conformal free boson regime, which exhibits many physical properties of the deconfined phase. Still, the flux tube sector remains protected from mixing with topologically trivial excitation by the unbroken center symmetry, even though the flux  ``tubes" in this phase do not look like narrow tubes at all and fill the whole of the transverse space instead.

$Z(N)$ theories lie in between. They first exhibit a magnetic BKT transition and enter into a conformal phase with unbroken center symmetry. However, given that the center symmetry is a finite $Z(N)$ group now, there is no obstruction for it to be spontaneoulsy  broken, which happens at the second ``electric" BKT transition.

The above discussion holds in an infinite volume. In a finite volume there
is a finite probability to tunnel between different $z_n$ vacua when in
the symmetry broken phase. During the transition of a field in vacuum $z$ to a
field in vacuum $z^\prime$ there will necessarily be fields where both
vacua coexist and are separated from each other by two domain `walls' that
extend across the lattice. (Two are required by the periodic boundary conditions.)
In a $Z(N)$ gauge theory the nature of these domain
walls can be readily understood. As an illustration consider the $Z(6)$ lattice
field theory at a finite temperature $T$, i.e. on a periodic  $L^2L_t$ lattice
with $L\gg L_t = 1/aT$ and coordinates $x,y,t$. 
 Suppose
that we are at a sufficiently high temperature, such that the center symmetry is broken and the average Polyakov loop (winding around
the temporal direction) takes a  value $\langle l_P\rangle = cz$ where $z\in Z(6)$
and $c$ is some real non-zero $\beta$-dependent renormalisation constant. So
we say that the theory is in the $z$-vacuum. We now construct a typical
field that occurs as the system transitions from the $z$-vacuum to
the $z^\prime \neq z$-vacuum. We start by choosing two fixed values
of $x$, $x_0 < x_1$, and a fixed value $t=t_0$, and multiply the links
$U_t(x,y,t_0)$ by a factor  $z^\prime z^{-1}$ for all $y$ and for all
$x_0 \le x \le x_1$. It is now clear that the value of the Polyakov loop
will have changed to  $\langle l_P(x,y) \rangle = cz^\prime$ in the interval
$x_0 \le x \le x_1$ for all $y$. It is also clear that the only plaquettes
that change are the $(x,t)$ plaquettes at sites
$(x_0-1,y,t_0)$ for all $y$ and at $(x_1,y,t_0)$ for all $y$.
These are two lines of parallel plaquettes that wind around the $y$-cycle.
Between these two lines of plaquettes the vacuum has changed from $z$ to $z^\prime$
and outside it remains $z$. These lines of plaquettes are, of course, just vortices that
wind around the $y$-cycle. They separate the two vacua and constitute the domain `walls'
between the vacua. In an ensemble of such fields these winding lines can deform  
and translate, so that averaged over many fields they will form averaged
domain walls that extend in both the $x$ and the $t$ directions.
However on individual fields they will be ultraviolet lines and so differ
from the domain walls associated with the spontaneous breaking of the $Z(N)$
center symmetry in $SU(N)$ gauge theories which extend across all $t$ and have
a finite width in $x$ even on an individual lattice field. Although we have
given this example in a finite $T$ context it can be straightforwardly
generalised to other contexts.

In a phase with spontaneous symmetry breaking the system cannot fluctuate
to another vacuum if we are in an infinite volume. This means that
in order to have spontaneous symmetry breaking we need the
domain walls to be suppressed with a probability $\to 0$ as the length
of the wall $\to \infty$. However these `walls' are just winding vortices
so we require long vortices to be suppressed in such a broken phase.
On the other hand, as we have emphasised earlier, to have linear confinement 
one needs arbitrarily long vortices, whether open or closed. If these
are suppressed then the theory is not confining. This argument needs to be
refined if, for example, the volume is asymmetric as in our above finite-$T$
example where the length of the $t$-torus remains fixed at $L_t=1/aT$,
while the $x$-tori and $y$-tori become large. Here it is the vortices along
the $x$ and $y$ directions that need to be suppressed, that is to say the vortices
that disorder $(y,t)$ and $(x,t)$ Wilson loops. The suppression of such vortices
does not necessitate the suppression of the relatively short vortices that
wind around the $t$-torus and which disorder $(x,y)$ Wilson loops.
These can produce an area law for such spatial loops and hence a non-trivial
`spatial' string tension.

We now look at the value of the Polyakov loop in sequences of fields obtained
in the various phases of the $Z(6)$ theory in order to determine where
the center symmetry is spontaneously broken and how this correlates with
the confining properties of the theory.

We begin with the `frozen' phase beyond the 2nd order phase transition at
$\beta=\beta_c\simeq 3.0068$. Here the center symmetry is clearly broken.
As an example we show in Fig.~\ref{fig_liney_l40b3.05} how the average Polyakov
loop varies during a sequence of 200000 $40^2100$ lattice fields generated at $\beta=3.05$,
just a little above the phase transition. In this case it corresponds to a phase
$z=-1$ (with a renormalised length) and this does not vary at all during the sequence
implying that the center symmetry is spontaneously broken. This phase is of course
not linearly confining.

As a further confirmation of the symmetry breaking it is useful to observe clear examples
of tunnelling between different $Z(6)$ vacua. We can only expect this to occur
very near the 2nd order transition. We therefore look at sequences of fields generated
around $\beta_c$ (which will be smoothed out a little on our not very large $40^2100$
lattice) and there we can find examples of tunnelling between the different vacua. An example
is shown in Fig.~\ref{fig_linex_l40b3.00} obtained on a $40^2100$ lattice at $\beta=3.0$.
The tunnelling takes place over a subsequence of $\sim 40000$ lattice fields. One can
imagine, as an idealised picture of the tunnelling, a closed vortex loop increasing
in size until it touches itself through a periodic boundary whereupon it splits into
two spatial winding vortices, with a different center vacuum appearing between these
two winding vortices. If these two vortices gradually separate in time and move apart
until they annihilate through the periodic boundary, then the whole lattice field
will be in the new center vacuum, as we see in our figure.

In the confined phases, whether in the range of $\beta$ where the mass gap is approximately
exponential in $\beta$ or in the range where it decreases as a power towards $\beta_c$,
the symmetry is clearly not broken. As an example we show in Fig.~\ref{fig_linex_l40b2.50}
the analogue of Fig.~\ref{fig_liney_l40b3.05} at $\beta=2.50$. Note the change in scale
needed to make visible the small fluctuations of the (binned) Polyakov loop values.

In addition to the two phases we have just considered there is the small volume phase
that exhibits some typical conformal characteristics. As we have seen a $80^2100$ $Z(6)$
lattice field is in this phase when $\beta\in [2.80,\beta_c]$. 
So in  Fig.~\ref{fig_linex_l80b2.95} we show a sequence of Polyakov loop bin averages
on  a sequence of $80^2100$ $Z(6)$ lattice fields at $\beta_c=2.95$ which is well within
this phase. We observe long scale fluctuations that occur roughly every 25000 sweeps.
The perturbative renormalisation of the Polyakov loop should vary approximately as the
power of the length so the fact that the fluctuations are small in magnitude does not
contradict the possibility that the symmetry is broken. Nonetheless if what we are seeing
is frequent tunnelling between different $z\in Z(6)$ vacua then the relative regularity
of this tunnelling is puzzling. The alternative interpretation is that what we are seeing
are normal fluctuations in a symmetric phase affected by the critical slowing down
associated with being very close to the phase transition
%\fixme{?}.
Again, if what we are seeing is
tunnelling between different $Z(6)$ phases then we would expect it to be much more
frequent on a smaller lattice since the winding vortices will be shorter and hence
less suppressed. Accordingly in  Fig.~\ref{fig_linex_l40b2.95} we show a similar plot
obtained on a smaller $40^2100$ lattice at the same $\beta$.
%\fixme{Question about changing two widths}.
While we observe a larger
amplitude of the fluctuations, consistent with the expected behaviour of the perturbative
renormalisation on this smaller lattice, the frequency of the fluctuations appears to be
little changed -- in any case it is not much greater than in Fig.~\ref{fig_linex_l80b2.95}.
So we infer, albeit with a little caution, that in this phase we are not seeing the spontaneous
breaking of the center symmetry.

%\fixme{SD for parameters in these paragraph, we actually do no expect to be in a center
%  broken phase, which seems compatible with the
%"surprisngly frequent tunnelings"}
We now turn briefly to the deconfining high $T$ phase of the $Z(6)$  gauge theory.
As an example we calculate the average Polyakov loop on a sequence of 600000
$6\times 240^2$ lattice fields. We show in Fig.~\ref{fig_linex_l6y240b2.60}
the value of the Polyakov loop averaged over bins of 150 fields where the fields
are separated by 20 sweeps. It is clearly possible to infer that
the system resides in non-trivial (renormalised) $Z(6)$ vacua with tunnelling perhaps every
100000 sweeps or so. This  tunnelling is surprisingly frequent given that any winding vortex
loops driving the transition have a length of $L=240$. We have performed calculations on a
range of smaller values of $L$ and we see that the fluctuations become more frequent as $L$
decreases. Indeed on lattices with $L\ll 240$ any apparent tunnelling becomes so frequent
that it obscures any symmetry breaking. For comparison we show in
Fig.~\ref{fig_linex_U1_l6y240b2.90b} a similar plot obtained in $U(1)$ at $\beta=2.90$
where the mass gap is similar (within about $10\%$) to that in $Z(6)$ at $\beta=2.60$.
(Here each point is an average of 500 rather than 150 measurements.) There is a slightly
smoother change in $U(1)$ but the plots look rather similar. Because in $U(1)$ the center is
continuos there are no domain walls and, to the extent that at high $T$ we are effectively in D=2,
there cannot be any spontaneous symmetry breaking. So this comparision suggests that there is no
symmetry breaking in $Z(6)$. Nonetheless one would require a careful finite volume
study, on larger volumes, to come to a definitive conclusion.

\section{Open and closed vortices and confinement}
\label{section_vortices}

Here we perform an exploratory study of the relative properties of open and closed
vortices in different  phases of the $Z(6)$ gauge theory. With this we hope to
obtain some direct evidence about their relative importance to linear confinement.
Since open vortices are attached to monopoles we are in effect trying to determine
the relative importance for confinement of the monopoles and of the closed vortices.

In each of these calculations we perform averages over 500 fields and we provide
examples from different phases of the theory. We do not show error bars. Since each
measured field is separated from the next one by a subsequence of 100 fields, the fields
have some mutual independence so a naive estimate of the error would be $1/\surd{500}$
of the average value shown. However since the properties we are most interested in are
long distance ones the true error will be larger and a reliable estimate would
require much higher statistics.

We begin by recalling that in $Z(N)$ lattice gauge theories all the field fluctuations
can be mapped to lie on loops of links on the dual lattice,
where the dual lattice sites are at the centers of the cubes of the original lattice, so that a
dual link pierces the middle of a plaquette on the original lattice. When that plaquette carries 
a non-trivial flux we assign that flux to the corresponding dual link, so that the sequence of
`occupied' plaquettes traces out a continuous loop of occupied dual links. These loops can be closed or
they can be `open', with the open ends attached to (anti)monopoles. The loops can be decomposed
into elementary loops carrying a flux $2\pi/N$. We call these elementary loops `vortices'.
Two or more vortices can cross at a given dual site and this creates an ambiguity when
tracing out the closed and open vortex loops, but in averages over many fields one may
expect that any bias should be largely washed out.

In the calculations discussed below we calculate the number of open/closed vortices for
each of these 500 lattice fields. We then produce
histograms of the total number of vortices, both open and closed. We also produce histograms
of the longest vortices in each field. The latter are particularly interesting since, in the case
of contractible closed vortex loops, only very long vortices  have any possibility of contributing
to the area decay of large Wilson loops and hence to linear confinement. 
All the calculations here are in $Z(6)$ although we also include some in $Z(7)$ for comparison.

We also calculate separately the number of net windings around
each periodic boundary of each closed vortex loop. On a large volume this will usually be zero,
but when one of the tori is much smaller than the other two, e.g. at high temperatures,
the windings around the short torus can become frequent, as indeed we find at high $T$, and a `gas'
of such non-contractible loops, although they are short, will contribute to the area law of
spatial Wilson loops and hence to the spatial string tension in the high $T$ deconfined phase.

All these calculations are small and exploratory and are largely limited to $Z(6)$. We recall that
a reason for studying $Z(6)$ is that it is the largest value of $N$ where one can easily cover
all the phases numerically. At smaller
$N$ one begins to run into the less interesting strong (bare) coupling regime. On the other hand, as
$Z(N)$ increases towards $U(1)$, the typical dual link will carry several `elementary' fluxes,
and one can expect that our elementary vortices eventually cease to be useful degrees of freedom.

So the goal is to perform calculations in the various phases of the theory and to determine whether
it is the open vortices (carrying the flux between monopoles) or the closed vortices that
lead to linear confinement. Or both. Note the argument in Section~\ref{appendix_D}
%\fixme{SD can we avoid referring into the future?} 
that for a closed vortex loop to contribute to the area law decay of a large Wilson loop
a necessary condition is that it must be very long. Indeed one really demands
the presence of one or more percolating clusters. For open vortex loops 
the story is more complicated. This type of study has some relevance for non-Abelian confinement since
there are long-standing suggestions that (suitably projected) Abelian monopoles or center vortices
may provide a mechanism for confinement
\cite{A3a}-\cite{A3e}.
(These ideas have been extensively implemented and explored by the lattice community, see for example
\cite{A35,A36}.)
%\fixme{Do we need to provide some refs?}.)

In our calculations below, the vortex  and monopole measurements are obtained after 5 'cooling' sweeps
so as to erase most of the uninteresting high frequency artifacts that simply increase the
statistical fluctuations. As shown in Appendix~\ref{appendix_E} the confining string tension
is unchanged by this local smoothening of the fields. As discussed earlier, for monopoles the
cooling primarily removes uninteresting short-range dipoles, while for vortices the cooling smoothens
the short distance fluctuations of the vortex path, which again should not affect the long distance physics. 

We recall that the $Z(6)$ theory exhibits a number of `phases' some of whose properties we
have analysed above and which we now summarise.

{\bf Phase 1}: For (roughly)  $1.60\le \beta \le 1.90$ the $Z(6)$ mass gap, string tension and
monopole density  decrease (roughly)
exponentially with $\beta$ very much like $U(1)$ and the phase is linearly confining. The lightest
particle has $J^{PC}=0^{--}$ with the $0^{++}$ close to twice that mass. The vacuum contains a
screened plasma of well-separated monopoles.

{\bf Phase 2}: For (roughly)  $2.30\le \beta \le \beta_c\simeq 3.0$ the $Z(6)$ mass gap etc.
decrease (roughly) as a power of $(\beta_c-\beta)$, where the power is determined by the
critical exponents of the 2nd order phase transition at $\beta=\beta_c\sim 3.0$. As we increase
$\beta$ we also need to increase the lattice volume so that it remains large compared to the
(large volume) inverse mass gap. This phase is
also linearly confining. Here the lightest particle also has $J^{PC}=0^{--}$, with the $0^{++}$ close to
twice that mass, and  the vacuum contains a gas of well-separated monopoles. The physics is very
close to that of the $U(1)$ theory with a suitable mapping between the couplings.

{\bf Phase 3}: If as we increase $\beta$ we stop increasing the lattice size $L$ then the size
decreases in units of the (large volume) inverse mass gap, and at some point we enter a
small volume phase. On a $80^2100$
lattice the crossover occurs at $\beta\sim 2.75$. In this phase the mass ordering flips, so that
$M_{0^{--}} > M_{0^{++}}$. In the compact boson regime the neutral KK masses scale as $1/L$.
The winding flux energies, however, probe the dimensionful stiffness of the three-dimensional
compact boson and remain constant to leading order on a square torus at fixed $\beta$,
see Eq.~(\mbox{\ref{eqn_small_area_flux_energy}}). This distinguishes the compact boson regime from the
XY conformal regime at still smaller volumes, where the winding energies also scale as $1/L$. Monopoles are
not present. The fate of the global center symmetry is not completely unambiguous in our calculations,
but it appears not to be broken, as discussed in the previous section. Also, as we see in
Fig.~\ref{fig_El_Z6b2.90n}, we no longer have linear confinement. We also see, as expected theoretically,
there is a further change of phase at very small volumes, again as expected theoretically.

{\bf Phase 4}: At $\beta=\beta_c\simeq 3.0$ there is a second order phase transition to a 'frozen'
phase with no non-trivial long-distance local physics and no well-separated monopoles. 
The global center symmetry is spontaneously broken -- only this global topological
degree of freedom survives. 
  
{\bf Phase 5}:
%\fixme{SD there are really several different finite $T$ phases as we discussed}
At finite temperature, with $L_t=1/aT$ on $L_tL^2$ lattices with $L\gg L_t$, we
enter a deconfined phase with some properties similar to Phase 3 above. This appears to involve
a crossover rather than a sharp phase transition and, unlike the non-Abelian case, does not
display spontaneous center symmetry breaking unambiguously, although numerically we cannot 
exclude the possibility that it will occur on sufficiently large spatial volumes. Spatial Wilson
loops display `spatial' confinement, just as in non-Abelian theories. Monopoles are strongly
but not completely suppressed. At still higher temperatures the system enters a further
phase in which the centre symmetry is clearly broken, as expected theoretically.
\\

We now turn to our preliminary calculations of open and closed vortex loops in the various phases.
In each case we calculate the lengths, $l_v$,  of all the loops on 500 lattice fields.
%These fields are separated by 100 Monte Carlo sweeps, giving them some level of mutual independence.
We then plot the total number of loops with lengths in bins whose size is chosen to provide
plots that look roughly continuous. Note that here we plot the total number {\it summed} over
all the 500 fields. Typically we choose to bin $l_v$ in  bins of size 100, e.g. $l_v \in [501,600]$,
but sometimes less. In addition to these plots we also make plots of the length
of the longest loop in each of the 500 lattice fields. We do so separately
for the open and closed vortices. (The total number of longest open loops will be less than 500
if some fields have no monopoles at all.)

Some qualitative observations about the open and closed vortex content of these $Z(6)$ phases are as follows.

{\bf Phase 1}: We perform calculations at various values of $\beta$
on lattices that are large in physical units.  We find that the open loops, which necessarily
end on (anti)monopoles, are in the overwhelming majority, and this is especially so for the
longest loops. The closed loops are too few and too short to contribute significantly to
linear confinement. As an example we show 
in Fig.~\ref{fig_histvorZ6_l28t48b1.90} and in Fig.~\ref{fig_histVlongZ6_l28t48b1.90}
the results obtained on $28^248$ lattices at $\beta=1.90$ after 5 cooling sweeps.

{\bf Phase 2}: As a first example we plot in Fig.~\ref{fig_histvorZ6_l40t60b2.35cl5} the results
of calculations on 500 $40^260$ lattices at $\beta=2.35$. We note the overwhelming dominance
of open over closed vortices. This is supported by our histogram of the longest vortices in
each field, illustrated in Fig.~\ref{fig_histVlongZ6_l40t60b2.35cl5}. As usual these results
are obtained on lattice fields that have been subjected to 5 cooling sweeps. We expect that
the primary effect of cooling is to smoothen the high frequency fluctuations of the vortices,
and hence shortening their lengths by some modest factor. To test this expectation we show in
Fig.~\ref{fig_histvorZ6_l40t60b2.35cl0} and Fig.~\ref{fig_histVlongZ6_l40t60b2.35cl0} the
corresponding histograms obtained on the original lattice fields prior to cooling.
We see that our expectations about the effects of cooling are indeed justified.

As a second example we analyse 500 $80^2100$ cooled lattice fields at $\beta=2.60$ and show
the appropriate histograms in Fig.~\ref{fig_histvorZ6_l80t100b2.60} and in
Fig.~\ref{fig_histVlongZ6_l80t100b2.60}. We again note the overwhelming dominance
of open over closed vortices, although at this larger $\beta$ one begins to see a tail
of very long closed vortices that
may reflect the start of the cross-over to the small volume phase. As an aside we note that
in our plots the number of open vortices appears to decrease with length exponentially, in
contrast to the closed loops where the decrease is approximately power-like.
%\fixme{Any interpretations?}

{\bf Phase 3}: We access the small volume phase by keeping the lattice volume fixed at $80^2100$
while increasing $\beta$. In Fig.~\ref{fig_histvorcZ6_l80t100b2.95} we plot the number of closed
vortices versus their length for 500 lattice fields generated at $\beta=2.95$. There are no monopoles in
any of these fields and hence no open vortices. We see that the vacuum contains very long closed vortices
which could in principle contribute to linear confinement. A striking feature is the near independence
of the number density of the large vortices on their length. (The cut-off at very large $l_v$ is
presumably due to the volume size.) This is very different to the distributions we have seen above.
The plot of the longest loop in each field,
shown in Fig.~\ref{fig_histVclongZ6_l80t100b2.95} again displays an approximate plateau against $l_v$
that is very different to our earlier plots. Why we have very long closed vortices but no monopoles,
and also why they do not lead to linearly confining flux tubes, are relevant questions.
(Although the lattice volume is very small in units of the $V=\infty$ inverse mass gap, this does
not a priori exclude the formation of a flux `tube' since the lattice is large in units of the
inverse mass gap as calculated
on the lattice volume in question, as we see for example from Fig.~\ref{fig_Eeff_l0--0++Z6l80b2.90}.)
%\fixme{It is probably a bit tricky to define linear confinement for a small volume phase?
%Usually one would like to take the loop to be infinitely large so that the Wilson loop does not have a VEV. }
It is instructive to compare Fig.~\ref{fig_histvorcZ6_l80t100b2.95} to
Fig.~\ref{fig_histvorZ7_l80t100b2.95} obtained from fields at the same $\beta$ and on the same
lattice size but in $Z(7)$, which has a larger
value of $\beta_c$ than $Z(6)$ so that the $80^2100$ lattice volume at $\beta=2.95$ is still `large'
rather than small in units of the (infinite volume) mass gap. We see vortex distributions
that are very much like $Z(6)$ in Phase 1 or Phase 2.
It is also interesting to compare these $Z(6)$ distributions to those on a smaller lattice.
As an example we add a plot on a smaller $40^2100$ lattice at $\beta=2.95$
in Fig.~\ref{fig_histvorcZ6_l40t100b2.95}. We again see a `plateau' with a cutoff at very
large $l_v$ that is a factor of $\sim 4$ smaller than on the above $80^2100$ lattice, i.e. roughly
proportional to the volume. Below the cut-off the density is larger than on the  larger $80^2100$ lattice,
which is presumably related to the increasing energy per unit length of winding flux loops with decreasing
lattice size $L$.

 {\bf Phase 4}: The $Z(6)$ gauge theory has a phase transition at $\beta=\beta_c\sim 3.0068$
 to a phase with no non-trivial long distance physics -- a `frozen' phase. (However the
 spontaneous breaking of the global center symmetry introduces a global topological
 degree of freedom in this phase so that the theory is a nontrivial TQFT in the IR.)
 %\fixme{It is a nontrivial TQFT in the IR though}.
 In Fig.~\ref{fig_histvorcZ6_l80t100b3.00.302} we compare the distribution of vortex lengths
 just below the transition, at $\beta=3.0$, to the distribution just above at $\beta=3.02$.
 (There are no open vortices since in neither case do any of the 500  cooled lattice fields have
 any monopoles.) We see that for $\beta>\beta_c$ the vacuum only contains small closed
 vortices so that in this phase there can be no confinement, and indeed no long distance
 physics of any kind, while just below $\beta_c$ we find a distribution of long
 vortices that can in principle support non-trivial long distance physics.
% This apparent discontinuity in the vortex density at $\beta=\beta_c$ provides
% additional support for our earlier observation that if one approaches this phase
% transition from the small volume phase then it has the characteristics of a 1st order
% rather than 2nd order phase transition.

{\bf Phase 5}: All the above phases are at zero (or low) temperature $T$. On a lattice
$L^2L_t$ with $L\gg L_t$ the system is at temperature $T=1/aL_t$ and the physics
becomes 'deconfining' at large enough $T$, just as in $SU(N)$ theories.  
Fig.~\ref{fig_histvorZ6_x6yt80b2.60} displays the number of open and closed vortex loops
on a $80^26$ lattice at $\beta=2.60$. We see that occasional monopoles are present, with
their associated open vortices, at the level of about one $M\bar{M}$ pair per 30
lattice fields, but the closed vortices are very much dominant and must be the drivers
of any long-distance physics. Indeed the distribution of the closed vortices is similar to
what we observed in the small volume Phase 3. (We saw above that at high enough $T$ we enter
another deconfined phase but we have not analysed its vacuum vortex content.) 

As discussed earlier, a necessary condition for the $Z(6)$ system to suffer
spontaneous breaking of the (temporal circle) center symmetry in the high $T$ phase,
is that the number of vortices that wind around the long $L$ tori should vanish
as $L\to\infty$. To address that question we have performed some calculations where
on each lattice field we calculate for each closed vortex loop the net number of times
it winds around each of the three tori. For example one finds on a $80^26$ lattice at $\beta=2.60$
that roughly a quarter of the lattice fields have a pair of vortices that wind around
a given $L=80$ torus. Such fields presumably belong to the transition between two center vacua
or to an attempted such transition. This is presumably enough to prevent a clear appearance
of center symmetry breaking on this lattice. It is interesting to note that even on
a larger $180^26$ lattice at the same $\beta$ one finds that about a fifth of lattice fields
have such a pair of winding vortices. However we emphasise that these are very much exploratory
calculations with large errors. Nonetheless they point to another means of obtaining some
detailed information about the important dynamics of these theories.

In addition to the rare windings of closed vortices about the long $L=80$ tori, we find very
frequent windings around the short $L_t=6$ torus. These often arise from the very short
vortex loops which, as we see in Fig.~\ref{fig_histvorZ6_x6yt80b2.60}, are very numerous.
These will contribute to the area decay of large spatial Wilson loops and hence to the
spatial string tension. We will return later in this section to a more detailed illustration
of how the number of windings and the physics changes with volume and temperature \\

With these preliminary studies of the $Z(6)$ vacua in various phases we can already make some
plausible statements.\\
1) In the large volume phases below $\beta_c$ linear confinement is driven by open vortices,
i.e. the flux from (anti)monopoles. The closed flux tubes are relatively rare and short and
hence irrelevant to linear confinement.\\
2) In the plots there is no striking/qualitative difference, in this respect, between
the `exponential' and `power law' phases below $\beta_c$.\\
3) The system enters the small volume compact boson regime (one can call it a `coulomb phase')
when the lattice size decreases through $LaM_{0^{--}}\sim 2$, where $aM_{0^{--}}$ is the large volume
mass gap. 
%There appears to be a discontinuity as we cross $\beta_c$ from this small volume phase,
%as one would expect in a 1st order transition. Since $aM_{0^{--}}\to\ 0$ as $\beta\to\beta_c^+$,
%this means that if we take $\beta\to\beta_c$ at any fixed $L$, however large, then the transition will
%look 1st order, although the discontinuity will vanish as an inverse power of $L$.
%Since a true phase and a true phase transition require an $\infty$ number of degrees of freedom,
%i.e. $L\to\infty$, we do not in fact have a true 1st order transition, since at any given $\beta$,
%however close to $\beta_c$, we will eventually exit the small volume `phase' as $L\to\infty$.\\
%One should be able to match this behaviour to the RG argument, where we
%appear to be heading to one
%fixed point and then on larger scales we head of to another critical point.
\\
4) The vacuum in the small volume phase contains very long closed vortex loops, but no monopoles: why?
Recall that one can think of e.g. a $M\bar{M}$ pair as equivalent to 6 elementary $2\pi/6$ closed vortex
loops where for part of their length all 6 pass through the same plaquettes thus forming an
`invisible' Dirac string. Perhaps this changes the energy/entropy argument enough for us
to understand why the monopoles `freeze out' of the vacuum before the very long
vortex loops do so at $\beta=\beta_c$, with the entropy also being sensitive to
the volume of the lattice? Analysing this would require a more careful calculation than the
naive illustrative estimates we have used in this paper. Or perhaps the very long closed
vortices in this phase have internal correlations that prevent them from being described,
naively, as simple random walks, that intersect randomly a surface spanned by a large
Wilson loop.\\

As remarked above (anti)monopoles are localised on dual sites with 6 ingoing or 6 outgoing vortices.
There will be other dual sites with 6 vortices but these will have 3 incoming and 3 outgoing
vortices since the net flux out of a lattice cube is zero unless it is occupied by a (anti)monopole.
In Table~\ref{table_Z6_vor6} we show the average number of sites at which 6 vortices meet
together with the average number of those sites occupied by (anti)monopoles, as well as
the fraction of dual sites, $f_{site}$, that are on at least one vortex. We do so
for fields prior to cooling, and also after 5 cooling sweeps. The calculation at
$\beta=2.95$ is in the conformal-like small volume phase, while the other two
calculations are in the large volume confining phase. (Each calculation is performed
on a batch of 500 lattice fields so the value $\bar{n}_M+\bar{n}_{\bar{M}}=0$  means
that there were no monopoles on any of the fields while $\bar{n}_{site}(6)=0.002$
means that there was only one site in the ensemble of 500 $80^2100$ lattice fields
at which 6 vortices met.) What we see is that on the fields prior to cooling 
the very large majority of sites where 6 vortices meet are not monopole sites,
just as one would expect with near-random fields. By contrast, after 5 cooling sweeps
nearly all the sites with 6 vortices are ones on which a (anti)monopole is localised
and in addition, as described in  Appendix~\ref{appendix_E}, these are the physically
relevant monopoles with the cooling having largely filtered out the uninteresting
near-dipoles. Not surprisingly the cooling rapidly eradicates the sites involved 
in multiple vortex intersections, while the monopoles, acting as instantons, are
impervious to the action minimisation as long as they are distant from each other.
We see in Table~\ref{table_Z6_vor6} a gradual suppression with increasing $\beta$ of the
fraction of dual sites embedded in vortices, both before and after cooling, reflecting
the change with $\beta$ of the average plaquette. In addition, prior to cooling, the decrease
in $\bar{n}_{site}(6)$ and the number of monopoles is not so different
as long as we remain in the large volume confining phase. However the decrease becomes markedly
more rapid when we transition to the small volume phase. (Rescaling the $40^260$ lattice to
$80^2100$ for all these comparisons.) 
%\fixme{This sentence is a bit too long... What is not so different?}
However after eliminating much of the ultraviolet noise with 5 cooling sweeps we find
a much more rapid suppression of $\bar{n}_{site}(6)$ and of the number of monopoles when
we increase $\beta$ while in the large volume phase, with only $\sim 10\%$ of the dual sites with
6 vortices not coinciding with a (anti)monopole. Then, when we enter the small volume phase
at $\beta=2.95$, both  $\bar{n}_{site}(6)$ and the number of monopoles suffer 
a dramatic suppression: in our ensemble of 500 $80^2 100$ lattice fields at $\beta=2.95$ there
are no monopoles at all, and in that whole ensemble there is just one dual site in just one
lattice field where 6 vortices meet. The precise mechanism of this suppression needs
to be understood, as emphasised in the previous paragraph.
%\fixme{This is related to the total length of vortex loops? It's hard to compare them here,
%  given that we have different lattice sizes (in string unit)?}

\begin{table}[htb]
\centering
\begin{tabular}{|ccccc|c|} \hline
$\beta$ & $L_s^2L_t$ & $n_{cool}$ & $f_{site}$ & $\bar{n}_{site}(6)$ & $\bar{n}_M+\bar{n}_{\bar{M}}$   \\ \hline
2.95   & $80^2100$ & 0  & $22.2\%$ &  40.17  & 1.73   \\
       &           & 5  & $6.6\%$  &  0.002  & 0    \\ \hline
2.65   & $80^2100$ & 0  & $46.5\%$ &  482.3  & 34.0  \\
       &           & 5  & $18.0\%$ &    5.6  & 5.1 \\ \hline
2.35   & $40^260$  & 0  & $63.3\%$ &  388.3  & 53.6   \\
       &           & 5  & $24.0\%$ &   22.6  & 20.8   \\ \hline
\end{tabular}
\caption{Number, $\bar{n}_{site}(6)$, of dual sites with 6 vortex links averaged
  over 500 $Z(6)$ lattice fields on the lattices and values of $\beta$ shown,
  and after  $n_{cool}$ cooling sweeps. Also the average number of monopoles and
  anti-monopoles and the fraction of dual sites, $f_{site}$, that are on at least
  one vortex.}
\label{table_Z6_vor6}
\end{table}

We have emphasised above that the distribution of closed vortex loops in the confined phases
does not contain loops that are long enough to contribute to linear confinement. We can
illustrate this quite directly by comparing the histogram of the lengths of the closed
vortex loops in the confining phase, at $\beta=2.60$, with that in the non-confining
small volume phase, at $\beta=2.95$, with both on $80^2100$ lattices. We do so in
Fig.~\ref{fig_histvorcZ6_l80t100b2.95b2.60}, together with a comparison of the longest closed
loop on each lattice field in Fig.~\ref{fig_histVclongZ6_l80t100b2.95b2.60}.
At $\beta=2.95$ all the physics is driven by the closed vortex loops since they are
the only fluctuations. However we have seen that they do not produce linear confinement;
instead they produce an energy for the flux loop $aE_f(l=80)= 0.030(1)$ which is roughly constant
with $l$ rather than increasing as we increase $l$ on an $l^2l_t$ lattice. As we see from the figures,
the closed vortex loops at $\beta=2.60$ are much shorter than those at $\beta=2.95$. (We list
some relevant averages in Table~\ref{table_Z6_vorb2.95b2.60}.) Since the much
longer closed loops at $\beta=2.95$ are unable to generate linear confinement, it is
clear that the much shorter closed vortex loops at $\beta=2.60$ cannot do so, and indeed
cannot contribute significantly to the observed energy of the winding loop, $aE_f(l=80)= 0.26(1)$.

\begin{table}[htb]
\centering
\begin{tabular}{|c|cc|cc|} \hline
$\beta$ & $L_s^2L_t$ & cools & $\bar{l}_{max}$ & $\bar{l}_{tot}$ \\ \hline
2.60   & $80^2100$ & 0  & 2420  & 97606   \\
       &           & 5  & 1772  & 18116   \\ \hline
2.95   & $80^2100$ & 0  & 27072 & 135054   \\
       &           & 5  & 18456 & 42357   \\ \hline
\end{tabular}
\caption{Average of the total length of all closed vortex loops, $\bar{l}_{tot}$,
  in each lattice field and the average length of the longest closed loop in each
  lattice field, $\bar{l}_{max}$,
  on an $80^2100$ lattice at the $\beta$ values and number of cooling sweeps shown.}
\label{table_Z6_vorb2.95b2.60}
\end{table}

%{NEW}
We turn now to the finite temperature calculation presented in Table~\ref{table_Z6_highT_beta}
and discussed in Section~\ref{subsection_highT}. We recall that here we perform
a scan across a wide range of $\beta$ of the physics on $4\times 80^2$ lattices in $Z(6)$,
with the temperature $T=1/4a(\beta)$ increasing as we increase $\beta$ so that
for $\beta\in [2.20,2.70]$ we are in the standard high $T$ deconfined phase and
around $\beta\sim 2.75,\,2.80$ we enter a second deconfined (very) high $T$ phase.

One aspect of the standard deconfined phase is `spatial confinement', i.e. large Wilson loops
in the $80^2$ spatial lattice should decrease exponentially with the area of the loop.
If present a gas of closed vortices that wind around the short T-torus provides
an evident dynamical mechanism contributing to spatial confinement. (There may
be additional mechanisms of course.) When such a winding vortex pierces a surface
bound by the Wilson loop it flips the value of the Wilson loop by a phase, e.g.
usually $\exp\{i2\pi/6\}$ in $Z(6)$. An uncorrelated gas of such vortices will give the
Wilson loop an `area law' decay implying  linear spatial confinement. (Simply seen
using a Poisson distribution.) Of course when such a winding vortex is formed it
will be accompanied by a neighbouring winding vortex with the opposite flux. (Indeed the
total winding flux must be zero modulo 6.) Once further apart these vortices may 
continue to interact through other
vortices that link them but as $\beta$ increases and long vortices become much rarer,
the effect of the interactions between winding vortices will be `short-distance' and
so any pairs that do not annihilate will typically separate gradually and randomly
within the subsequent sequence of Monte Carlo fields and will be part of a
dilute gas of winding vortices (if we keep $a(\beta)T$ fixed, as we do here with $1/aT=4$).
Any pairs of vortices with opposite flux that are close together are irrelevant to
linear confinement as they will only contribute to the perimeter term of the Wilson loop.
This argument becomes exact when $\beta$ is large enough that there are (almost) no vortex
loops long enough to induce an interaction between well separated winding vortices, so
possibly undermining our assumption of a dilute gas. That is to say, the dilute gas
approximation improves at sufficiently high $T$.
This argument tells us that as we increase $\beta$ then as long as we are in a
high T phase on $l\times L^2$ lattices with $l=1/aT$ fixed, we should continue to observe
spatial confinement. In particular this should continue to be the case for $\beta>\beta_c$,
i.e. beyond the `freeze-out' phase transition. To see what happens in reality we carry
out the calculations listed in Table~\ref{table_Z6_highT_beta}. This also provides
an opportunity to see how the dynamics varies with $\beta$.

To be a little more specific, note that at
large enough $\beta$ the probability of a vortex will decrease exponentially with its length.
Hence interactions between distant winding vortices will vanish exponentially, since this
interaction must be  mediated by vortices linking the two winding vortices. So we have a
dilute gas of winding vortices. Since the probability of forming a winding vortex decreases
exponentially with $\beta$ times the action of a pair of winding vortices (they are formed
in pairs from expanding contractible vortex loops) the density of the winding vortices
also decreases exponentially and so the minimal size of Wilson loops that display an area
law decay needs to increase exponentially with $\beta$ and the size $L$ of our
$l\times L^2$ lattice needs to increase correspondingly. Here we keep $L=80$ fixed
so we expect to effectively lose spatial linear confinement at some large value of $\beta$.

In Table~\ref{table_Z6_highT_beta} the calculation relevant to spatial confinement is
the ground state energy of a flux tube that winds around the long $l=80$ spatial circle,
$aE(l=80)$. Of course the energy for a single value of $l$ does not imply linear confinement,
although we have seen that this is the case on $6\times l^2$ lattices at $\beta=2.60$,
shown in Fig.~\ref{fig__Ely_x6yt40-240b2.60}. To strengthen this
assumption, particularly for $\beta>\beta_c$, we have calculated  $aE(l)$ for $l=30, 40, 60$
at $\beta=3.10$ to complement the $l=80$ value listed in Table~\ref{table_Z6_highT_beta}. The
energies are $aE(l)=0.168(11),0.303(9),0.476(7),0.611(10)$ respectively, showing an approximate
linear increase with $l$. At high $T$ in the deconfined phase, here for $aT=1/4$, we therefore
expect spatial linear confinement to persist for all $\beta$ up to a value that will
depend on the spatial lattice size $l$ and which will be $\gg \beta_c$ for sensibly large values
of $l$.

A sufficient condition for spatial deconfinement is that $\bar{l}_y$, the Polyakov loop
winding around an $l=80$ torus averaged over a single lattice field, becomes non-zero
signalling the spontaneous breaking of the relevant centre symmetry. We see from
Table~\ref{table_Z6_highT_beta}  that its average is consistent with zero with very small
fluctuations for $\beta \leq 3.05$, and continues to be so for  $\beta \in [3.10,3.60]$, albeit
with much larger fluctuations, consistent with spatial confinement throughout these ranges of
$\beta$. Beyond that $\bar{l}_y$ develops a non-zero vacuum expectation value implying the 
absence of spatial confinement.

The picture of the dominant dynamics at large enough  $\beta$ on a $l\times L^2$ lattice with
$l\ll L$ being this `dilute gas' of vortices winding around the short $l=1/aT$ circle implies also
that on such a $l\times L^2$ lattice the $\beta$ where we lose the non-zero spatial string tension
will grow with increasing $L$ and decrease with increasing $l$. It would be interesting
to demonstrate this expectation numerically. Of course the limit where this mechanism for
spatial confinement becomes exact is also the limit in which one expects that 
one can accurately view the $D=3$ theory as accurately represented by its dimensional
reduction to $D=2$. Indeed if we consider a symmetric $L^3$ lattice in a limit where
long closed vortices are suppressed exponentially in their length then in order to
calculate larger Wilson loops we must increase $L$ and the density of winding modes
will decrease exponentially with $L$ so that instead of contributing a linearly rising potential
one simply has a contribution to the potential that is exponentially decreasing with $L$ as $L$ increases.

To complement the above picture where at large enough $\beta$ the spatial string tension
is generated by vortices winding around the short `temperature' torus, we have calculated
the average number of such winding vortices at selected values of $\beta$. These
calculations, on 500 well separated lattice fields, are presented in
Table~\ref{table_Z6_highTvortex_beta}. We show the number of winding modes around each of
the 3 tori both on the original lattice fields and after 5 cooling (smoothening)
sweeps.  The observed absence of any vortices around the $z$ and $y$ tori for $\beta\geq 2.85$
is consistent with the strong symmetry breaking shown by $\langle \bar{l}_x \rangle$
in Table~\ref{table_Z6_highT_beta}. The occasional vortices around the $z$ and $y$ tori
for $\beta = 2.60,2.70$ can enable tunnelling attempts between the $Z_6$ vacua of any
symmetry breaking along the $x$-direction and this is consistent with the values of the
large fluctuations shown for $\langle \bar{l}_x \rangle$ in Table~\ref{table_Z6_highT_beta}
at those values of $\beta$. The near-disappearance of the spatial string tension at the
largest values of $\beta$ is consistent with the near-disappearance of the vortices winding
the $x$-torus. At small $\beta$ we can expect other sources of spatial confinement, including
monopoles and large contractible vortex loops. We note also that the apparent break in the
behaviour of the $0^{++}$ mass around $\beta\in[2.70,2.85]$ coincides with the disappearance
of the $y$ and $z$ winding vortices.

\begin{table}[htb]
\centering
\begin{tabular}{|cc|ccc|} \hline
\multicolumn{5}{|c|}{$4\times 80^2$ lattices in $Z(6)$}   \\ \hline
$\beta$  & cools  & $N_{Vx}$ & $N_{Vy}$ & $N_{Vz}$  \\ \hline
 4.50   & 0  & 2.04(30)    & 0.0  & 0.0  \\
        & 5  & 2.04(30)    & 0.0  & 0.0  \\ \hline
 4.00   & 0  & 7.06(2.20)  & 0.0  & 0.0  \\
        & 5  & 7.06(2.20)  & 0.0  & 0.0  \\ \hline
 3.60   & 0  & 19.84(4.3)  & 0.0  & 0.0  \\
        & 5  & 19.74(4.3)  & 0.0  & 0.0  \\ \hline
 3.10   & 0  & 100.9(9.8)  & 0.0  & 0.0  \\
        & 5  &  98.6(9.8)  & 0.0  & 0.0  \\ \hline
 2.85   & 0  & 203.8(13.7) & 0.0  & 0.0 \\
        & 5  & 195.7(12.6) & 0.0  & 0.0  \\ \hline
 2.70   & 0  & 206.9(20.1) & 0.21(62)  &  0.19(59) \\
        & 5  & 199.8(18.5) & 0.18(58)  &  0.18(59) \\ \hline
 2.60   & 0  & 209.2(30.7) & 0.30(74)  &  0.28(69) \\
        & 5  & 205.8(30.9) & 0.32(74)  &  0.30(72) \\ \hline
\end{tabular}
\caption{$Z(6)$ fields at high $T$ on $4\times 80^2$ lattices at various $\beta$.
  The number of vortices winding around the short $x$-torus, $N_{Vx}$,
  averaged over 500 measured fields, and similarly for the long $y$-torus,  $N_{Vy}$,
  and $z$-torus, $N_{Vz}$. In brackets we show the standard deviation rather than
  the error since that is more informative in the present context. The entry `0.0'
  means no vortices at all in any of the 500 fields.
    }
\label{table_Z6_highTvortex_beta}
\end{table}

%{ENDNEW}

Finally we remark that it would obviously
be useful to calculate directly the separate contributions of closed vortices to
Wilson/Polyakov loops in order to quantify their possible contribution to any
linear confinement. In Section~\ref{appendix_D} we carry out some simplified
calculations that provide an upper bound to such a contribution. These show that
any such contribution in the confining phases is necessarily negligible.
This is no surprise given our above calculations of the length distribution
of closed vortex loops: they certainly do not include any closed loops that
percolate throughout the lattice, and as emphasised in  Section~\ref{appendix_D},
this would normally be a necessary condition. We outline in Section~\ref{appendix_D}
how one can economically perform an exact calculation but we do not pursue such a
calculation in the present paper.

\section{Confinement from monopoles and vortices in $Z(N)$ and $U(1)$}
\label{appendix_D}

Here we summarise some heuristic arguments for how monopole-instantons and vortices drive
linear confinement. We recall that the potential $V(r)$  between opposite charges a
distance $r$ apart can be obtained from the expectation value of a  rectangular
Wilson loop of extent $r \times \tau$ when $\tau\to\infty$:
\begin{equation}
  \langle \exp\{i\int_{r \times \tau}Ads\}\rangle
  =\langle \exp\{iB(r,\tau)\}\rangle
  \stackrel{\tau \to \infty}{=} c(r)\exp\{-V(r)\tau\},
\label{eqn_WLa}
\end{equation}
where $B(r,\tau)$ is the `magnetic' flux passing through the rectangular surface
spanned by the loop (up to an irrelevant additive integer multiple of $2\pi$).
(Because the flux is conserved any surface spanned by the Wilson loop will
give the same result, so for simplicity of visualisation  we shall consider the minimal
surface.) This magnetic flux may be smooth as in $U(1)$ or it may be the sum of
vortex fluxes as in $Z(N)$. Linear confinement, $V(r) \stackrel{r\to\infty}{\sim} \sigma r$,
corresponds to an area decay of the Wilson loop
\begin{equation}
  \langle \exp\{i\int_{r \times \tau}Ads\}\rangle
  \stackrel{r,\tau \to \infty}{\propto} \exp\{-\sigma r \tau\},
\label{eqn_WL}
\end{equation}
which provides the criterion we focus upon in this section. We note that the Wilson loop
is a phase and we recall
\cite{A37}
that as its size increases the fastest possible decay of the
average Wilson loop is an area law as in eqn(\ref{eqn_WL}). To achieve this the phase,
and hence the flux, clearly needs to be highly disordered.

We begin with $U(1)$ where only monopoles
are relevant. As is well known a gas of monopole charges in 3 dimensions forms a
screened plasma. The reason for this is that if we consider an unscreened dilute gas then we see 
that the interaction energy/action of a monopole with the surrounding dilute gas
will diverge. (The potential energy with a single (anti-)monopole is $\propto \pm 1/r$;
within a shell a distance $r$ from the monopole we have a number of (anti)monopoles
$n_M(r),n_{\bar{M}}(r) \propto r^2$ which in a random dilute gas leads to a net
magnetic charge $|n_M(r)-n_{\bar{M}}(r)| \propto \sqrt{r^2} \sim r$ which contributes to the
monopole energy $\propto \pm r\times 1/r \sim \pm r^0$; integrate this over $r$
with random signs and one has a weak divergence.) To avoid this the gas needs to
acquire some order at the cost of losing some entropy: so at large distances
the field of our monopole is screened so that its average field falls exponentially
with $r$ and the interaction energy is finite. The inverse screening length
defines a screening mass, $M_D$, which is  essentially a `massive photon' with
$J^{PC}=0^{--}$ quantum numbers. More careful analytic calculations in a
saddle-point approximation
\cite{A0a}-\cite{A0g}
%\cite{Polyakov1,Polyakov2,Polyakov3,BMK77,Mack1,Mack2,Mack3}
show  that
\begin{equation}
  a^2M^2_D \stackrel{\beta\to\infty}{=} c\beta \exp\{-\tilde{c}\beta\}
\label{eqn_mD}
\end{equation}
and
\begin{equation}
  a^2\sigma \stackrel{\beta\to\infty}{=} c^\prime ag^2 aM_D.
\label{eqn_K}
\end{equation}
Here the (semi)classical values of the various constants are
\begin{equation}
  \tilde{c}=0.2527\pi^2,\qquad c=\sqrt{8\pi^2},\qquad c^\prime=\frac{8}{\sqrt{2\pi^2}}
\label{eqn_KmDconst}
\end{equation}
where $\tilde{c}$ is directly related to the action of an isolated monopole
on the lattice. (For a more detailed analysis see for example
\cite{A1a}-\cite{A1c}.) 
To estimate the contribution of the monopole plasma to $B(r,\tau)$ in
eqn(\ref{eqn_WLa}) we make the approximation that
the flux of any  monopole within a slab extending a distance of
$l_D=1/M_D$ either side of the Wilson loop is not screened and contains
a dilute gas, while monopoles further away are completely screened.
Thus the flux $B(r,\tau)$ only receives contributions from monopoles within
the two $r\times\tau\times 1/M_D$ space-time slabs either side of the
Wilson loop. Assuming a symmetric
flux from each monopole and given that $r$ and $\tau$ are arbitrarily
large, half of the flux, i.e. $\pi$ units, will pass through the
rectangle. (Neglecting the monopoles near the boundary which make a contribution
proportional to the length of the loop boundary and not to the area of the loop.)
For a random dilute gas we can use the Poisson distribution
for the probability of having a particular number of (anti)monopoles
and we can factorise the contributions of monopoles and antimonopoles, and those
from the lower and upper slabs. Since the contribution to $B(r,\tau)$
of any (anti-)monopole within the slabs is $\pm \pi$ it gives a factor
of $\exp\{\pm i\pi\} = -1$ to the Wilson loop in eqn(\ref{eqn_WL}).
The average number of monopoles in a slab of volume $l_D r\tau$ 
is $\bar{n}=c(\beta)l_D r\tau$ where the probability of finding one in
a unit volume is $c(\beta) \propto \exp\{-\beta S_M\}$ with $S_M$ the action
on the lattice of an isolated monopole. Thus we have the estimate
\begin{equation}
  \langle \exp\{iB(r,\tau)\}\rangle
  =
  \left(\sum_n \frac{(c(\beta)l_D r\tau)^n}{n!}e^{-\bar{n}}(-1)^n\right)^4
  =
  e^{-8\bar{n}}
  =
  e^{-8c(\beta)l_D r\tau},
\label{eqn_WLb}
\end{equation}
showing that the monopoles produce a linearly confining potential between the charges
\begin{equation}
  V(r) = 8c(\beta)l_D r = \frac{8c(\beta)}{M_D} r = \sigma r
\label{eqn_V_M}
\end{equation}
with a string tension $\sigma$. This argument is clearly very approximate and
is only intended to  capture the reason why a  screened monopole gas produces a
linearly confining potential between static charges. 

To extend the above argument from $U(1)$ to $Z(N)$ we note that
we can change the individual fluxes of $\pi$ to any finite
non-zero value $\theta$ and, as long as the fluxes have a random distribution
such as Poisson, one will still get an area decay and linear confinement.
For example, these fluxes could belong to closed vortices
that involve no monopoles.
Suppose the Wilson loop minimal surface is penetrated on average by $\bar{n}$
fluxes of $\theta$ and on average an equal number of fluxes $-\theta$ and
that these are proportional to the area, $\bar{n}=\mu r\tau$.
Then one finds
\begin{equation}
  \langle \exp\{iB(r,\tau)\}\rangle
  =
  \left(\sum_{n_+} \bar{n}^{n_+}\frac{e^{in_+\theta}}{n_+!}e^{-\bar{n}}
  \sum_n \bar{n}^{n_-}\frac{e^{-in_-\theta}}{n_-!}e^{-\bar{n}}
  \right)
  =
  e^{-2\mu (1-\cos\theta)r \tau}
  =
  e^{-a^2 \sigma r\tau}.
\label{eqn_WLtheta}
\end{equation}
For a $Z(6)$ vortex we have $\theta=2\pi/6$ and hence $a^2\sigma = \mu$, where $\mu$ is
the probability of a plaquette being threaded by a vortex $\theta=2\pi/6$.

The above result depends on the vortex  intersections with the $r\times \tau$ Wilson
loop surface being mutually random. However a `short' closed vortex will
necessarily intersect a large Wilson loop surface with an equal number of positive
and negative fluxes, unless it straddles the perimeter, and so will not contribute to
the area term, i.e. to the string tension. (If a short vortex straddles the perimeter it
will only produce a perimeter term.) For its intersections with the $r\times \tau$ Wilson
loop surface to be mutually random across the surface a necessary condition is that 
the closed vortex should have a cross-section that extends well beyond the Wilson loop
surface. In addition this should apply to almost all Wilson loops of a given area in the
lattice volume and to all the lattice field configurations being averaged over, since
if the fraction of Wilson loops to which this does not apply is non-zero it is this fraction
that will dominate the average for large area Wilson loops. (Here we use the expression
`almost all' in the mathematical sense.)
Since one requires that this be true for Wilson loops of arbitrarily large
area, one requires at least one closed vortex loop that fills the volume of the lattice,
i.e. to be a percolating closed vortex loop, in order to produce a finite asymptotic
string tension from closed loops.
(Or indeed a non-zero fraction of the string tension where open loops
provide the remaining fraction.) And this must be so for almost every lattice field. 

If one looks at the distribution of closed vortex lengths that we have obtained, 
we see that while there are a very large number of small loops, there are only
a few that are very long and the very longest is usually much longer than any others.
We can therefore treat this longest closed vortex loop as a possible candidate for the
`percolating' closed loop discussed above and we can attempt
to obtain a very rough estimate of the maximum possible contribution of closed vortices
to the string tension using eqn(\ref{eqn_WLtheta}) with a value of $\mu$  
that corresponds just to this longest loop. That is to say,  we take $2\mu$ to equal the
length $l_v$ of the longest closed loop divided by the total number of plaquettes on the lattice.
This is just the fraction of plaquettes on the lattice that carry a non-zero flux due to
the longest loop and hence also the fraction of plaquettes in the minimal surface
that are on average intersected by the closed loop. If we make the (extremely optimistic)
assumption that the sign of the flux through each of these intersections is completely
random, we obtain the maximum possible contribution of such a closed vortex loop to the
area law decay of the Wilson loop.

In Table~\ref{table_lcsigma_Z6} we show some relevant results of such toy calculations for various
phases of the $Z(6)$ gauge theory. In each case we perform measurements of the length
of the longest closed vortex loop, $l_v^{max}$, on each of 500 lattice fields, which are separated
by 100 sweeps.
This gives us an average value of $\mu$ which we can use in eqn(\ref{eqn_WLtheta})
to obtain $a^2\sigma^{vmax}_{eff}$, the contribution of the longest closed vortex to the
string tension assuming the loop is large enough for its intersections with the Wilson
loop to be random. (The errors shown assume the 500 values are uncorrelated which undoubtedly
means that they are underestimated.) We also show the effective string tension  $a^2\sigma_{eff}$
that we obtain from correlators by dividing the measured winding flux loop energy  $E(l)$
by its length. We also show the typical size, $r\times\tau$, of the minimal surface
spanned by the two periodic line operators whose correlation contributes to the
measurement of $E(l)$. (This plays no role in the calculated result.)
We see from Table~\ref{table_lcsigma_Z6}
that any contribution from closed loops to the string tension in the linearly
confining phases, $\beta=1.90,2.40,2.60$, is at most very small. Indeed
the closed vortex loops are clearly small compared to what one needs to disorder the
corresponding $r\times\tau$ loops so the value of $a^2\sigma^{vmax}_{eff}$ is certainly
a large overestimate. Moreover the vortex loops are clearly not `percolating' here:
for a random walk on an $L^3$ lattice to extend right across the lattice, we expect
to require a length of at least $L^2$ steps, and the quoted values of $l_v^{max}$
are much less than this. However if we now regard the `conformal' phase, $\beta=2.95$,
the closed loops are very large  and readily meet our criteria for the length
of a percolating loop. As we see they provide an upper bound
to the contribution that they can make to the effective
string tension that is an order of magnitude larger than what one obtains by direct
calculation of the correlators, and so are a plausible source of the observed
effective string tension on this lattice.  This is of course as it should be:
in this phase there are no monopoles so all the observed
dynamics must have its origin in closed vortex loops. 
Here the winding energy $E(l)$ does not grow with $l$ over the measured range,
as it would for a linearly confining flux tube.
It would be interesting to analyse the closed loops on different lattice sizes
so as to understand what particular features of these very long loops prevent them
from leading to linear confinement in this `small volume' phase.

%NEW
In the above, in calculating the maximum possible contribution of closed vortices
to confinement, we made some implausibly optimistic assumptions designed to maximise
that estimate. For example we assumed that the number of vortices on the longest loop
in a given field could be spread throughout the lattice to provide an area contribution
to all the Wilson loops on the lattice, although in reality the typical longest loop
is far from being large enough to do so. More subtle is the assumption that the closed
vortex loop always follows something close to a random walk. If we step back to the original
lattice, the elementary changes are of the phases on individual links. Such a change
affects the four plaquettes involving that link, which translates into a $1\times 1$
vortex on the dual lattice, i.e. around the appropriate dual plaquette.
That is to say a closed vortex loop on the dual lattice
is generated by the accretion of single neighbouring $1\times 1$ vortex loops.
On the original lattice this involves the update of a neighbouring link phase. This
update depends on the plaquettes to which the link contributes and some of these
plaquettes will be shared with links that are already in the existing vortex loop.
This will provide a bias in the directionality of the closed vortex loop. In a
densely populated vacuum the difference with a true random walk may wash out, but
once the vacuum becomes thinly populated this will no longer be the case. In particular
one can see that vortex loops that are one-dimensional may be enhanced and so
it may turn out that even a very long vortex loop will not disorder large Wilson
loops in the manner assumed above. This may well be relevant to understanding
why in the small volume phase we have very long closed vortex loops but no
contribution to a Wilson loop area decay. It may be that in this phase the
bias in directionality translates into an attractive interaction between vortex
lines sufficient to undermine the idea of the vortex intersections with a Wilson loop area
being largely independent. Although this is an important issue, we do not
pursue it in this paper since we find that, in any case, in any phase that is linearly
confining the closed vortex loops are too short to disorder large Wilson loops even
if they were to form something very close to a random walk.

As an aside we will now briefly outline how one can obtain an exact result for the actual
contribution of closed (or open) vortices to the expectation value of Wilson loops
or Wilson line correlators, although we do not carry out such a desirable calculation
in this paper. We label the directions of the lattice tori by $x,y,t$ and the
size of the lattice tori by $L_x,L_y,L_t$. Consider the correlation between
two Wilson lines winding around the $x$-torus and located at $y_1,t_1$ and $y_2,t_2$
respectively with the second line conjugated.
In any given field the contribution of the closed vortices to this correlation can be
obtained by multiplying the phases that these vortices induce in any surface bounded by
these two lines. By labelling the links along these closed vortices by their position
and orientation this can be readily done. By averaging over fields we obtain the
correlator for separation $|t_2-t_1|$. In practice it is very useful to use zero
momentum operators which means summing the above correlation over both $y_1$
and $y_2$. To do this efficiently one can calculate the phases of all the
$L_x\times 1$ rectangles in the $x,t$ plane with $y=1$ and for all $t$, and also
all the $L_x\times 1$ rectangles in the $x,y$ plane for all $y$ and for all $t$.
By multiplying the phases of suitably chosen rectangles one can clearly obtain the
correlator of lines at  $y_1,t_1$ and $y_2,t_2$ for separation $|t_2-t_1|$ and then
by summing the result for all $y_1$ and $y_2$ and repeating for all $|t_2-t_1|$ one obtains
the zero momentum correlator for a given field. If the overlap of the fluxtube ground state
onto the Wilson line operator is not good enough, i.e. cases where one needs to smear
or block in a conventional calculation, then smearing the fields within each time slice
or cooling with a few sweeps should finesse this issue. Obviously such a calculation
can also be applied to open vortices and indeed to subsets of vortices, such as the
longest vortex in each field.

%ENDNEW

So we conclude that since linear confinement is not driven by the closed vortices
in all the linearly confining phases it must be driven by the open vortices
which carry the flux of monopoles. This is consistent with the apparent absence
of percolating closed vortex loops in the confining phases.

\begin{table}[htb]
\centering
\begin{tabular}{|cc|cc|cc|} \hline
 $\beta$ &  lattice  &  $\bar{l}_v^{max}$ & $a^2\sigma^{vmax}_{eff}$ & $a^2\sigma_{eff}\sim$ & $r,\tau$ \\ \hline
 1.90  & $14^236$   & 31(1)      & 0.0007  & 0.057   & 14,5  \\
 2.40  & $40^260$   & 400(20)    & 0.0007  & 0.008   & 40,10 \\
 2.60  & $80^2100$  & 2200(100)  & 0.0006  & 0.003   & 80,15 \\ \hline
 2.95  & $80^2100$  & 18300(260) & 0.0048  & 0.00045  & 80,30 \\ \hline
 3.05  & $80^2100$  & 103(2)     & 0.00003 &  --     & --  \\ \hline
\end{tabular}
\caption{Maximum contribution of the longest closed loop, length $l_v^{max}$, to the effective
  string tension compared to actual effective string tensions obtained on `Wilson loops'
  of typical size $r\times \tau$.}
\label{table_lcsigma_Z6}
\end{table}

In the above we focused on just the longest closed loops in each lattice field assuming
that smaller ones will not be important. To test this assumption we show in
Table~\ref{table_lolc_Z6} the average lengths of the longest 3 closed loops as well
as the number of closed loops. The values in the square brackets are not the errors
but the full standard deviations, albeit calculated without regard to the large asymmetry
in some of the length distributions. (For comparison we also show the values for open
vortices in those cases where their number is not effectively zero.) This confirms that
as far as the closed vortices are concerned, restricting our attention to the
potential contribution to the effective string tension of just the very longest closed loop
is a plausible approximation.

\begin{table}[htb]
\centering
\begin{tabular}{|cc|ccc|c|} \hline
\multicolumn{6}{|c|}{3 longest closed and open vortices} \\ \hline
 $\beta$ &  lattice  &  $\bar{l}_v^{max}$ &   $\bar{l}_v^{2nd}$ &   $\bar{l}_v^{3rd}$ & number \\ \hline
 1.90  & $14^236$   & 29[19]      & 10[9]        & 3[5]      & 7[3]     \\
 2.40  & $40^260$   & 491[546]    & 107[167]     & 34[53]    & 135[12]   \\
 2.60  & $80^2100$  & 1770(1750)  & 382[530]     & 116[165]  & 854[30]  \\
 2.95  & $80^2100$  & 18455(5700) & 2263[3694]   & 124[632]  & 722[27]   \\
 3.05  & $80^2100$  & 106[34]     & 68[24]       & 45[22]    & 540[22]   \\ \hline
 1.90  & $14^236$   & 152[45]     & 96[36]       & 62[35]    & 82[17]   \\
 2.40  & $40^260$   & 2620[1020]  & 1540[750]    & 825[610]  & 38[14]   \\  
 2.60  & $80^2100$  & 11430[3590] & 7050[2950]   & 4140[2730]& 45[13]   \\   \hline
\end{tabular}
\caption{Average lengths of the longest 3 closed loops, length (top 5 rows)
  and of the longest 3 open loops (bottom 3 rows). Also the average number
  of closed and open loops.}
\label{table_lolc_Z6}
\end{table}

One may ask how much difference the cooling makes to the above estimates. To do so
we compare the closed loop distribution prior to any cooling
with what one finds after 5 cooling sweeps. In the small volume conformal-like phase,
at $\beta=2.95$ on a $80^2100$ lattice, we find that the average length of the
longest closed loop decreases from $\sim 27000$ before cooling to $\sim 18500$
after cooling (with the second longest loop about 8 times shorter in both cases).
This is a minor change compared to the decrease in the fraction of dual sites
lying on a vortex, from $\sim 21\%$ to $\sim 6.6\%$, and so would make little
difference to the estimates above. In the large volume confining
phase, at $\beta=2.60$ on a $80^2100$ lattice, we find that the average length of the
longest closed loop decreases from $\sim 2800$ before cooling to $\sim 2200$
after cooling. Again this is a minor change, especially as compared to the
decrease we observe in the fraction of dual sites lying on a vortex,
from $\sim 15\%$ to $\sim 3\%$.
%\fixme{?}

  We finish with some comments. \\
$\bullet$ In a large contractible intertwined
vortex loop we can imagine 6 vortex lines coalescing onto one dual link to form an
invisible Dirac string. However such a Dirac string will necessarily have 
(anti)monopoles located where it begins and where it ends. Since a closed vortex loop
has, by definition, no monopoles it cannot contain Dirac strings. This
holds on an `infinite' volume.\\
$\bullet$ This argument breaks down when we consider closed loops that are not contractible
but wind around the same torus. A simple contractible vortex loop can expand
till it overlaps with itself across a periodic boundary whereupon it can separate into
two winding loops with opposite flux. If now 6 (or $N$ in $Z(N)$) of these winding loops
with the same flux coalesce they can form an invisible winding Dirac string, without
any (anti)monopoles present. (At an intermediate stage of this process there may be
a monopole and antimonopole formed but these can then anihilate to leave just
the winding Dirac string.)
Thus the net winding about any 1-torus of winding closed vortex loops need not be zero,
but can be a multiple of $N$. And indeed we observe this when we calculate the net winding
in our calculations. This is particularly relevant at high temperature around the short
Euclidean time torus. Here winding closed vortices will produce an area decay in large
spatial Wilson loops without the help of a monopole plasma.\\
$\bullet$ We normally assume that on a large $L^3$ lattice volume in the usual linearly
confining phase the area law of Wilson loops holds for arbitrarily large Wilson loops,
up to effects due to the periodicity of the volume. In that case we have been driven to conclude
that a necessary condition for linear confinement to be caused, even partly, by closed vortex loops 
is the presence of a percolating closed loop that extends throughout the lattice volume
and that this needs to be so for almost every lattice field. However we are here really discussing
two limits: the lattice large volume limit and the Wilson loop large area limit. One can imagine
that on an $L^3$ volume the area decay of the Wilson loop only holds for loops up to a size
$L_{wmax}\times L_{wmax}$ where as $L\to\infty$ we also have $L_{wmax}\to\infty$, but
one can even have $L_{wmax}/L \to 0$. This maintains the criterion that on an infinite
volume linear confinement extends to infinite separation, but raises the possibility
that in this case a single closed loop that percolates the whole volume may not be
necessary -- some distribution of nearly percolating closed loops may be sufficient.\\
$\bullet$ We have emphasised that the action-entropy balance for vortex loops is different
between closed and open loops. The latter gain through a smaller action because the Dirac
strings cost nothing, but they lose the entropy generated by the $N$ strings localised in
the Dirac string. Although we have not attempted any calculation to confirm this idea,
we speculate that it may be a reason why monopole associated loops dominate the fields
in the confining phase. A further possibility is that in any sufficiently large vortex
loop, such as a percolating loop with sufficient density, somewhere in that loop $N$ lines
are almost certain to coalesce into a Dirac string just by chance. At the ends of the
Dirac string there will be a monopole and an antimonopole so that the loop is in fact
an open vortex loop. It would be very useful to calculate the associated probabilities
in both these case and also to do so taking into account deviations from an exact random walk.

%
%
%
%
%\section{Conclusions}
%\label{section_concl}
\section{Discussion}
\label{section_discuss}

In this paper we studied various properties of $Z(N)$ lattice gauge theories in $2+1$
dimensions. In contrast to many previous calculations, which were performed in the
dual spin models, we worked directly with the local gauge theory using the same techniques
used in studying non-Abelian gauge theories. We calculated the glueball spectrum
and the energy of flux loops winding around the spatial torus in the various phases
of the theory. These include high temperature phases, small volume phases,
the freeze out phase, as well as the usual linearly confining large volume phase
at $T\sim 0$ where we treated as separate phases the regime where the mass gap
decreases exponentially with $\beta$, just like $U(1)$, and the regime where it
is captured by the 2nd order freeze-out transition at $\beta_c$ and decreases
as a power $\propto (\beta_c-\beta)^\gamma$ with $\gamma$ a critical exponent.
Since the minimum non-zero action per plaquette is $O(1/N^2)$ one can readily
argue that $\beta_c \propto N^2$ at large $N$. In fact this is not a bad approximation
even from  $N = 5$, and one obtains an excellent approximation if one uses the actual cosine
that appears in the action. 

A major aim of our calculations was to understand what vacuum fluctuations
drive linear confinement. The vacuum fluctuations can be decomposed into closed
vortex loops carrying the minimum flux of $2\pi/N$ with the proviso that when
$N$ of these converge within a single plaquette they form an invisible Dirac string.
At the end of the Dirac string we have a field that we can identify as a
monopole(-instanton). We gave an explicit construction of fields containing
a monopole or one containing a closed vortex loop, showing that one
can view a monopole as a particular configuration of closed loops.
By examining the distribution of monopoles and elementary
closed vortices in each of the phases, some linearly confining and some not, we
attempt to identify which kind of vacuum fluctuation drives linear confinement.

We began by showing that for typical couplings the large volume physics of the $Z(N)$ theories
rapidly approaches that of the $U(1)$ theory, even for small values of $N$ such as $Z(6)$.
We showed that the $Z(6)$ theory in a large volume
is linearly confining, for $\beta < \beta_c$, and that the glueball spectrum
consists of one stable particle, the $J^{PC}=0^{--}$ mass gap, with other states composed of 
multiparticle scattering states (up to lattice spacing corrections) just like $U(1)$.
In particular the mass ratio $M_{0^{++}}/M_{0^{--}} \sim 2$  remains unchanged
as $\beta$ approaches the second order `freeze-out' phase transition at
$\beta_c\propto N^2$, indicating that the physics does not change when the mass gap
transits from decaying exponentially in $\beta$ to decaying as a power of $(\beta_c-\beta)$.
Indeed we found that the ratio $M_{0^{--}}/\surd\sigma$ plotted as a function of $M_{0^{--}}$
is essentially identical for $Z(6)$ and $U(1)$, even  in the range where the $U(1)$
ratio is exponential in $\beta$ while the $Z(6)$ ratio decreases as a power of
$\beta_c-\beta$. That is to say, to a very good approximation one can go from
the $U(1)$ theory to the $Z(6)$ theory by a simple mapping of the lattice coupling $\beta$.
We also find that the monopole density shows a qualitatively similar behaviour.

As $\beta$ approaches $\beta_c$ on a large but fixed $L^2L_t$ lattice we have $aM_{0^{--}}\to 0$
and so at some point the lattice ceases to be large in physical units,
i.e. $L {\not\gg} 1/aM_{0^{--}}$ where $M_{0^{--}}$ is the mass gap in the large volume limit.
We find that we then cross over to a small volume regime in which the neutral KK masses are set by the box size. At the same time
the mass ratio reverses from $M_{0^{++}}/M_{0^{--}} \simeq 2$ to $M_{0^{--}}/M_{0^{++}} \sim 2$,
providing a good order parameter for the change of phase. In addition the masses become
independent of $\beta$, and are typically orders of magnitude larger than the
(extrapolated) large volume masses. However they vary as $aM \propto 1/L$ as one
would expect in a conformal theory. The winding energy per unit length also falls as $1/L$,
since the winding energy itself is approximately constant, as expected from Eq.~(\mbox{\ref{eqn_small_area_flux_energy}}).
The monopole density drops vertiginously as we enter this small volume phase,
e.g. in $Z(6)$ at $\beta=2.90$ on an $80^2100$ lattice only about 1 lattice field
out of every 300 contains a monopole-antimonopole pair after 5 cooling sweeps,
in contrast to $U(1)$ at the same $\beta$ and the same lattice size where we find
on every lattice field about 9 monopole-antimonopole pairs after 5 cooling sweeps,
and even in $Z(7)$ an average of about 4.4 pairs. So there are essentially no
well separated $M\bar{M}$ pairs in the small volume phase, and this also
provides a useful order parameter to distinguish the large and small volume phases.

In addition to the above small and large volume phases there is a high temperature phase
with $aT=1/L_t > T_c$ on $L^2L_t$ lattices with $L\gg L_t$.
The transition to this phase is gradual on our lattice sizes,
which is not surprising if, as expected, the transition is infinite order like the $D=2$
vortex condensation transition. We found this high $T$ phase to have some similarities
to the small volume phase and also to the high $T$ phase in non-Abelian gauge theories.
For example the reversal of the $M_{0^{++}}/M_{0^{--}}$ mass ratio and a strong
suppression in the monopole density are similar to the small volume phase.
(Here we define the transfer matrix on the $L\times L_t$ slice so technically
these are really screening masses.) We find that for $T>T_c$ these masses
behave roughly as $aM \propto 1/L$ at fixed $L_t=1/aT$.
In addition if we take a flux loop around the short $L_t$ direction and take
the correlator along one of the two spatial directions, the resulting effective
energy depends on the transverse size as $\propto 1/L$. All this is similar
to the conformal-like behaviour of the small volume phase. If instead we calculate
the energy of a flux loop around a spatial torus of length $L$, treating the
$L_t$ torus as the transverse spatial direction and taking correlators in the
remaining direction, we find an approximate linear increase of the energy,
$aE(L)\propto L$. And if we vary $L_t$, while maintaining $T>T_c$, then we find
$aE(L;L_t)\propto 1/L_t \propto T$. This is precisely the phenomenon of
`spatial' confinement that one finds in $D=2+1$ $SU(N)$ gauge theories in the
high $T$ deconfined phase. (And is, of course, unlike the small volume phase.)

The effective field theory in Section~\ref{sec:EFT} provides predictions for the
spectrum when one periodic spatial dimension becomes small, corresponding to high $T$,
and also when both spatial dimensions become small, corresponding to small $V$.
This is essentially counting the Kaluze-Klein modes. Our calculations of the
`glueball' energies both at zero and non-zero momenta are in very good
agreement with these predicted energies. In addition this analysis predicts
a further higher $T$ phase where the centre symmetry is spontaneously broken
and this has been confirmed by our consequent numerical calculations. At still smaller
spatial volumes, the spectrum also shows the expected crossover to the XY regime.
Unlike our $Z(N)$ lattice gauge theory calculations, the starting
point for the effective field theory analysis is the dual $Z(N)$ spin model,
encoded in the simplest continuous scalar field theory with the appropriate
symmetries. The overall closeness of the predictions to our numerical results
is remarkable given the potential for lattice spacing corrections and emphasises
the fact that the discreteness of the fields plays a marginal role even when
that discreteness is as large as in $Z(6)$.

In $SU(N)$ gauge theories deconfinement is associated with the spontaneous
breaking of the center symmetry under which each Polyakov loop (thermal line) $l_p$
is multiplied by a factor $z_i\in Z_N$. When the symmetry is broken
$\langle l_p \rangle \not= z_i \langle l_p \rangle$ which implies that
$\langle l_p \rangle \not= 0$ which then implies that the flux loop has a non-zero
overlap with the vacuum, i.e. we do not have confinement. The different
vacua in the $T>T_c$ phase are labelled by $z_i\in Z_N; i=1,...,N$ and in a sequence of
field configurations generated at high $T$ one will have tunnelling between
the phases. A tunnelling involves intermediate fields containing 2 domain walls
separating two phases on the periodic lattice, with each domain wall wrapped
around one of the tori. So the  frequency of tunnelling between phases will
depend on the action of such a wall. In $SU(N)$ we have a wall of finite thickness,
even on a single lattice field, but in the $Z(N)$ gauge theory where the center
is the whole group, a single vortex wrapped around a torus acts as such a wall.
We saw that for $\beta > \beta_c$, i.e. in the freeze-out phase, we have center
symmetry breaking with no tunnelling visible in sequences of $O(10^6)$ lattice
fields. But for $\beta \sim \beta_c$ we saw very rare but very clear tunnelling
events. However in the small volume phase below $\beta_c$ it was not clear whether
the fluctuations we were seeing were very frequent tunnelling events or just usual
fluctuations slowed down by critical slowing down, although the finite volume
study pointed very much to the latter. Also in the high $T$ phase our calculations
on  $6.L^2$ lattices at $\beta=2.60$ were ambiguous, but our calculations on $80^24$
lattices over a wide range of $\beta$ were clear that the spontaneous breaking of the
centre symmetry only occurred in the phase at even higher $T$, just as predicted
by the theoretical analysis.

As far as linear confinement is concerned we found that on a large volume
(in physical units) the theory is linearly confining at $\beta<\beta_c$
in both the lower range of $\beta$
where the mass gap has a $U(1)$-like exponential variation with $\beta$
and in the range where it approaches $\beta_c$ and has a power-like dependence.
For $\beta>\beta_c$ it is deconfining. It is also not linearly confining in
the small volume phases or the high $T$ phases, although in the latter case
we have `spatial' linear confinement. While in $U(1)$ it is monopoles that drive
linear confinement, in the $Z(N)$ theory the vacuum also possesses closed
vortex loops that disorder Wilson loops with which they are entwined. It is
easy to see that an appropriate distribution of large closed vortex loops that
follow an approximate random walk can
induce an area law decay of large Wilson loops. In fact one can readily provide
a simple argument that in order to obtain an area law decay of Wilson loops of
arbitrarily large area from closed vortex loops, a necessary condition is that 
the vacuum contains a percolating closed vortex loop with the fraction of lattice
fields for which this is not the case becoming vanishingly small in the
large volume limit. To obtain some quantitative insight into
the relative importance to confinement of monopoles and closed vortex loops
we performed in the $Z(6)$ theory calculations of
the distribution of both the open vortex lines that end on (anti)monopoles
and also of the closed vortex loops. We showed that in the large
volume confining phase the longer vortices are completely dominated by
the open vortices, which end on monopoles, while long closed vortices are
far too rare to sufficiently disorder large Wilson loops.
Indeed, as emphasised in Section~\ref{appendix_D}, the only kind of
closed vortex loop that may possibly produce linear confinement is one
that percolates throughout the lattice volume. If one ignores this one
can calculate an upper bound to the contribution that the observed closed
vortex loops can make to linear confinement and one finds this to be
negligible, as shown in  Section~\ref{appendix_D}. By contrast, in
the various deconfined phases there are effectively no monopoles present,
even though in the small volume phase very long closed vortex loops are present.
(It may be that in this phase the fact that the `random walks' of the closed
vortices contain intrinsic biases may be sufficiently important as to
nullify the naive argument for confinement.)
Indeed we saw that these closed vortex loops in the non-confining small volume phase
at $\beta=2.95$ are much more numerous and longer than the closed loops in the
confined phase on the same size $80^2100$ lattice at $\beta=2.60$, confirming
that the closed vortex loops one observes in the confining phase do not
contribute to linear confinement.
We conclude that in these $Z(N)$ theories the evidence that linear confinement
is entirely driven by monopoles and not by closed vortices is compelling.

This exploratory study of the dynamics of linear confinement in $Z(N)$
lattice gauge theories leaves open a number of questions. We emphasised that
monopoles and their associated open vortices are equivalent to special
configurations of closed vortex loops. For example in $Z(6)$ if one has
6 closed vortices where for some distance all 6 pass through the same plaquettes,
then over that distance they form an invisible Dirac string which begins and
ends on a monopole-antimonopole pair. Such a configuration will have a
different weighting than 6 closed vortices that do not form such a Dirac string.
By not forming a Dirac string there is an extra suppression due to the non-zero action
of the now separated vortices. On the other hand there is an enhancement due to the
entropy factor for each of the 6 separated strings which is reduced when for part of
their length the vortices are constrained to be together in a Dirac string.
However the Dirac string can take an arbitrary path on the lattice at no
cost. This could explain why the monopoles disappear on small volumes?
It may be that on purely probabilistic grounds a very large percolating
cluster almost always contains sections that are Dirac strings and hence
(anti)monopole pairs.
It should be possible to perform analytic calculations that go beyond
the `toy' entropy factors we have used earlier in this paper, to see if
this heuristic explanation is correct. Of course a realistic calculation
would need to take into account the complications of a relatively dense
and hence interacting gas of closed vortices, but even a plausible
approximate calculation would be valuable in elucidating why the desired
percolating vortex clusters necessarily include monopoles. 

A comment related to the above is that in order for a closed vortex to
intersect a $R\times R$ Wilson loop at a random point in the minimal surface
without being automatically cancelled by a return intersection,
the vortex length should be $\gg O(R)$. Indeed for a vortex
that is a random walk one would require its length to be $>O(R^2)$. In contrast
an open vortex can disorder the Wilson loop in a similar way even if its length
is $\ll R$. This makes monopoles a more effective means of disordering large
Wilson loops than closed vortices. Of course the monopoles and their associated
open vortex lines can also be decomposed into connected clusters. Just as for a
connected closed vortex cluster, the contribution of any finite such cluster
to disordering a much larger Wilson loop can only lead to a perimeter piece
and not to the area piece that gives us asymptotic linear confinement.
This means that our screened monopole plasma must effectively also
incorporate a cluster, parts of which are concealed in Dirac strings,
that percolates throughout the
lattice. It should be possible to show this both analytically and numerically.
 
In addition a number of analytic calculations, such as improvements on the various
heuristic arguments, would be desirable, and there is obviously much that remains to
be done numerically.  For example 
in the small volume phase the conformal-like behaviour must be driven by the
ensemble of closed vortices since these are the only vacuum fluctuations present.
It would be useful to study these vortices with enough statistical precision
that one could determine what aspect of their distribution was relevant
to this physics and how they produce an effective string tension that decreases as the
inverse of the lattice size. It would also be very interesting to investigate the dynamics
of the vacuum for $Z(N<5)$ lattice gauge theories. For $Z(N>4)$ we have seen that the
physics, in particular  the $0^{--}$ mass gap, is so close to that of $U(1)$
that it was plausible for us to couch our discussion in terms of a screened
charged plasma where the $0^{--}$ mass gap arises from the screening length.
It would be useful to demonstrate to what extent a partial sum over the
vortex $Z(N)$ fields may reproduce the well-known properties of smooth
$U(1)$ fields.

\section*{Acknowledgements}

SD and MT acknowledge support by the Simons Collaboration on Confinement and QCD Strings.
We are indebted to the participants of Simons collaboration meetings for useful discussions. Especially, we thank Jack Donahue, Theo Jacobson, Mithat \"Unsal, Yifan Wang for helpful discussions. 
S.D.'s work was supported in part by Simons Foundation grant 994296 and NSF Award 2610067.
AA has been financially supported by the
European Union's Horizon 2020 research and innovation programme ``Tips in SCQFT'' under
the Marie Sklodowska-Curie grant agreement No. 791122 as well as by the EuroCC2 project
funded by the Deputy Ministry of Research, Innovation and Digital Policy and the
Cyprus Research and Innovation Foundation and the European High-Performance
Computing Joint Undertaking (JU) under grant agreement No 101101903. C.L. is supported by the U.S. Department of Energy, Office of Science, Office of High Energy Physics of U.S. Department of Energy under grant Contract Number DE-SC0011687, as well as Gordon \& Betty Moore Foundation Postdoctoral Fellowship.
Numerical simulations have been carried out on the HYDRA Cluster at Oxford Theoretical Physics, as well as the Greene HPC Cluster at New York University.

AI tools from OpenAI and Anthropic were used to assist with editing and proofreading the manuscript, writing code for selected fits and numerical checks, and preparing figures comparing effective theory predictions with lattice data. The authors take responsibility for the analysis and the manuscript.

S.D. thanks OpenAI and Anthropic for providing access to their tools through their programs for academic researchers.

\clearpage
\appendix

\section{Smearing and blocking: $Z(N)$ versus $U(1)$}
\label{appendix_A}

\begin{figure}[htb]
\begin	{center}
\leavevmode
\input	{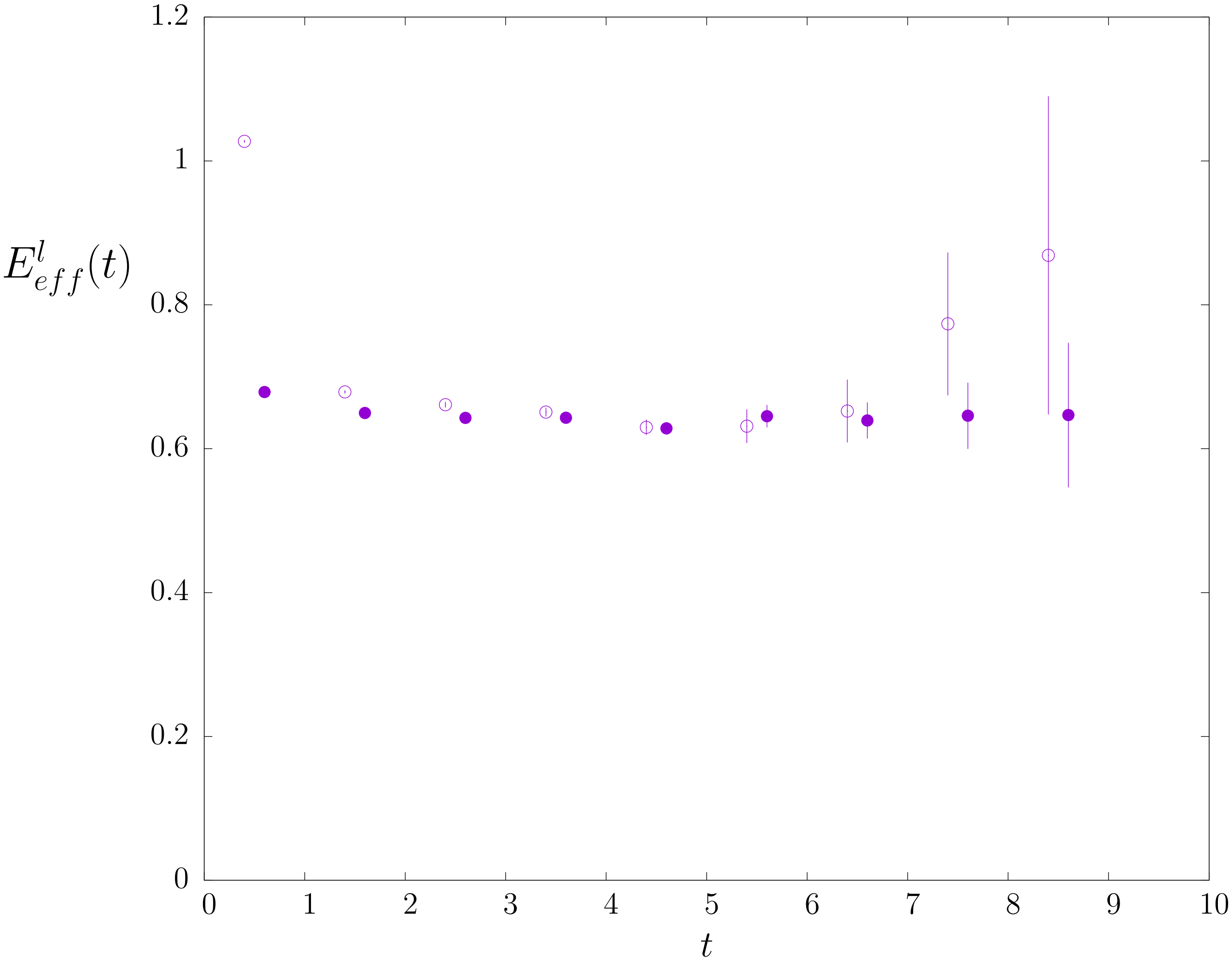}
\end	{center}
\caption{$Z(6)$ at $\beta=2.15$ on $28^248$ lattices. Effective energy $E^l_{eff}(t)$
   versus time $t$, in lattice units, of the winding flux tube ground state.
   Using blocked links  that are $Z(6)$, $\circ$, versus blocked links that are $U(1)$, $\bullet$.
   Points shifted for clarity.}
\label{fig_corlgs_Z6l28b2.15}
\end{figure}

\begin{figure}[htb]
\begin	{center}
\leavevmode
\input	{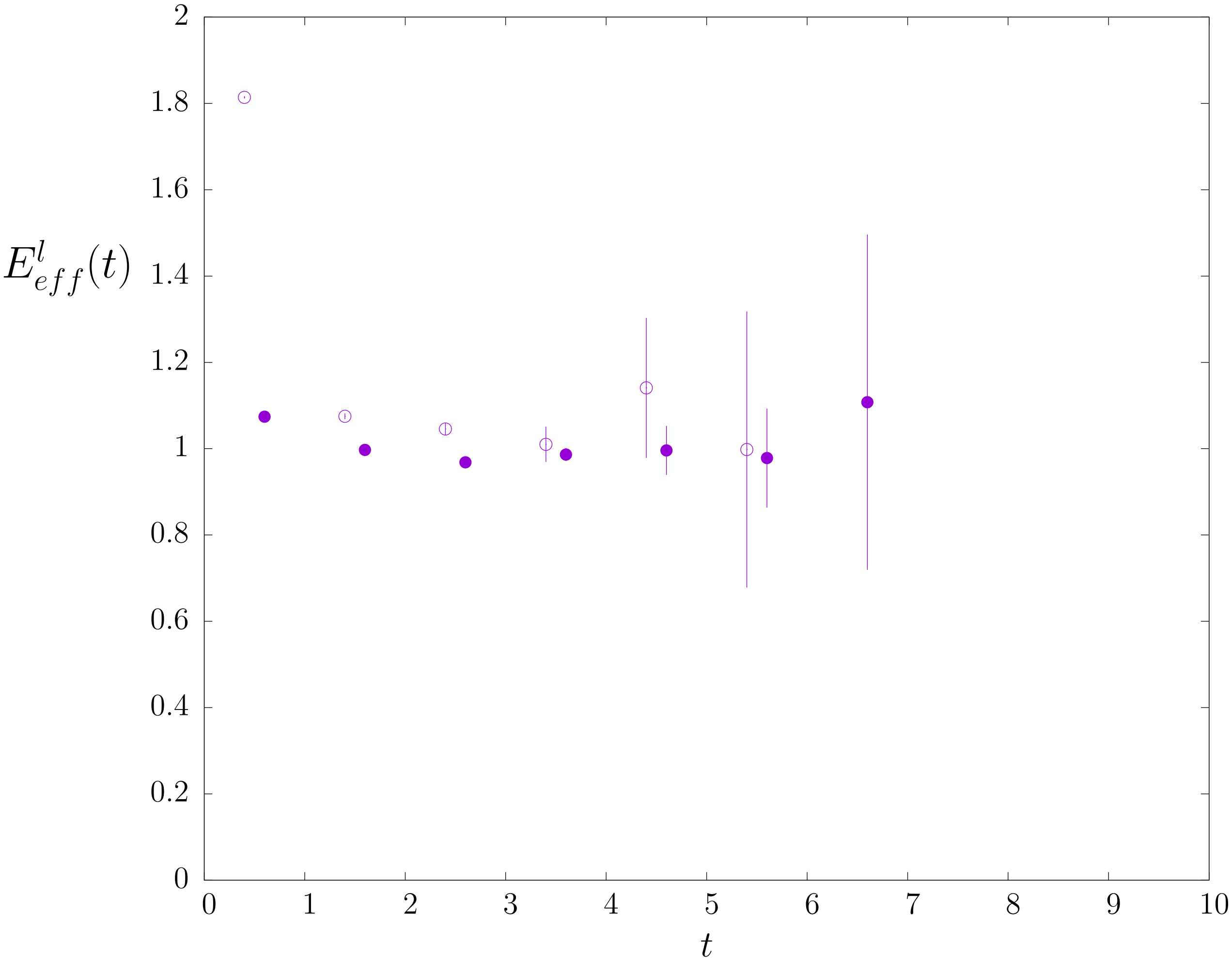}
\end	{center}
\caption{As in Fig.~\ref{fig_corlgs_Z6l28b2.15} but for the first excited state
  of the  winding flux tube. Points shifted for clarity.}
\label{fig_corlex_Z6l28b2.15}
\end{figure}

\begin{figure}[htb]
\begin	{center}
\leavevmode
\input	{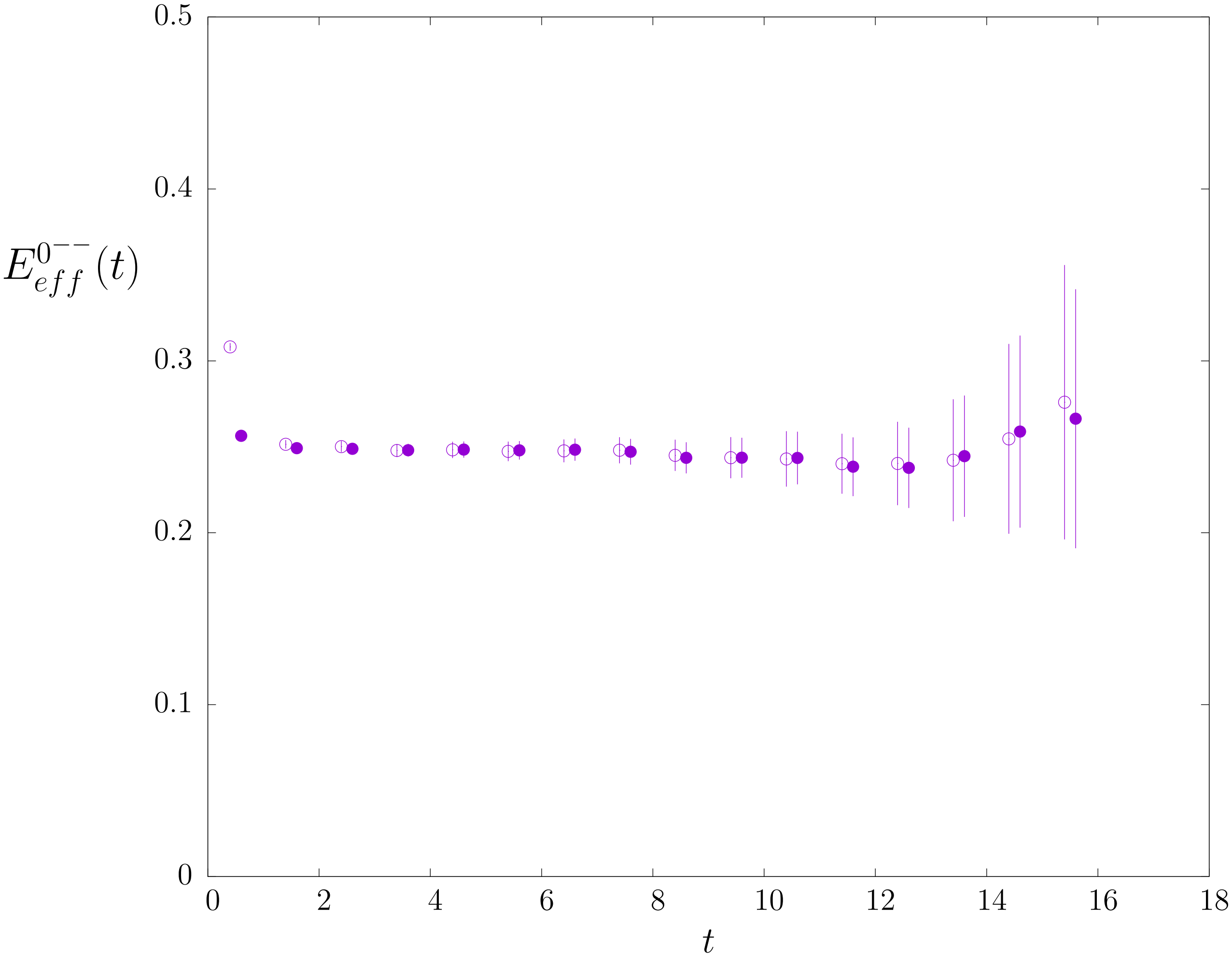}
\end	{center}
\caption{As in Fig.~\ref{fig_corlgs_Z6l28b2.15} but for the effective mass of the
    $0^{--}$ glueball ground state. Points shifted for clarity.}
\label{fig_cor0mmgs_Z6l28b2.15}
\end{figure}

\begin{figure}[htb]
\begin	{center}
\leavevmode
\input	{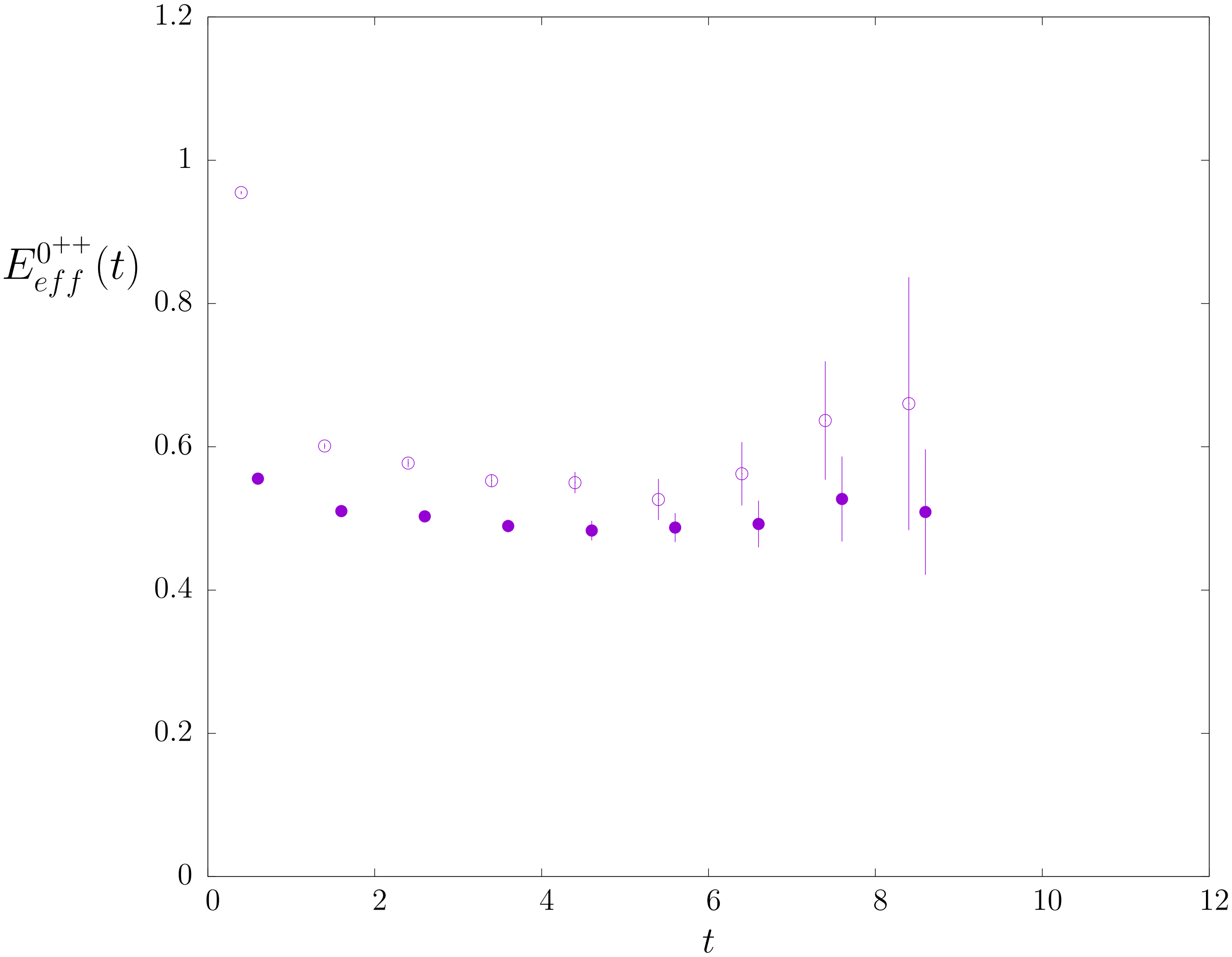}
\end	{center}
\caption{As in Fig.~\ref{fig_cor0mmgs_Z6l28b2.15} but for the effective energy of the
    $0^{++}$ glueball ground state. Points shifted for clarity.}
\label{fig_cor0ppgs_Z6l28b2.15}
\end{figure}

When we sum several paths between two lattice sites on our $Z(N)$ lattice field in order
to obtain a smeared or blocked link field between those sites, we obtain after normalisation
a complex number which has a phase in $U(1)$ rather than in $Z(N)$. We can
either project back to the nearest $Z_N$ phase,
in analogy to what one does for $SU(N)$ where we project the sum of paths, which is in $GL(N,C)$,
back to the `nearest' $SU(N)$ matrix, or we can keep the blocked fields in $U(1)$. Since the $U(1)$
blocked field is a functional of the lattice $Z_N$ fields (and maintains gauge invariance) it is a perfectly
acceptable choice for constructing glueball or flux tube operators.
The heuristic reason for doing so is that $U(1)$ fields have more `resolution'
than $Z_N$ fields and this might help to better filter out excited states from our
variationally obtained correlators, making it easier to identify effective mass plateaux in
those correlators. So the question is: which choice leads to better overlaps
onto the states of interest? We have performed comparisons for the important states
at typical values of $\beta$ and we find that  using $U(1)$ blocked fields
leads to a significant improvement. As examples we show in
Figs.~\ref{fig_corlgs_Z6l28b2.15}-\ref{fig_cor0ppgs_Z6l28b2.15} effective $0^{--}$ masses
and effective torelon energies obtained on $28^248$ lattices at $\beta=2.15$.
As a result in many, but not all, of our calculations we have used $U(1)$ blocked fields
in the construction of our operators.

\section{Finite volume corrections}
\label{appendix_B}

The aim of many of our calculations is to calculate the particle masses and the energies
of winding flux loops in the limit of infinite volume (transverse to the
loop direction in the latter case). In practice this means using large
enough volumes that any remaining corrections are within the statistical
errors of our calculations. Here we describe some of the checks we have made
to achieve this.

In contrast to non-Abelian theories the two important physical quantities,
the mass gap and string tension, evolve separately as $\beta$ increases,
and so the finite volume corrections may also evolve with $\beta$. Our $U(1)$
and $Z(N>5)$ calculations are largely confined to $\beta\in [1.6,3.0]$ and 
in $U(1)$, for example, at $\beta=2.8$ one has $aM_{0^{--}}/\surd\sigma \sim 0.75$
while at $\beta=1.7$ one has $aM_{0^{--}}/\surd\sigma \sim 2.5$.
We have therefore chosen to perform the finite volume checks at
$\beta=2.2$, i.e. at roughly the mid-point of our range of $\beta$, where 
$aM_{0^{--}}/\surd\sigma \sim 1.6$. We assume that this roughly characterises
the finite volume corrections throughout our range of $\beta$. We shall
also assume that these calculations, which are largely in $U(1)$, provide
a rough approximation to the finite
volume corrections in our $Z(N)$ calculations. This is plausible for
$N$ large, and we supplement it with some explicit calculations for
$Z(5)$ and for $Z(6)$, the latter being the focus of our most extensive
calculations.

When calculating the energy of a winding flux tube of length $l$ on a
$l\times l_\perp\times l_t$ lattice we need to ensure that $l_\perp$ is
large enough that we are effectively in the $l_\perp = \infty$ limit
within the typical statistical errors of our calculation. Earlier
calculations, mainly in non-Abelian gauge theories, have shown that
while choosing $l_\perp = l$ is adequate for larger $l\surd\sigma$
one needs to increase $l_\perp$ when $l\surd\sigma$ becomes small. Here we
perform a detailed check in the $U(1)$ theory at $\beta=2.2$ for
$l\in [10,48]$ corresponding to $l\surd\sigma \in [1.6,8.0]$.
The results are listed in Table~\ref{table_Vperp_U1}. (We
also list the value of the mass gap, $am_{0^{--}}$ and
the mass of the lightest $0^{++}$ state which
we expect to be a scattering state of two $0^{--}$ particles in the large
volume weak-coupling limit.) We infer from Table~\ref{table_Vperp_U1} the
following. For $l\surd\sigma \sim 1.6$
($l=10$ here), the finite volume corrections on the flux loop energy and the mass
gap are invisible at the $<1\%$ level for $l_\perp=36=3.6l$. For
$l\surd\sigma \sim 2.6$ ($l=16$ here) this is so for the flux loop energy for
$l_\perp=24=1.5l$ (and for the mass gap for $l_\perp=16=l$).
For larger $l\surd\sigma$ we see that $l_\perp=l$ suffices. This provides some
justification for the transverse lattice sizes we have chosen to use in this paper.

Having estimated the minimum transverse lattice sizes, $l_{perp}$, that we need
to use in order to calculate the flux tube energy, $aE(l)$, at various values
of $l$, we calculate these energies at $\beta=2.2$ (see Table~\ref{table_El_U1})
and use eqn(\ref{eqn_NG})
to estimate the asymptotic $l\to\infty$ value of the string tension, $a^2\sigma$,
which we label here as $a^2\sigma(l)$. We plot in Fig.~\ref{fig_k1fit_U1b2.2}
the resulting values of $a^2\sigma(l)$ against $l\surd\sigma$, where $l\in[6,48]$
in lattice units and $a^2\sigma$ is our best estimate
of the asymptotic string tension as obtained at large $l$. We see that
$a^2\sigma(l)\simeq a^2\sigma$ within the statistical errors, i.e. within $\sim 1\%$,
for $l\surd\sigma \gtrsim 2.0$. That is to say we infer that eqn(\ref{eqn_NG})
embodies the finite $l$ corrections to $E(l)$ down to $l\surd\sigma \simeq 2.0$,
and with more than sufficient accuracy for our purposes, given our statistical errors.
For comparison we also show in Fig.~\ref{fig_k1fit_U1b2.2} the values of
$a^2\sigma(l)$ that one obtains by simply equating it to the energy per unit length
using $E(l)=\sigma(l)l$. This shows that the corrections become very large as we
approach  $l\surd\sigma \simeq 2.0$, so that the success of eqn(\ref{eqn_NG}) in
encoding those corrections is significant.

It is interesting to ask how many of the
universal terms that are encoded in  eqn(\ref{eqn_NG}) are important to this
result. One can begin with the first correction term that one obtains in expanding
eqn(\ref{eqn_NG}), which is just the well known Luscher correction
\cite{A11aa}, i.e. $E(l)=\sigma l - \pi/6l$. Calculating $a^2\sigma(l)$ using
this expression we obtain the open points in Fig.~\ref{fig_k1fit_U1b2.2}.
We see that the results are essentially identical within errors with those using
eqn(\ref{eqn_NG}) over the range of $l\surd\sigma$ where the latter is successful.
This tells us that our data will not be able to constrain any higher order corrections
even if we can constrain the fitted value of the Luscher term. The Luscher correction
provides a good fit to lengths $l\in [14,48]$ and if we fit $E(l)=\sigma l - c\pi/6l$
to the data over the same range of $l$ we obtain $c\simeq 1.05(+0.15,-0.10)$.
We note that the smallest values of $l$ are influenced by the finite volume
transition that is simply a relabelling of the finite temperature transition
with a critical length $l_c=1/T_c$ and which is very smooth. Clearly the
universal correction terms will no longer be relevant in this region.

Since $Z(N)$ is a subgroup of $U(1)$ it is reasonable to carry over the above
conclusions to our $Z(N)$ string tension calculations, at least when $N$ is not very
small. As a check we have carried out a similar but much smaller calculation in $Z(6)$.
The results are displayed in  Fig.~\ref{fig_k1fit_Z6b2.2} and are similar to those
in $U(1)$ albeit with less precision and over a smaller range of lengths.

We typically extract particle masses on symmetric $l^2l_t$ lattices, so that
the boundary does not break the $\pi/2$ rotational symmetry. Here we need to
check that our spatial $l^2$ volume is large enough that finite volume
corrections on the glueball masses are within our typical statistical errors. In
Tables~\ref{table_V_U1},~\ref{table_V_Z6} we show how the  $0^{++}$  and $0^{--}$
masses vary with volume size at $\beta=2.2$ in $U(1)$ and $Z(6)$ respectively.
We see that in both cases the finite volume corrections to the  $0^{--}$
ground state are invisible, at the
$\sim 1\%$ level of the statistical errors, for $l\surd\sigma \gtrsim 2.7$ or
$lM_{0^{--}} \gtrsim 4.0$, although the latter criterion is ambiguous given the
increase in mass with decreasing volume.
We have also performed a similar calculation
in $Z(5)$ at $\beta=2.0$ where $aM_{0^{--}}\sim 0.165$ with a very similar conclusion.
These results inform our choice of volumes in this paper.

We also note that the finite volume effects on the $0^{++}$ ground state are much
larger, which we expect since this is presumably a composite of two $0^{--}$
particles.
%\fixme{I also remember that when we approach the critical point,
%the finite volume effects also grow larger and the $0^{++}$ becomes heavier
%than twice of $0^{--}$}
The fact that the $M_{0^{++}}/M_{0^{--}}$ mass ratio decreases with
decreasing volume suggests that the interaction between the two $0^{--}$ particles
is attractive. Indeed the spectrum of this two-particle state as a function of
volume can in principle tell us about the scattering amplitude of two $0^{--}$
particles and of any resonances or bound states in that channel. This would be
interesting but lies beyond the scope of the present paper.

\begin{table}[htb]
\centering
\begin{tabular}{|c|cccc|} \hline
\multicolumn{5}{|c|}{$U(1)$ at $\beta=2.2$ on $l\times l_\perp\times l_t$ lattices} \\ \hline
$l$ & $l_\perp$ & $aE(l)$ & $aM_{0^{--}}$ &  $aM_{0^{++}}$  \\ \hline
 10 & 10  & 0.3184(9)   & 0.397(4)  &  0.430(4)  \\
    & 16  & 0.2467(9)   & 0.293(3)  &  0.367(3)  \\
    & 24  & 0.2250(10)  & 0.258(3)  &  0.376(4)  \\
    & 36  & 0.2202(16)  & 0.253(2)  &  0.404(4)  \\
    & 48  & 0.2200(17)  & 0.251(2)  &  0.412(6)  \\
    & 60  & 0.2192(16)  & 0.251(2)  &  0.422(3)  \\ \hline
 16 & 10  & 0.537(3)  & 0.293(3)  & 0.367(3)   \\
    & 16  & 0.433(5)  & 0.269(2)  & 0.421(2)   \\
    & 20  & 0.418(3)  & 0.265(3)  & 0.457(4)  \\
    & 24  & 0.403(3)  & 0.262(3)  & 0.472(4)   \\
    & 36  & 0.400(4)  & 0.266(2)  & 0.495(10)   \\
    & 48  & 0.404(3)  & 0.268(2)  & 0.495(17)   \\ \hline
 20 & 16  & 0.562(3)  & 0.265(3)  & 0.457(4)  \\
    & 20  & 0.536(3)  & 0.269(2)  & 0.484(4)  \\
    & 24  & 0.530(3)  & 0.269(2)  & 0.506(7)  \\
    & 36  & 0.524(3)  & 0.267(3)  & 0.528(6)  \\
    & 48  & 0.523(2)  & 0.268(3)  & 0.521(9)  \\  \hline
 24 & 10  & 0.823(4)  & 0.258(3)  & 0.376(4)   \\
    & 16  & 0.685(2)  & 0.262(3)  & 0.472(4)   \\
    & 20  & 0.656(3)  & 0.269(2)  & 0.506(7)  \\
    & 24  & 0.635(7)  & 0.264(2)  & 0.495(5)   \\
    & 36  & 0.638(3)  & 0.267(2)  & 0.527(10)   \\
    & 48  & 0.639(2)  & 0.267(2)  & 0.519(15)   \\ \hline
 36 & 10  & 1.245(12) & 0.253(2)  & 0.404(4)   \\
    & 16  & 1.043(11) & 0.266(2)  & 0.495(10)   \\
    & 20  & 1.012(3)  & 0.267(3)  & 0.528(6)  \\
    & 24  & 0.986(5)  & 0.267(2)  & 0.527(10)   \\
    & 36  & 0.977(4)  & 0.268(2)  & 0.551(8)   \\ \hline
 48 & 10  & 1.668(32)  & 0.251(2)  & 0.412(6)   \\
    & 16  & 1.399(14)  & 0.268(2)  & 0.495(17)   \\
    & 20  & 1.348(15)  & 0.268(3)  & 0.521(9)  \\
    & 24  & 1.324(10)  & 0.267(2)  & 0.519(15)   \\
    & 48  & 1.319(10)  & 0.269(2)  & 0.534(3)   \\ \hline
\end{tabular}
\caption{Energy $aE(l)$ of a winding flux loop of length $l$ on
  $l\times l_\perp\times l_t$ lattices in $U(1)$ at $\beta=2.2$.
  Also the masses of the lightest ${0^{--}}$ and ${0^{++}}$ states.}
\label{table_Vperp_U1}
\end{table}

\begin{table}[htb]
\centering
\begin{tabular}{|c|cc|c|cc|} \hline
\multicolumn{6}{|c|}{$E(l)$ in $U(1)$ at $\beta=2.2$ on $l\times l_\perp\times l_t$ lattices } \\ \hline
$l$ & $l_\perp$ & $aE(l)$ & $l$ & $l_\perp$ & $aE(l)$ \\ \hline
 6   & 90  & 0.0834(11) & 16  & 48 & 0.4046(18)     \\
 7   & 80  & 0.1167(11) & 16  & 36 & 0.4041(15)     \\
 7   & 70  & 0.1178(14) & 20  & 48 & 0.5230(17)     \\
 8   & 70  & 0.1533(12) & 20  & 36 & 0.5238(23)     \\
 8   & 60  & 0.1519(20) & 24  & 48 & 0.6374(24)     \\
 9   & 60  & 0.1874(11) & 24  & 36 & 0.6386(16)     \\
 9   & 48  & 0.1846(23) & 36  & 36 & 0.9732(82)     \\
10   & 60  & 0.2192(16) & 48  & 48 & 1.319(10)     \\
10   & 48  & 0.2204(14) & 72  & 72 & 2.061(76)     \\
12   & 48  & 0.2812(21) &   &  &      \\
14   & 48  & 0.3448(20) &   &  &      \\  \hline
\end{tabular}
\caption{Energy $aE(l)$ of a winding flux loop of length $l$ on
  $l\times l_\perp\times l_t$ lattices in $U(1)$ at $\beta=2.2$.}
\label{table_El_U1}
\end{table}

\begin{table}[htb]
\centering
\begin{tabular}{|c|ccc|} \hline
\multicolumn{4}{|c|}{$U(1)$ at $\beta=2.2$ on $l^2l_t$ lattices} \\ \hline
$l$ & $aM_{0^{--}}$ &  $aM_{0^{++}}$ & $aE(l)$ \\ \hline
 8   & 0.551(11)  & 0.562(8)  &  0.299(1)  \\
 10  & 0.397(4)  & 0.430(4)  &  0.318(2)  \\
 12  & 0.300(5)  & 0.364(7)  &  0.351(2)  \\
 14  & 0.281(3)  & 0.388(3)  &  0.390(2)  \\
 16  & 0.269(2)  & 0.421(2)  &  0.433(5)  \\
 24  & 0.264(2)  & 0.495(5)  &  0.635(7)  \\
 36  & 0.268(2)  & 0.551(8)  &  0.974(4)  \\
 48  & 0.269(2)  & 0.534(3)  &  1.319(10)  \\ \hline
\end{tabular}
\caption{Masses of the lightest ${0^{--}}$ and ${0^{++}}$ states
  on $l^2l_t$ lattices in $U(1)$ at $\beta=2.2$.
  Also the ground state energy $aE(l)$ of a winding flux loop of length $l$.}
\label{table_V_U1}
\end{table}

\begin{table}[htb]
\centering
\begin{tabular}{|c|ccc|c|c|} \hline
\multicolumn{6}{|c|}{$Z(6)$ at $\beta=2.2$} \\ \hline
 & \multicolumn{3}{|c|}{$l^2l_t$ lattices} & \multicolumn{2}{|c|}{$ll_{\perp}l_t$ lattices} \\ \hline
$l$ & $aM_{0^{--}}$ &  $aM_{0^{++}}$ & $aE(l)$  & $l_{\perp}$  & $aE(l)$ \\ \hline
  8   & 0.654(12)   & 0.665(11)   & 0.250(2) &   &  \\
 10   & 0.421(11)   & 0.430(11)   & 0.258(2) &   &      \\
 12   & 0.319(7)    & 0.341(8)    & 0.273(2) &   &      \\
 14   & 0.249(6)    & 0.296(6)    & 0.291(2) &   &      \\
 16   & 0.229(4)    & 0.309(3)    & 0.318(2) & 56  & 0.268(3)     \\
 18   & 0.222(3)    & 0.325(3)    & 0.351(2) & 48  & 0.314(5)     \\
 20   & 0.214(3)    & 0.351(5)    & 0.380(3) & 40  & 0.347(8)     \\
 22   & 0.214(3)    & 0.359(16)   & 0.418(3) & 40  & 0.401(6)     \\
 24   & 0.218(3)    & 0.411(5)    & 0.457(3) & 36  & 0.461(6)     \\
 28   & 0.216(3)    & 0.395(31)   & 0.527(3) &   &      \\
 36   & 0.218(3)    & 0.456(7)    & 0.681(4) &   &      \\
 40   & 0.214(3)    & 0.472(11)   & 0.767(7) &   &      \\
 48   & 0.217(3)    & 0.447(14)   & 0.919(5) &   &      \\ \hline
\end{tabular}
\caption{Masses of the lightest ${0^{--}}$ and ${0^{++}}$ states
  on $l^2l_t$ lattices in $Z(6)$ at $\beta=2.2$.
  Also the ground state energy $aE(l)$ of a winding flux loop of length $l$
  on both $l^2\times l_t$ and $l\times l_{\perp}\times l_t$ lattices.}
\label{table_V_Z6}
\end{table}

\section{Monopoles in $Z(6)$ gauge theory}
\label{appendix_C}

Our initial reason for focusing on monopoles as useful degrees of freedom in, for example,
the $Z(6)$ gauge theory is their well-known role in driving the dynamics of the $U(1)$ theory.
In the $U(1)$ theory the `monopoles' are instantons, i.e. minima of the action, and
so are appropriate fields around which to calculate fluctuations in the weak coupling limit.
In $Z(N)$ the action of an isolated monopole is $\infty$ because the flux is localised in
vortices at large enough distances and these have a finite action per unit length. Of course
this $\infty$ is outweighed by the `entropy' of a vortex, as emphasised elsewhere
in this paper. However rather than pursuing this argument we shall limit ourselves to
addressing their utility more directly by demanding that they should not simply be artifacts
of the cooling procedure and also that they should have some stability in the Monte Carlo
sequence of lattice fields. These are the two things we address through explicit
calculations.

We choose to look at fields on a $60^280$ lattice at $\beta=2.60$. The typical such
field has 1, 2 or 3 $M\bar{M}$ pairs after 5 cooling sweeps. We store and analyse
a number of lattice fields that are very well equilibrated and are mutually uncorrelated.
 As examples we discuss here 3 of these fields.
After 5 cooling sweeps the first field has one well-separated
$M\bar{M}$ pair, the second has two almost nearest neighbour pairs that one would naively have
expected to be erased under cooling, and the third has two  well-separated  $M\bar{M}$ pairs.
We now summarise what happens to these monopoles under 
(1) a different number of cooling sweeps, up to 100 and including no cooling at all and
(2) doing a further Monte Carlo update of up to 1000 sweeps on each of the fields,
with subsequently 5 cooling sweeps.\\

{\bf Case 1}\\

Here we find 1 $M\bar{M}$ pair after 5 cooling sweeps.
The (x,y,t) locations are (9,9,28)+ and (30,10,45)-, where the
+,- denote +ve and -ve charges respectively. So the monopoles are well separated.\\

Performing from 1 to 100 cools one  always finds one $M\bar{M}$ pair at (9,9,28)+ and (30,10,45)-.\\
Prior to cooling one finds 11 $M\bar{M}$ pairs, with 10 nearest neighbours which disappear after
1 cooling sweep, and a pair at precisely (9,9,28)+ and (30,10,45)-.\\

We now perform extra Monte Carlo sweeps at $\beta=2.60$ and then, in each case,
5 cooling sweeps to expose any robust (under cooling) $M\bar{M}$ pairs.\\
1-10 MC sweeps: always  one $M\bar{M}$ pair at (9,9,28)+ and (29,10,45)-;\\
20 MC sweeps:  one $M\bar{M}$ pair at (9,9,28)+ and (29,10,45)-
and another pair that is almost nearest neighbour at (21,30,44)+ and (20,30,43)-;\\
50 MC sweeps:  one $M\bar{M}$ pair at (6,9,28)+ and (26,10,45)-;\\
100 MC sweeps: one $M\bar{M}$ pair at (10,9,26)+ and (23,9,45)-;\\
200 MC sweeps:  one $M\bar{M}$ pair at (10,8,26)+ and (24,9,47)-;\\
500 MC sweeps:  one $M\bar{M}$ pair at (15,7,30)+ and (24,8,48)-
and a second pair at (21,53,51)+ and (20,48,51)-;\\
1000 MC sweeps:  one $M\bar{M}$ pair at (12,4,33)+ and (28,2,46)-
and another, almost nearest neighbour, at (1,37,77)+ and (59,36,80)-.\\

So the original $M\bar{M}$ pair is completely stable under cooling
and is remarkably robust under even a long series of MC sweeps although
the monopoles do gradually change position as one would expect.\\

{\bf Case 2}\\

Here we find 2 $M\bar{M}$ pairs after 5 cooling sweeps.
The $M\bar{M}$  locations are (8,43,42)+ with (9,44,42)-
and (7,45,64)+ with (7,46,62)-. So 
given how close each pair is, it is naively surprising that
they survive the cooling and indeed such a survival is in practice
quite rare.\\

Prior to cooling the field has 11 $M\bar{M}$ pairs. These
include exactly the above at (8,43,42)+ with (9,44,42)-
and (7,45,64)+ with (7,46,62)- with the others being
nearly nearest neighbours. \\
At 1 cooling sweep only these 2  $M\bar{M}$ pairs survive
and they remain under further cooling.\\

Under additional MC sweeps, both pairs are there (with some translation)
for the first 5 sweeps but one disappears after 6 sweeps and the other after 10 sweeps,
confirming our naive expectation that such nearest neighbour pairs should not
be very robust.\\

{\bf Case 3}\\

Here we find 2 $M$ and 2$\bar{M}$  after 5 cooling sweeps; they are all very well separated
and so hard to pair. Their locations are (21,18,28)+ , (44,43,11)- , (43,25,74)+ , (11,51,61)-\\

Prior to cooling these $M$ and $\bar{M}$ are present in the same locations, except for a shift by
1 lattice spacing for two of them. There are also 16 nearest neighbour $M\bar{M}$ pairs which
disappear on the first cooling sweep. There is no change from 5 to 20 cooling sweeps.\\

Under additional Monte Carlo sweeps, followed by 5 cooling sweeps,
all 4 (anti)monopoles remain present although somewhat translated.
After 1000 extra sweeps their coordinates are (30,31,28)+, (41,47,24)-,
(35,12,66)+, (12,53,58)-. On the way an extra nearest neighbour pair can appear and
then disappear.\\

The behaviour of these three examples is characteristic of other cases that
we analyse. Neighbouring monopole pairs are almost entirely filtered out by 5 cooling sweeps,
leaving the more distantly spaced monopole pairs. The latter typically survive a very
large number of Monte Carlo sweeps and thus act as one would expect of instantons.
The rapid disappearance of nearby $M\bar{M}$ pairs under further Monte Carlo sweeps
implies that these are short distance fluctuations with no special role in
driving long distance physics. By contrast, the stability of the well separated
$M\bar{M}$ pairs implies that they  are potentially useful/important degrees of freedom.
The evidence presented here is `anecdotal' but the conclusions are not controversial
so we do not attempt to support this with significant statistics because that
would be computationally expensive.

\section{Monopoles, vortices and confinement on cooled fields}
\label{appendix_E}

\begin{figure}[htb]
\begin	{center}
\leavevmode
\input	{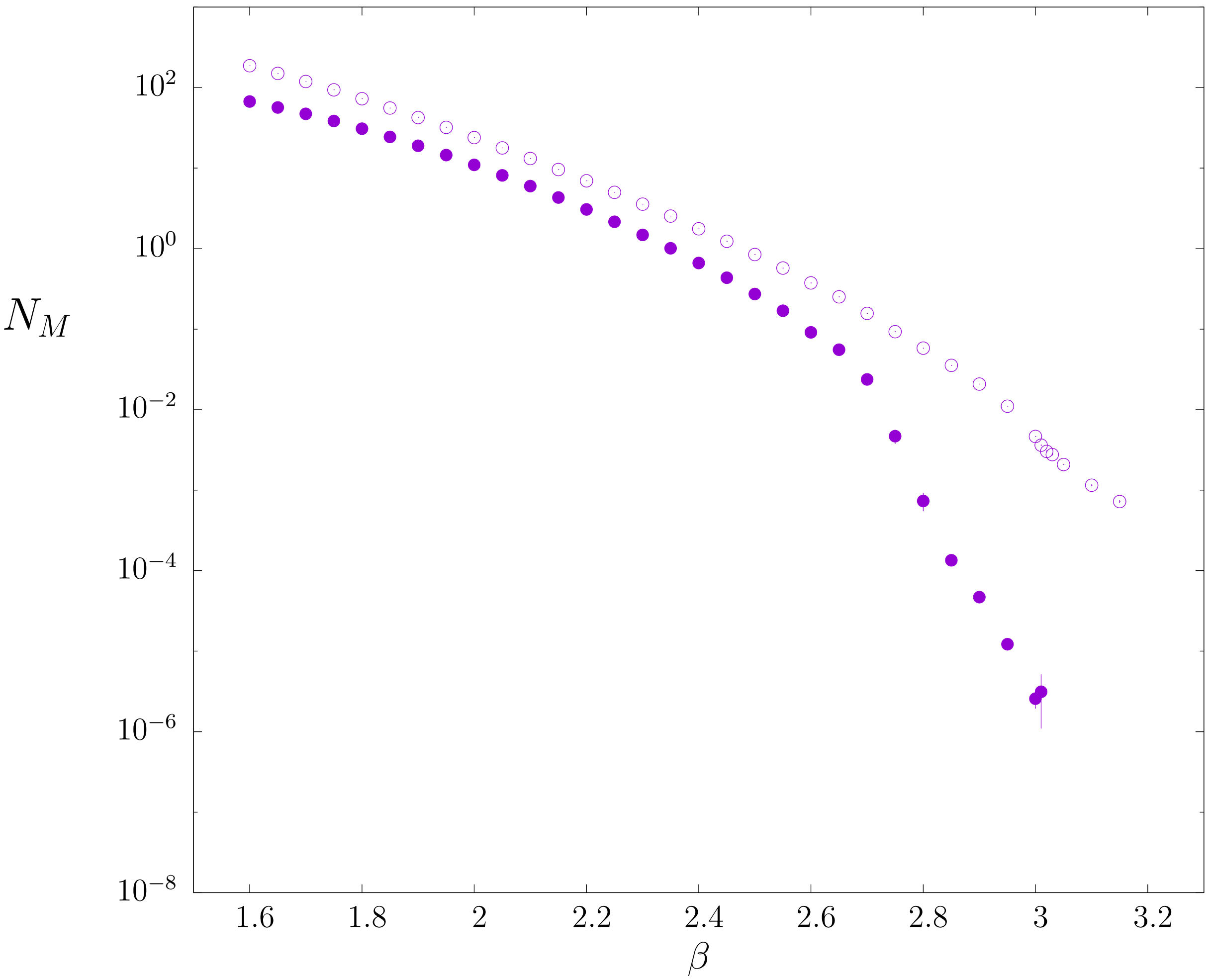}
\end	{center}
\caption{Number of monopoles per $10^4$ lattice cubes without cooling, $\circ$,
  and after 5 cooling sweeps, $\bullet$. In $Z(6)$. Constant lattice size for $\beta > 2.60$.
  Points shifted for clarity.}
\label{fig_MonZ6_cl0cl5}
\end{figure}

To illustrate our motivation for performing some of our calculations
on fields that have been smoothened by some cooling, we show in
Fig.~\ref{fig_MonZ6_cl0cl5} the monopole density on the original $Z(6)$ 
fields and after those fields have been subjected to 5 cooling sweeps.
Up to $\beta=2.60$ we increase the lattice size with
$\beta$ so as to stay in the large volume phase, while for $\beta\geq 2.60$
we use a fixed $80^2100$ lattice size. As we saw in Section~\ref{section_phases}
there are two transitions, the first at $\beta\sim 2.75$ to a small
volume phase and the second at $\beta\sim 3.0$ to a frozen phase.
In Fig.~\ref{fig_MonZ6_cl0cl5} these transitions are clearly visible in the
monopole density calculated on the cooled fields: a much more rapid
decrease in the monopole density after $\beta\sim 2.75$ and no monopoles
at all beyond $\beta=3.01$ where we have, in total, measurements on $\sim 10^7$
blocks of $10^4$ lattice cubes. By contrast, the monopole density on the
fields prior to cooling shows no clear sign of the large to small volume transition
and only a very weak indication of the freeze-out transition at $\beta\sim 3.0$.
That is to say, the monopole density on the cooled fields provides us with
a useful order parameter while the density on the original fields does not.

\begin{figure}[htb]
\begin	{center}
\leavevmode
\input	{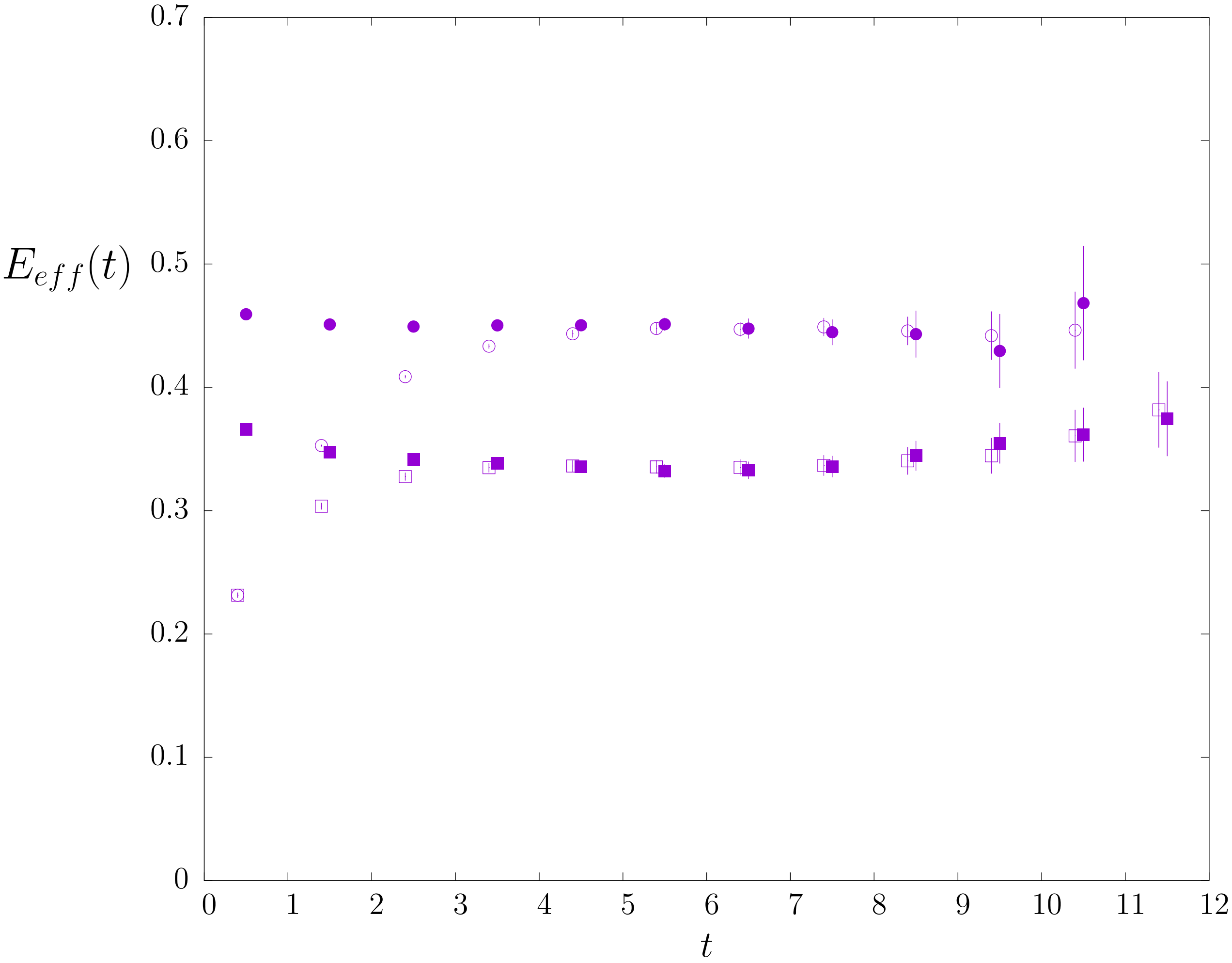}
\end	{center}
\caption{Effective energy of the ground state flux loop of length $l=40$
  at $\beta=2.40$ prior to cooling, $\blacksquare$, and after 5 cooling sweeps,
  $\square$; also for length $l=8$ at $\beta=1.90$ prior to cooling, $\bullet$,
  and after 5 cooling sweeps, $\circ$. Points shifted for clarity.}
\label{fig_Eeff_lZ6b1.9b2.4cl05}
\end{figure}

\begin{figure}[htb]
\begin	{center}
\leavevmode
\input	{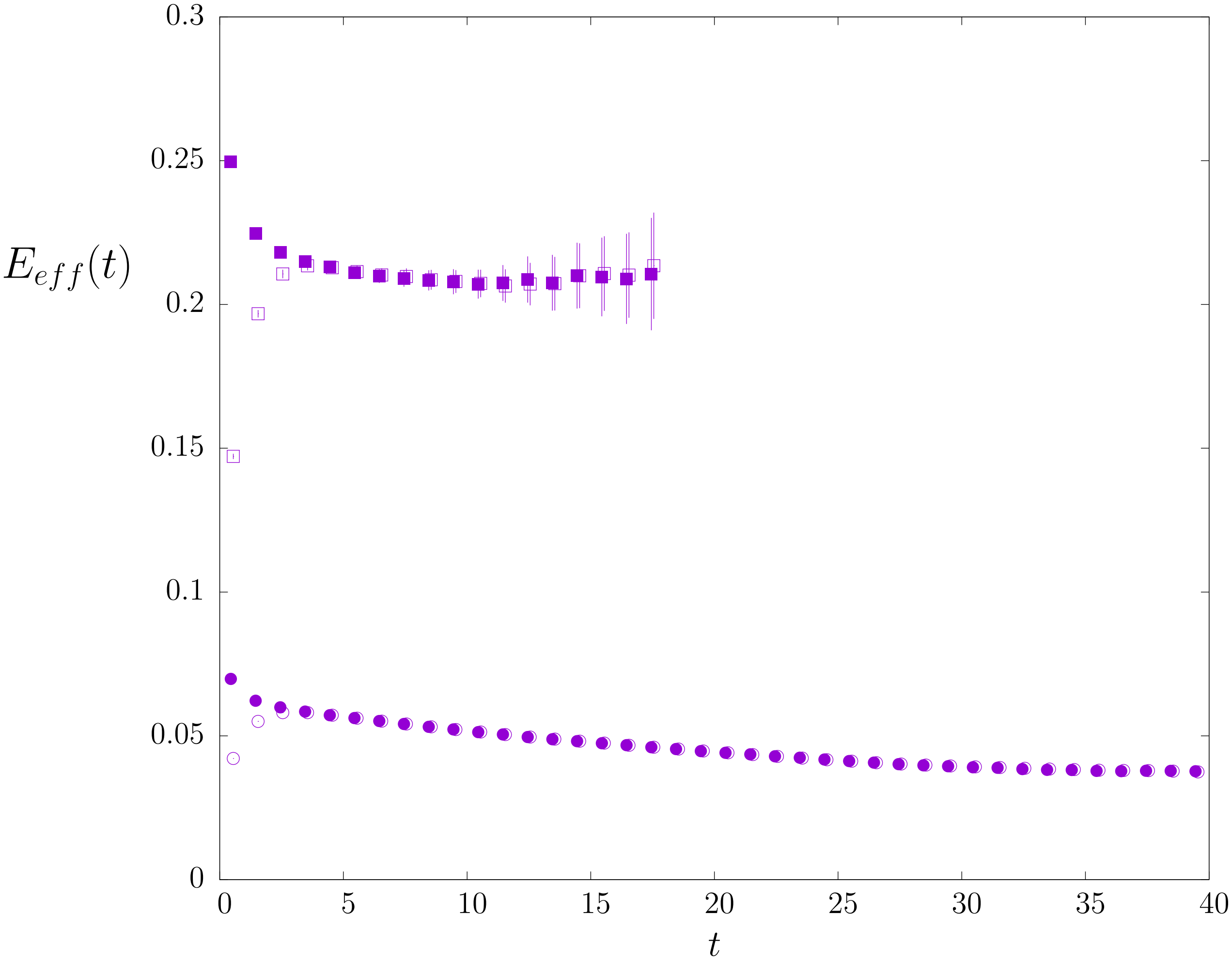}
\end	{center}
\caption{Effective energy of the ground state flux loop of length $l=80$ in $Z(6)$
  at $\beta=2.90$ prior to cooling,  $\bullet$, and after 5 cooling sweeps,
  $\circ$; also of the first excited state prior to cooling, $\blacksquare$,
  and after 5 cooling sweeps, $\square$. Points shifted for clarity.}
\label{fig_Eeff_lgsexZ6b2.9cl05}
\end{figure}

Of course since our interest in monopoles is primarily in their link to
linear confinement, we need to be assured that an ensemble of confining
fields continues to be linearly confining after 5 cooling sweeps. We expect
this to be the case since updating a link phase, whether by cooling or heat bath,
is a local process and so 5 cooling sweeps should have a rapidly decreasing
effect on correlations between different links as their mutual separation
increases. That is to say the area decay of a Wilson loop should not be affected
by our 5 cooling sweeps once the loop is large enough. To see what actually
happens we compare effective energies obtained from the flux tube ground state
correlation functions before cooling and after 5 cooling sweeps.
In Fig.~\ref{fig_Eeff_lZ6b1.9b2.4cl05} we make such a comparison in $Z(6)$
on a $8^248$ lattice at $\beta=1.90$, which is in the range where the
mass gap varies exponentially in $\beta$, and on a $40^260$ lattice at
$\beta=2.40$ where the variation has become a power of $\beta_c-\beta$.
We see that beyond a few of the shortest time separations the effective energies
before and after cooling are identical. In Fig.~\ref{fig_Eeff_lgsexZ6b2.9cl05}
we do the same for a $80^2100$ lattice at $\beta=2.90$. This is in the small
volume phase and there is some ambiguity in identifying the large-$t$
effective energy plateau. However irrespective of that we see that the
effect of cooling is invisible except for the very smallest values of $t$.
Here we also show the effective energies for the first excited state, which
shows that such states are also unaffected by a few cooling sweeps.
Finally, we remark that these are just examples and that the same holds
for glueball correlators. We conclude that there is no obstacle to studying
confinement on the cooled fields. Of course, as we see from these plots,
there is no benefit in calculating the masses and energies on such fields,
so in this paper all such calculations are performed on the original
Monte Carlo generated fields.

We now turn to our claim that the main effect of cooling is to remove most of the
physically irrelevant nearest neighbour monopole-antimonopole pairs (`ultraviolet dipoles').
We will illustrate this here with two calculations. 

Our first calculation involves the density of monopoles as a function of temperature $T$.
Ultraviolet dipoles should be unaffected by the value of $T$, while the probability of
distantly separated (anti)monopole pairs should decrease at high $T$, as the system
effectively becomes two dimensional where monopoles become confined. So our claim is that
after 5 cooling sweeps the monopole density should decrease rapidly at high enough $T$
while the density of monopoles before cooling minus that after 5 cooling sweeps should
consist mostly of ultraviolet dipoles and so should be insensitive to $T$. To test this
expectation we show in Table~\ref{table_Nmon_cools_Z6b2.60} the result of calculations
at $\beta=2.60$ in $Z(6)$ on  $120^2L$ lattices for various $L$, i.e. effectively
at a temperature $aT=1/L$. We tabulate the average number of monopoles in a space-time
volume of $120^2$ lattice cubes. We show values after 5 cooling sweeps as well as
the number before cooling minus the number after 5 cooling sweeps. We observe that
the latter is indeed independent of the temperature $aT=1/L$ (apart from a very small
increase at $L=4$) as expected for ultraviolet fluctuations. Moreover these UV
fluctuations should change rapidly during the sequence of configurations, and so the
error will be very small, as indeed we see it to be the case here. By contrast the
monopoles and anti-monopoles that survive 5 cooling sweeps must be significantly
separated from each other
and will usually require many Monte Carlo sweeps before they annihilate, and hence
the errors will be much larger as we see in the Table. Moreover we see that the density
of the monopole-instantons after 5 cooling sweeps does decrease rapidly as the system
transitions to the high-$T$ phase, as one would expect for well-separated
monopole anti-monopole pairs.

\begin{table}[htb]
\centering
\begin{tabular}{|c|cc|c|cc|} \hline
\multicolumn{6}{|c|}{$Z(6)$ monopoles on $L\times 120^2$ lattices at $\beta=2.60$}   \\ \hline
$L$  & $N_M(5)/L$  & $[N_M(0)-N_M(5)]/L$ & $L$  & $N_M(5)/L$  & $[N_M(0)-N_M(5)]/L$  \\ \hline
 4   & 0.0093(3)   & 0.4171(13) & 18 & 0.095(10)  & 0.4070(9)   \\
 6   & 0.0137(6)   & 0.4084(9)  & 20 & 0.117(9) & 0.4107(7)   \\
 8   & 0.0223(30)  & 0.4082(8)  & 30 & 0.124(7) & 0.4096(8)   \\
 10  & 0.0252(20)  & 0.4099(14) & 40 & 0.130(6) & 0.4075(6)   \\
 12  & 0.0368(53)  & 0.4074(10) & 50 & 0.148(6) & 0.4091(6)   \\
 14  & 0.0481(75)  & 0.4066(11) & 60 & 0.144(5) & 0.4090(5)   \\
 16  & 0.0797(106) & 0.4086(9)  & 70 & 0.145(5) & 0.4091(4)   \\ \hline
\end{tabular}
\caption{Average number of $Z(6)$ monopoles, $N_M(n_c)$, after $n_c$ cooling sweeps,
  on $L\times 120^2$ lattices in $Z(6)$ at $\beta=2.60$, hence at temperature $aT=1/L$.
  $N_M(n_c)/L$ is the number per $120^2$ lattice cubes.}
\label{table_Nmon_cools_Z6b2.60}
\end{table}

\begin{figure}[htb]
\begin	{center}
\leavevmode
\input	{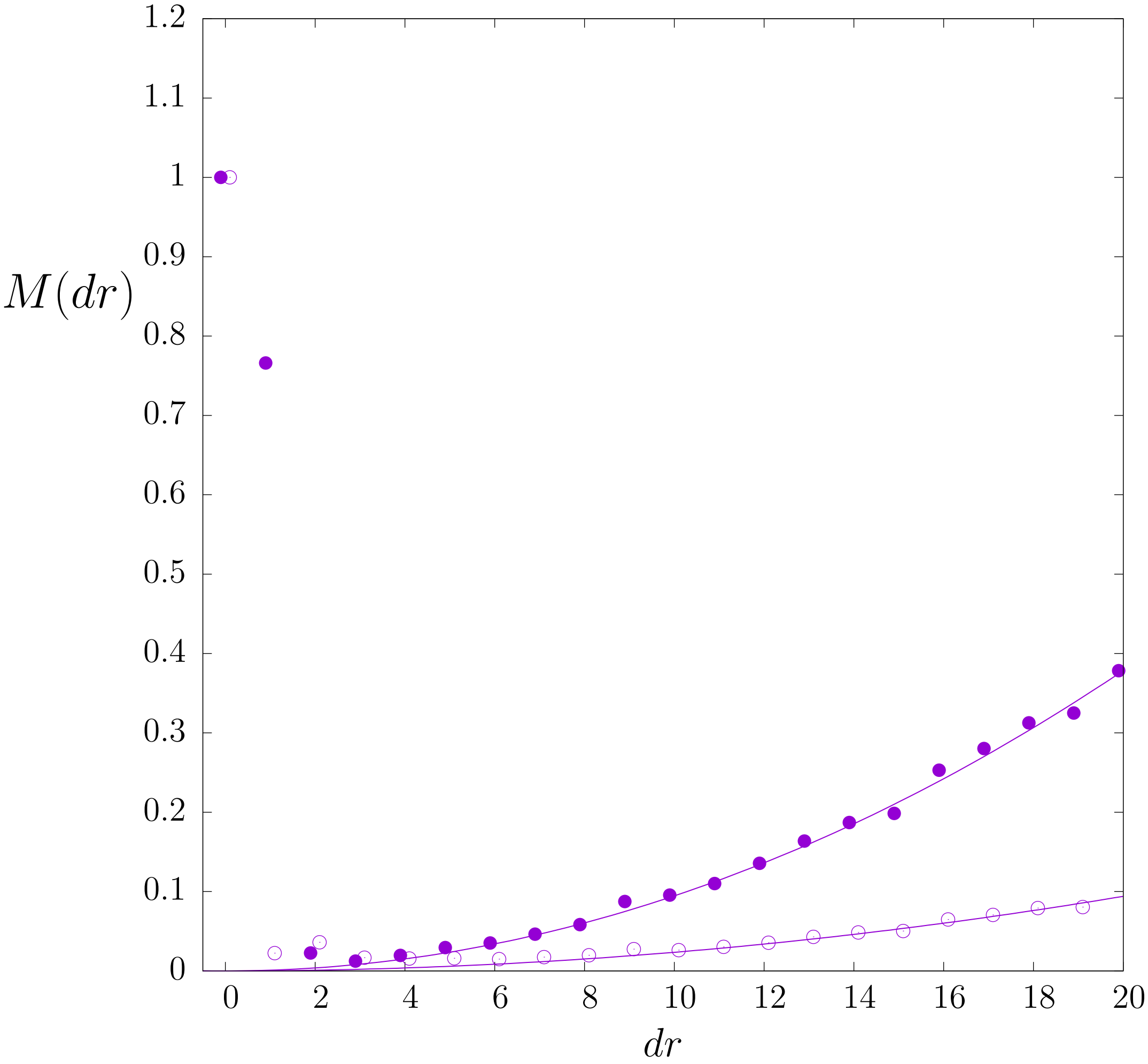}
\end	{center}
\caption{Number of (anti)monopoles around a given monopole as a function of distance $dr$
  from it (to nearest integer).
  On $80^2100$ lattices in $Z(6)$ at $\beta=2.60$ both before any cooling, $\bullet$, and after
  5 cooling sweeps, $\circ$. Points shifted slightly for clarity. Curves are $M(r)\propto r^2$.}
\label{fig_distMM_l80t100b2.60}
\end{figure}

Our second calculation is on a $80^2100$ lattice at $\beta=2.60$ which is
well within the low-$T$ linearly confining phase.
We plot in Fig.~\ref{fig_distMM_l80t100b2.60} the number of monopoles and antimonopoles
as a function of their distance from a monopole. (For the purposes of this plot
we have shifted the distance to the nearest integer.) We do so separately for the
ensemble of fields prior to any cooling and for the fields after 5 cooling sweeps.
For the original fields we see that a monopole has a $\sim 75\%$ probability
of having an monopole or anti-monopole in a neighbouring cube. We have also
performed calculations of the net sign of the monopoles as a function of distance
and we find that $> 99\%$ of these immediate neighbours are anti-monopoles.
That is to say $\sim 75\%$ of these monopoles are in ultraviolet dipoles. By
contrast for the fields after 5 cooling sweeps we see in
Fig.~\ref{fig_distMM_l80t100b2.60} that only  $\sim 2.5\%$ of monopoles are
part of such ultraviolet dipoles. This shows that the cooling gets rid
of almost all the very short monopole-antimonopole pairs that are of no
physical interest to us but by their large number can obscure the details
of the physically relevant monopole plasma.

This example is in fact characteristic of all the phases. In the 
case of $\beta > \beta_c$ where after 5 cooling sweeps one has no monopoles
(in 10000 $80^2100$ lattice fields) one finds a much more extreme result,
e.g. at $\beta=3.05$ in the original fields $ > 99.9\%$ of monopoles
are accompanied by antimonopoles in adjacent cubes, with the tiny
remainder one cube further away. The small volume phase is very similar:
at $\beta=2.85$ some $ > 99.7\%$ of monopoles are accompanied by antimonopoles
in adjacent cubes.

At larger separations we see in Fig.~\ref{fig_distMM_l80t100b2.60} that the number
of (anti)monopoles increases with distance. This simply reflects that there are
other monopoles in the lattice field. There are on average $\sim 48$ (anti)monopoles
on this $80^100$ lattice before cooling and $\sim 11.7$ after 5 cooling sweeps.
At large distances from a given monopole these should simply grow as the
volume of the spherical shell i.e. $\propto r^2$, and we see that this is
indeed the case.

It is interesting to complement the above statistical averages with an example
of what happens on individual lattice fields. We consider a $Z(6)$ $60^280$
lattice field generated at $\beta=2.60$. It happens to have 18 monopoles and 18
antimonopoles. Of these 16 monopoles and 16 antimonopoles form pairs separated 
by 1 lattice spacing, e.g. $(x,y,z)=(12,51,3)$ and $(13,51,3)$. Then there
are 2 monopoles, located at $(21,18,28)$ and $(43,25,74)$, and 2 anti-monopoles,
located at $(43,43,11)$ and $(11,51,60)$, that are far from each other and from
all the other (anti)monopoles. After just 1 cooling sweep all the 16 nearest
neighbour pairs have disappeared leaving just the 4 (anti)monopoles listed
above, at the same locations except a shift in one case, $(11,51,60)\to (11,51,61)$.
After 5 cooling sweeps the only further change is another shift by one lattice 
spacing, $(43,43,11)\to (44,43,11)$. Further cooling leads to no change in
the location of the 4 (anti)monopoles. The major change in going from 1 to 5
cooling sweeps is that the flux out of the monopoles has become perfectly symmetric
after 5 cooling sweeps, i.e. a single vortex exiting each face of the cube containing
a monopole, which is what one expects for the minimum action instanton field.
Another property of these monopole fields that changes with cooling is the
total length of the 12 open vortices that carry the flux between the monopoles
and antimonopoles. This length changes from 54286 to 48898 to 47294 as the number
of cooling sweeps increases from 1 to 5 to 20 respectively. Simultaneously
the total length of the closed vortex loops varies as well: 38596 to 6306 to 6678
respectively. The total length decreases very slowly after 5 cooling sweeps and
one cannot completely trust the partition into open and closed loops because
of the ambiguity in following the loops when there are crossing vortex lines
at a dual site. Here, for example, the increase in the total length of the
closed loops between 5 and 20 cooling sweeps, which is much less than the decrease
in length of the open loops, presumably reflects this ambiguity.

Under cooling the changes in vortex length will primarily occur where the
vortex turns a corner. Minimising the action will smoothen the vortex and
will thus shorten its length. In particular it will tend to erase the highest
frequency fluctuations, including the very smallest closed loops. So our expectation
is that large closed vortex loops will gradually shrink while open vortices will
become smoother. In Section~\ref{section_vortices} we compared histograms of
the closed and open loop lengths before and after 5 cooling sweeps. These are
displayed in Figs.~\ref{fig_histvorZ6_l40t60b2.35cl5}-\ref{fig_histVlongZ6_l40t60b2.35cl0}
and show that apart from a factor $\sim 2$ shrinkage in lengths the two distributions of
vortex lengths show no significant change. As with all our vortex calculations these
are exploratory calculations that will benefit from a dedicated and detailed future
analysis.

\section{Finite circle sine-Gordon matching}
\label{appendix_sg_matching}

Here we derive the matching coefficient used in
(\ref{eqn_small_circle_matched}).  We separate the circle zero mode from the nonzero KK modes,
\be
\label{eqn_appendix_sg_mode_split}
N\theta(x,z)=N\theta_0(x)+\chi(x,z),
\qquad
\int_0^{\mathcal L}dz\,\chi(x,z)=0.
\ee
To derive an effective action for $\theta_0$ we need to integrate out  the massive KK modes.
At leading order in the weakly interacting three dimensional theory,
$\chi$ is a free massive field.  Its self-contractions at a monopole vertex
exponentiate, with
\be
\label{eqn_appendix_sg_nonzero_kk}
\left\langle e^{\pm i\chi(x,z)}\right\rangle
=\exp\left(-{1\over2}\left\langle\chi^2\right\rangle\right),
\ee
where
\be
\label{eqn_appendix_sg_chi_contraction}
\left\langle\chi^2\right\rangle
={N^2\over K\mathcal L}
\sum_{k\ne0}\int{d^2p\over(2\pi)^2}
{1\over p^2+(2\pi k/\mathcal L)^2+m^2}.
\ee
Diagrammatically, (\ref{eqn_appendix_sg_nonzero_kk}) sums all one loop
tadpoles attached to the monopole vertex.

The expression in (\ref{eqn_appendix_sg_chi_contraction}) is UV divergent.
The monopole vertex is normalized in the infinite-volume 3d
theory, so the physical matching correction is determined by the difference
between this expression and its infinite-volume counterpart.  To evaluate
this difference, we add and subtract the zero mode in the KK sum and perform the Poisson
resummation.  Factoring out $N^2/K$ gives
\be
\label{eqn_appendix_sg_poisson_sum}
{1\over\mathcal L}\sum_{k\ne0}\int{d^2p\over(2\pi)^2}
{1\over p^2+(2\pi k/\mathcal L)^2+m^2}
-\int{d^3q\over(2\pi)^3}{1\over q^2+m^2}
=\sum_{n\ne0}{e^{-m|n|\mathcal L}\over4\pi|n|\mathcal L}
-{1\over\mathcal L}\int{d^2p\over(2\pi)^2}{1\over p^2+m^2}.
\ee
Here the infinite-volume part cancels the $n=0$ term in the sum over images.
The last term in (\ref{eqn_appendix_sg_poisson_sum}) is still logarithmically divergent.
Evaluating it using dimensional regularization with $\overline{\rm MS}$ subtraction
at the KK scale, $\mu_{\overline{\rm MS}}=1/\mathcal L$, and performing the image sum gives
\be
\label{eqn_appendix_sg_matched_contraction}
\left(
\left\langle\chi^2\right\rangle_{\mathcal L}
-\left\langle(N\theta)^2\right\rangle_\infty
\right)_{\mu_{\overline{\rm MS}}=1/\mathcal L}
=-2\Delta\log\left(
{1-e^{-m\mathcal L}\over m\mathcal L}
\right),
\ee
which exponentiates into (\ref{ZKK}).

\clearpage

%
%
%\section{Exponential and Power Fits}
%\label{section_MKfits}

\begin{table}[htb]
\centering
\begin{tabular}{|ccc|ccc|} \hline
\multicolumn{6}{|c|}{ $Z(5)$ : $aM_{0^{--}}$ on $L_s^2L_t$} \\ \hline
$\beta$ & $L_s^2L_t$ & $aM_{0^{--}}$ & $\beta$ & $L_s^2L_t$ & $aM_{0^{--}}$  \\ \hline
1.60   &  $20^248$  & 0.972(8)  & 2.029  &  $60^260$  & 0.1310(24) \\
1.65   &  $20^248$  & 0.842(5)  & 2.033  &  $60^260$  & 0.1278(25) \\
1.70   &  $20^248$  & 0.715(6)  & 2.04   &  $60^260$  & 0.1210(24) \\
1.75   &  $20^248$  & 0.590(8)  & 2.045  &  $60^260$  & 0.1171(20) \\
1.80   &  $20^248$  & 0.501(5)  & 2.05   &  $28^248^\star$  & 0.127(7)  \\
1.85   &  $20^248$  & 0.407(6)  & 2.05   &  $45^245^\star$  & 0.1147(22) \\
1.90   &  $20^248$  & 0.3148(51) & 2.05   &  $60^260$  & 0.1098(28)  \\
1.90   &  $30^245$  & 0.3149(13) & 2.05   &  $80^280$  & 0.1097(21) \\
1.90   &  $45^250$  & 0.3124(14) & 2.055  &  $80^280$  & 0.1038(24)  \\
1.90   &  $60^260$  & 0.3115(22)  & 2.06   &  $80^280$  & 0.1025(20) \\
1.933  &  $40^240$  & 0.2601(24)   & 2.067  &  $65^265$  & 0.0885(27) \\
1.95   &  $20^248^\star$  & 0.2441(20)  & 2.072  &  $80^280$  & 0.0820(25) \\
1.95   &  $28^248^\star$  & 0.2385(16)  & 2.078  &  $80^280$  & 0.0833(18) \\
1.95   &  $36^248$  & 0.2357(23)  & 2.083  &  $80^280$  & 0.0730(28) \\
1.95   &  $60^248$  & 0.2370(26)  & 2.09   &  $80^280$  & 0.0674(21) \\
1.95   &  $60^260$  & 0.2398(15)  & 2.10   &  $24^236^\star$  & 0.257(32) \\
1.967  &  $40^240$  & 0.2143(25)  & 2.10   &  $50^250^\star$  & 0.0564(30) \\
1.967  &  $50^250$  & 0.2159(23)  & 2.10   &  $70^270^\star$  & 0.0608(22) \\
1.983  &  $50^250$  & 0.1906(20)  & 2.10   &  $80^280$  & 0.0610(30) \\
1.99   &  $50^250$  & 0.1791(28)   & 2.105   &  $80^280$  & 0.0578(25) \\
2.00   &  $28^248^\star$  & 0.171(8) & 2.110   &  $80^280$  & 0.0539(24) \\
2.00   &  $45^245$  & 0.1719(21)   & 2.115   &  $80^280$  & 0.0459(24) \\
2.00   &  $60^260$  & 0.1724(15)  & 2.120   &  $80^280$  & 0.0455(29) \\
2.01   &  $60^260$  & 0.1562(25)  & 2.130   &  $100^2100$ & 0.0342(24) \\
2.017  &  $50^250$  & 0.1455(25)  &   &    &   \\
2.017  &  $60^260$  & 0.1501(18)   &   &    &  \\ \hline
\end{tabular}
\caption{Mass of lightest $0^{--}$ glueball in $Z(5)$ at values of $\beta$
  and on lattice sizes as shown. Values not used in fits are starred.}
\label{table_Z5_M0--}
\end{table}

\begin{table}[htb]
\centering
\begin{tabular}{|ccc|} \hline
\multicolumn{3}{|c|}{$Z(5)$: string tension} \\ \hline
$\beta$ & $l$ & $a^2\sigma$ \\ \hline
  1.60   &  $20$ &   0.1148(70)   \\
  1.65   &  $20$ &   0.1013(30)   \\
  1.70   &  $20$ &   0.08172(85)     \\
  1.75   &  $20$ &   0.06127(75)    \\
  1.80   &  $20$ &   0.04743(40)   \\
  1.85   &  $20$ &   0.03490(38)   \\
  1.90   &  $30,45,60$ & 0.02406(27)   \\
  1.933  &  $40$ &    0.01905(12)   \\
  1.950  &  $36,60,60$ & 0.01653(18)   \\
  1.967  &  $40,50$ & 0.01382(11)    \\
  1.975  &  $28$ &    0.01311(14)   \\
  1.983  &  $50$ &    0.01216(4)    \\
  1.99   &  $50$ &    0.01077(30)   \\
  2.00   &  $45$ &    0.01010(6)    \\
  2.01   &  $60$ &    0.00890(17)   \\
  2.017  &  $60$ &    0.00834(6)    \\
  2.029  &  $60$ &    0.00727(9)    \\
  2.033  &  $60$ &    0.00678(9)    \\
  2.04   &  $60$ &    0.00609(12)   \\
  2.045  &  $60$ &    0.00576(8)    \\
  2.05   &  $60$ &    0.00533(10)   \\
  2.055  &  $80$ &    0.00475(26)   \\
  2.06   &  $80$ &    0.00428(30)   \\
  2.067  &  $65$ &    0.00425(8)     \\
  2.072  &  $80$ &    0.00392(9)     \\
  2.078  &  $80$ &    0.00328(15)   \\
  2.083  &  $80$ &    0.00334(8)     \\
  2.09   &  $80$ &    0.00282(7)     \\
  2.10   &  $80$ &    0.00239(7)     \\
  2.105  &  $80$ &    0.00210(5)     \\
  2.11   &  $80$ &    0.00190(6)     \\
  2.115  &  $80$ &    0.00142(12)    \\
  2.12   &  $80$ &    0.00151(7)     \\
  2.13   &  $100$ &   0.00104(9)     \\ \hline
\end{tabular}
\caption{String tensions in $Z(5)$ at values of $\beta$ shown and
  extracted from the energy $E(l)$
  of a winding flux loop of length $l$ using eqn(\ref{eqn_NG}).
  Several values of $l$ indicate an average over these lengths.}
\label{table_Z5_K}
\end{table}

\clearpage

\begin{table}[htb]
\centering
\begin{tabular}{|ccc|ccc|} \hline
\multicolumn{6}{|c|}{$Z(6)$: $aM_{0^{--}}$} \\ \hline
$\beta$ & $L_s^2L_t$ & $aM_{0^{--}}$ & $\beta$ & $L_s^2L_t$ & $aM_{0^{--}}$  \\ \hline
1.60   &  $20^248$  & 1.025(30) & 2.35  &  $40^260$ & 0.137(5) \\
1.60   &  $28^248$  & 1.083(10) & 2.35  &  $45^245$ & 0.133(2) \\
1.65   &  $20^248$  & 0.970(6)  & 2.40  &  $60^260$ & 0.113(2)  \\ 
1.65   &  $28^248$  & 0.965(7)  & 2.40  &  $60^280$ & 0.114(7)  \\
1.70   &  $20^248$  & 0.856(7)  & 2.425 &  $60^260$ & 0.0984(20) \\
1.70   &  $28^248$  & 0.851(6)  & 2.45  &  $60^260$ & 0.0898(17) \\
1.75   &  $20^248$  & 0.766(12) & 2.45  &  $60^280$ & 0.092(8) \\
1.75   &  $28^248$  & 0.762(8)  & 2.475 &  $60^260$ & 0.0851(13) \\
1.80   &  $20^248$  & 0.652(16) & 2.50  &  $60^260$ & 0.0746(13) \\
1.80   &  $28^248$  & 0.671(6)  & 2.50  &  $60^280$ & 0.078(6) \\
1.85   &  $20^248$  & 0.576(8)  & 2.525 &  $80^280$ & 0.0689(20) \\
1.85   &  $28^248$  & 0.588(5)  & 2.55  &  $80^280$ & 0.0613(13) \\
1.90   &  $20^248$  & 0.510(3)  & 2.55  &  $80^2100$ & 0.055(8) \\
1.90   &  $28^248$  & 0.509(6)  & 2.575 &  $80^280$ & 0.0511(18) \\
1.95   &  $28^248$  & 0.449(7)  & 2.60  &  $60^260^\star$ & 0.0453(14)   \\
1.95   &  $28^248$  & 0.448(5)  & 2.60  &  $80^2100^\star$ & 0.033(6)   \\
2.00   &  $28^248$  & 0.380(8)  & 2.60  &  $100^2140$ & 0.0508(37)  \\
2.00   &  $28^248$  & 0.392(6)  & 2.625 &  $80^280$ & 0.0438(18) \\
2.05   &  $28^248$  & 0.343(4)  & 2.65  &  $80^280$ & 0.0362(16) \\
2.05   &  $28^248$  & 0.337(5)  & 2.65  &  $80^2100$ & 0.042(10) \\
2.10   &  $20^240$  & 0.293(2)  & 2.675 &  $80^280$ & 0.0303(16) \\
2.10   &  $28^248$  & 0.293(4)  & 2.70  &  $80^280$ & 0.0278(19) \\
2.10   &  $28^248$  & 0.292(6)  & 2.70  &  $80^2100$ & 0.028(6) \\
2.10   &  $40^240$  & 0.292(2)  & 2.70  &  $100^2140$ & 0.0204(24) \\
2.15   &  $28^248$  & 0.252(4)  & 2.725 &  $80^280$ & 0.0236(20) \\
2.15   &  $28^248$  & 0.248(6)  & 2.75  &  $80^280$ & 0.0179(26) \\
2.20   &  $24^236$  & 0.211(3)  & 2.75  &  $80^2100$ & 0.069(25) \\
2.20   &  $28^248$  & 0.218(7)  & 2.75  &  $100^2140$ & 0.0244(30) \\
2.20   &  $40^260$  & 0.214(6)  &   &   & \\
2.20   &  $40^240$  & 0.214(3)  &   &   & \\
2.20   &  $48^248$  & 0.217(3)  &   &   & \\
2.25   &  $40^260$  & 0.187(7)  &   &   & \\
2.25   &  $40^240$  & 0.186(2)  &   &   & \\
2.30   &  $40^260$  & 0.162(6)  &   &   & \\
2.30   &  $60^260$  & 0.155(2)  &   &   & \\ \hline
\end{tabular}
\caption{Mass of lightest $0^{--}$ glueball in $Z(6)$ at values of $\beta$
  and lattice sizes shown.}
\label{table_Z6_M0--}
\end{table}

\begin{table}[htb]
\centering
\begin{tabular}{|c|cc|} \hline
\multicolumn{3}{|c|}{$Z(6)$: string tension} \\ \hline
$\beta$ & $l$ & $a^2\sigma$ \\ \hline
  1.60  & 10  & 0.15982(40)   \\
  1.65  & 10 & 0.13504(90)    \\
  1.70  & 10 & 0.11576(50)   \\ 
  1.75  & 10 & 0.09901(10)    \\
  1.80  & 16 &   0.08332(18)  \\
  1.85  & 16 &   0.06977(34)  \\
  1.90  & 16 &   0.05854(27)  \\
  1.95  & 16 &   0.04901(29)  \\
  2.00  & 16 &   0.04182(17)  \\
  2.05  & 16 &   0.03497(25)  \\
  2.10  & 40 &   0.02883(27)  \\
  2.20  & 40 &   0.01951(17)  \\
  2.25  & 40 &   0.01558(45)  \\
  2.30  & 60 &   0.01386(37)  \\
  2.35  & 45 &   0.01055(13)   \\
  2.40  & 60 &   0.00863(20)   \\
  2.425 & 60 &   0.00786(32)  \\
  2.45  & 60 &   0.00661(20)   \\
  2.475 & 60 &   0.00636(10)  \\
  2.50  & 60 &   0.00478(45)   \\
  2.525 & 80 &   0.00487(20)  \\
  2.55  & 80 &   0.00423(17)   \\
  2.575 & 80 &   0.00406(15)  \\
  2.60  & 60 &   0.00350(25)   \\
  2.625 & 80 &   0.00297(15)  \\
  2.65  & 80 &   0.00248(24)   \\ 
  2.675 & 80 &   0.00241(12)  \\
  2.70  & 80 &   0.00175(25)   \\  \hline
\end{tabular}
\caption{String tension in $Z(6)$ at values of $\beta$ extracted from the energy $E(l)$
  of a winding flux loop of length $l$ using eqn(\ref{eqn_NG}).}
\label{table_Z6_K}
\end{table}

\begin{table}[htb]
\centering
\begin{tabular}{|c|cc|cc|} \hline
\multicolumn{5}{|c|}{$aM_{0^{--}}$} \\ \hline
        & \multicolumn{2}{|c|}{Z(7)} & \multicolumn{2}{|c|}{Z(8)} \\ \hline
$\beta$ & $L_s^2L_t$ & $aM_{0^{--}}$ & $L_s^2L_t$ & $aM_{0^{--}}$  \\ \hline
1.60   &           &            &   $20^248$  & 1.061(23)      \\
1.65   &           &            &   $20^248$  & 0.9890(51)       \\
1.70   & $28^248$  & 0.841(22)  &   $20^248$  & 0.8802(31)       \\
1.75   &           &            &   $20^248$  & 0.7833(47)      \\
1.80   & $28^248$  & 0.6954(42) &   $20^248$  & 0.6989(21)      \\
1.85   &           &            &   $20^248$  & 0.6223(40)     \\
1.90   & $28^248$  & 0.5434(36) &   $20^248$  & 0.5470(30)     \\
1.95   &           &            &   $20^248$  & 0.4885(50)      \\
2.00   & $28^248$  & 0.4175(65) &   $28^248$  & 0.4314(24)      \\
2.05   &           &            &   $28^248$  & 0.3827(64)     \\
2.10   & $28^248$  & 0.3295(47) &   $28^248$  & 0.3421(51)     \\
2.15   &           &            &   $28^248$  & 0.3070(38)     \\
2.20   & $40^260$  & 0.2530(50) &   $28^248$  & 0.2645(69)       \\
2.20   &           &            &   $48^248$  & 0.2645(16)      \\
2.20   &           &            &   $40^240$  & 0.2656(11)      \\
2.25   &           &            &   $28^348$  & 0.2306(43)      \\
2.30   & $40^260$  & 0.208(6)   &   $28^348$  & 0.2117(65)      \\
2.40   & $60^280$  & 0.163(5)   &   $60^260$  & 0.1637(11)      \\
2.50   & $60^280$  & 0.121(6)   &   $60^260$  & 0.1268(20)      \\
2.60   & $80^2100$ & 0.0970(44) &   $60^260$  & 0.1009(16)      \\
2.70   & $80^2100$ & 0.0606(63) &   $80^280$  & 0.0788(18)      \\
2.80   & $80^2100$ & 0.0550(80) &   $80^280$  & 0.0627(16)      \\ \hline
\end{tabular}
\caption{Mass of lightest $0^{--}$ glueball at values of $\beta$
  and lattice sizes shown for $Z(7)$ and $Z(8)$.}
\label{table_Z7Z8_M0--}
\end{table}

\begin{table}[htb]
\centering
\begin{tabular}{|ccc|ccc|} \hline
\multicolumn{6}{|c|}{$U(1)$: $aM_{0^{--}}$} \\ \hline
$\beta$ & $L_s^2L_t$ & $aM_{0^{--}}$ & $\beta$ & $L_s^2L_t$ & $aM_{0^{--}}$  \\ \hline
1.60       & $28^248$  & 1.098(7)  & 2.25  & $40^260$  & 0.243(5)   \\
1.65       & $28^248$  & 0.982(5)  & 2.30  & $40^260$  & 0.208(4)   \\
1.70       & $28^248$  & 0.883(6)  & 2.35  & $40^260$  & 0.187(4)   \\
1.75       & $28^248$  & 0.788(5)  & 2.40  & $60^280$  & 0.165(4)   \\
1.80       & $28^248$  & 0.700(5)  & 2.45  & $60^280$  & 0.149(6)   \\
1.85       & $28^248$  & 0.612(7)  & 2.50  & $60^280$  & 0.131(7)   \\
1.90       & $28^248$  & 0.543(6)  & 2.55  & $80^2100$  & 0.116(6)   \\
1.95       & $28^248$  & 0.494(3)  & 2.60  & $80^2100$  & 0.103(7)   \\
2.00       & $28^248$  & 0.430(5)  & 2.65  & $80^2100$  & 0.093(5)   \\
2.05       & $28^248$  & 0.381(4)  & 2.70  & $80^2100$  & 0.079(5)   \\
2.10       & $28^248$  & 0.339(4)  & 2.75  & $80^2100$  & 0.079(5)   \\
2.15       & $28^248$  & 0.302(4)  & 2.80  & $80^2100$  & 0.058(4)   \\
2.20       & $40^260$  & 0.272(6)  &   &   &    \\ \hline
\end{tabular}
\caption{Mass of lightest $0^{--}$ glueball at values of $\beta$
  and lattice sizes shown, for $U(1)$.}
\label{table_U1_M0--}
\end{table}

\begin{table}[htb]
\centering
\begin{tabular}{|c|cc|cc|} \hline
     & \multicolumn{2}{|c|}{$U(1)$} & \multicolumn{2}{|c|}{$Z(6)$}   \\ \hline
$M_{0^{--}}/\surd\sigma$  & $\beta_{U(1)}$  & $aM_{0^{--}}$ & $\beta_{Z(6)}$ & $aM_{0^{--}}$  \\ \hline
 0.707  & 3.00   & 0.039    & 2.657   & 0.036  \\
 0.406  & 3.50   & 0.011    & 2.802   & 0.012  \\
 0.230  & 4.00   & 0.003    & 2.889   & 0.004  \\  \hline
\end{tabular}
\caption{Values of the $0^{--}$ mass gap at 3 values of $\beta$ in $U(1)$
  and $Z(6)$ respectively, corresponding to the ratios of the mass gap 
  to string tension as shown.}
\label{table_MgK_U1Z6}
\end{table}

\begin{figure}[htb]
\begin	{center}
\leavevmode
\input	{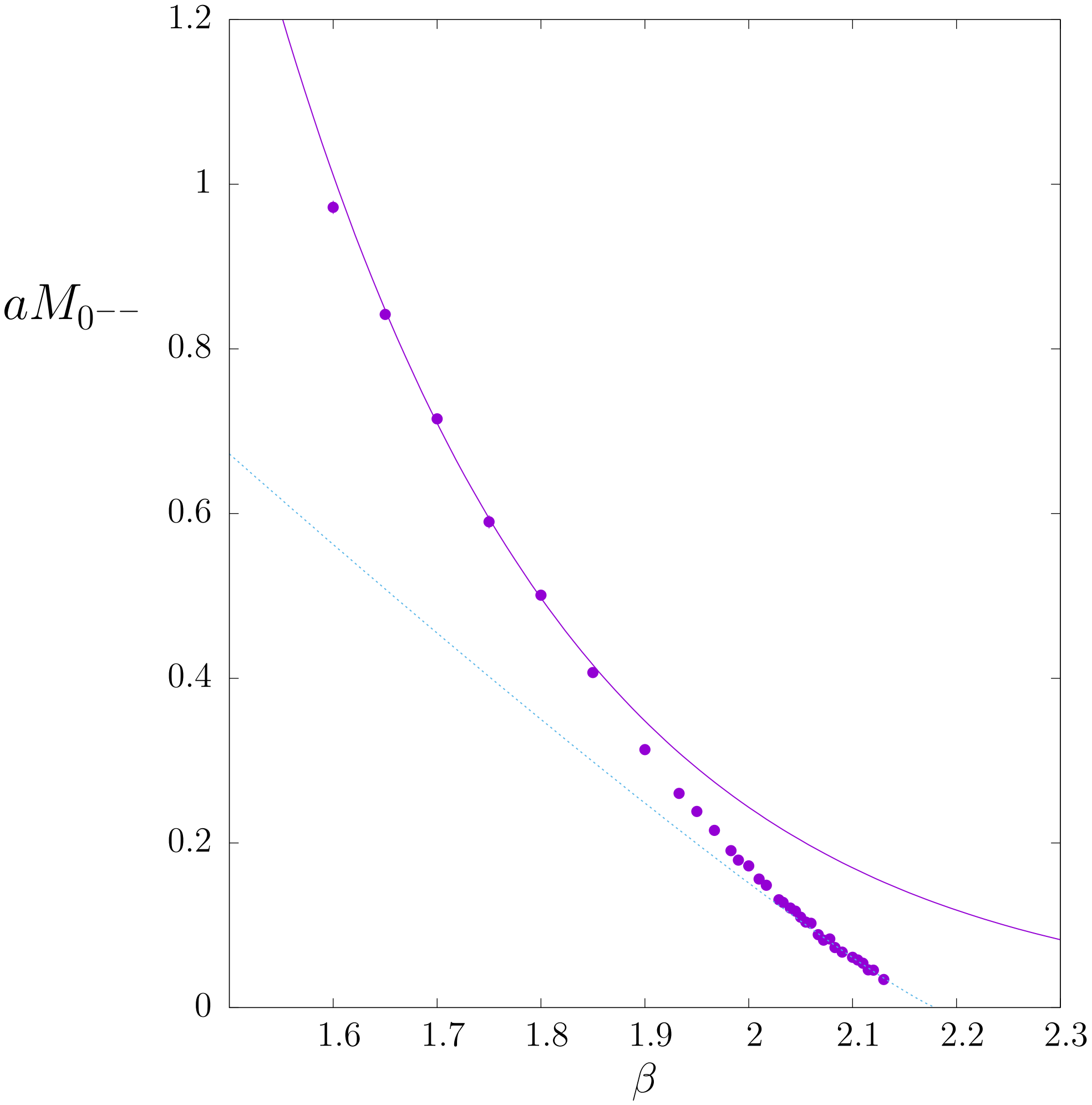}
\end	{center}
\caption{Mass gap versus $\beta$ in $Z(5)$. Solid line is
  exponential fit, $aM \propto \beta^{1/2}\exp\{-c\beta\}$,
  dashed line is power fit, $aM\propto (\beta_c-\beta)^{\nu}$
  with $\beta_c=2.1796$, with $\nu=1.121$ for $\beta\geq 2.067$.}
\label{fig_M0mm_Z5fits}
\end{figure}

\begin{figure}[htb]
\begin	{center}
\leavevmode
\input	{./plot_nu0mm_Z5fits.tex}
\end	{center}
\caption{Power fits for $\nu$, $aM_{0^{--}}\propto (\beta_c-\beta)^{\nu}$
  with $\beta_c=2.1796$, for $\beta\in[\beta_{min},2.13]$,
  for $Z(5)$. Both acceptable fits, $\bullet$, and (very) poor fits, $\circ$.
  Solid horizontal line is theoretical expected value of $\nu$.
  Short vertical line denotes position of phase transition.}
\label{fig_nu0mm_Z5fits}
\end{figure}

\begin{figure}[htb]
\begin	{center}
\leavevmode
\input	{./plot_nuK_Z5fits.tex}
\end	{center}
\caption{Power fits for $\nu$, $a^2\sigma\propto (\beta_c-\beta)^{\nu}$
  with $\beta_c=2.1796$, for $\beta\in[\beta_{min},2.13]$,
  for $Z(5)$. Both acceptable fits, $\bullet$, and (very) poor fits, $\circ$.
  Solid horizontal line is theoretical expected value of $\nu$.
  Short vertical line denotes position of phase transition.}
\label{fig_nuK_Z5fits}
\end{figure}

\begin{figure}[htb]
\begin	{center}
\leavevmode
\input	{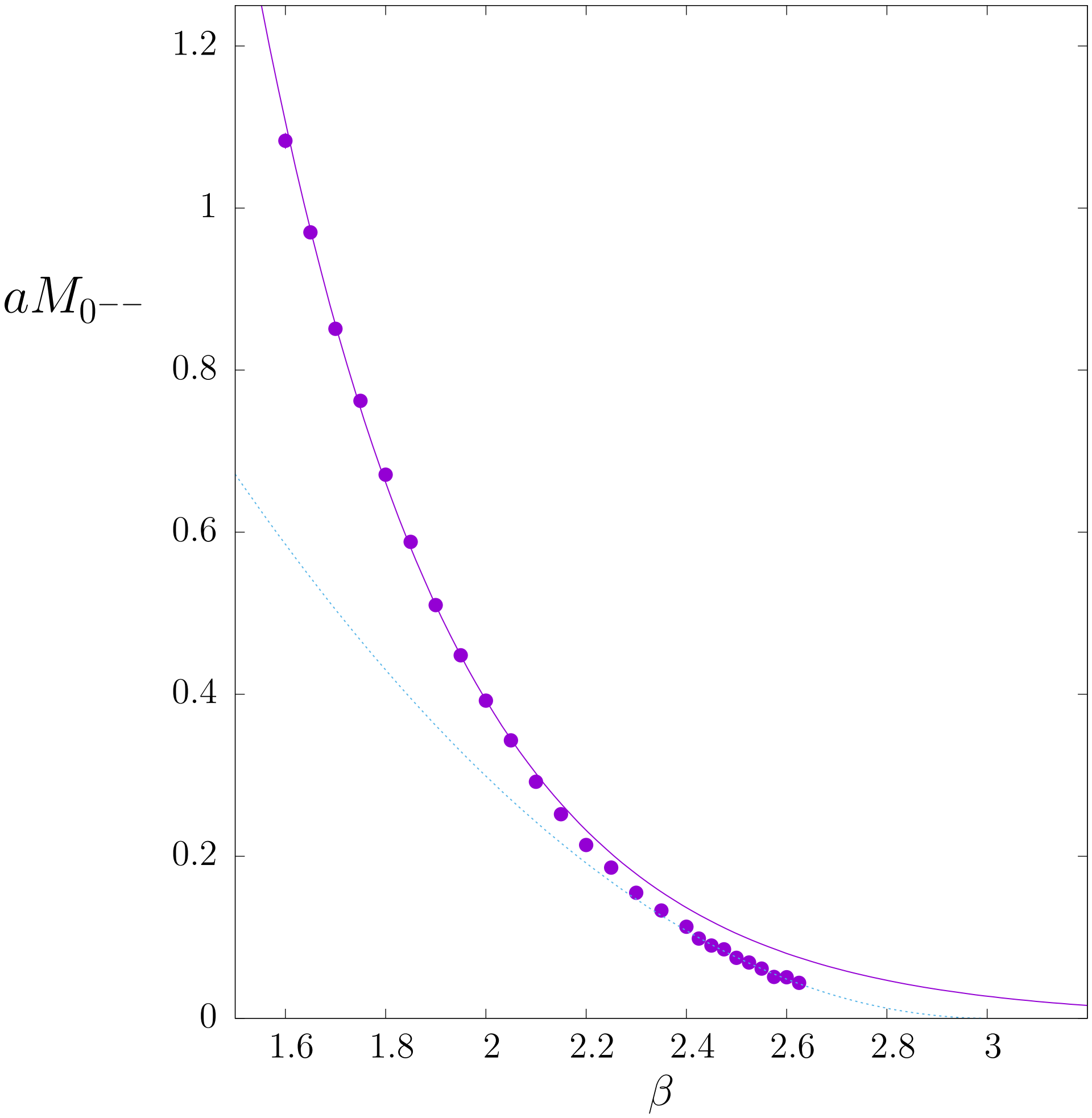}
\end	{center}
\caption{Mass gap versus $\beta$ in $Z(6)$. Solid line is
  exponential fit, $aM \propto \beta^{1/2}\exp\{-c\beta\}$,
  dashed line is power fit, $aM\propto (\beta_c-\beta)^{\nu}$
  with $\beta_c=3.00683$ and $\nu=2.007$ for $\beta\geq 2.425$.}
\label{fig_M0mm_Z6fits}
\end{figure}

\begin{figure}[htb]
\begin	{center}
\leavevmode
\input	{./plot_nu0mm_Z6fits.tex}
\end	{center}
\caption{Power fits for $\nu$, $aM_{0^{--}}\propto (\beta_c-\beta)^{\nu}$
  with $\beta_c=3.00683$, for $\beta\in[\beta_{min},2.625]$,
  for $Z(6)$. Both acceptable fits, $\bullet$, and (very) poor fits, $\circ$.
  Solid horizontal line is theoretical expected value of $\nu$.
  Short vertical line denotes position of phase transition.}
\label{fig_nu0mm_Z6fits}
\end{figure}

\begin{figure}[htb]
\begin	{center}
\leavevmode
\input	{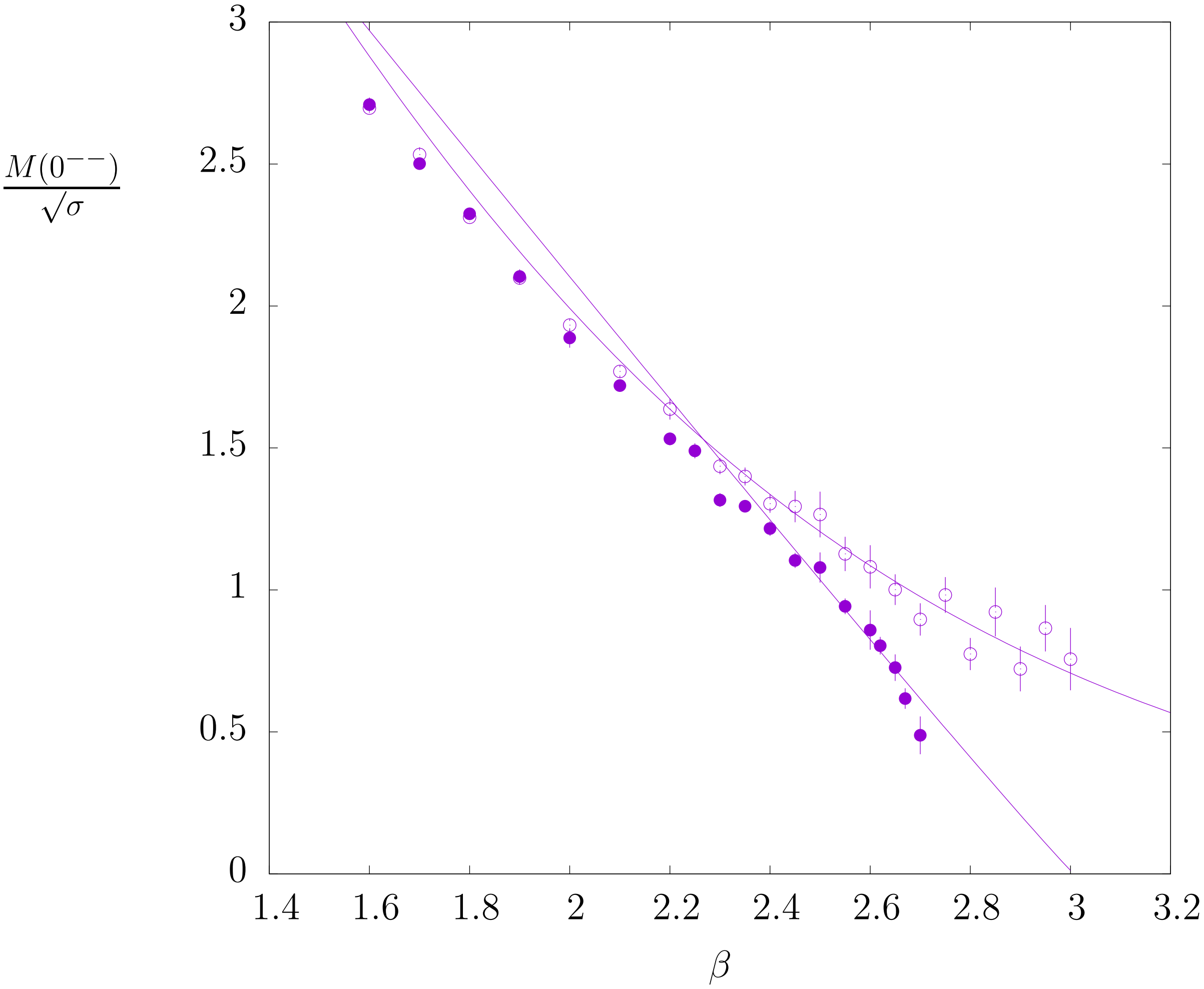}
\end	{center}
\caption{Ratio of the mass gap to the string tension plotted against $\beta$ 
  for $Z(6)$, $\bullet$, and $U1$, $\circ$. Lines are fits at larger $\beta$:
  exponential for $U(1)$ and power law for $Z(6)$}
\label{fig_MKratio_Z6U1}
\end{figure}

\begin{figure}[htb]
\begin	{center}
\leavevmode
\input	{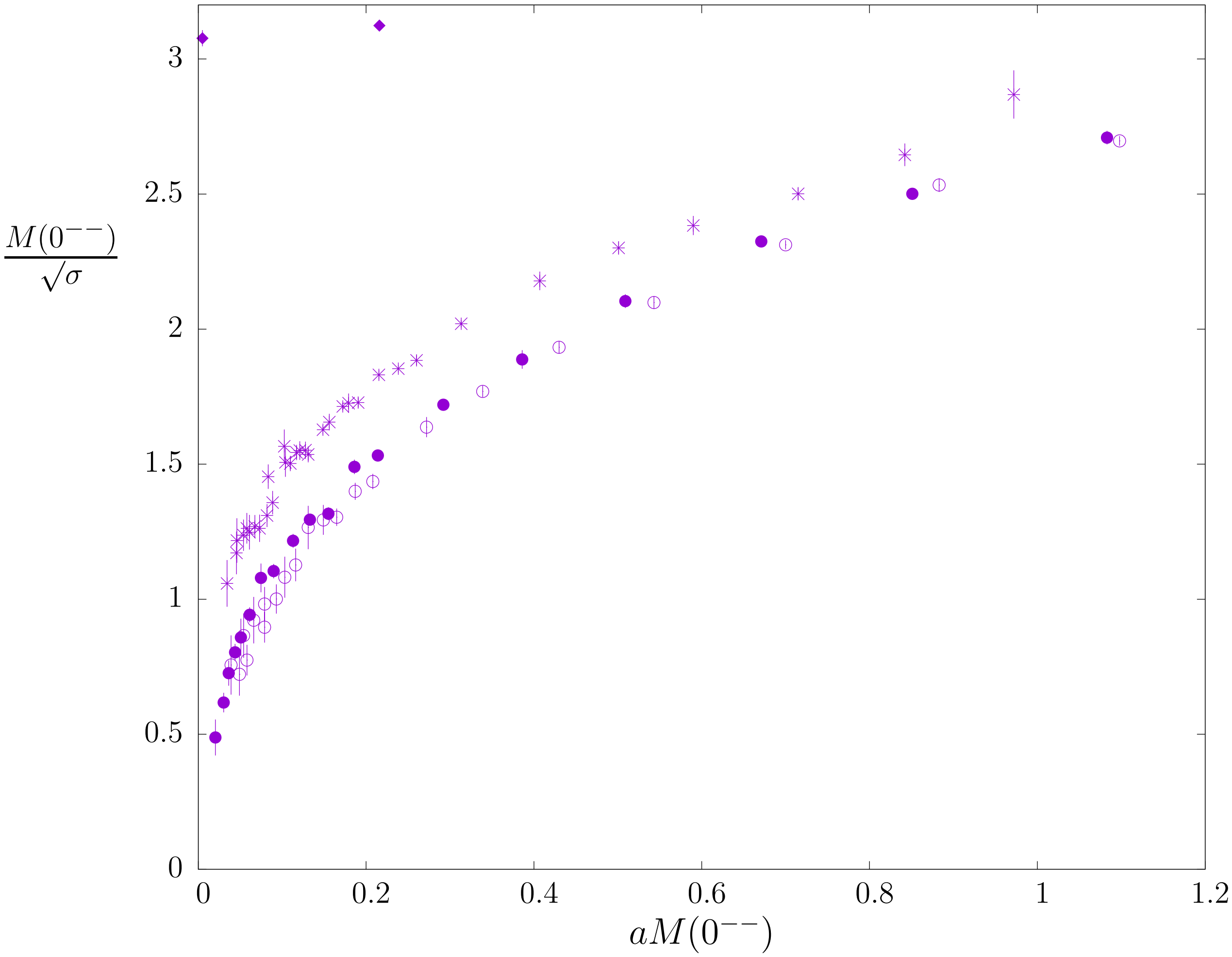}
\end	{center}
\caption{Ratio of the mass gap to the string tension plotted against the corresponding
  mass gap for $Z(6)$, $\bullet$, and $U(1)$, $\circ$, as well as $Z(5)$, $\ast$,
  and $Z(4),\,Z(2)$, $\blacklozenge$.}
\label{fig_MKratioM_Z6U1}
\end{figure}

\begin{figure}[htb]
\begin	{center}
\leavevmode
\input	{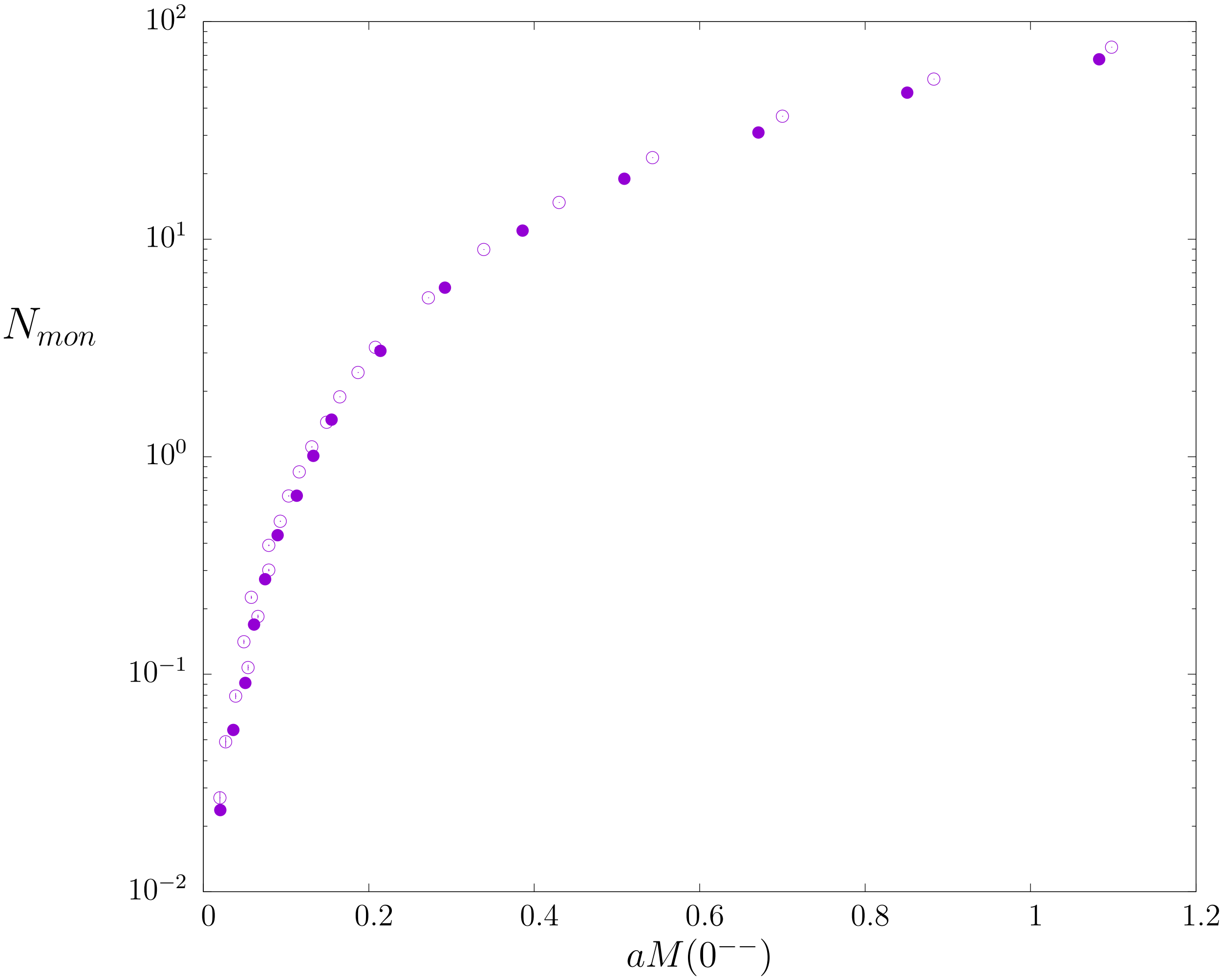}
\end	{center}
\caption{Number of monopoles per $10^4$ lattice cubes, after 5 cooling sweeps,
  plotted against the mass gap, $aM(0^{--})$, in the large volume confining phases of
  $Z(6)$, $\bullet$, and $U(1)$, $\circ$. }
\label{fig_MonMg_Z6U1}
\end{figure}

\clearpage

%
%
%\section{Phases of $Z(N)$ and $U(1)$ gauge theories}
%\label{section_phases}

\begin{figure}[htb]
\begin	{center}
\leavevmode
\input	{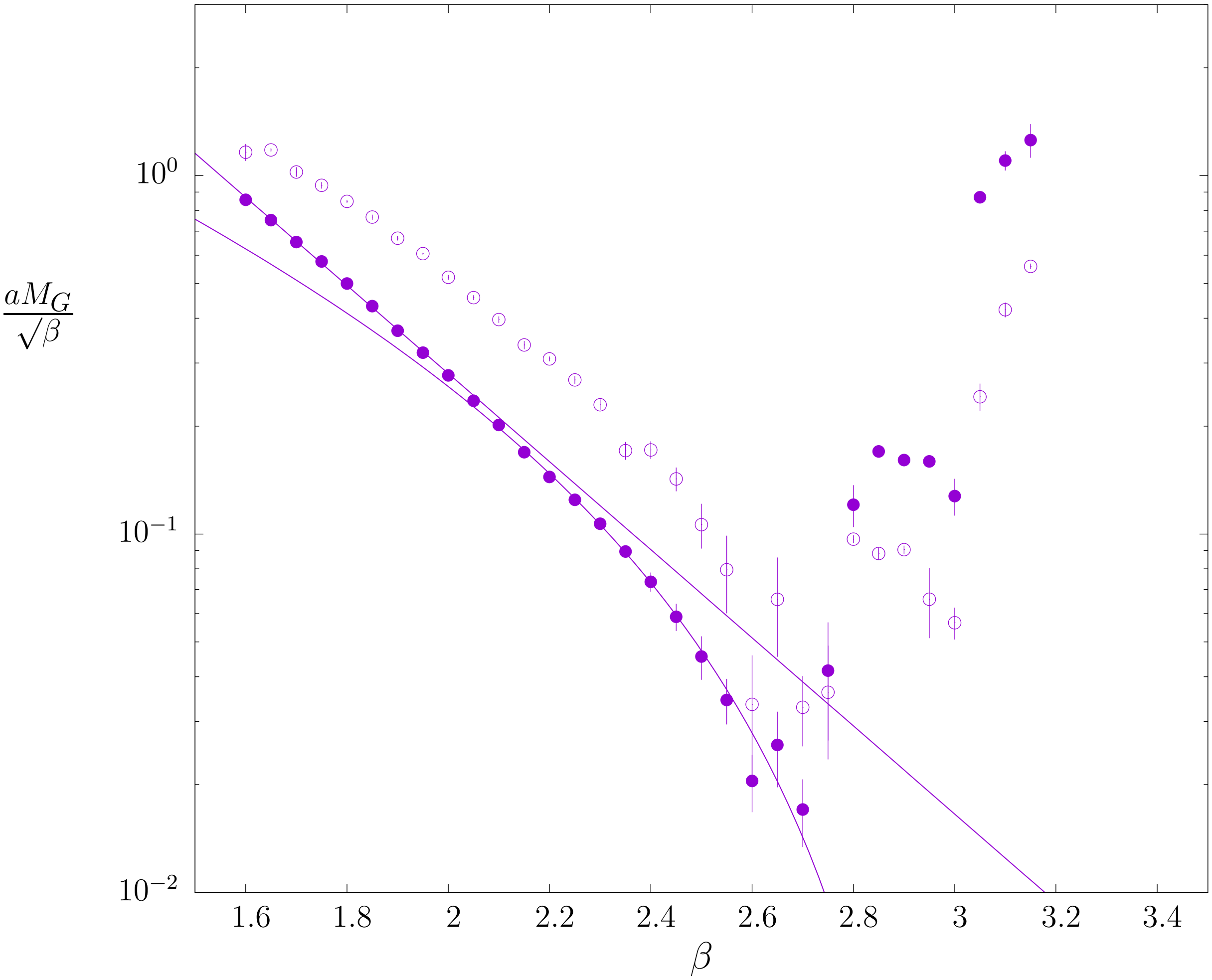}
\end	{center}
\caption{For $Z(6)$: $0^{--}$, $\bullet$, and $0^{++}$, $\circ$ ground state masses.
  Lattice size is $80^2100$ for $\beta \geq 2.60$.
  Note crossover to a small volume phase around $\beta\sim 2.75$ and the
  symmetry breaking phase transition at $\beta\sim 3.0$.
  Lines are exponential and power law fits to $0^{--}$ at smaller and larger $\beta$ respectively. 
  See text for caveats.}
\label{fig_M0mm0pplog_Z6b}
\end{figure}

%
%
%\subsection{Low $T$ and large $V$ phases.}

\begin{figure}[htb]
\begin	{center}
\leavevmode
\input	{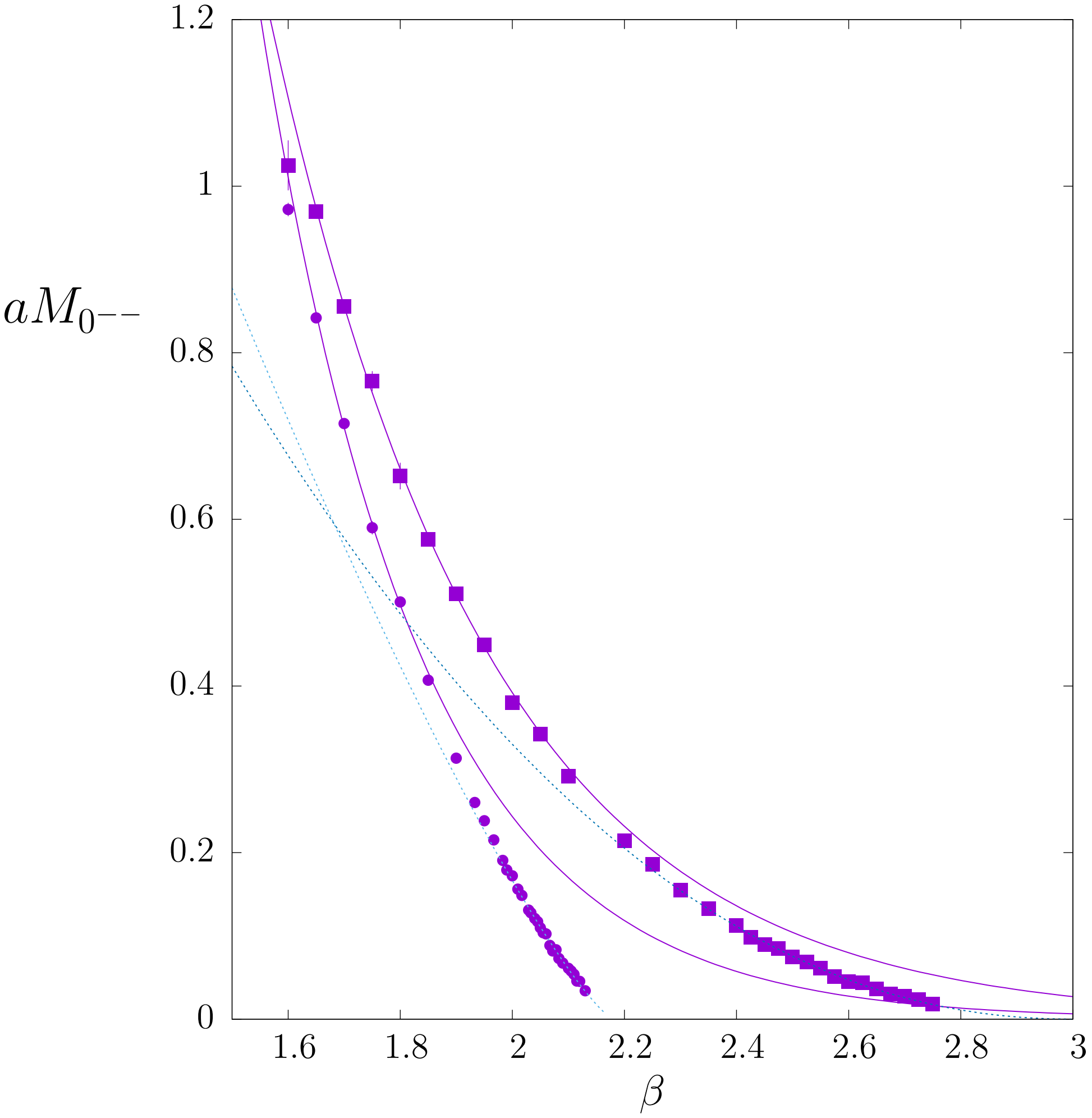}
\end	{center}
\caption{The mass gap versus $\beta$ for $Z(5)$, $\bullet$, and $Z(6)$, $\blacksquare$.
  Shown are exponential $\propto \beta^{1/2} \exp\{-c\beta\}$ fits at lower $\beta$ and
  power-like $\propto (\beta_c-\beta)^\gamma$ fits as $\beta \to \beta_c$. All in the
large volume phase.}
\label{fig_M0mm_Z5Z6fits}
\end{figure}

\begin{figure}[htb]
\begin	{center}
\leavevmode
\input	{./plot_k1NG_Z5b2.00b1.85.tex}
\end	{center}
\caption{Energy of winding flux tube of length $l$
  in $Z(5)$ at $\beta=1.85$, $\circ$, and $\beta=2.00$, $\bullet$.
  Nambu-Goto fit shown for illustration.}

\label{fig_k1NG_Z5b2.00b1.85}
\end{figure}

%\begin{figure}[htb]
%\begin	{center}
%\leavevmode
%\input	{./plot_k1NG_U1b2.20.tex}
%\end	{center}
%\caption{Energy of winding flux tube of length $l$
%%  in $U(1)$ at $\beta=2.20$.
%  Nambu-Goto fit shown for illustration.}
%\label{fig_k1NG_U1b2.20}
%\end{figure}

\begin{figure}[htb]
\begin	{center}
\leavevmode
\input	{./plot_k1NG_Z5U1.tex}
\end	{center}
\caption{Energy of winding flux tube of length $l$
  in $Z(5)$ at $\beta=1.85$, $\circ$, and $\beta=2.00$, $\bullet$,
  and in $U(1)$ at $\beta=2.20$, $\blacksquare$.
  Nambu-Goto fit shown for illustration.}
\label{fig_k1NG_Z5U1}
\end{figure}

%\begin{figure}[htb]
%\begin	{center}
%\leavevmode
%\input	{./plot_M0mm0pplog_Z6.tex}
%\end	{center}
%\caption{Masses of lightest $0^{--}$ and $0^{++}$ states in the $Z(6)$ gauge theory,
% at smaller $\beta$, at smaller $\beta$,  with exponential and power law fits to the $0{--}$ state.}
%\label{fig_M0mm0pplog_Z6}
%\end{figure}

\begin{figure}[htb]
\begin	{center}
\leavevmode
\input	{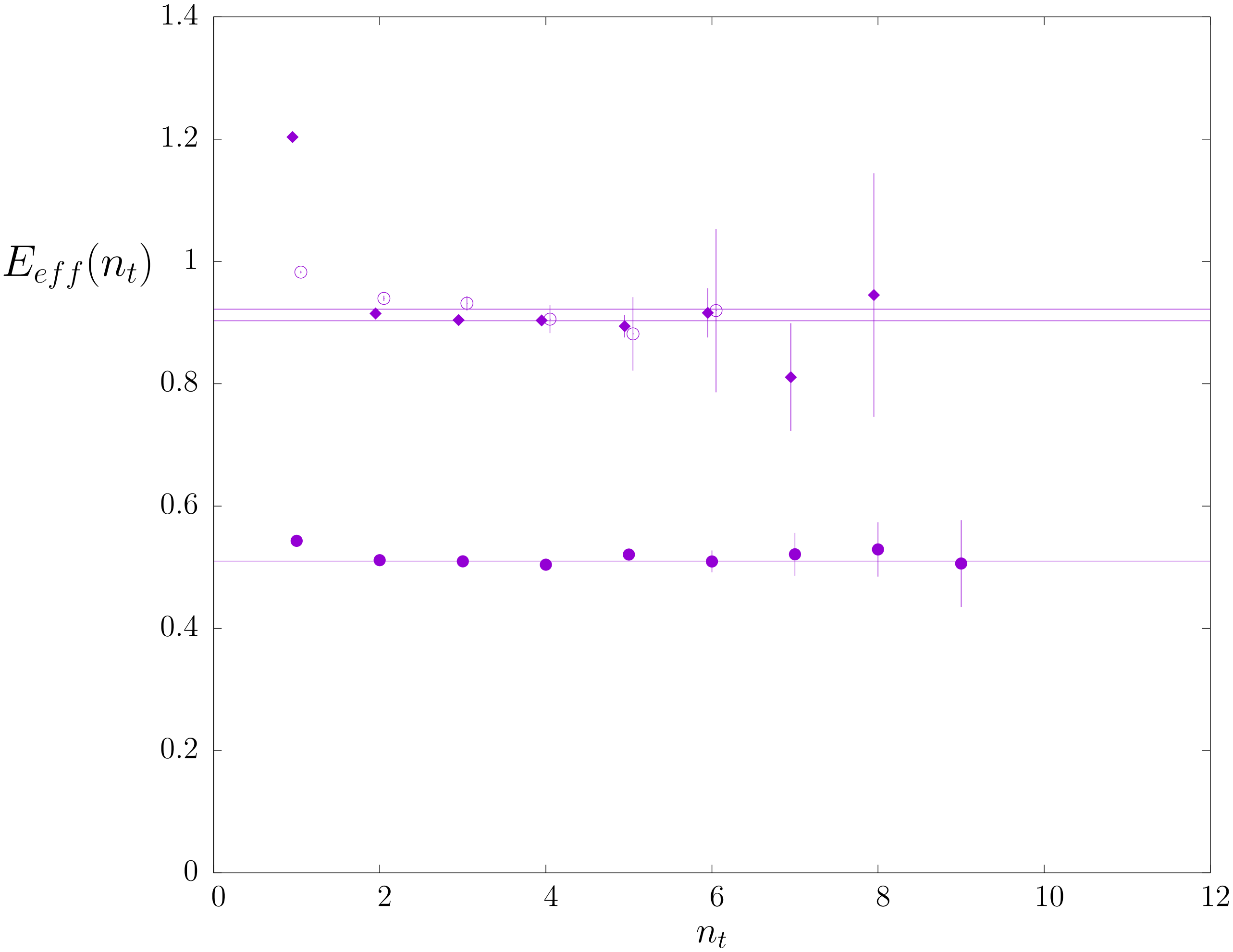}
\end	{center}
\caption{Effective energies of glueball and winding flux loop ground states on various lattices
  at $\beta=1.90$ in $Z(6)$: $0^{--}$,$\bullet$, on $20^248$ lattices;
  $0^{++}$,$\circ$, on $28^248$ lattices; $l$,$\blacklozenge$, on $16^232$ lattices}
\label{fig_Eeff_l0--0++Z6b1.90}
\end{figure}

\begin{figure}[htb]
\begin	{center}
\leavevmode
\input	{./plot_Eeff_l0--0++Z6l14b1.90.tex}
\end	{center}
\caption{Effective energies of glueball and winding flux loop ground states
  at $\beta=1.90$ in $Z(6)$ on $14^236$ lattices:
  $0^{--}$,$\bullet$, $0^{++}$,$\circ$, $l$,$\blacklozenge$.}
\label{fig_Eeff_l0--0++Z6l14b1.90}
\end{figure}

\begin{figure}[htb]
\begin	{center}
\leavevmode
\input	{./plot_Eeff_l0--0++Z6l60b2.50.tex}
\end	{center}
\caption{Effective energies of glueball and winding flux loop ground states
  at $\beta=2.50$ in $Z(6)$ on $60^280$ lattices:
  $0^{--}$,$\bullet$, $0^{++}$,$\circ$, $l$,$\blacklozenge$.}
\label{fig_Eeff_l0--0++Z6l60b2.50}
\end{figure}

%
%
%\subsection{Small $V$ phase.}

\begin{figure}[htb]
\begin	{center}
\leavevmode
\input	{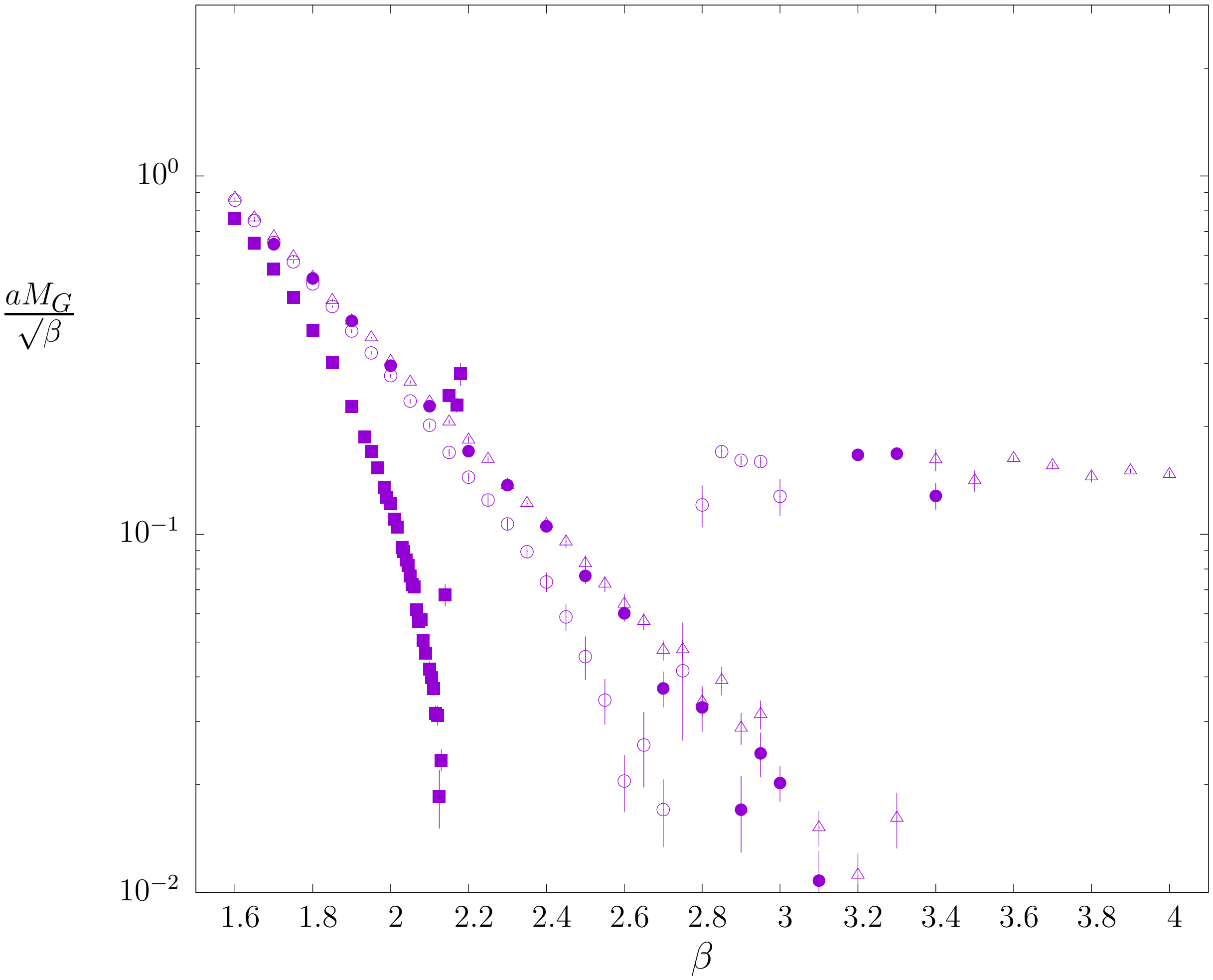}
\end	{center}
\caption{$0^{--}$ ground state masses in $Z(5)$, $\blacksquare$,
  $Z(6)$, $\circ$, $Z(7)$,$\bullet$, and $U(1)$, $\vartriangle$.
  Largest lattices are $80^2100$ except $60^280$ for $Z(5)$
  so system enters a small volume phase at larger $\beta$.}
\label{fig_M0mmlog_ZNU1}
\end{figure}

\begin{figure}[htb]
\begin	{center}
\leavevmode
\input	{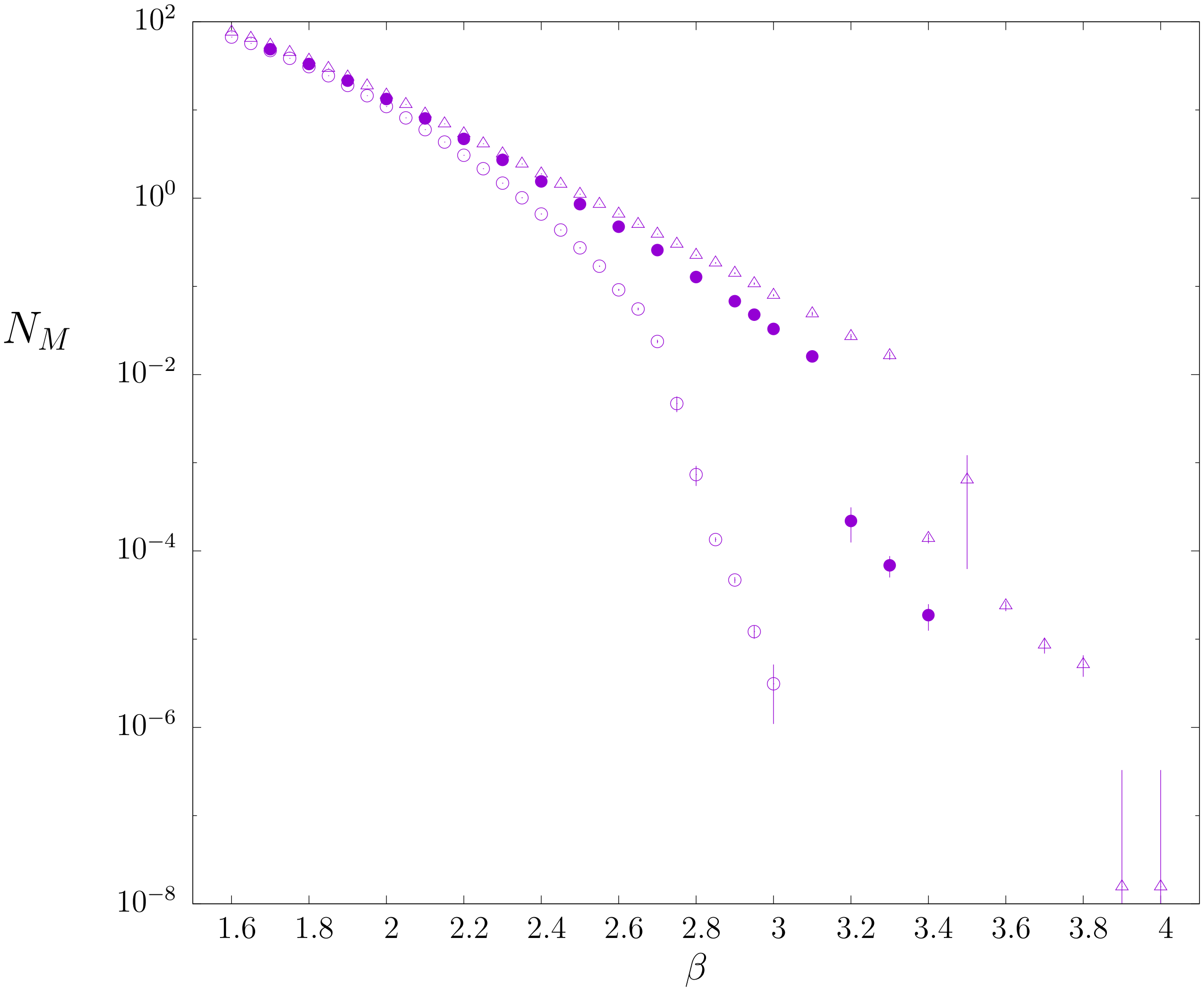}
\end	{center}
\caption{Number of monopoles per $10^4$ lattice volume for $Z(6)$, $\circ$,
  $Z(7)$, $\bullet$, and $U(1)$, $\vartriangle$, after 5 `cooling' sweeps. Lattice size is $80^2100$
  for $\beta \geq 2.60$. Note small volume phase transition for $Z(6)$, $Z(7)$ and $U(1)$
  at $\beta\sim 2.75$, $\beta\sim 3.15$ and  $\beta\sim 3.3$ respectively.}
\label{fig_Mon_Z6Z7U1}
\end{figure}

%
%\begin{figure}[htb]
%\begin	{center}
%\leavevmode
%\input	{./plot_MonV_Z5Z6Z7U1.tex}
%\end	{center}
%\caption{Number of monopoles per $10^4$ lattice volume for $Z5$, $\Box$, $Z6$, $\circ$,
%  $Z7$, $\bullet$, and $U(1)$, $\vartriangle$, after 5 `cooling' sweeps.
%  Lattice size is $80^2100$ for $\beta \geq 2.60$ except for $Z(5)$.
%  Note small volume phase transition for $Z5$, $Z6$, $Z7$ and $U(1)$
%  at $\beta\sim 2.14$, $\beta\sim 2.75$, $\beta\sim 3.15$ and  $\beta\sim 3.3$ respectively.}
%\label{fig_Mon_Z6Z7U1}
%\end{figure}

\begin{figure}[htb]
\begin	{center}
\leavevmode
\input	{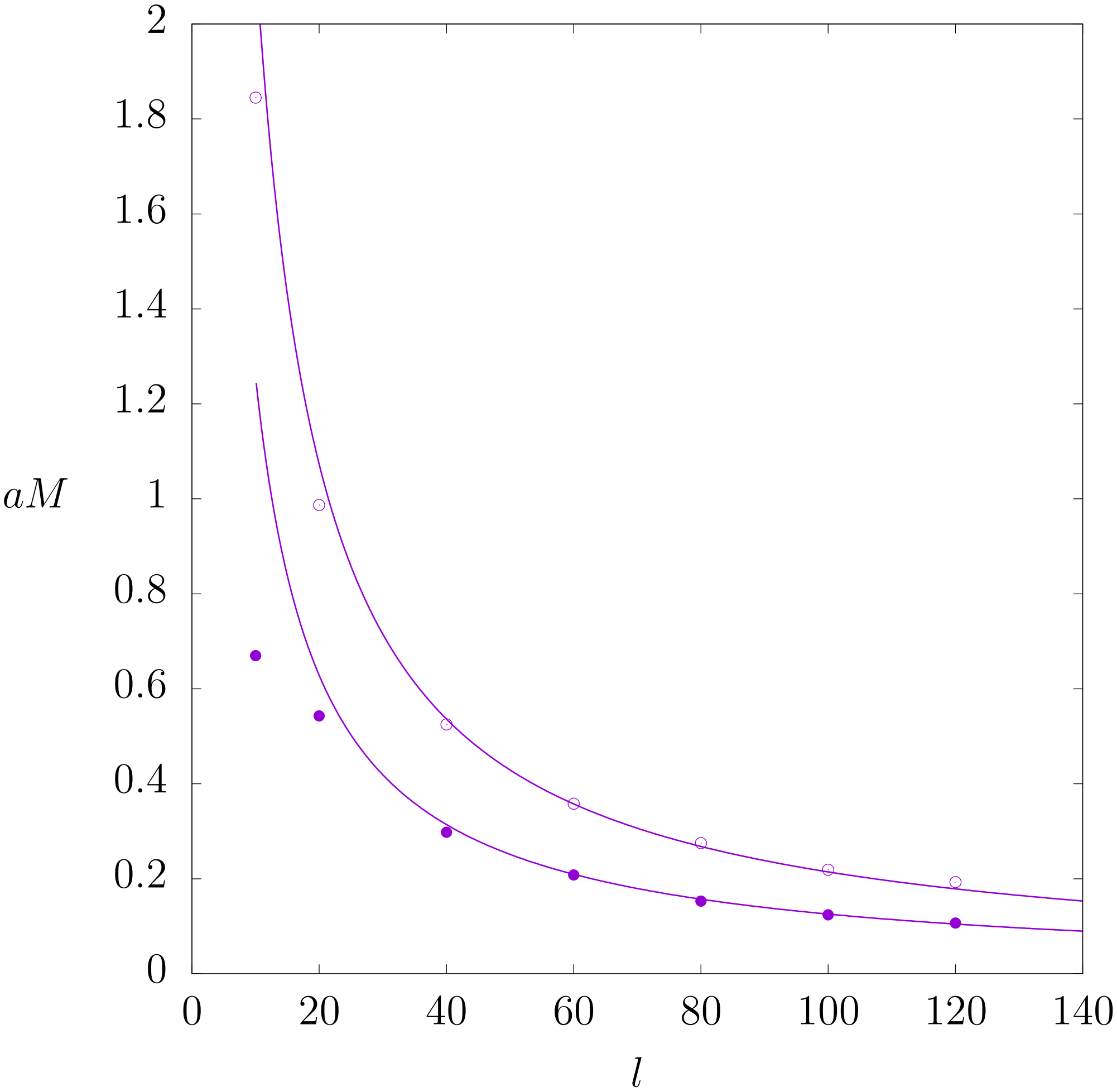}
\end	{center}
\caption{Lightest $0^{++}$, $\bullet$, and $0^{--}$, $\circ$, masses
  on $l^2$ spatial lattices at $\beta=2.90$ in $Z(6)$. Curves show the
  free compact boson predictions $4\pi/l$ and $2\pi(2+\sqrt{2})/l$.}
\label{fig_m0mm0pp_ll_Z6b2.90}
\end{figure}

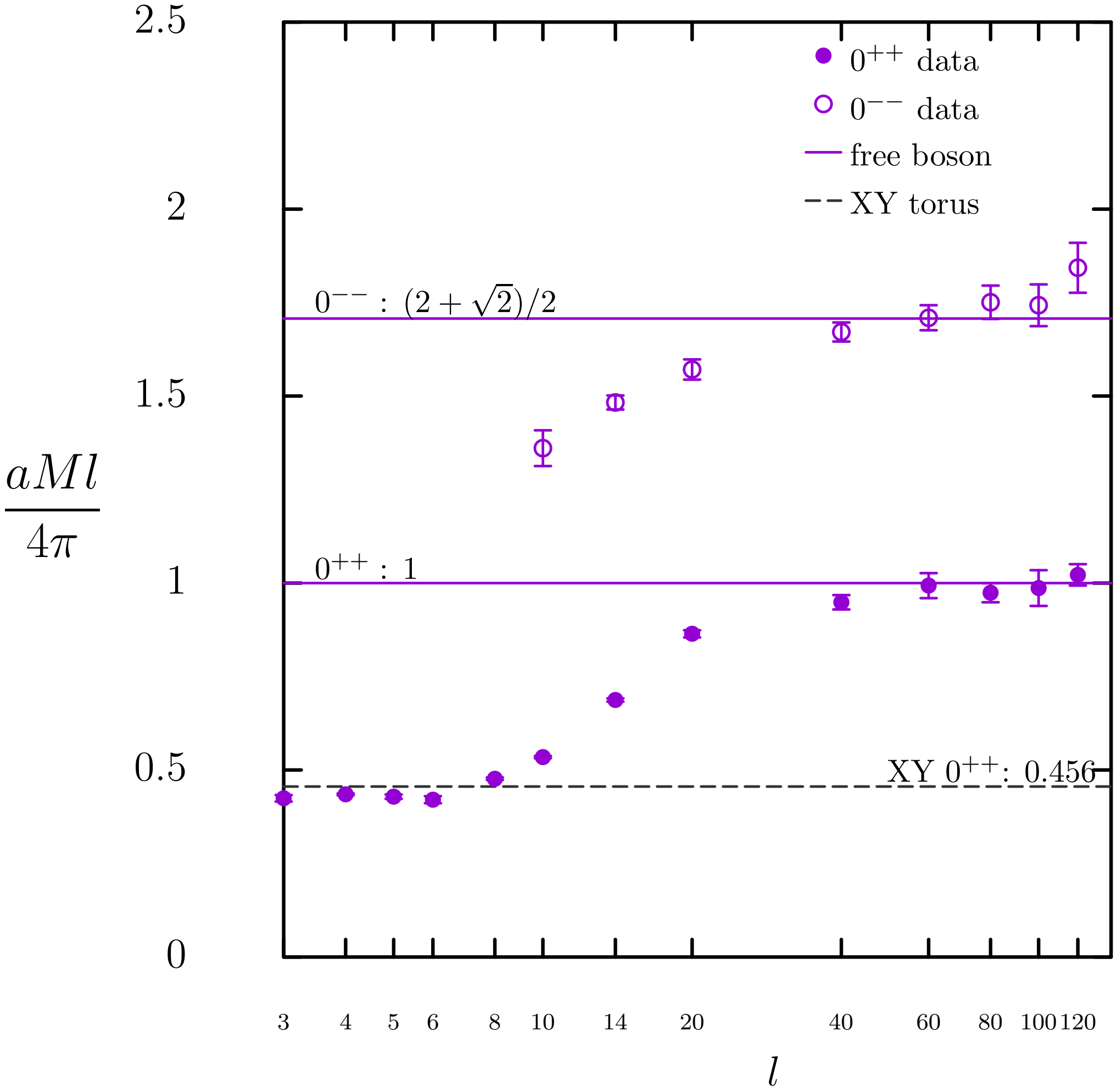
\begin{figure}[htb]
\begin	{center}
\leavevmode
% Generated by make_m0mm0pp_log_plot.py from the table in Figsn4.pdf.
% Self-contained LaTeX picture with embedded PostScript; suitable for latex/dvips.
\begingroup%
\makeatletter%
\newcommand{\PLOTspecial}{%
  \@sanitize\catcode`\%=14\relax\special}%
\setlength{\unitlength}{0.0500bp}%
\begin{picture}(7920,7560)(0,0)%
  {\PLOTspecial{"
/M {moveto} bind def
/L {lineto} bind def
/S {stroke} bind def
/C {setrgbcolor} bind def
/LW {setlinewidth} bind def
/FC {newpath 0 360 arc closepath fill} bind def
/OC {newpath 0 360 arc closepath stroke} bind def
1 setlinejoin 1 setlinecap
gsave
0 0 translate
0.050 0.050 scale
0 0 0 C 24 LW
newpath 1764 896 M 7414 896 L 7414 7279 L 1764 7279 L closepath S
newpath 1764 896 M 0 120 rlineto S
newpath 1764 7279 M 0 -120 rlineto S
newpath 2187 896 M 0 120 rlineto S
newpath 2187 7279 M 0 -120 rlineto S
newpath 2515 896 M 0 120 rlineto S
newpath 2515 7279 M 0 -120 rlineto S
newpath 2783 896 M 0 120 rlineto S
newpath 2783 7279 M 0 -120 rlineto S
newpath 3206 896 M 0 120 rlineto S
newpath 3206 7279 M 0 -120 rlineto S
newpath 3534 896 M 0 120 rlineto S
newpath 3534 7279 M 0 -120 rlineto S
newpath 4029 896 M 0 120 rlineto S
newpath 4029 7279 M 0 -120 rlineto S
newpath 4553 896 M 0 120 rlineto S
newpath 4553 7279 M 0 -120 rlineto S
newpath 5572 896 M 0 120 rlineto S
newpath 5572 7279 M 0 -120 rlineto S
newpath 6168 896 M 0 120 rlineto S
newpath 6168 7279 M 0 -120 rlineto S
newpath 6591 896 M 0 120 rlineto S
newpath 6591 7279 M 0 -120 rlineto S
newpath 6919 896 M 0 120 rlineto S
newpath 6919 7279 M 0 -120 rlineto S
newpath 7187 896 M 0 120 rlineto S
newpath 7187 7279 M 0 -120 rlineto S
newpath 1764 896 M 120 0 rlineto S
newpath 7414 896 M -120 0 rlineto S
newpath 1764 2173 M 120 0 rlineto S
newpath 7414 2173 M -120 0 rlineto S
newpath 1764 3449 M 120 0 rlineto S
newpath 7414 3449 M -120 0 rlineto S
newpath 1764 4726 M 120 0 rlineto S
newpath 7414 4726 M -120 0 rlineto S
newpath 1764 6002 M 120 0 rlineto S
newpath 7414 6002 M -120 0 rlineto S
newpath 1764 7279 M 120 0 rlineto S
newpath 7414 7279 M -120 0 rlineto S
[] 0 setdash 0.58 0.00 0.83 C 18 LW newpath 1764 3449 M 7414 3449 L S
[] 0 setdash 0.58 0.00 0.83 C 18 LW newpath 1764 5255 M 7414 5255 L S
[95 55] 0 setdash 0.20 0.20 0.20 C 18 LW newpath 1764 2060 M 7414 2060 L S
[] 0 setdash
0.58 0.00 0.83 C 18 LW
newpath 1764 1957 M 1764 2002 L S
newpath 1709 1957 M 1819 1957 L S
newpath 1709 2002 M 1819 2002 L S
1764 1980 55 FC
newpath 2187 2000 M 2187 2013 L S
newpath 2132 2000 M 2242 2000 L S
newpath 2132 2013 M 2242 2013 L S
2187 2007 55 FC
newpath 2515 1976 M 2515 2006 L S
newpath 2460 1976 M 2570 1976 L S
newpath 2460 2006 M 2570 2006 L S
2515 1991 55 FC
newpath 2783 1946 M 2783 1994 L S
newpath 2728 1946 M 2838 1946 L S
newpath 2728 1994 M 2838 1994 L S
2783 1970 55 FC
newpath 3206 2105 M 3206 2122 L S
newpath 3151 2105 M 3261 2105 L S
newpath 3151 2122 M 3261 2122 L S
3206 2113 55 FC
newpath 3534 2253 M 3534 2269 L S
newpath 3479 2253 M 3589 2253 L S
newpath 3479 2269 M 3589 2269 L S
3534 2261 55 FC
newpath 4029 2640 M 4029 2662 L S
newpath 3974 2640 M 4084 2640 L S
newpath 3974 2662 M 4084 2662 L S
4029 2651 55 FC
newpath 4553 3078 M 4553 3127 L S
newpath 4498 3078 M 4608 3078 L S
newpath 4498 3127 M 4608 3127 L S
4553 3103 55 FC
newpath 5572 3269 M 5572 3367 L S
newpath 5517 3269 M 5627 3269 L S
newpath 5517 3367 M 5627 3367 L S
5572 3318 55 FC
newpath 6168 3346 M 6168 3517 L S
newpath 6113 3346 M 6223 3346 L S
newpath 6113 3517 M 6223 3517 L S
6168 3432 55 FC
newpath 6591 3318 M 6591 3448 L S
newpath 6536 3318 M 6646 3318 L S
newpath 6536 3448 M 6646 3448 L S
6591 3383 55 FC
newpath 6919 3293 M 6919 3537 L S
newpath 6864 3293 M 6974 3293 L S
newpath 6864 3537 M 6974 3537 L S
6919 3415 55 FC
newpath 7187 3432 M 7187 3578 L S
newpath 7132 3432 M 7242 3432 L S
newpath 7132 3578 M 7242 3578 L S
7187 3505 55 FC
newpath 3534 4248 M 3534 4492 L S
newpath 3479 4248 M 3589 4248 L S
newpath 3479 4492 M 3589 4492 L S
3534 4370 55 OC
newpath 4029 4634 M 4029 4730 L S
newpath 3974 4634 M 4084 4634 L S
newpath 3974 4730 M 4084 4730 L S
4029 4682 55 OC
newpath 4553 4838 M 4553 4976 L S
newpath 4498 4838 M 4608 4838 L S
newpath 4498 4976 M 4608 4976 L S
4553 4907 55 OC
newpath 5572 5098 M 5572 5228 L S
newpath 5517 5098 M 5627 5098 L S
newpath 5517 5228 M 5627 5228 L S
5572 5163 55 OC
newpath 6168 5175 M 6168 5346 L S
newpath 6113 5175 M 6223 5175 L S
newpath 6113 5346 M 6223 5346 L S
6168 5260 55 OC
newpath 6591 5252 M 6591 5480 L S
newpath 6536 5252 M 6646 5252 L S
newpath 6536 5480 M 6646 5480 L S
6591 5366 55 OC
newpath 6919 5203 M 6919 5488 L S
newpath 6864 5203 M 6974 5203 L S
newpath 6864 5488 M 6974 5488 L S
6919 5346 55 OC
newpath 7187 5431 M 7187 5772 L S
newpath 7132 5431 M 7242 5431 L S
newpath 7132 5772 M 7242 5772 L S
7187 5602 55 OC
0.58 0.00 0.83 C 18 LW 5450 7050 55 FC
0.58 0.00 0.83 C 18 LW 5450 6720 55 OC
[] 0 setdash 0.58 0.00 0.83 C 18 LW newpath 5330 6390 M 5570 6390 L S
[95 55] 0 setdash 0.20 0.20 0.20 C 18 LW newpath 5330 6060 M 5570 6060 L S
[] 0 setdash
grestore
  }}%
\put(5109,120){\makebox(0,0){\large{$l$}}}%
\put(185,3980){\makebox(0,0){\Large{$\displaystyle \frac{aMl}{4\pi}$}}}%
\put(1764,440){\makebox(0,0){\scriptsize{$\strut 3$}}}%
\put(2187,440){\makebox(0,0){\scriptsize{$\strut 4$}}}%
\put(2515,440){\makebox(0,0){\scriptsize{$\strut 5$}}}%
\put(2783,440){\makebox(0,0){\scriptsize{$\strut 6$}}}%
\put(3206,440){\makebox(0,0){\scriptsize{$\strut 8$}}}%
\put(3534,440){\makebox(0,0){\scriptsize{$\strut 10$}}}%
\put(4029,440){\makebox(0,0){\scriptsize{$\strut 14$}}}%
\put(4553,440){\makebox(0,0){\scriptsize{$\strut 20$}}}%
\put(5572,440){\makebox(0,0){\scriptsize{$\strut 40$}}}%
\put(6168,440){\makebox(0,0){\scriptsize{$\strut 60$}}}%
\put(6591,440){\makebox(0,0){\scriptsize{$\strut 80$}}}%
\put(6919,440){\makebox(0,0){\scriptsize{$\strut 100$}}}%
\put(7187,440){\makebox(0,0){\scriptsize{$\strut 120$}}}%
\put(1100,896){\makebox(0,0)[r]{\large{$\strut 0$}}}%
\put(1100,2173){\makebox(0,0)[r]{\large{$\strut 0.5$}}}%
\put(1100,3449){\makebox(0,0)[r]{\large{$\strut 1$}}}%
\put(1100,4726){\makebox(0,0)[r]{\large{$\strut 1.5$}}}%
\put(1100,6002){\makebox(0,0)[r]{\large{$\strut 2$}}}%
\put(1100,7279){\makebox(0,0)[r]{\large{$\strut 2.5$}}}%
\put(1974,3564){\makebox(0,0)[l]{\small{$0^{++}:\,1$}}}%
\put(1974,5370){\makebox(0,0)[l]{\small{$0^{--}:\,(2+\sqrt2)/2$}}}%
\put(7319,2180){\makebox(0,0)[r]{\small{XY $0^{++}$: $0.456$}}}%
\put(5630,7035){\makebox(0,0)[l]{\small{$0^{++}$ data}}}%
\put(5630,6705){\makebox(0,0)[l]{\small{$0^{--}$ data}}}%
\put(5630,6375){\makebox(0,0)[l]{\small{free boson}}}%
\put(5630,6045){\makebox(0,0)[l]{\small{XY torus}}}%
\end{picture}%
\endgroup
 
\end	{center}
\caption{Lightest $0^{++}$, $\bullet$, and $0^{--}$, $\circ$, masses
  on $l^2$ spatial lattices at $\beta=2.90$ in $Z(6)$, normalized as
  $aMl/4\pi$. The horizontal lines show the free compact boson predictions
  for the $0^{++}$ and $0^{--}$ states and the lowest $A_1$ prediction
  for the square torus at the XY fixed point \cite{A27a}.}
\label{fig_m0mm0pp_ll_Z6b2.90log}
\end{figure}

\begin{figure}[htb]
\begin	{center}
\leavevmode
\input	{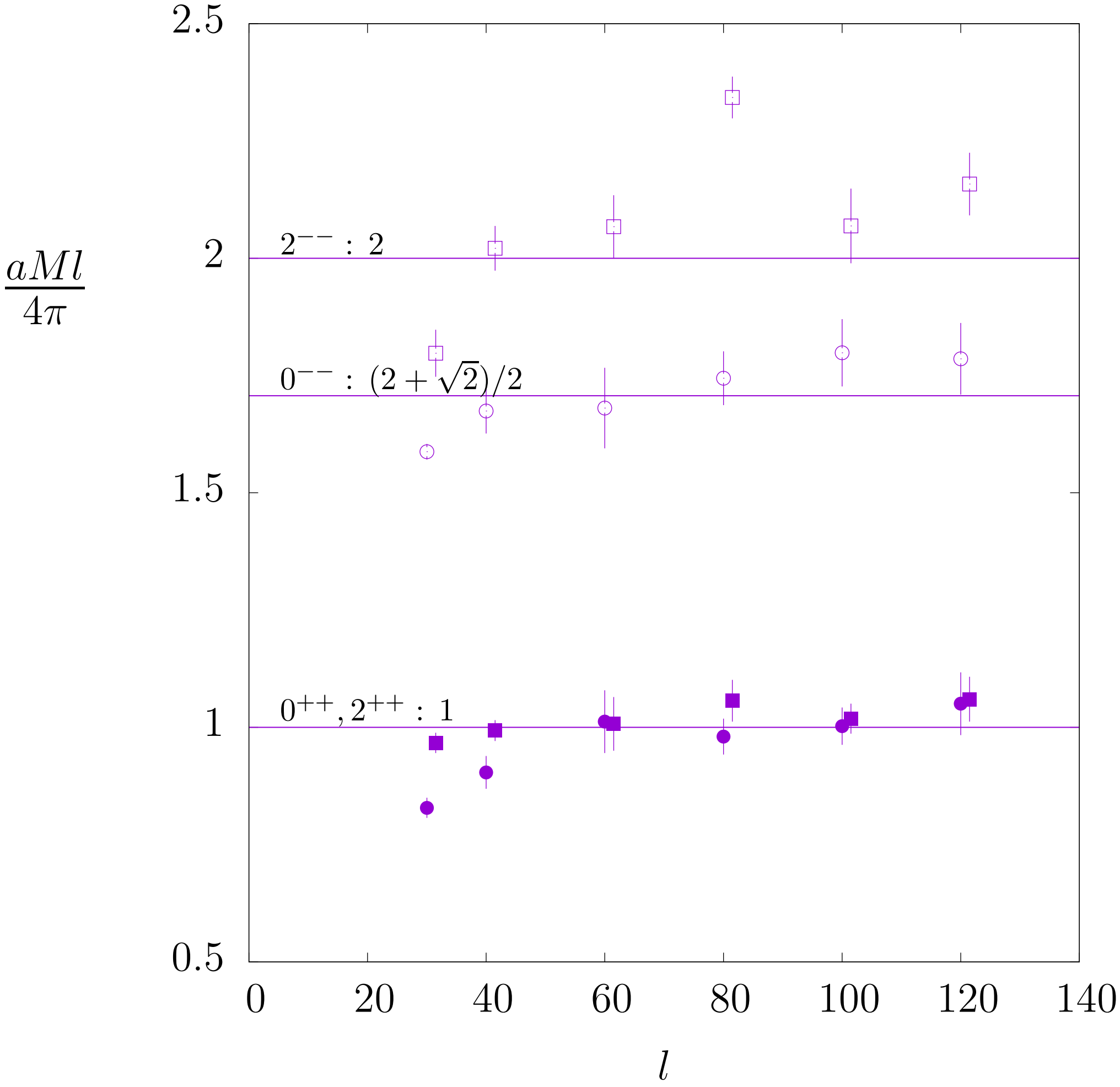}
\end	{center}
\caption{Lightest $0^{++}$, $\bullet$, $0^{--}$, $\circ$,
  $2^{++}$, $\blacksquare$, and $2^{--}$, $\square$, masses
  on $l^2$ spatial lattices at $\beta=2.95$ in $Z(6)$.
  Squares shifted for clarity. Lines include
  predicted values (see text).}
\label{fig_m02mm02pp_ll_Z6b2.95n}
\end{figure}

\begin{figure}[htb]
\begin	{center}
\leavevmode
\input	{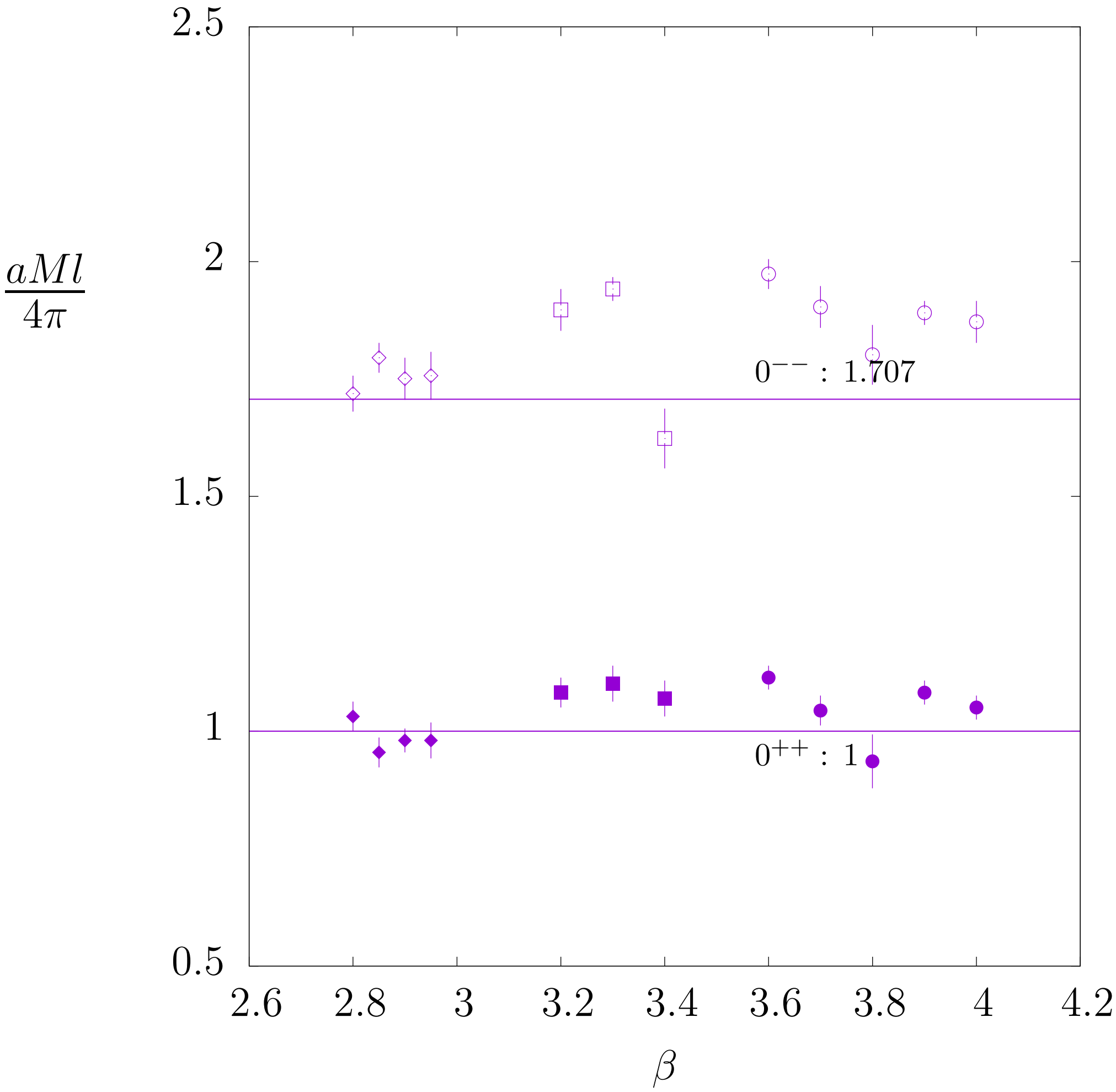}
\end	{center}
\caption{Lightest masses of $0^{++}$, solid points, and $0^{--}$, open points, 
  on $l\times l$ spatial lattices with $l=80$ for  $Z(6)$ (diamonds), $Z(7)$
  (squares) and $U(1)$ (circles). Lines include
  predicted values (see text).}
\label{fig_m0mm0pp_ll80_AllCFTn}
\end{figure}

\begin{figure}[htb]
\begin	{center}
\leavevmode
\input	{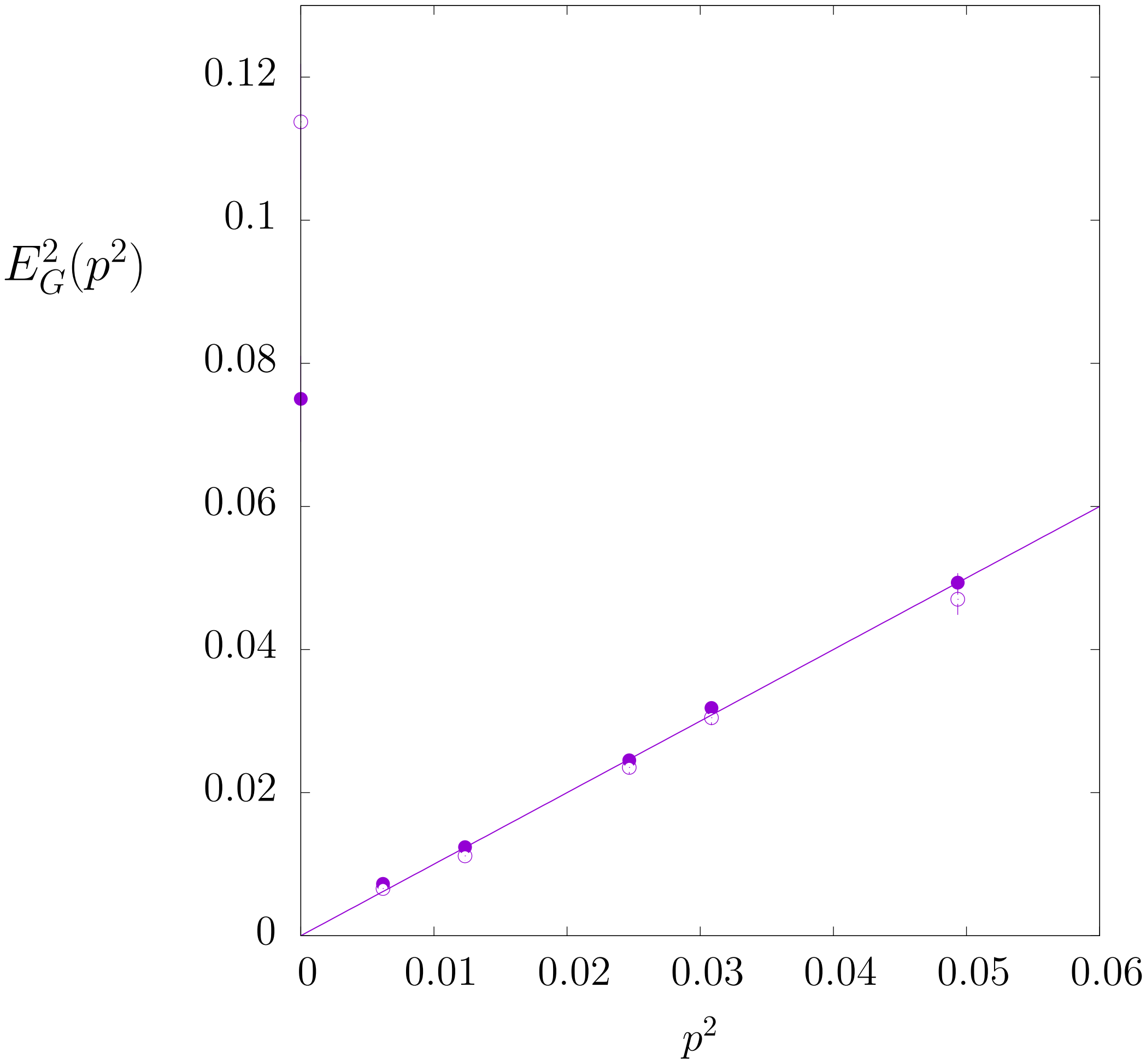}
\end	{center}
\caption{Lightest $0^{--}$,$\bullet$, and $2^{--}$, $\circ$, energies squared versus
  momentum squared in $Z(6)$ on a $80^2100$ lattice at $\beta=2.95$, in the
  small volume compact boson regime. The line is the dispersion relation for a massless particle,
  i.e. $E^2=p^2$. The solid and open points have been shifted vertically by $\pm 0.0005$
  for clarity.}
\label{fig_m0mm2mm_p_ll80_CFT}
\end{figure}

\begin{figure}[htb]
\begin	{center}
\leavevmode
\input	{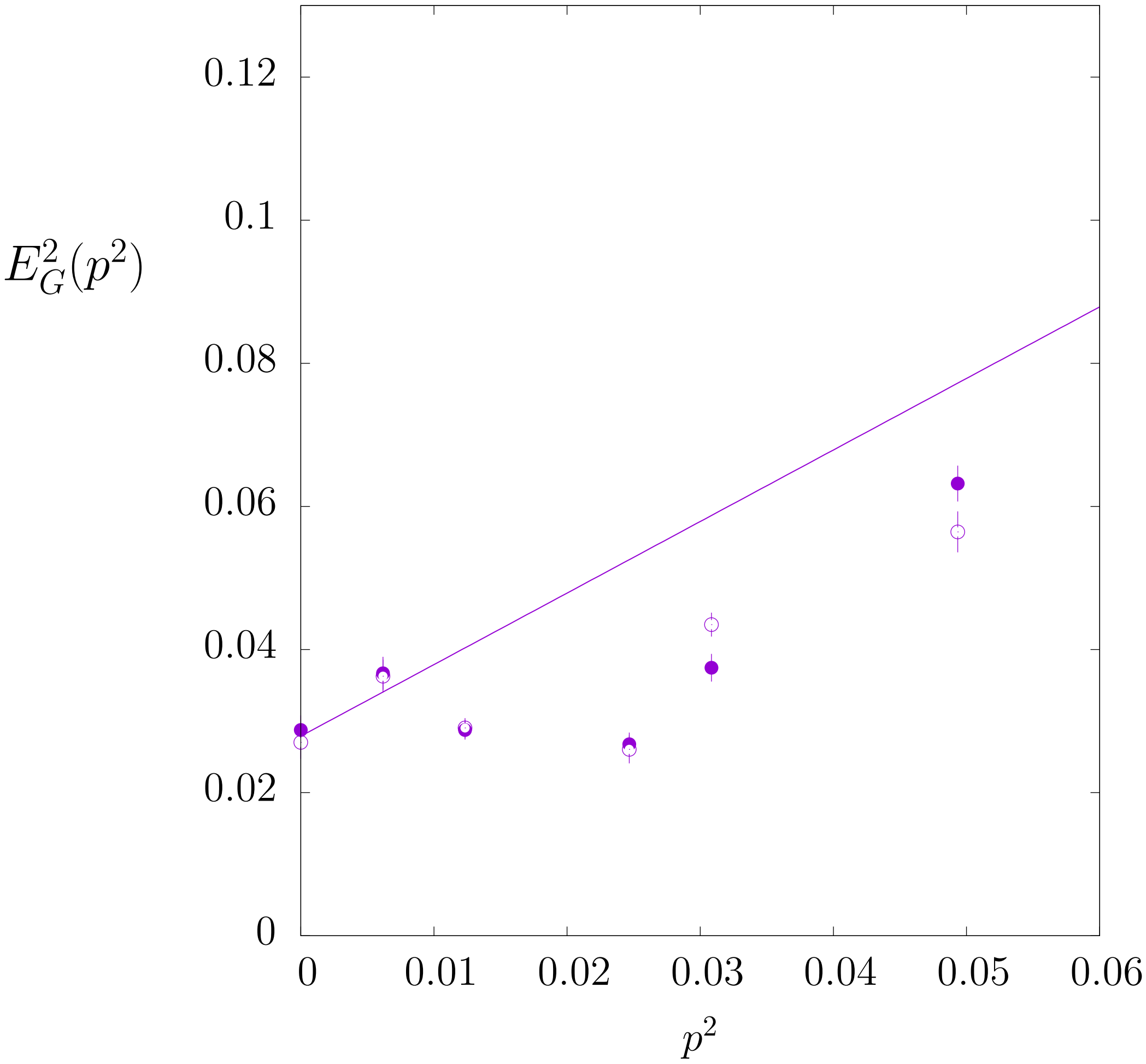}
\end	{center}
\caption{Lightest $0^{++}$,$\bullet$, and $2^{++}$, $\circ$, energies squared versus
  momentum squared in $Z(6)$ on a $80^2100$ lattice at $\beta=2.95$, in the
  small volume compact boson regime. The line is the dispersion relation $E^2(p)=E^2(0)+p^2$.
  The solid and open points have been shifted vertically by $\pm 0.0002$
  for clarity.}
\label{fig_m0pp2pp_p_ll80_CFT}
\end{figure}

\begin{figure}[htb]
\begin	{center}
\leavevmode
\input	{./plot_Eeff_l0--0++Z6l80b2.90.tex}
\end	{center}
\caption{Effective energies  of glueball and winding flux loop ground states
  at $\beta=2.90$ in $Z(6)$ on $80^2100$ lattices:
  $0^{--}$,$\bullet$, $0^{++}$,$\circ$, $l$,$\blacklozenge$.}
\label{fig_Eeff_l0--0++Z6l80b2.90}
\end{figure}

\begin{figure}[p]
\centering
\includegraphics[width=0.93\textwidth]{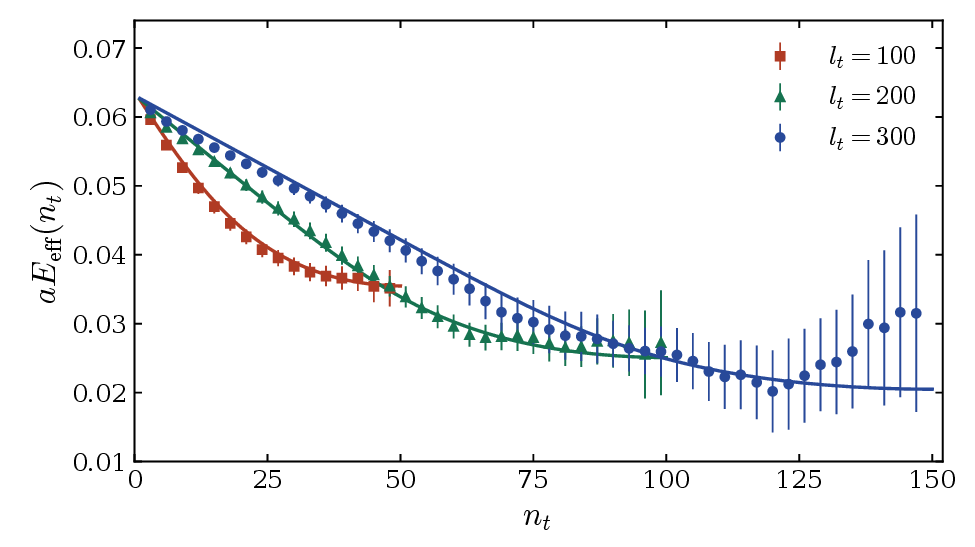}
\caption{Effective winding flux energies on $20^2\times l_t$ lattices in $Z(6)$
at $\beta=2.90$. The curves are obtained from Eq.~(\ref{eqn_zero_winding_correlator})
using $aE_1=0.0629$ from the $40^2\times 200$ lattice and the same prescription
for extracting effective energies as for the lattice data. Every third point is shown.}
\label{fig_Eeff_l_Z6b2.90}
\end{figure}

\begin{figure}[p]
\centering
\includegraphics[width=0.93\textwidth]{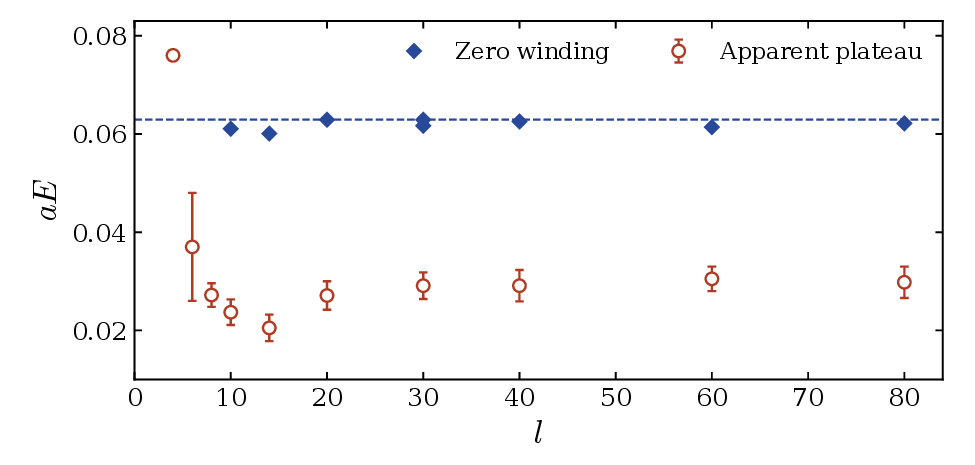}
\caption{Winding flux energies on $l^2\times 200$ lattices in $Z(6)$ at $\beta=2.90$.
Diamonds show the central values from uncorrelated fits of the zero winding
profile to the effective energies for $11\leq n_t\leq99$.
The dashed line is the result from the $40^2\times 200$ correlator.
Circles show single cosh fits to the apparent late time plateaux.}
\label{fig_El_Z6b2.90n}
\end{figure}

%\begin{figure}[htb]
%\begin	{center}
%\leavevmode
%\input	{./plot_m0mm0pp_ll_Z6b2.90n.tex}
%\end	{center}
%\caption{Lightest $0^{++}$, $\bullet$, and $0^{--}$, $\circ$, masses
%  on $l^2$ spatial lattices at $\beta=2.90$ in $Z(6)$. Lines include
%  predicted values (see text).}
%\label{fig_m0mm0pp_ll_Z6b2.90n}
%\end{figure}

%
%
%\subsection{High $T$ phase.}

\begin{figure}[htb]
\begin	{center}
\leavevmode
\input	{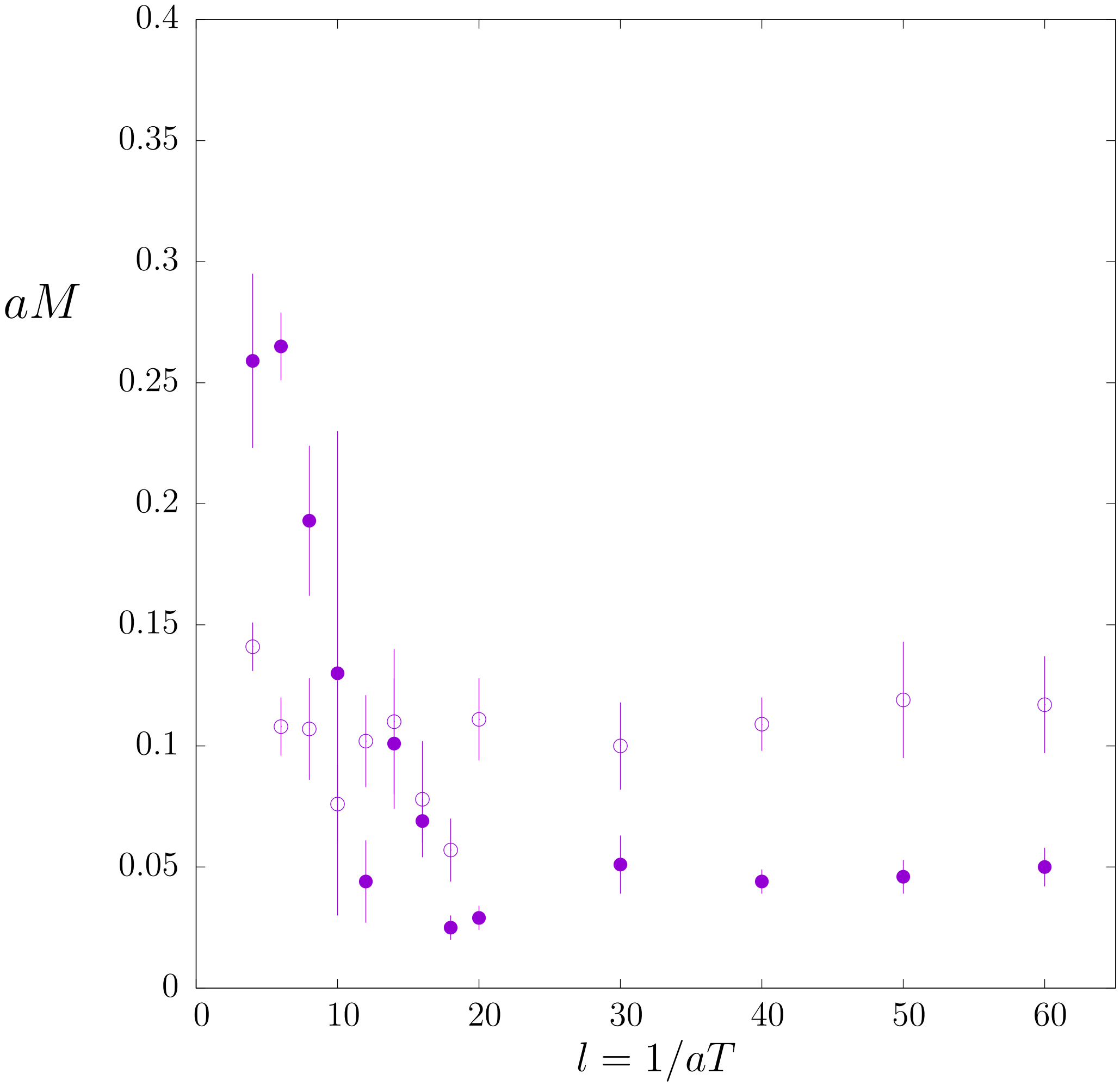}
\end	{center}
\caption{$J^{PC}=0^{--}$, $\bullet$, and $0^{++}$, $\circ$, glueball masses
  on $l\times 120^2$ lattices, i.e. at `temperature' $aT=1/l$.
  All at $\beta=2.60$ in $Z(6)$. Masses obtained from correlators of
  contractible closed loops localised on the $l\times 120$ lattice slices.
%\fixme{Need some clarification about how to compute the correlators}
}
\label{fig_m0mm0pp_l_yz120b2.60}
\end{figure}

\begin{figure}[htb]
\begin	{center}
\leavevmode
\input	{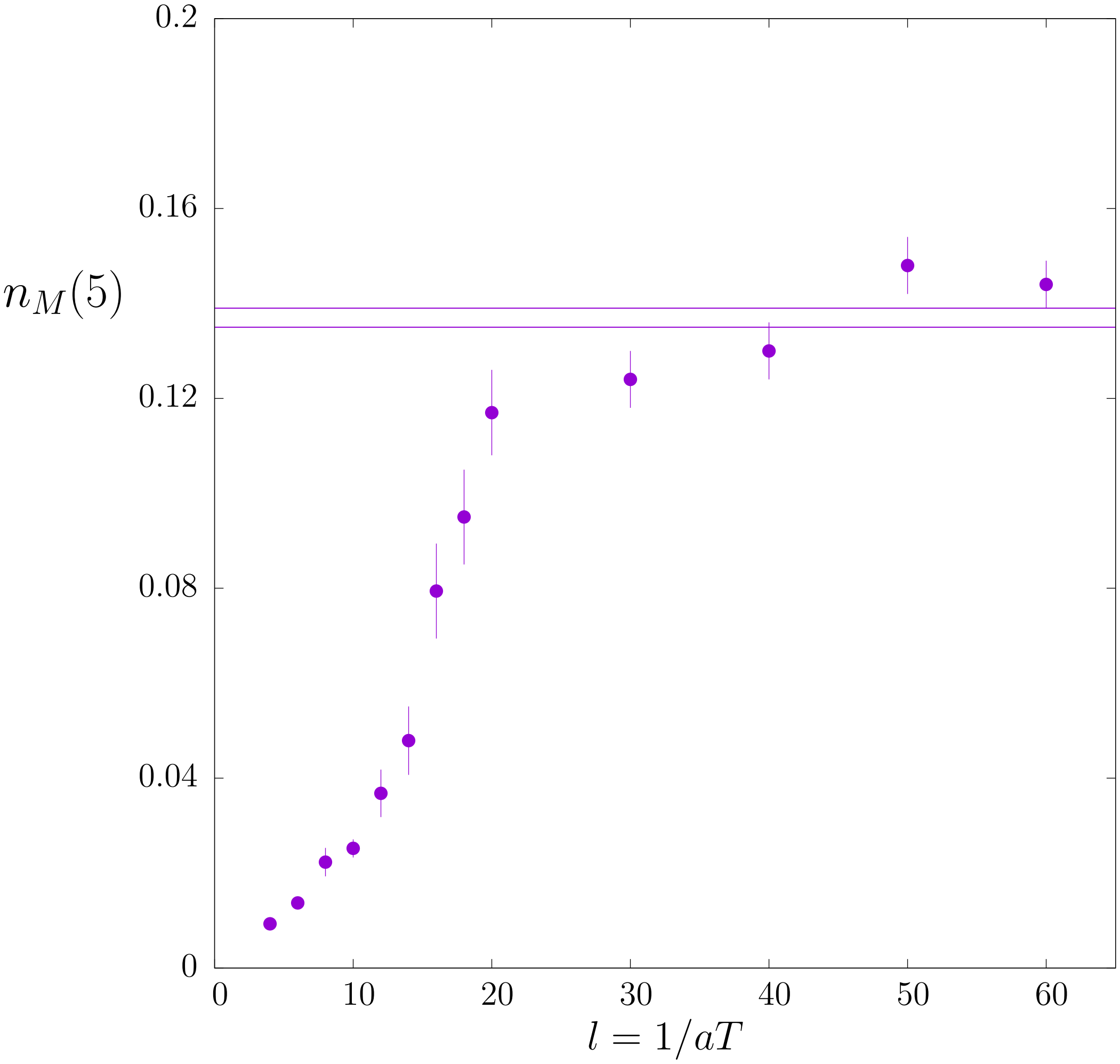}
\end	{center}
\caption{Number of $M\bar{M}$ pairs per $120^2$ cubes,
  $\bullet$, on $l\times 120^2$ lattices after 5 cooling sweeps,
  i.e. at temperature $aT=1/l$, at $\beta=2.60$ in $Z(6)$.
  Horizontal lines are respective $\pm 1\sigma$ error bands
  obtained from very large lattices (average of $100^2140$ and $80^2100$).}
\label{fig_monc5_l_yz120b2.60}
\end{figure}

\begin{figure}[p]
\centering
\resizebox{0.59\linewidth}{!}{\input{./plot_El6_lperp_b2.60.tex}}\par
\vspace{0.45cm}
\includegraphics[width=0.99\linewidth]{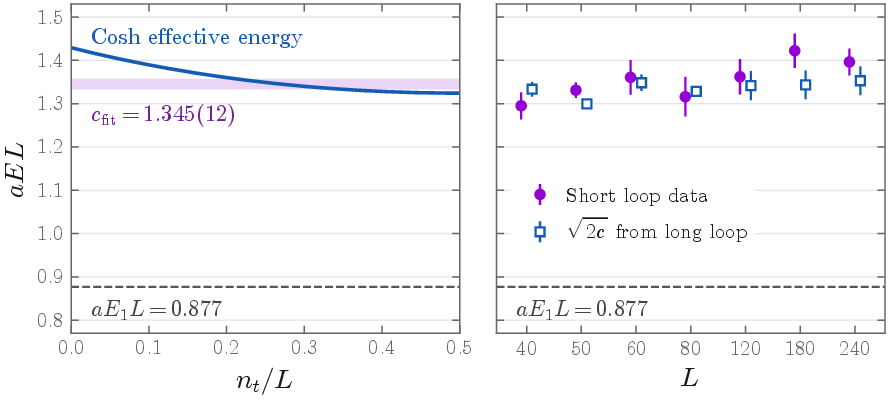}
\caption{Flux loops on $6\times L^2$ lattices at $\beta=2.60$ in $Z(6)$.
  Top: energies extracted for the loop of length $6$ as a function of $L=l_\perp$.
  The fit $aE=c_{\rm fit}/L$ gives $c_{\rm fit}=1.345(12)$ with
  $\chi^2/{\rm dof}=9.74/6$. Bottom left: the cosh effective energy of
  Eq.~(\ref{eqn_zero_winding_correlator}) for $c=0.877$ from Fig.~\ref{fig__Ely_x6yt40-240b2.60},
  compared with $c_{\rm fit}$ (shaded band). Bottom right: the data above
  multiplied by $L$ (circles) and the midpoint estimate $\sqrt{2c}$ (squares)
  using $c=36aE_{\rm long}/L$ separately at each $L$. The dashed lines show
  the energy of one unit of flux in units of $1/(aL)$.}
\label{fig__El6_lperpb2.60}
\end{figure}

\begin{figure}[htb]
\begin	{center}
\leavevmode
\input	{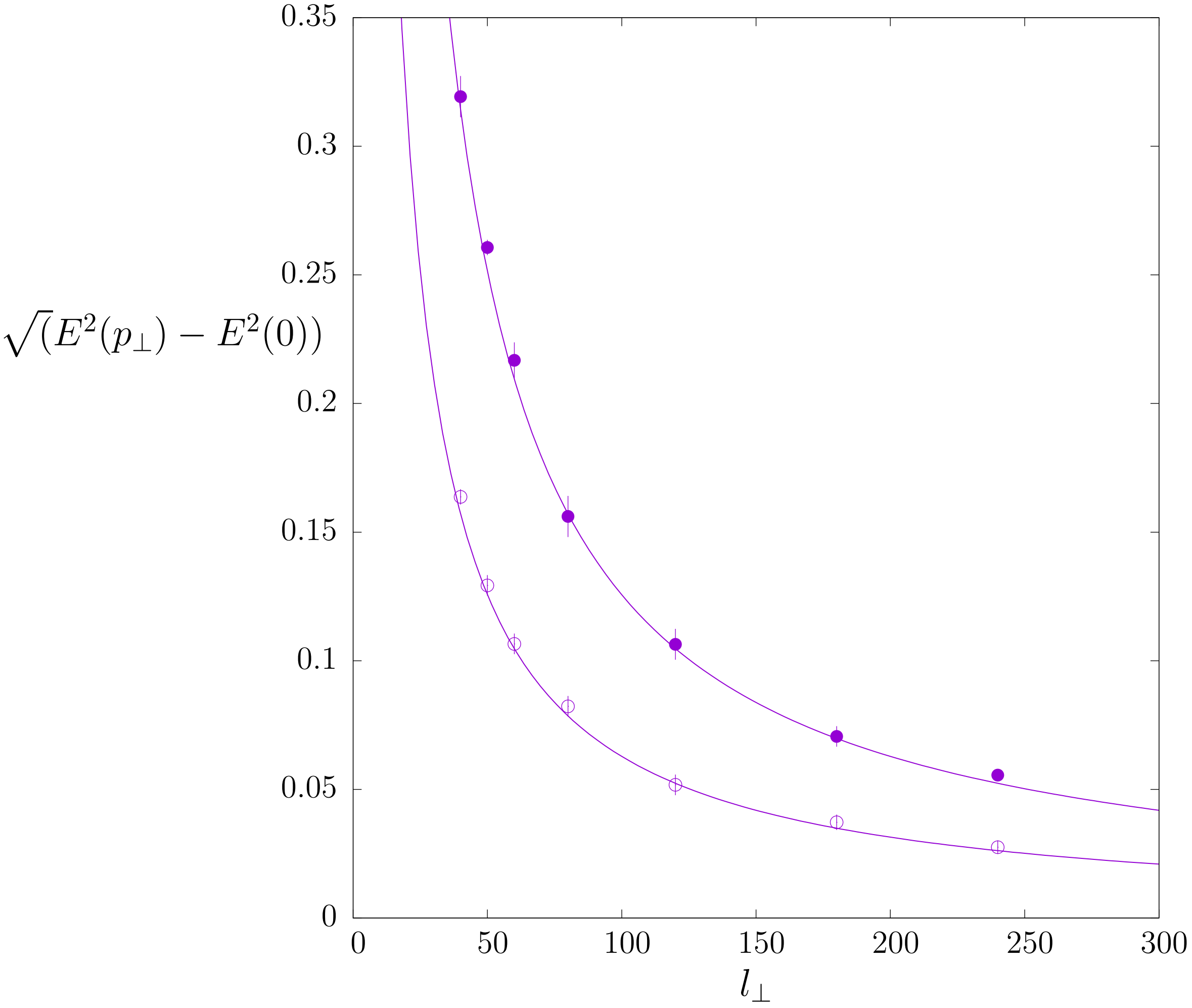}
\end	{center}
\caption{Test of $E^2(p)=p^2+E^2(0)$ for a winding flux loop of length l=6,
  on $6\times l_\perp$ spatial lattices for lightest two transverse momenta,
  $p=p_\perp=2\pi/l_\perp,\circ$ and  $4\pi/l_\perp,\bullet$, with
  solid curves equal to these momenta. In $Z(6)$ at $\beta=2.60$.}
\label{fig__El6p_lperpb2.60}
\end{figure}

\begin{figure}[htb]
\begin	{center}
\leavevmode
\includegraphics[width=0.92\linewidth]{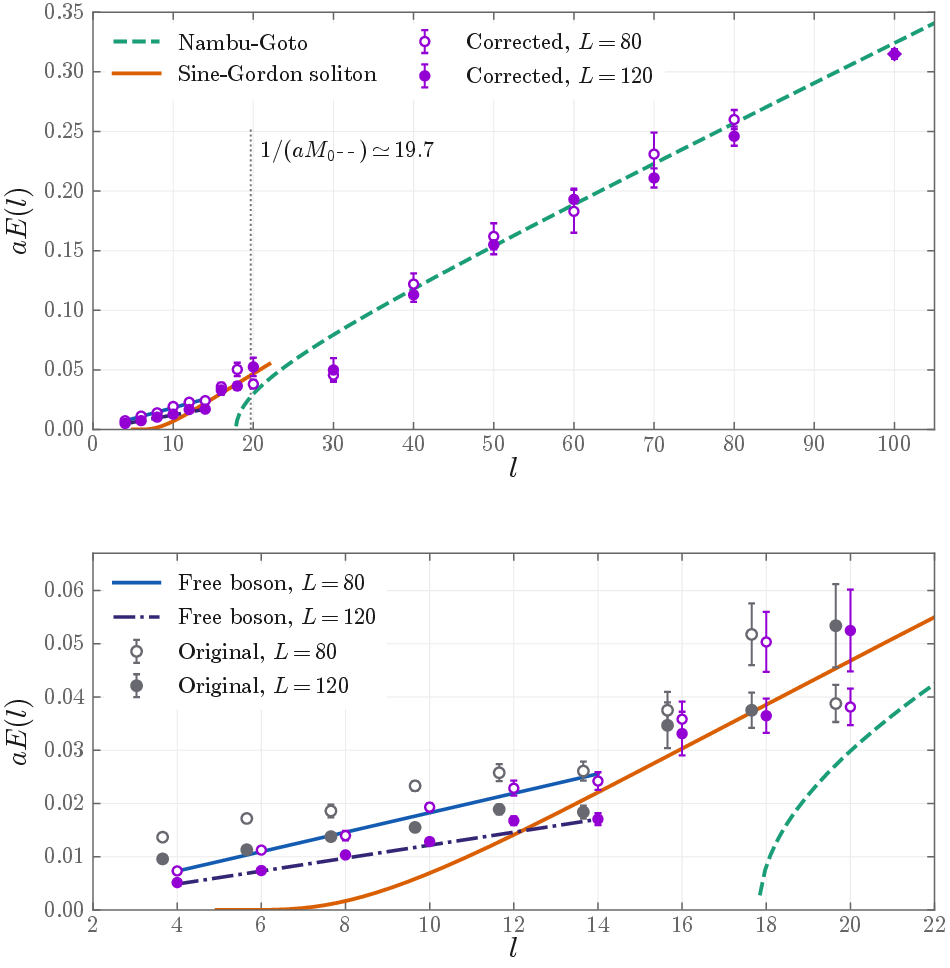}
\end	{center}
\caption{Winding flux energies in $Z(6)$ at $\beta=2.60$ as a function of the loop
  length $l$. The lower panel enlarges the small $l$ region. The dashed green curve
  is the Nambu--Goto prediction for $a^2\sigma=0.00329$ and the orange curve is the
  sine-Gordon soliton mass for the same tension and $aM_{0^{--}}=0.0508$.
  The straight lines show the free boson prediction $aE_1=\pi^2 aK l/(18L)$.
  Purple circles show the corrected energies. In the lower panel the original
  measurements (grey circles) are shifted slightly to the left for clarity.
  We estimate the correction by fitting
  the logarithm of Eq.~(\ref{eqn_flux_rotor_trace}) with uniform weights over
  $0.2\leq n_t/L\leq0.5$. The error bars show the rescaled statistical errors.
  The diamond is the measurement on the $100^2\times140$ lattice.}
\label{fig__El4-80_yt80-120_b2.60}
\end{figure}

\begin{figure}[htb]
\begin	{center}
\leavevmode
\input	{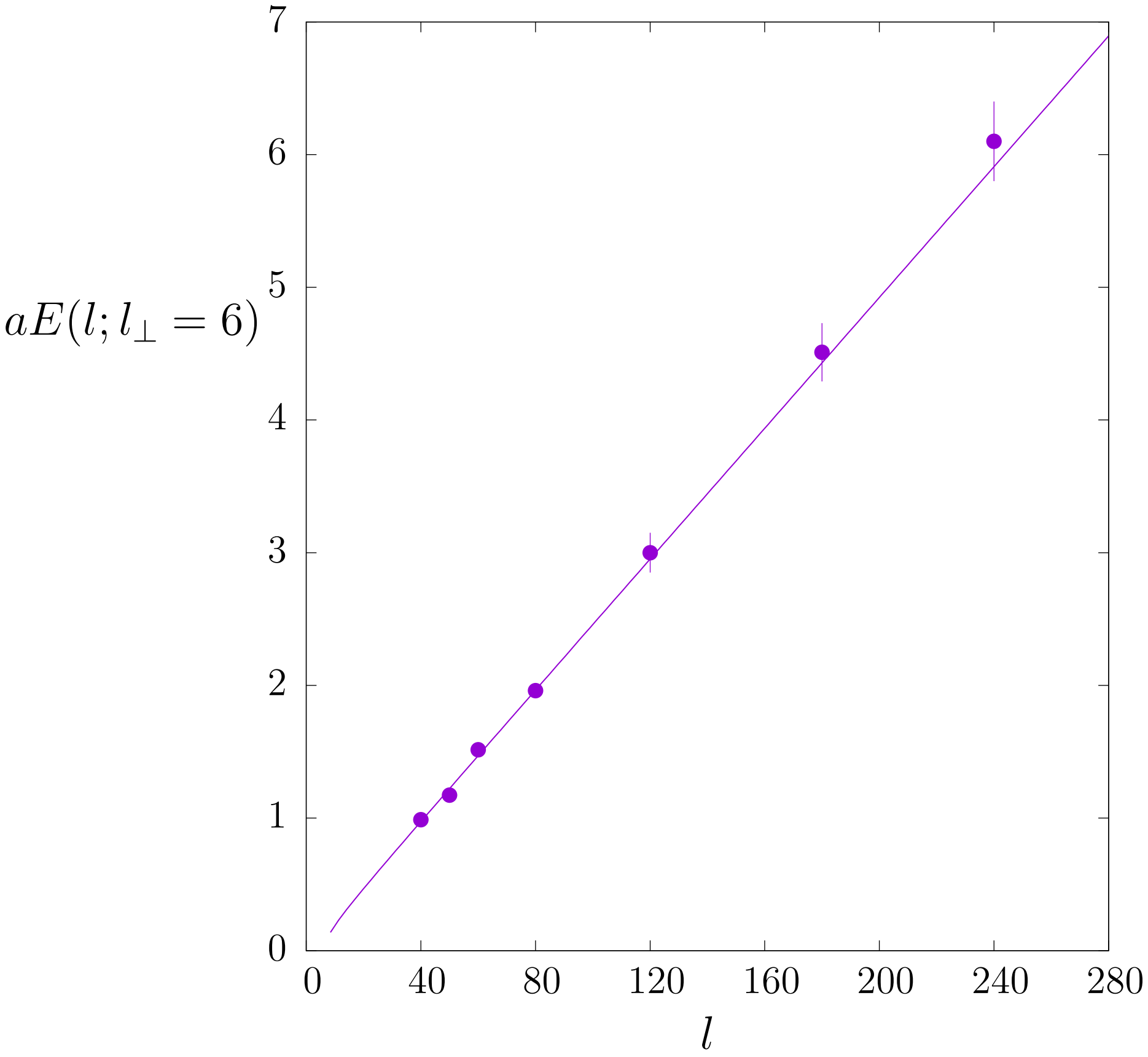}
\end	{center}
\caption{Energy of winding flux loop of length $l$ on $l\times 6$ spatial lattices
  at $\beta=2.60$ in $Z(6)$. Curve is a Nambu-Goto fit.}
\label{fig__Ely_x6yt40-240b2.60}
\end{figure}

\clearpage

%\begin{figure}[htb]
%\begin	{center}
%\leavevmode
%\input	{./plot_El80-120_lperp_b2.60.tex}
%\end	{center}
%\caption{Energy of flux loop of length l=120, $\bullet$, on $120\times l_\perp$ spatial lattices
%  with $l_\perp\in [4,80]$; also for length l=80, $\circ$, on $80\times l_\perp$ spatial lattices.
%  The two curves are $E\propto 1/l_\perp$ in the ratio $1.5$.  All at $\beta=2.60$ in $Z(6)$.}
%\label{fig__El80-120_lperpb2.60}
%\end{figure}

\begin{figure}[htb]
\begin	{center}
\leavevmode
\includegraphics[width=0.95\linewidth]{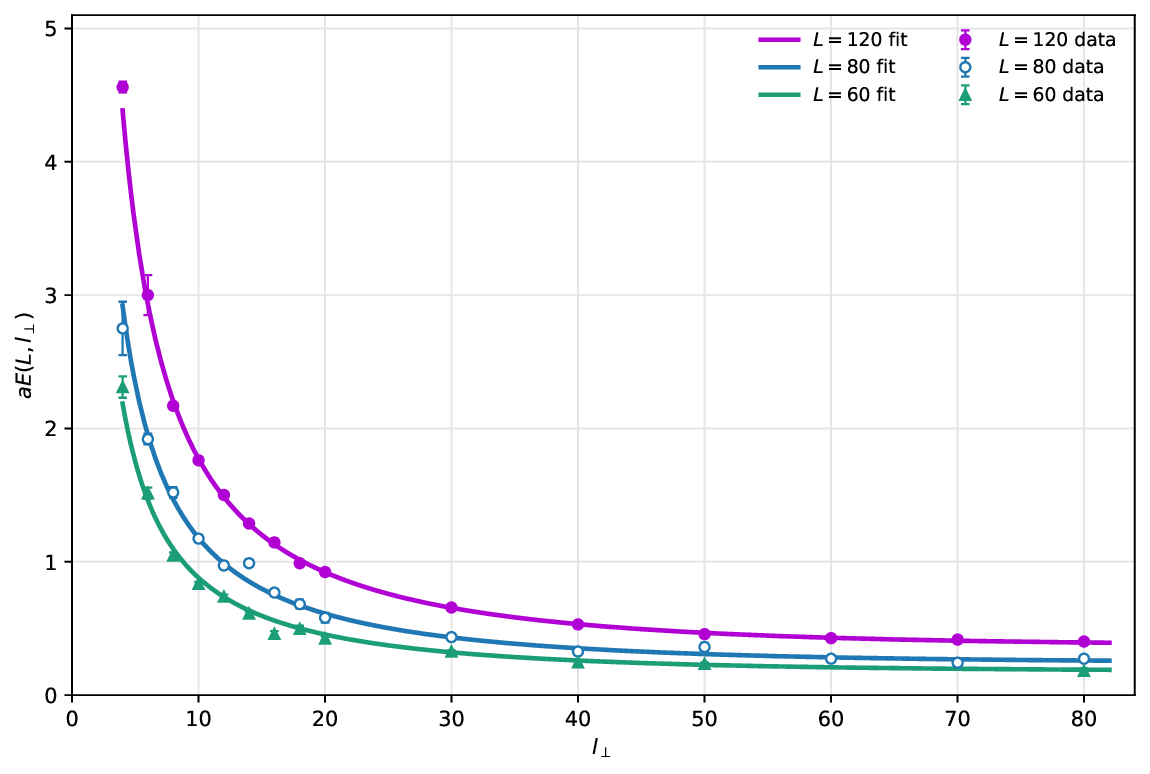}
\end	{center}
\caption{Energy of flux loops of length $La$, with $L=120$, $\bullet$, on
  $120\times l_\perp$ spatial lattices with $l_\perp\in [4,80]$; also for
  $L=80$, $\circ$, on $80\times l_\perp$ spatial lattices and for
  $L=60$, $\vartriangle$, on $60\times l_\perp$ spatial lattices.
  The solid curves are the simultaneous two parameter finite circle sine-Gordon
  fit described in the text, using the same values of $a^2\sigma$ and
  $aM_{0^{--}}$ for all three values of $L$. All at $\beta=2.60$ in $Z(6)$.}
\label{fig__El60-80-120_lperpb2.60}
\end{figure}

%\begin{figure}[htb]
%\begin	{center}
%\leavevmode
%\input	{./plot_El_b2.60.tex}
%\end	{center}
%\caption{Energy of flux loop of length $l$ on $l\times l_\perp$ spatial lattices at $\beta=2.60$,
%  with $l_\perp$ large.
%  Curve is a Nambu-Goto curve to guide the eye.}
%\label{fig__El_b2.60}
%\end{figure}

\begin{figure}[htb]
\begin	{center}
\leavevmode
\input	{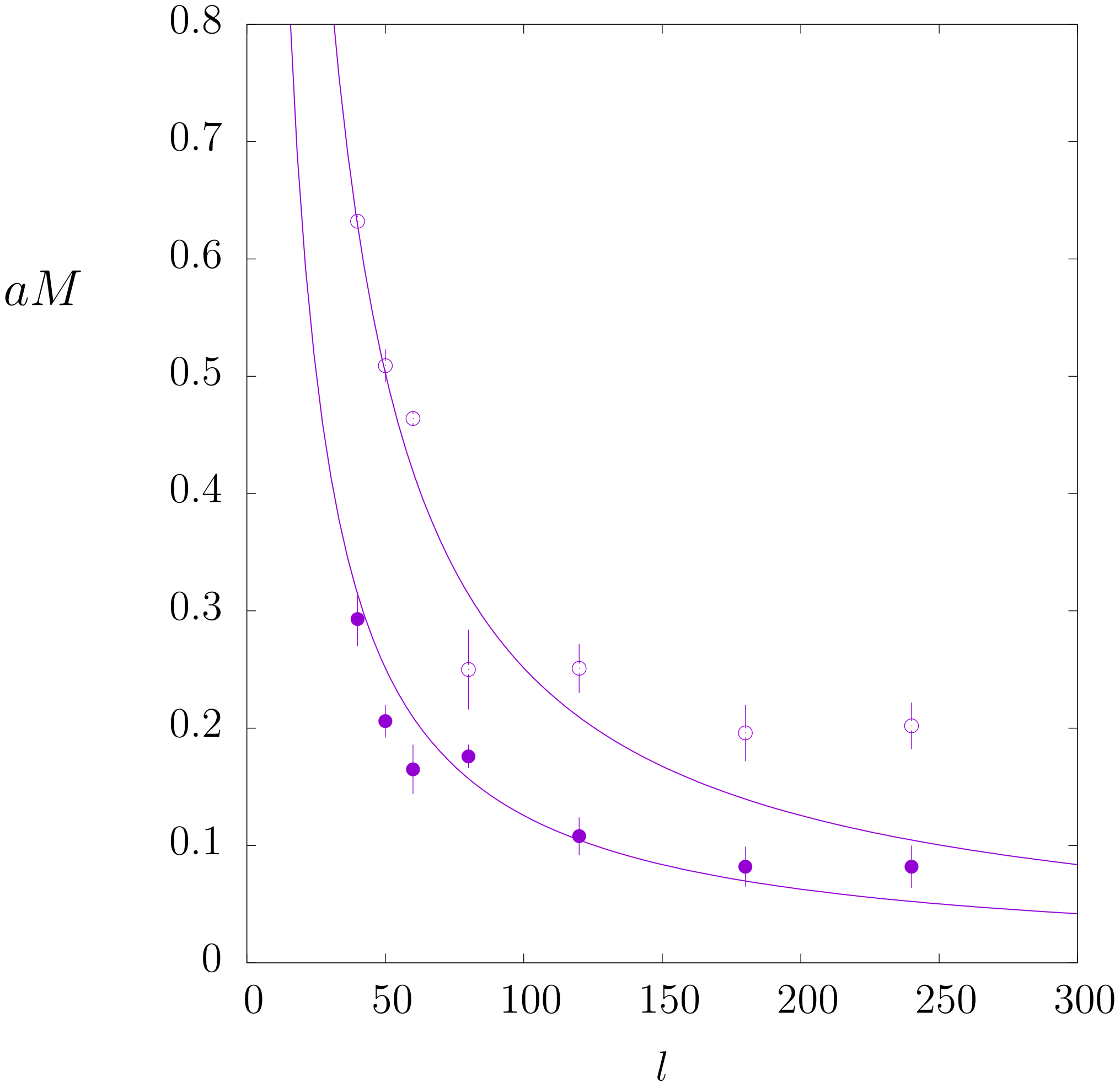}
\end	{center}
\caption{Lightest $0^{++}$, $\bullet$, and $0^{--}$, $\circ$, masses
  on $6\times l$ spatial lattices at $\beta=2.60$ in $Z(6)$. Lines 
  are predicted values, i.e. $4\pi/l$ and $8\pi/l$
  .}
\label{fig_m0mm0pp_l6_lperp_b2.60nn}
\end{figure}

%
%
%\subsection{Monopole density}
%\label{subsection_mon_density}

%\begin{figure}[htb]
%\begin	{center}
%\leavevmode
%\input	{./plot_MonV_Z6U1b.tex}
%\end	{center}
%\caption{Number of monopoles per $10^4$ lattice volume for $Z6$, $\bullet$,
%  and $U(1)$, $\circ$, after 5 `cooling' sweeps. Lattice size is $80^2100$
%  for $\beta \geq 2.60$. Lines are an exponential fit to $U(1)$ and a
%  power law fit to $Z(6)$.}
%\label{fig_Mon_Z6U1b}
%\end{figure}

\begin{figure}[htb]
\begin	{center}
\leavevmode
\input	{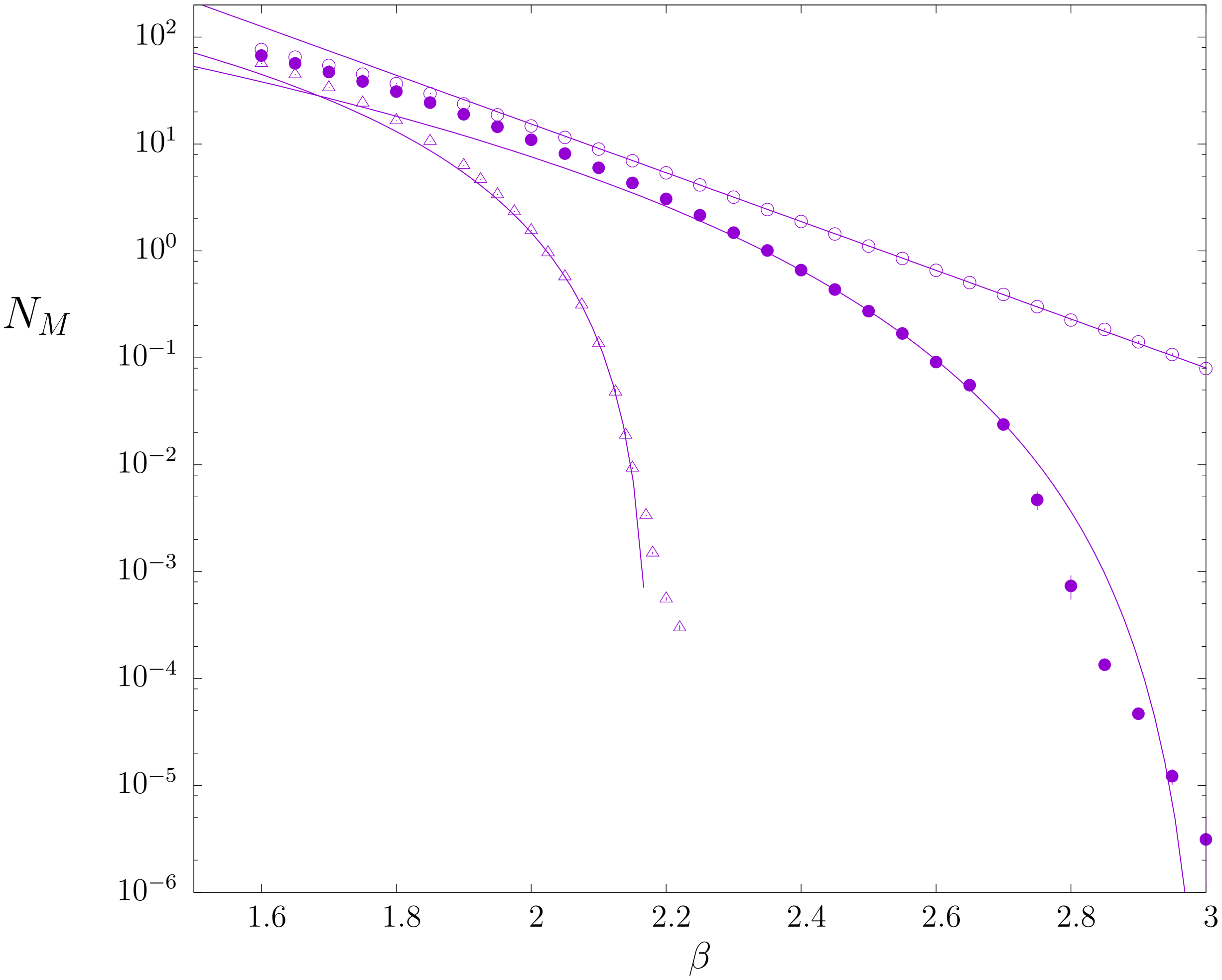}
\end	{center}
\caption{Number of monopoles per $10^4$ lattice cubes for $Z(5)$,
  $\vartriangle$,$ Z(6)$, $\bullet$,
  and $U(1)$, $\circ$, after 5 `cooling' sweeps. Lattice size is fixed at $80^2100$
  for $\beta \geq 2.60$ for $Z(6)$ and $U(1)$. Lines are an exponential fit
  to $U(1)$ and power law fits to $Z(5)$ and $Z(6)$.}
\label{fig_Mon_Z5Z6U1}
\end{figure}

\begin{figure}[htb]
\begin{center}
\leavevmode
\input{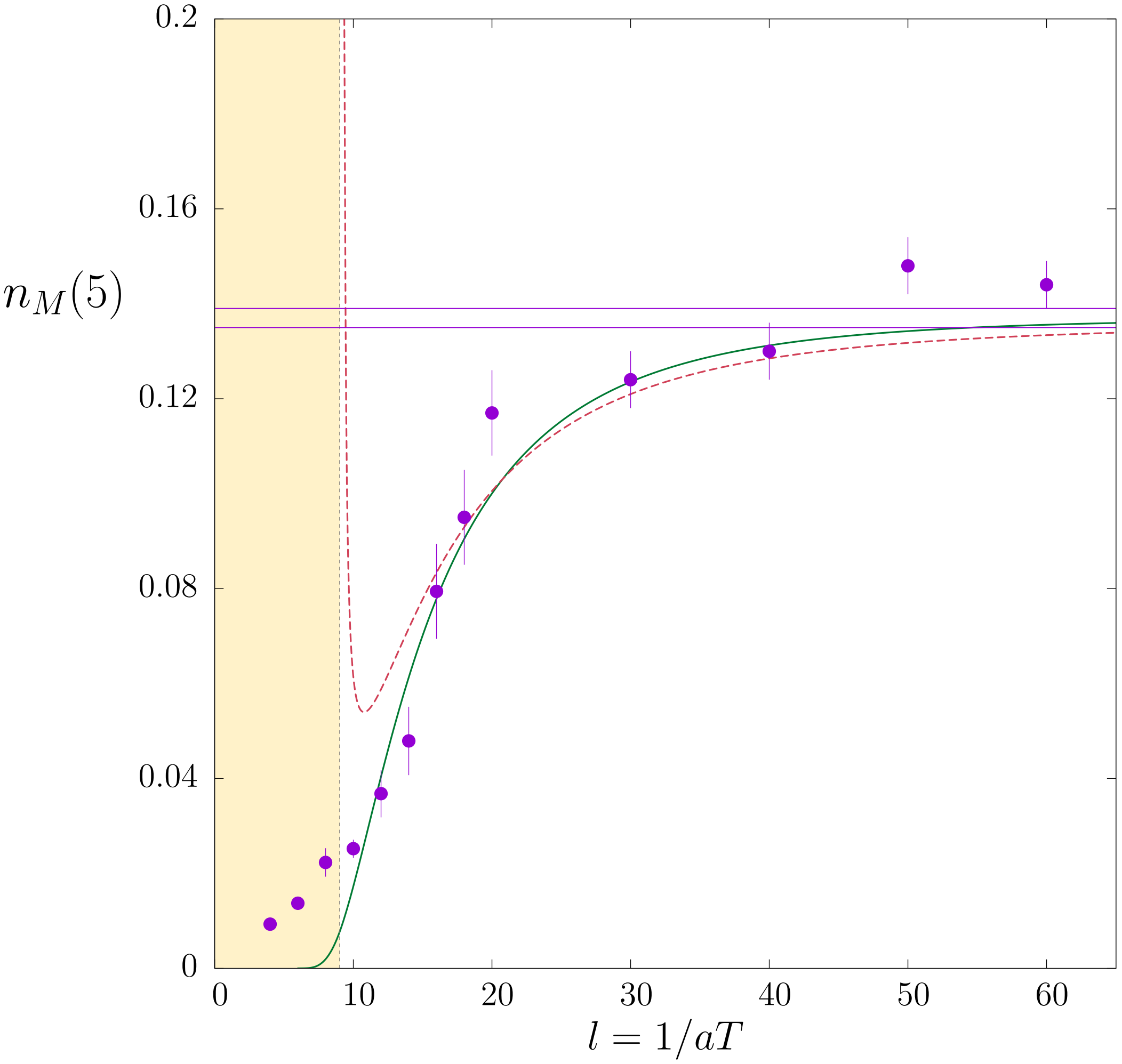}
\end{center}
\caption{The monopole-pair density from
Fig.~\ref{fig_monc5_l_yz120b2.60} compared with the heuristic estimate
(\ref{eqn_cooled_monopole_density}) (solid green) and the exact sine-Gordon
result for $\Delta<1$ (dashed red).  Both curves use the large volume
normalization $A_{\rm cool}$ from (\ref{Acool}).  The yellow region marks
$R M_{\rm gap}(\mathcal L)<1$, where finite transverse size effects become
important.}
\label{fig_monc5_l_yz120b2.60_sg}
\end{figure}

%
%
%\section{center symmetry breaking?}

\begin{figure}[htb]
\begin	{center}
\leavevmode
\input	{./plot_liney_l40b3.05.tex}
\end	{center}
\caption{Average Polyakov loop, $\bar{l}_y$, in $Z(6)$ on a $40^2100$ lattice at $\beta=3.05$,
  just above the phase transition,
  during a sequence of 200000 lattice fields with the real part $\bullet$ and the imaginary
  part, $\circ$, shown separately. Each average is over a bin of
  50 measurements with measurements every 20 lattice sweeps. The starting field has $\bar{l}_y=-1$,
  followed by 100000 thermalisation sweeps before any measurement.}
\label{fig_liney_l40b3.05}
\end{figure}

\begin{figure}[htb]
\begin	{center}
\leavevmode
\input	{./plot_linex_l40b3.00.tex}
\end	{center}
\caption{Average Polyakov loop, $\bar{l}_x$, in $Z(6)$ on a $40^2100$ lattice at $\beta=3.00$,
  just below the phase transition,
  during a sequence of 200000 lattice fields, with the real part $\bullet$ and the imaginary
  part, $\circ$, shown separately. Each average is over a bin of
  50 measurements with measurements every 20 lattice sweeps.  The starting field has $\bar{l}_x=+1$,
  followed by 100000 thermalisation sweeps before any measurement.}
\label{fig_linex_l40b3.00}
\end{figure}

\begin{figure}[htb]
\begin	{center}
\leavevmode
\input	{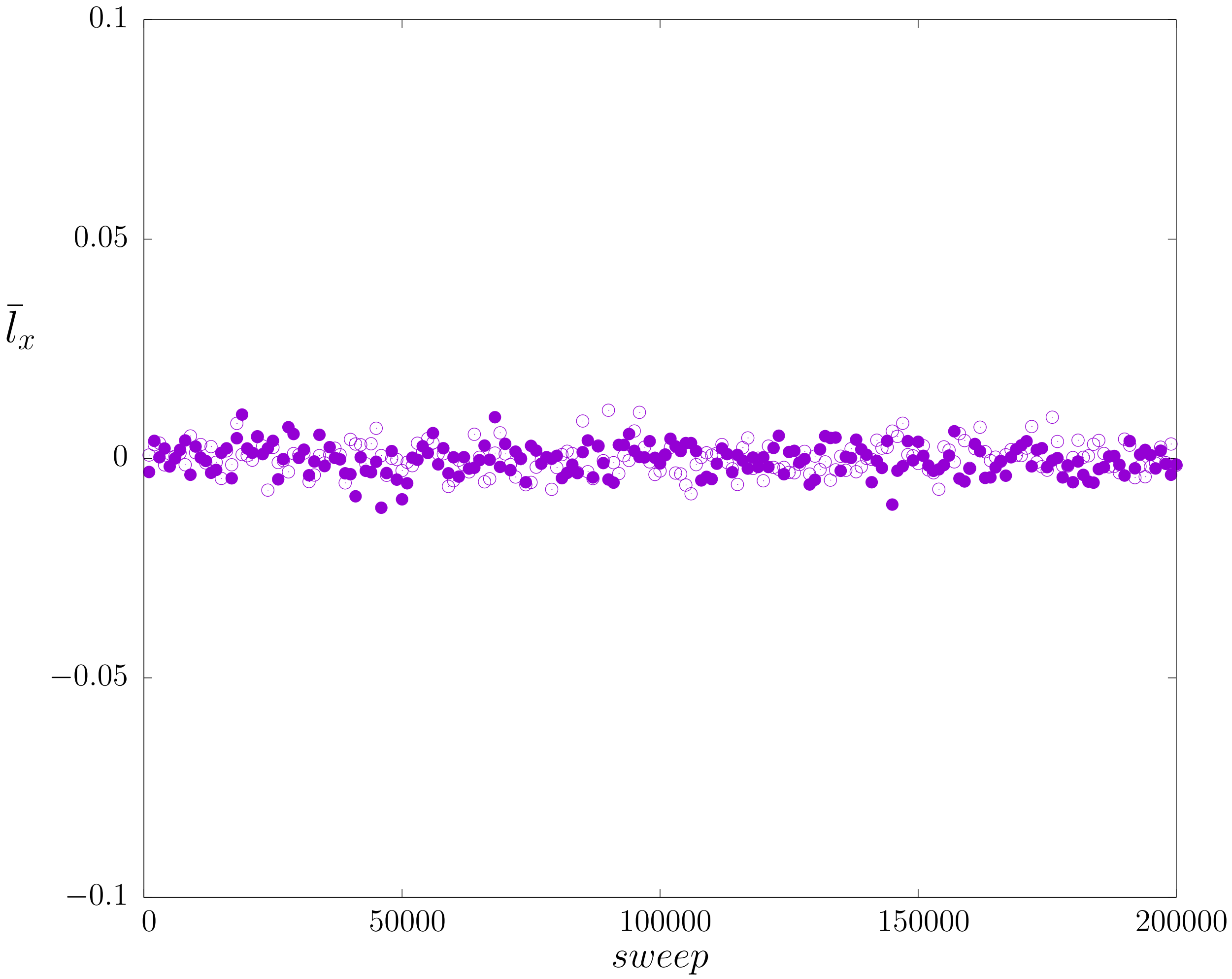}
\end	{center}
\caption{Average Polyakov loop, $\bar{l}_x$, in $Z(6)$ on a $40^2100$ lattice at $\beta=2.50$,
  well within the large volume confining phase,
  during a sequence of 200000 lattice fields, with the real part $\bullet$ and the imaginary
  part, $\circ$, shown separately. (Note expanded scale.) Each average is over a bin of
  50 measurements with measurements every 20 lattice sweeps.  The starting field has $\bar{l}_x=+1$,
  followed by 100000 thermalisation sweeps before any measurement.}
\label{fig_linex_l40b2.50}
\end{figure}

\begin{figure}[htb]
\begin	{center}
\leavevmode
\input	{./plot_linex_l80b2.95.tex}
\end	{center}
\caption{Average Polyakov loop, $\bar{l}_x$, in $Z(6)$ on a $80^2100$ lattice at $\beta=2.95$,
  in the small volume phase,
  during a sequence of 200000 lattice fields, with the real part $\bullet$ and the imaginary
  part, $\circ$, shown separately. (Note expanded scale.) Each average is over a bin of
  50 measurements with measurements every 20 lattice sweeps.  The starting field has $\bar{l}_x=+1$,
  followed by 100000 thermalisation sweeps before any measurement.}
\label{fig_linex_l80b2.95}
\end{figure}

\begin{figure}[htb]
\begin	{center}
\leavevmode
\input	{./plot_linex_l40b2.95.tex}
\end	{center}
\caption{Average Polyakov loop, $\bar{l}_x$, in $Z(6)$ on a $40^2100$ lattice at $\beta=2.95$,
  in the small volume phase,
  during a sequence of 200000 lattice fields, with the real part $\bullet$ and the imaginary
  part, $\circ$, shown separately. Each average is over a bin of
  50 measurements with measurements every 20 lattice sweeps.  The starting field has $\bar{l}_x=+1$,
  followed by 100000 thermalisation sweeps before any measurement.}
\label{fig_linex_l40b2.95}
\end{figure}

\begin{figure}[htb]
\begin	{center}
\leavevmode
\input	{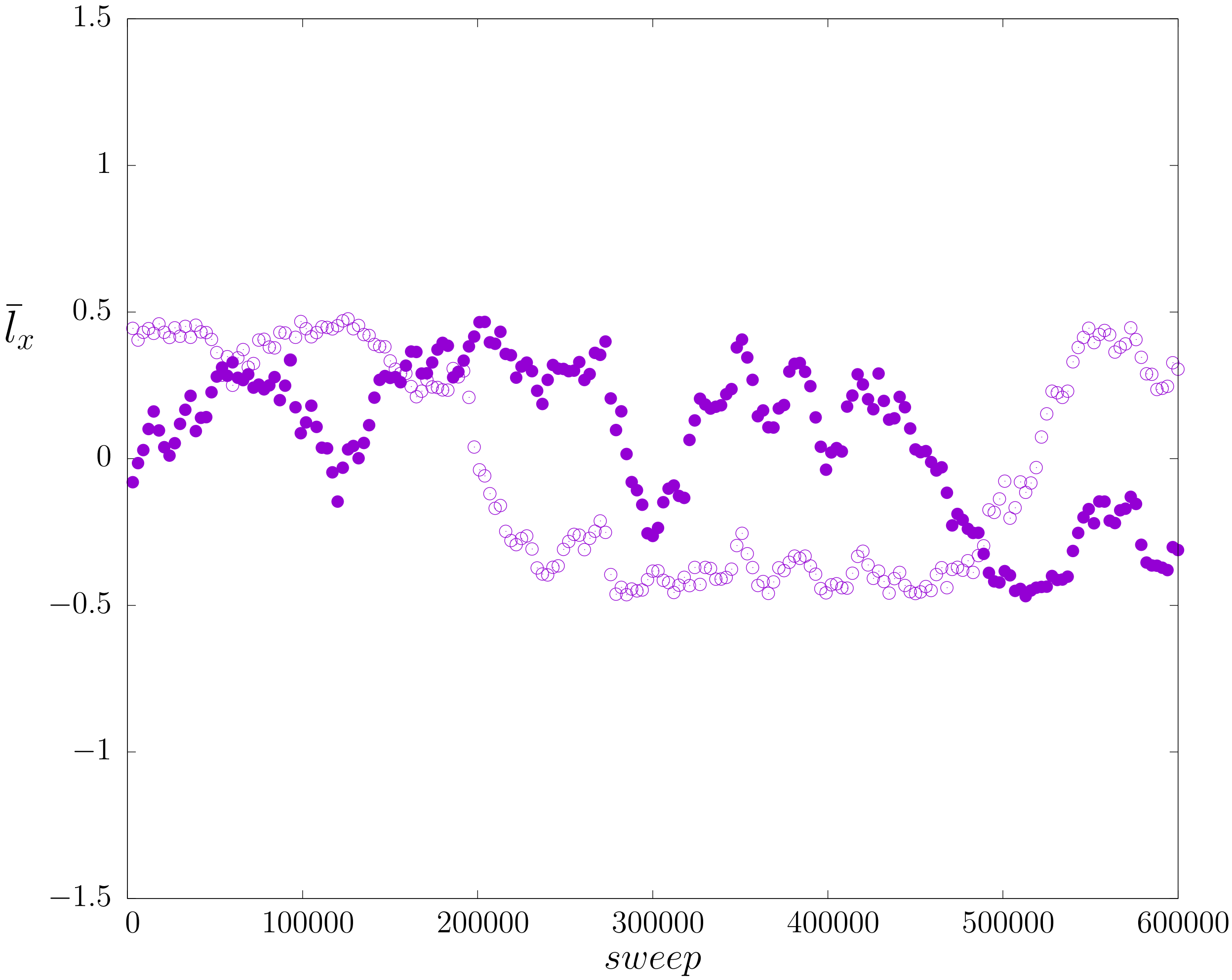}
\end	{center}
\caption{Average Polyakov loop, $\bar{l}_x$, in $Z(6)$ on a $6\times 240^2$ lattice at $\beta=2.60$,
  well within the high T phase,
  during a sequence of 600000 lattice fields, with the real part $\bullet$ and the imaginary
  part, $\circ$, shown separately.Each average is over a bin of
  150 measurements with measurements every 20 lattice sweeps.  The starting field has $\bar{l}_x=+1$,
  followed by 300000 thermalisation sweeps before any measurement.}
\label{fig_linex_l6y240b2.60}
\end{figure}

%\begin{figure}[htb]
%\begin	{center}
%\leavevmode
%\input	{./plot_linex_l4y120b2.60.tex}
%\end	{center}
%\caption{Average Polyakov loop, $\bar{l}_x$, in $Z(6)$ on a $4\times 120^2$ lattice at $\beta=2.60$
%  during a sequence of 1000000 lattice fields, with the real part $\bullet$ and the imaginary
%  part, $\circ$, shown separately.Each average is over a bin of
%  250 measurements with measurements every 20 lattice sweeps.  The starting field has $\bar{l}_x=+1$,
%  followed by 200000 thermalisation sweeps before any measurement.}
%\label{fig_linex_l4y120b2.60}
%\end{figure}

%\begin{figure}[htb]
%\begin	{center}
%\leavevmode
%\input	{./plot_linex_U1_l6y240b2.90.tex}
%\end	{center}
%\caption{Average Polyakov loop, $\bar{l}_x$, in $U(1)$ on a $6\times 240^2$ lattice at $\beta=2.90$
%  during a sequence of 2000000 lattice fields, with the real part $\bullet$ and the imaginary
%  part, $\circ$, shown separately. Each average is over a bin of
%  500 measurements with measurements every 20 lattice sweeps.  The starting field has $\bar{l}_x=+1$,
%  followed by 500000 thermalisation sweeps before any measurement.}
%\label{fig_linex_U1_l6y240b2.90}
%\end{figure}

\begin{figure}[htb]
\begin	{center}
\leavevmode
\input	{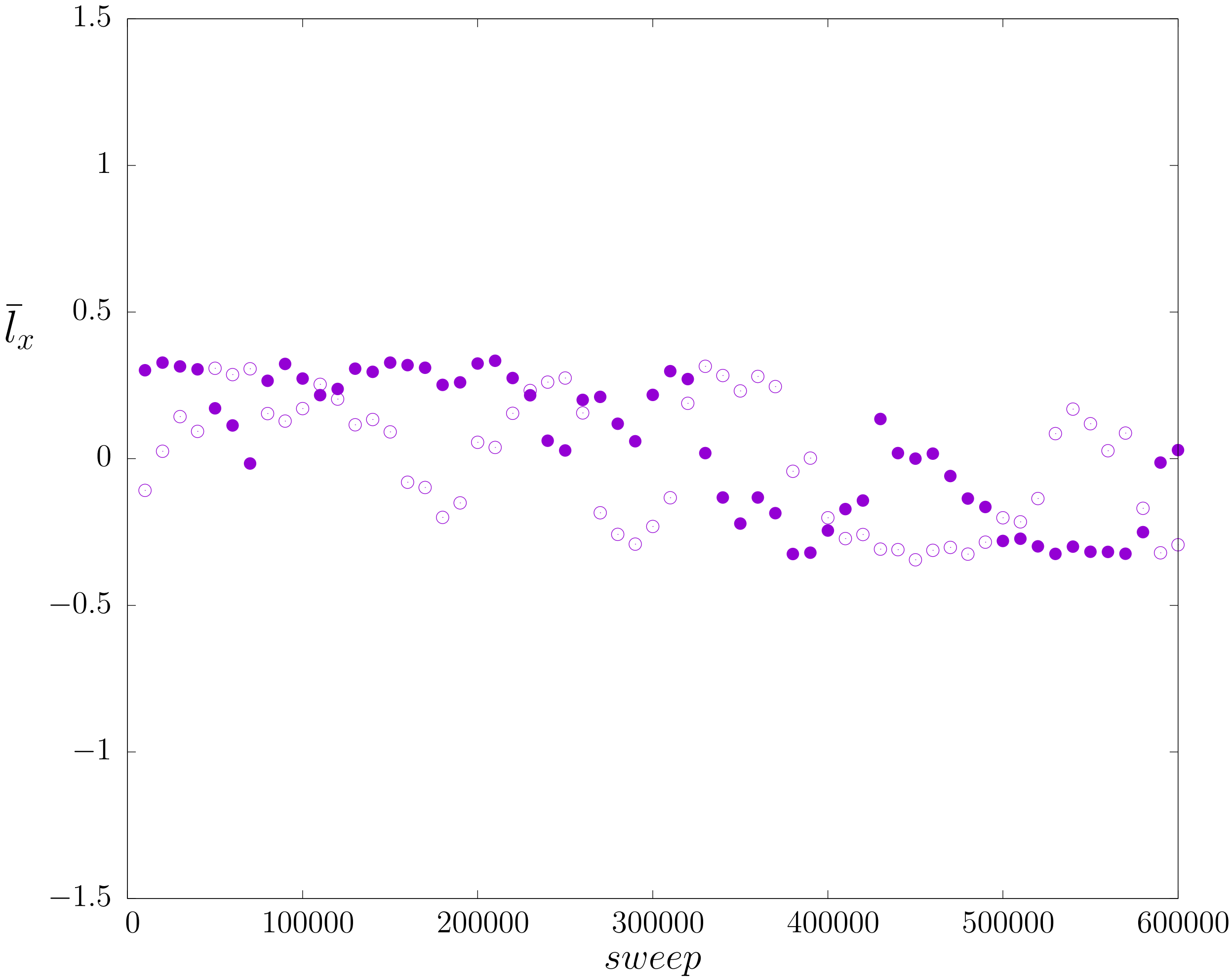}
\end	{center}
\caption{Average Polyakov loop, $\bar{l}_x$, in $U(1)$ on a $6\times 240^2$ lattice at $\beta=2.90$
  during a sequence of 600000 lattice fields, with the real part $\bullet$ and the imaginary
  part, $\circ$, shown separately. Each average is over a bin of
  500 measurements with measurements every 20 lattice sweeps.  The starting field has $\bar{l}_x=+1$,
  followed by 500000 thermalisation sweeps before any measurement.}
\label{fig_linex_U1_l6y240b2.90b}
\end{figure}

\clearpage

%
%
%\section{Open and closed vortices and confinement}

\begin{figure}[htb]
\begin	{center}
\leavevmode
\input	{./plot_histvorZ6_l28t48b1.90.tex}
\end	{center}
\caption{Total number of open ($\bullet$) and closed ($\circ$) vortex loops against their length $l_v$ 
  (in bins of width 10) summed over 500 well separated $28^248$ $Z(6)$ fields at $\beta=1.90$ after 5 cools.
  Average number of $M\bar{M}$ pairs is $\sim 72.0$.}
\label{fig_histvorZ6_l28t48b1.90}
\end{figure}

\begin{figure}[htb]
\begin	{center}
\leavevmode
\input	{./plot_histVlongZ6_l28t48b1.90.tex}
\end	{center}
\caption{Total number of the longest (in each field) open ($\bullet$) and closed ($\circ$) vortex
  loops against their length $l_v$ (in
  bins of width 10) summed over 500 well separated $28^248$ $Z(6)$ fields at $\beta=1.90$ after 5 cools.}
\label{fig_histVlongZ6_l28t48b1.90}
\end{figure}

\begin{figure}[htb]
\begin	{center}
\leavevmode
\input	{./plot_histvorZ6_l40t60b2.35cl5.tex}
\end	{center}
\caption{Total number of open ($\bullet$) and closed ($\circ$) vortex loops against
  their length $l_v$ (in
  bins of width 100) summed over 500 well separated $40^260$ $Z(6)$ fields at $\beta=2.35$ after 5 cools.
  Average number of $M\bar{M}$ pairs is $\sim 10.4$.}
\label{fig_histvorZ6_l40t60b2.35cl5}
\end{figure}

\begin{figure}[htb]
\begin	{center}
\leavevmode
\input	{./plot_histVlongZ6_l40t60b2.35cl5.tex}
\end	{center}
\caption{Total number of longest (in each field) open ($\bullet$) and closed ($\circ$) vortex
  loops against their length $l_v$ (in
  bins of width 100) for 500 well separated $40^260$ $Z(6)$ fields at $\beta=2.35$ after 5 cools.}
\label{fig_histVlongZ6_l40t60b2.35cl5}
\end{figure}

\begin{figure}[htb]
\begin	{center}
\leavevmode
\input	{./plot_histvorZ6_l40t60b2.35cl0.tex}
\end	{center}
\caption{Total number of open ($\bullet$) and closed ($\circ$) vortex loops against
  their length $l_v$ (in
  bins of width 100) summed over 500 well separated $40^260$ $Z(6)$ fields at $\beta=2.35$ without any cooling.
  Average number of $M\bar{M}$ pairs is $\sim 26.8$.}
\label{fig_histvorZ6_l40t60b2.35cl0}
\end{figure}

\begin{figure}[htb]
\begin	{center}
\leavevmode
\input	{./plot_histVlongZ6_l40t60b2.35cl0.tex}
\end	{center}
\caption{Total number of longest (in each field) open ($\bullet$) and closed ($\circ$) vortex
  loops against their length $l_v$ (in
  bins of width 100) for 500 well separated $40^260$ $Z(6)$ fields at $\beta=2.35$ without any cooling.}
\label{fig_histVlongZ6_l40t60b2.35cl0}
\end{figure}

\begin{figure}[htb]
\begin	{center}
\leavevmode
\input	{./plot_histvorZ6_l80t100b2.60.tex}
\end	{center}
\caption{Total number  of open ($\bullet$) and closed ($\circ$) vortex loops against
  their length $l_v$ (in
  bins of width 100) summed over 500 well separated $80^2100$ $Z(6)$ fields at $\beta=2.60$ after 5 cools.
  Average number of $M\bar{M}$ pairs is $\sim 5.8$.}
\label{fig_histvorZ6_l80t100b2.60}
\end{figure}

\begin{figure}[htb]
\begin	{center}
\leavevmode
\input	{./plot_histVlongZ6_l80t100b2.60.tex}
\end	{center}
\caption{Total number of longest (in each field) open ($\bullet$) and closed ($\circ$) vortex
  loops against their length $l_v$ (in
  bins of width 100) for 500 well separated $80^2100$ $Z(6)$ fields at $\beta=2.60$ after 5 cools.}
\label{fig_histVlongZ6_l80t100b2.60}
\end{figure}

\begin{figure}[htb]
\begin	{center}
\leavevmode
\input	{./plot_histvorcZ6_l80t100b2.95.tex}
\end	{center}
\caption{Total number of closed vortex loops at $\beta=2.95$ ($\circ$) 
  against their length $l_v$ (in bins of width 100) summed over 500 well separated
  $80^2100$ $Z(6)$ fields after 5 cools: in the small volume phase.
  Number of $M\bar{M}$ pairs, and open vortex loops is zero.}
\label{fig_histvorcZ6_l80t100b2.95}
\end{figure}

\begin{figure}[htb]
\begin	{center}
\leavevmode
\input	{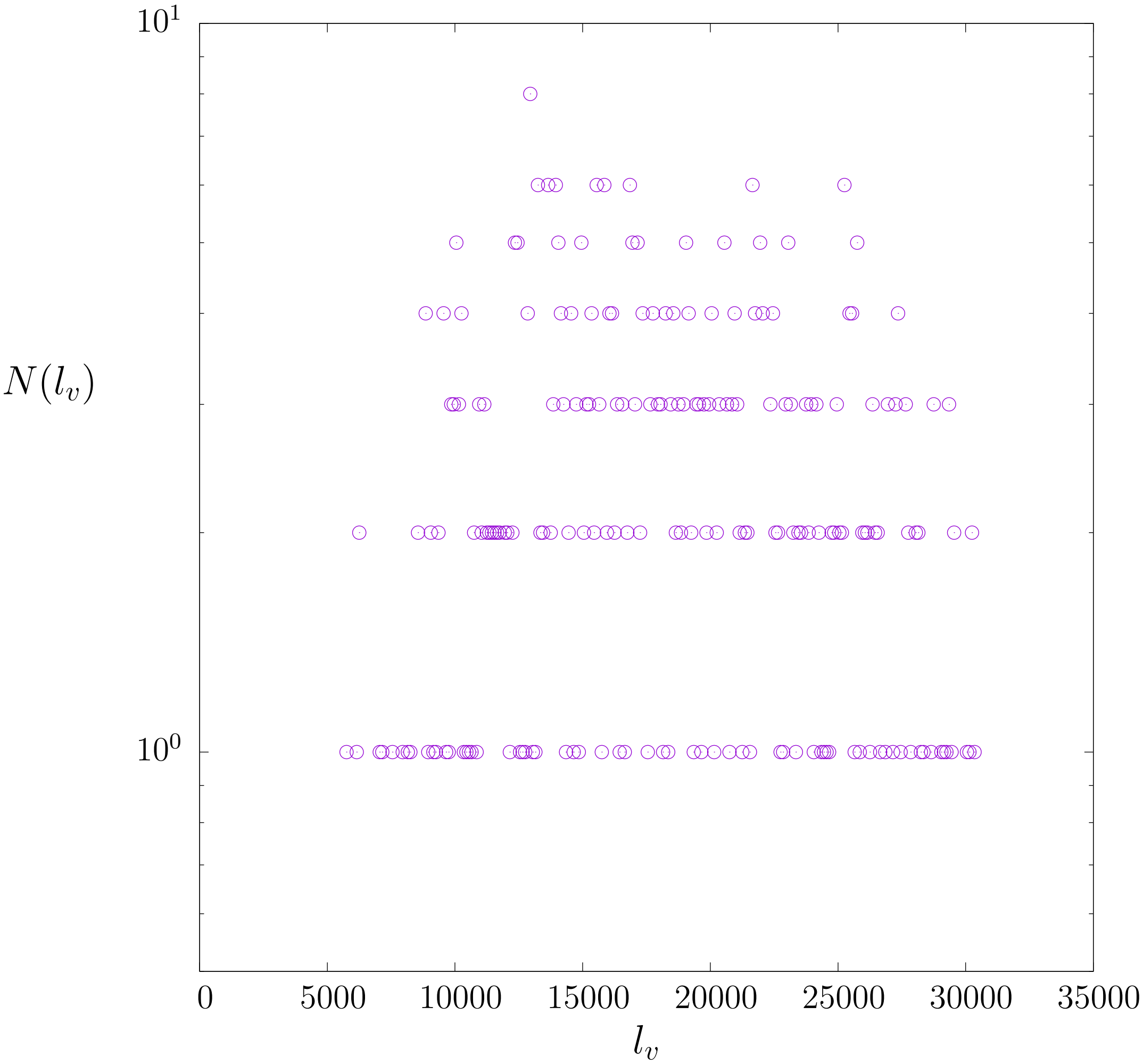}
\end	{center}
\caption{Total number of longest (in each field) closed ($\circ$) vortex loops against
  their length $l_v$ (in
  bins of width 100) for 500 well separated $80^2100$ $Z(6)$ fields at $\beta=2.95$,
  after 5 cools: in the small volume phase.}
\label{fig_histVclongZ6_l80t100b2.95}
\end{figure}

\begin{figure}[htb]
\begin	{center}
\leavevmode
\input	{./plot_histvorZ7_l80t100b2.95.tex}
\end	{center}
\caption{Total number of open ($\bullet$) and closed ($\circ$) vortex loops against
  their length $l_v$ (in bins of width 100)
  summed over 500 well separated $80^2100$ $Z7$ fields at $\beta=2.95$ after 5 cools.
  Average number of $M\bar{M}$ pairs is $\sim 4.5$.}
\label{fig_histvorZ7_l80t100b2.95}
\end{figure}

\begin{figure}[htb]
\begin	{center}
\leavevmode
\input	{./plot_histvorcZ6_l40t100b2.95.tex}
\end	{center}
\caption{Total number of closed vortex loops at $\beta=2.95$ ($\circ$) 
  against their length $l_v$ (in bins of width 100) summed over 500
  well separated $40^2100$ $Z(6)$ fields
  after 5 cools: in the small volume phase.
  Number of $M\bar{M}$ pairs, and open vortex loops is zero.}
\label{fig_histvorcZ6_l40t100b2.95}
\end{figure}

\begin{figure}[htb]
\begin	{center}
\leavevmode
\input	{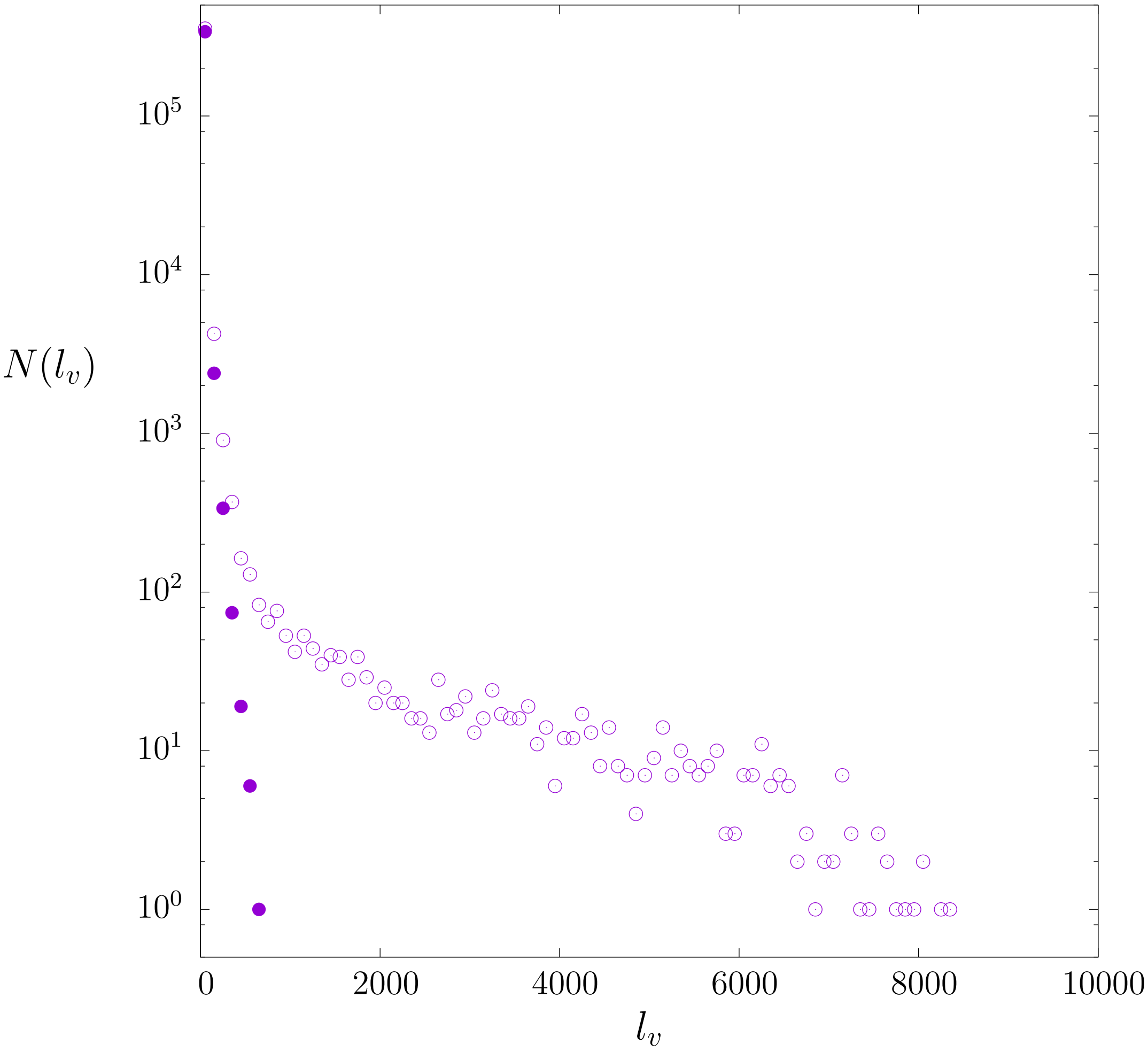}
\end	{center}
\caption{Total number of closed vortex loops at $\beta=3.00$ ($\circ$) and  $\beta=3.02$ ($\bullet$)
  against their length $l_v$ (in bins of width 100) summed over 500 well separated $80^2100$ $Z(6)$ fields
  after 5 cools: in the small volume phase just below the phase transition and just above, respectively.
  Number of $M\bar{M}$ pairs is zero in both cases.}
\label{fig_histvorcZ6_l80t100b3.00.302}
\end{figure}

\begin{figure}[htb]
\begin	{center}
\leavevmode
\input	{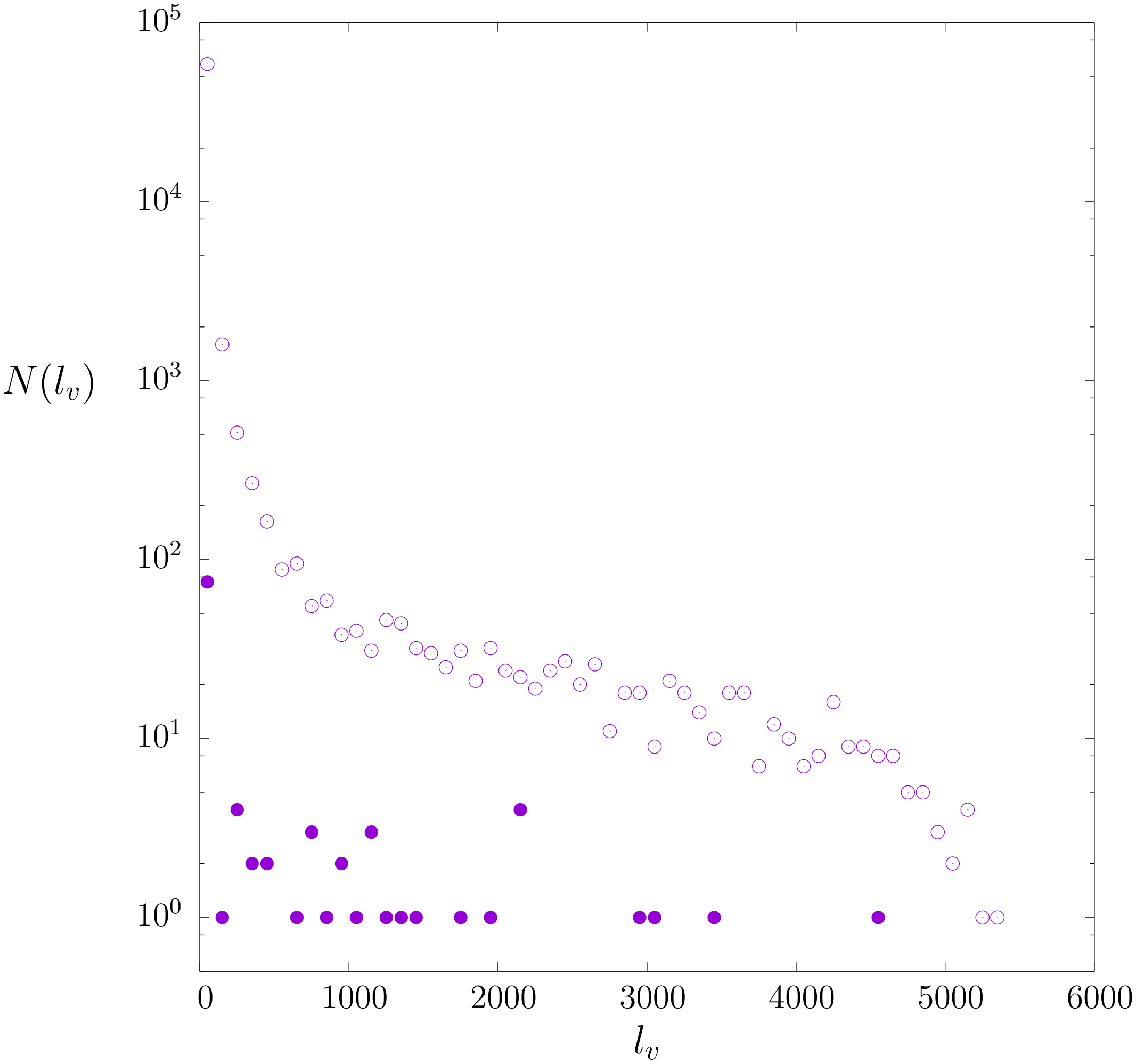}
\end	{center}
\caption{Total number of of open ($\bullet$) and closed ($\circ$) vortex loops against
  their length $l_v$ (in bins of width 100)
  summed over 500 well separated $80^26$ $Z(6)$ fields at $\beta=2.60$ after 5 cools:
  in the high $aT=1/6$ deconfined phase.
  Average number of $M\bar{M}$ pairs is $\sim 0.036$.}
\label{fig_histvorZ6_x6yt80b2.60}
\end{figure}

\begin{figure}[htb]
\begin	{center}
\leavevmode
\input	{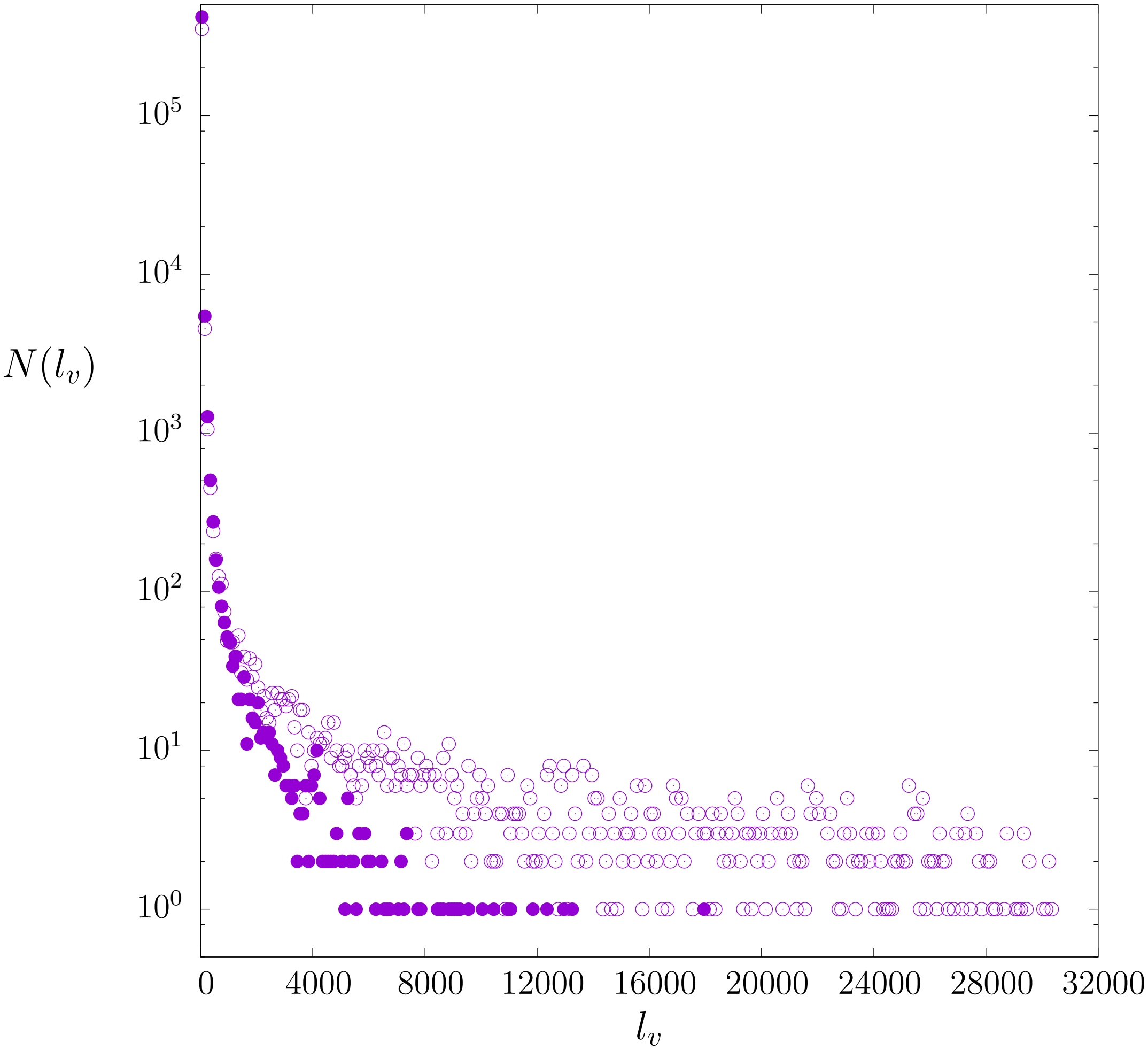}
\end	{center}
\caption{Total number of closed vortex loops at $\beta=2.95$ ($\circ$) and at $\beta=2.60$ ($\bullet$) 
  against their length $l_v$ (in bins of width 100) summed over 500 well sepaerated $80^2100$ $Z(6)$ fields,
  after 5 cools: in the small and large volume phases respectively.}
\label{fig_histvorcZ6_l80t100b2.95b2.60}
\end{figure}

\
\begin{figure}[htb]
\begin	{center}
\leavevmode
\input	{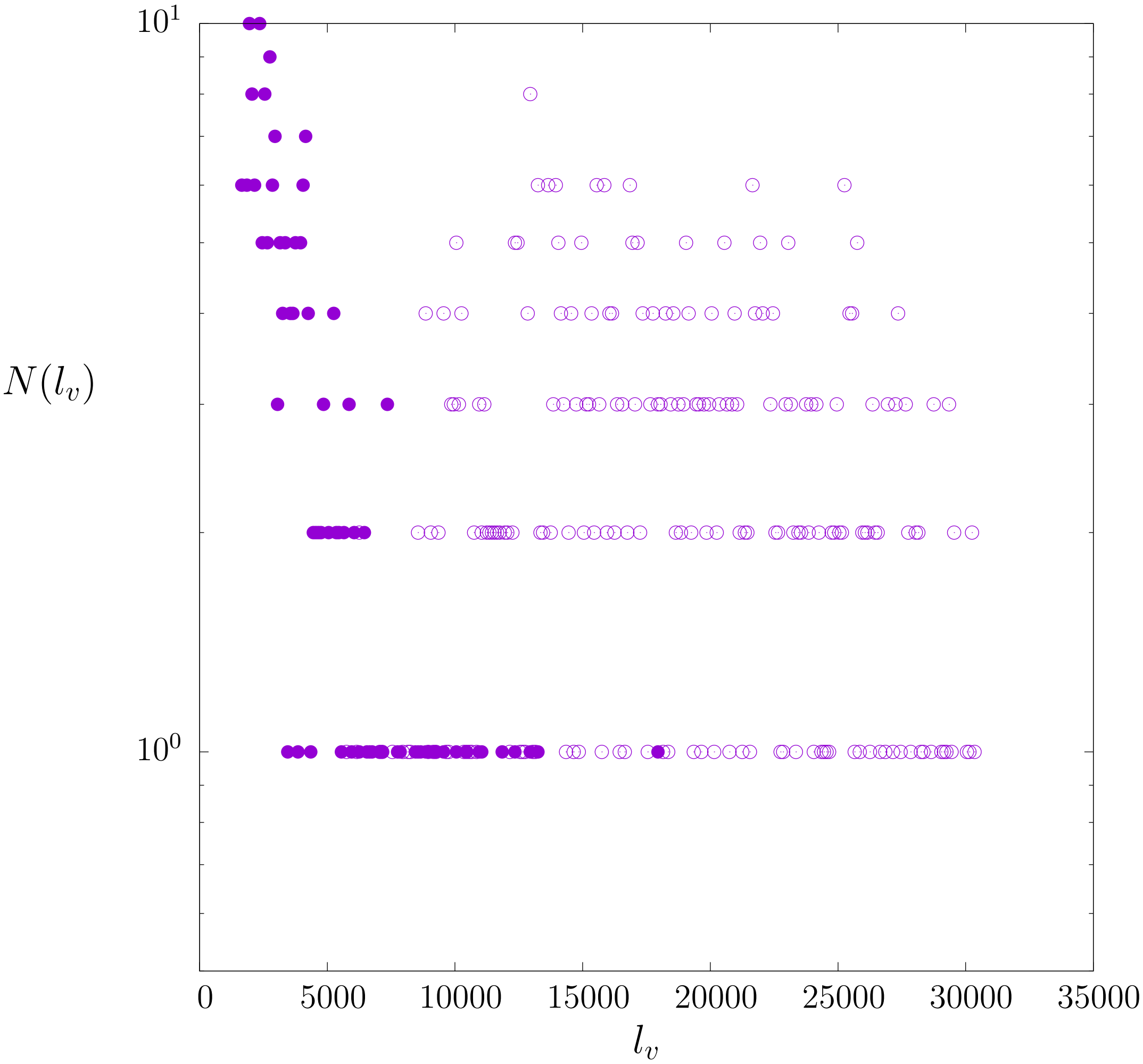}
\end	{center}
\caption{Total number of longest closed vortex loops against length $l_v$ (in
  bins of width 100) for 500 well sepaerated $80^2100$ $Z(6)$ fields at $\beta=2.95$ ($\circ$) and at
  $\beta=2.60$ ($\bullet$), after 5 cools.}
\label{fig_histVclongZ6_l80t100b2.95b2.60}
\end{figure}

\clearpage

%
%
%\section{Smearing and blocking: $Z(N)$ or $U(1)$}

% from mteper/papers_25/d3ZNU1/Notes_MT/Note_Jan24/Figs

% from mteper/papers_25/d3ZNU1/Notes_MT/Note_Jan24/Figs

% from mteper/papers_25/d3ZNU1/Notes_MT/Note_Jan24/Figs

% from mteper/papers_25/d3ZNU1/Notes_MT/Note_Jan24/Figs

%
%
%\section{{Finite volume corrections}}

\begin{figure}[htb]
\begin	{center}
\leavevmode
\input	{./plot_k1fit_U1b2.2.tex}
\end	{center}
\caption{Estimates, $a^2\sigma(l)$,  of the asymptotic string tension, $a^2\sigma$,
  calculated from winding flux tubes of length $l$ in $U(1)$ at $\beta=2.20$. For
  three `models' for the finite-$l$ corrections: Nambu-Goto eqn(\ref{eqn_NG}), $\bullet$;
  only the leading (Luscher) correction, $\circ$; no correction, $\ast$.
  Line is best estimate of asymptotic string tension. Points shifted for clarity.}
\label{fig_k1fit_U1b2.2}
\end{figure}

\begin{figure}[htb]
\begin	{center}
\leavevmode
\input	{./plot_k1fit_Z6b2.2.tex}
\end	{center}
\caption{Estimates, $a^2\sigma(l)$,  of the asymptotic string tension, $a^2\sigma$,
  calculated from winding flux tubes of length $l$ in $Z(6)$ at $\beta=2.20$. For
  three `models' for the finite-$l$ corrections: Nambu-Goto eqn(\ref{eqn_NG}), $\bullet$;
  only the leading (Luscher) correction, $\circ$; no correction, $\ast$.
  Line is best estimate of asymptotic string tension. Points shifted for clarity.}
\label{fig_k1fit_Z6b2.2}
\end{figure}

%
%
%\section{Monopoles, vortices and confinement on cooled fields}

\clearpage

\end{document}